\pdfoutput=1
\documentclass[%
 amsmath,amssymb,
 aps,
 pre,
 twocolumn,
]{revtex4-2}

\usepackage{graphicx}
\usepackage{dcolumn}%
\usepackage{bm}
\usepackage{hyperref}
\usepackage{lipsum}
\usepackage{color}
\usepackage{cancel}
\usepackage{mathtools}
\usepackage{mathrsfs} %
\usepackage[T1]{fontenc}
\usepackage{tikz}
\usepackage{multirow}

\usepackage{amsmath,amsfonts,bm}
\usepackage{dsfont}

\DeclareMathAlphabet{\mathsfit}{\encodingdefault}{\sfdefault}{m}{sl}
\SetMathAlphabet{\mathsfit}{bold}{\encodingdefault}{\sfdefault}{bx}{n}

\newcommand{\R}{\mathbb{R}}

\newcommand{\reg}{\lambda}

\DeclareMathOperator*{\argmin}{arg\,min}

\DeclareMathOperator{\sign}{sign}

\DeclareMathOperator{\tr}{tr}

\newcommand{\norm}[1]{\left\lVert#1\right\rVert}
\newcommand{\magn}[1]{\left\lvert#1\right\rvert}

\definecolor{resultframe}{rgb}{0.46,0.52,0.64}
\definecolor{resultfill}{rgb}{0.97,0.98,1.00}
\newsavebox{\resultboxsavebox}

\newcommand{\evalbelow}[2]{\mathop{\Big[#1\Big]}\limits_{\lvert#2}}
\usepackage{amsthm}

\def\reg#1{} 

\begin{document} 

\title{Self-assembly of a compartmentalized extracellular matrix \\ through polymerization-induced phase separation}

\author{Anand Srinivasan}
\email[]{as3273@cam.ac.uk}
\affiliation{Department of Applied Mathematics and Theoretical 
Physics, Centre for Mathematical Sciences,\\ University of Cambridge, Wilberforce Road, Cambridge CB3 0WA, 
United Kingdom}

\author{Jane Chui} 
\email[]{yyjc2@cam.ac.uk}
\affiliation{Department of Applied Mathematics and Theoretical 
Physics, Centre for Mathematical Sciences,\\ University of Cambridge, Wilberforce Road, Cambridge CB3 0WA, 
United Kingdom}

\author{Raymond E. Goldstein}
\email[]{R.E.Goldstein@damtp.cam.ac.uk}
\affiliation{Department of Applied Mathematics and Theoretical 
Physics, Centre for Mathematical Sciences,\\ University of Cambridge, Wilberforce Road, Cambridge CB3 0WA, 
United Kingdom}

\date{\today}

\begin{abstract}
Some of the simplest multicellular organisms build a multilayered, complex extracellular matrix (ECM) which is responsible for holding them together; in these organisms, the ECM is essentially what classifies them as multicellular. In the spherical green alga \textit{Volvox carteri}, one such hallmark structure compartmentalizes the outer somatic cell monolayer (comprising \textit{Chlamydomonas}-like cells) in an epithelium-like assembly which is remarkably close to a Voronoi tessellation, thought to be load-bearing and to selectively restrict the diffusion of further cellular products. These structures are understood as self-assembling polymeric networks comprising proteins secreted into the shared extracellular bulk. Yet, following observation of this striking polyhedral gel meshwork for over a century, there exists no proposed theoretical mechanism underlying its assembly. In this work, we propose that a minimal explanation comprising decreasing miscibility of crosslinking proteins and cell surface wetting is sufficient to assemble these sharply  tessellated gels. To investigate this, we develop a general extension of Model B (the Cahn-Hilliard equation) to a multi-component mixture in which each phase may separately polymerize and gel. We develop the first full finite-strain theory of such an aging mixture, in which gelation and demixing occur simultaneously with gel material response determined by the history of crosslinking in the varying states of the mixture's strain. We discretize the underlying (Onsager) variational principle and use convex-splitting to deduce an energy-stable finite element scheme, enforcing wetting boundary conditions against complex geometries via the diffuse-domain method (DDM). Over a range of crosslinking rates and surface tensions (gradient penalties), such Voronoi-like gelled structures with sharp near-polyhedral walls form robustly, dividing the space between cells at their midpoints. We hypothesize that the sharpening mechanism is fundamentally a polymerization-demixing feedback, to be confirmed through \textit{in vivo} time-lapse developmental study. 
\end{abstract}

\maketitle

\section{Introduction}

\reg{\it Reaction-diffusion pattern formation.}
Since Turing's original work \cite{turing_chemical_1952}, diffusion- or mobility-driven pattern formation has been established as a mechanism of symmetry-breaking in chemically reacting systems.
Differing mobilities of a reactive pair of chemical species\textemdash termed \textit{morphogens}, with one typically acting as an activator and the other an inhibitor\textemdash produce, at different balances of reaction rates and diffusivities, a variety of droplet and labyrinthine morphologies \cite{kuramoto_chemical_1984,kondo_reaction-diffusion_2010} not commonly encountered in single-component diffusion processes.
The striking regularity of certain patterns, particularly stripe- and droplet-patterns, resulting from these instabilities is remarkable.
This led naturally to longstanding hypotheses that such simple self-assembly mechanisms, whether implemented by cells or bulk chemical reactions \cite{winfree_rotating_1974}, may underlie many observed patterned morphologies across the animal kingdom, such as striped and spotted coats \cite{murray_how_1988}.
While shown to govern population-level cellular dynamics, particularly in skin color patterning \cite{milinkovitch_unreasonable_2023}, this model still raises certain difficulties from the perspective of biological implementation, including the (general) domain-independence of pattern lengthscales and the realization of large enough mobility ratios in the case of reacting morphogens.
Other approaches inspired by the Ising model \cite{zakany_lizard_2022} propose alternative, stochastic mechanisms for symmetry-breaking.

\reg{\it Patterns from phase separation.}
Thermodynamic phase separation \cite{flory_thermodynamics_1942,cahn_free_1958} is another mechanism by which symmetry is broken.
In the simplest form, mixture components with volume-fractions $\phi \in [0, 1]$, $(1-\phi)$ have a free energy density of mixing
\begin{align}
    \label{eq:fe_intro}
    \frac{g(\phi)}{k_BT} &= \frac{\phi}{N}\log\phi + (1-\phi)\log(1-\phi) + \chi\phi(1-\phi),
\end{align}
with $N$ the degree of polymerization of phase $\phi$.
This density is in general nonconvex due to energetically unfavorable interactions $\chi$ between the two phases.
\textit{Spinodal decomposition} \cite{cahn_spinodal_1961}, demixing from a spatially homogeneous state, occurs spontaneously\textemdash without the need for nucleation\textemdash due to the nonconvexity \eqref{eq:fe_intro} and leads eventually to the formation of droplet and bicontinuous patterns.
Originally used to model binary mixtures of metal alloys \cite{cahn_free_1958}, a spatial regularization term %
$\kappa |\nabla \phi|^2/2$ is added to \eqref{eq:fe_intro} as a long-wavelength approximation of a nonlocal counterpart to the pointwise interaction $\chi\phi(1-\phi)$ (under symmetry considerations; a self-contained argument is in the Appendix, \eqref{eq:E_nonlocal_appendix}).
This gives rise to the Cahn-Hilliard equation, with free energy of the Ginzburg-Landau form
\begin{align}
    \label{eq:E_intro}
    E &= \int_\Omega \Big[g(\phi) + \frac{\kappa}{2}|\nabla \phi|^2\Big]\,dx,
\end{align}
with the interfacial constant $\kappa$.
More recently, it has been discovered \cite{hyman_liquid-liquid_2014,brangwynne_polymer_2015,boeynaems_protein_2018,tanaka_viscoelastic_2022} that the same principle underlies the formation of several membrane-less compartmentalizations and other biomolecular condensates within the intracellular space.
In this case, Flory-Huggins solution theory \cite{flory_thermodynamics_1942} motivates the free energy of mixing \eqref{eq:fe_intro} of one or more poorly miscible biopolymers in solution.

\reg{\it Surface-directed patterning.}
Surface thermodynamics \cite{zhao_theory_2024} at the cell membrane provides a clear route to domain-dependence of the resulting patterns; in the intracellular case, wetting of phase-separated polymers against vesicle surfaces arrests coarsening, even leading to membrane deformation \cite{su_kinetic_2024}.
Wetting phenomena and other surface dynamics are captured by a genuine surface free energy $E_\Gamma$ analogous to that in the bulk \eqref{eq:E_intro}, resulting in a dynamically or statically bulk-surface coupled system \cite{zhao_theory_2024}.
The former is often referred to as the Cahn-Hilliard equation with dynamic boundary conditions \cite{liu_energetic_2019}.
Even in the static case, surfaces which present distinct affinities to chemical species (relative to the bulk, or to one another) have long been known to significantly alter the course of pattern formation during coarsening by imposing an alignment on wave vectors normal to them, a process termed \textit{surface-directed spinodal decomposition} \cite{jones_surface-directed_1991,puri_surface-directed_1992}.
This has been harnessed in synthetic materials by introducing patterned surfaces \cite{kielhorn_phase_1999} as well as isotropically \cite{herzig_bicontinuous_2007} and anisotropically \cite{krekhov_periodic_2013} wetting free-floating particles in order to favor the formation of certain patterns and lengthscales.
In cell biology, dynamically bulk-surface coupled Cahn-Hilliard systems have been used to model the formation of lipid rafts via surface phase-separation within cell membranes \cite{garcke_coupled_2016}.

\reg{\it Role of phase separation in the ECM.}
Liquid-liquid phase separation (LLPS) in cell biology has focused primarily on compartmentalization of the intracellular space \cite{hyman_liquid-liquid_2014,brangwynne_polymer_2015}, but 
phase separation is also a mechanism of extracellular matrix (ECM) self-assembly \cite{xie_designer_2025}. 
Coacervation of ECM proteins, such as elastin \cite{reichheld_direct_2017}, into polymeric fibrillar forms which possess key elastomeric properties including load-bearing function, extensibility, and recovery from strain, is thought to be a widespread organizing principle for macromolecules in the ECM (\cite{muiznieks_role_2018} and references therein).
Many ECMs exhibit a clear bi-phasic structure with a strong degree of hydration heterogeneity: a low-mass-fraction, load-bearing or tensile (often stiff, fibrous, insoluble, and water-poor) system of networks interpenetrating a high-mass-fraction, water-rich hydrogel-like soft matrix which transports liquid and solute (including nutrients and signals) to other parts of the tissue while providing resistance to compression.
This structure and developmental pattern recurs across kingdoms, from the collagen fibril/proteoglycan-rich ground substance of animal tendons \cite{kannus_structure_2000} and articular cartilage \cite{mow_cartilage_1992}, to the cellulose microfibril/pectin-rich gel of plant cell walls \cite{cosgrove_structure_2024}.

A quantifiable motivation for such dual (water-rich/water-poor) structures emerged within attempts to engineer synthetic connective tissue: they improve the toughness of hydrogels \cite{gong_why_2010}.
A biocompatible matrix must be largely water by mass fraction, yet the mechanical strength of traditional hydrogels is typically inversely correlated with water content, failing at $<1$ MPa while tendons and cartilage sustain $10-100$ MPa at similar water fraction \cite{gong_why_2010}.
This makes standard hydrogels often uncompetitive in natural environments as load-bearing extracellular matrices.
This led to the double network concept \cite{gong_double-network_2003, gong_why_2010}, a two-step polymerization process in which an interpenetrating, loosely crosslinked water-rich ``major'' network swells against and localizes stress into a stiff, tightly crosslinked ``minor'' polymer network.
Such hydrogels approach the tensile and compressive fracture strength of their living counterparts at 90\% water weight \cite{gong_double-network_2003}. 
This stress concentration as a result of (chemical and/or purely topological) interpenetration ruptures sacrificial bonds in the stiff network as an energy dissipation mechanism.  Moreover, if the stiff phase is associated with a larger lengthscale (e.g. ``macroscale double networks'' \cite{king_macroscale_2022}) stresses and fractures are de-localized in the soft second network, improving toughness further.
This de-localization can be imposed by design \cite{feng_highly_2016} or self-assembled by phase separation of a hydrophobic polymer network \cite{zhang_hydrogels_2023} which is topologically entangled but not crosslinked with a hydrophilic network.
Synthetic hydrogels formed by elastically arrested phase separation \cite{zhang_hydrogels_2023}\textemdash inspired by the self-assembly of biological ECMs such as tendons \cite{kannus_structure_2000}\textemdash spontaneously form water-poor ``compartmentalizations'' of a well-hydrated bulk and exhibit improved strength and recovery from strain over their separately gelled counterparts.

\reg{\it Elastic effects.}
Phase separation of an imbibed liquid within an elastomeric matrix is typically modeled by augmenting the free energy of mixing \eqref{eq:E_intro} with an elastic strain energy of the solid phase \cite{onuki_spinodal_1999,hong_theory_2008,bouklas_nonlinear_2015,hennessy_phase_2020,oudich_phase-field_2026}
taken as that of a compressible neo-Hookean solid, following Flory and Rehner \cite{flory_statistical_1943}.
This process of phase separation within a swollen elastomer is typically called \textit{elastic microphase separation}, due to the competition of elastic stress and thermodynamic forces which arrests coarsening at finite lengthscales into regular droplet or bicontinuous phases depending on the liquid fraction.
However, it is known that the process of preparation of the elastomer phase is a key control parameter in all such cases; varying the crosslink density (and hence matrix stiffness) results in arrested patterns ranging from micron-scale labyrinthine networks to densely packed droplets exceeding 10 $\mu$m in diameter \cite{fernandez-rico_elastic_2024}, resembling foams.
Models, on the other hand, typically assume that the elastomer phase is already prepared \cite{hennessy_phase_2020}, with the crosslinking reaction having proceeded to equilibrium, or even already swollen, with the elastic response linearized about the latter state \cite{oudich_phase-field_2026}.
This naturally captures the onset of spinodal decomposition in synthetic preparations, such as the temperature quench of PDMS with varying crosslink density swollen with oil \cite{fernandez-rico_elastic_2024}.
However, biological self-assembly often does not follow such a staged preparation procedure. 
Macromolecule synthesis, export, polymerization, and spinodal decomposition occur simultaneously from intracellular expression to secretion and mixing within the extracellular bulk. 
Thus, self-assembly of an ECM seemingly requires in principle a careful tuning of timescales, controlled by\textemdash among other things\textemdash a Damk\"ohler number ${\rm Da} = \tau_{\rm sp}/\tau_{\rm gel}$ relating the timescales of biopolymer spinodal decomposition and gelation.
In the absence of a globally coordinated temperature quench \cite{fernandez-rico_elastic_2024} or submersion into a solvent \cite{zhang_hydrogels_2023}, questions remain with regard to temporal onset of instability of biopolymers in solution; poor miscibility at synthesis would suggest condensate formation already within the intracellular environment, while perhaps sufficiently slow timescales of demixing are required to pattern the extracellular environment.
Since gelation is expected to arrest the patterns at selected finite rather than domain-scale sizes, $\tau_{\rm gel}$ and $\tau_{\rm sp}$ must be comparable; the limits ${\rm Da} \to 0^+$, ${\rm Da} \to +\infty$ correspond to bulk-phase-separated and fully homogeneous gels, respectively.
Thus, in the general case, self-assembly of an ECM through polymerization involves a sol-gel transition (through e.g. biopolymer crosslinking) occurring in varying states of strain \cite{flory_elasticity_1960}.
The dynamics are expressed as a balance of thermodynamic forces penalizing homogeneity of the mixture \eqref{eq:E_intro} and elastic stress in the continuously forming gel phase.
It is well known that such ``preparation'' procedures (here, simply ECM self-assembly) introduce memory into the material \cite{flory_elasticity_1960} in which the preparation dynamics are encoded within the final stress distribution, as the resulting material has no single (stress-free) reference configuration \cite{rajagopal_thermomechanics_2004}.

\reg{\it Polymerization-induced phase separation.}
A solution to the timing issue is to have the same underlying polymerization process initiate both; this is known as polymerization-induced phase separation (PIPS) \cite{chan_polymerization-induced_1996}.
It underlies the self-assembly of at least one biologically inspired double-network hydrogel \cite{zhang_hydrogels_2023} in which hydrophobic functional sites of initially amphiphilic monomers react to form a final hydrophilic network.
Returning to Turing patterns, PIPS is a specific instance of more general reaction-induced phase separation, and hence a certain kind of reaction-diffusion system (where the diffusive flux here no longer purely arises from translational entropy but rather from the more general free energy of mixing \eqref{eq:E_intro}).
In the context of ECM self-assembly, this addresses at least a few of the issues regarding the biological plausibility of classical diffusion-driven instability: (1) the assumed chemistry is simply polymerization kinetics, (2) the fundamental instability arises at the level of thermodynamic forces, not fluxes (i.e. we can assume nearly uniform Onsager mobilities of the monomers), and (3) the patterns formed are readily tuned by the underlying kinetic constants as well as affinities for extracellular bulk and cell surface.
Moreover, as monomers oligomerize to $k$-mers, the translational entropy decreases as $1/N \mapsto 1/kN$ in \eqref{eq:fe_intro} and the resulting patterns are effectively frozen at various stages of coarsening.
Demixing can drive the reaction to exhaustion faster by spatially localizing polymerizing species, naturally leading to densely gelled regions interleaving with solvent-rich regions.
Prior theoretical and numerical studies \cite{chan_polymerization-induced_1996,chan_polymerization-induced_1997,motoyama_target_2001} have incorporated this time-dependence of the free energy of mixing \eqref{eq:E_intro} in PIPS (via $\chi$ and $N$, both dependent upon the reaction extent) by coupling the Cahn-Hilliard/Flory-Huggins system to a reaction kinetics (e.g., polymerization of trifunctional monomers).

While regions in which the polymerization degree diverges experience vanishing entropic forces, forces due to the Flory-Huggins interaction \eqref{eq:fe_intro}, and bulk and surface affinities which we have not included there, still apply.
As the \textit{weight-average molecular weight} (second moment of the $k$-mer distribution) diverges, these regions cross the \textit{gel point} at which infinitely large clusters form, classically predicted by Flory and Stockmayer \cite{flory_principles_1992,stockmayer_theory_1943} to occur at the critical reaction extent $0 \le \alpha \le 1$ 
\begin{align}
    1 &\le \alpha(f-1),
\end{align}
where $f$ is the monomer functionality (number of reactive or crosslinking sites).
(This result may be derived independently from the perspective of branching processes \cite{miller_new_1976}.)
Beyond this point, such regions are no longer diffusive species, with thermodynamic forces balancing a Darcy-type ($L^2$) dissipation penalty like $|\phi v|^2/2M(\phi)$ arising from an Onsager mobility $M(\phi)$; rather, they are genuine (visco)elastic solids with force-balances against history-dependent elastic stresses arising from crosslinks formed in varying states of strain. From the phase-field perspective, these gelled subvolumes (both heterogeneously in space and pointwise as volume-fractions) are to be treated as a genuinely distinct phase.

This requires resolution of the sol-gel split; compartmental and spatially extended kinetic gelation models \cite{ziff_kinetics_1980,fogelson_framework_2015} continue the polymerization reaction (a similar step-growth reaction as those classically considered in PIPS) through the second-moment divergence via the introduction of an oligomer moment-generating function \cite{ziff_kinetics_1980}, which allows dynamic resolution of the decrease in total sol concentration as a result of $k$-mers lost to infinite clusters.
However, while the spatially extended version \cite{fogelson_framework_2015} accounts for diffusive forces on remaining sol, there remain considerable drag and thermodynamic forces on newly formed gel, which is to be understood as infinitely soft (of vanishing shear modulus) at formation, and therefore susceptible to large deformations.
The second temporal regime, in which all polymerizing species have proceeded to full reaction extent (i.e. the case in which gel has already been prepared prior to the onset of spinodal decomposition) is separately well understood \cite{hennessy_phase_2020,oudich_phase-field_2026} particularly as a model of elastic microphase separation \cite{fernandez-rico_elastic_2024}.
In summary, to our knowledge, existing theoretical and numerical studies of PIPS cover two distinct temporal regimes: (a) the decrease in translational entropy and miscibility \eqref{eq:fe_intro} up to the gel point $\tau_{\rm gel}$ \cite{chan_polymerization-induced_1996,chan_polymerization-induced_1997,motoyama_target_2001}, and (b) spinodal decomposition and arrested coarsening of a solvent which is already poorly miscible within a prepared gel \cite{hennessy_phase_2020,oudich_phase-field_2026}, which may be viewed as a limiting case of PIPS in which the reaction extent is unity and $\tau_{\rm sp} \gg \tau_{\rm gel}$.
Kinetic gelation models \cite{ziff_kinetics_1980,fogelson_framework_2015} treat the  polymerization reaction up to and beyond the gel point $\tau_{\rm gel}$, but no existing theory treats the mechanical deformation of gel under continued demixing forces, which we anticipate further influences the reaction dynamics as a non-negligible fraction of reactive sites remain within the gel as it is formed \cite{ziff_kinetics_1980,fogelson_framework_2015}.
In turn, taking the cycle-rank constitutive relation of phantom network theory \cite{flory_elastic_1982}, spatially localized gel stiffens as the reaction proceeds further and intra-gel bonds form.

\reg{\it The goals of this work.}
In this work, we aim to address this gap by the derivation of a multi-component phase-field system which interpolates smoothly between these two previously studied regimes by augmenting the classical free energy of mixing \eqref{eq:fe_intro} of sol species with a free energy of deformation of dynamically formed gel whose rest-frame accrues incrementally \cite{rajagopal_thermomechanics_2004} as intra-gel crosslinks continue to form.
As noted earlier, this interpolating regime, in which timescales of spinodal decomposition and gelation are comparable (${\rm Da} = O(1)$), is the setting in which self-assembly takes place.
The resulting system is more than a pure augmentation of the standard Cahn-Hilliard system \eqref{eq:E_intro} with internal chemical state variables capturing the polymerization reaction extent (as modeled in prior variants of PIPS, e.g. \cite{chan_polymerization-induced_1996,chan_polymerization-induced_1997}).
In particular, the phase field is kinematically split at the level of fluxes as 
\begin{align}
    \label{eq:phases_intro}
    \frac{\partial \phi_i}{\partial t} + \nabla \cdot (v_i^{\rm s}\phi_i^{\rm s} + v_i^{\rm g}\phi_i^{\rm g}) &= 0,\quad i=1\ldots N,
\end{align}
with a dynamically resolved gel phase $\phi_i^{\rm g}$ and distinct velocities $v_i^{\rm s}, v_i^{\rm g}$ resolved by respective force-balance laws.
(This formulation generalizes certain prior settings \cite{hennessy_phase_2020} by allowing for multiple sol and gel species.)
The derivation and numerical analysis of these force-balances is greatly simplified by application of the Onsager variational principle (OVP) \cite{doi_gel_2009,doi_onsagers_2011,doi_onsager_2015} for dissipative systems; in the developmental timescale, we assume inertia is negligible.
The application of OVP also yields insight into the well-posedness of the resulting system, and provides a rigorous basis on which to make approximations.

We term the resulting system ``Polymerizing-Model B'' (``PolyB''), leaving open the possibility that similar extensions can be derived for other pattern-forming systems \cite{cross_pattern_1993}.
The coupling of elastic stress and mixing forces upon transient gels is well-studied experimentally in systems undergoing viscoelastic phase separation \cite{tanaka_viscoelastic_2000,tanaka_universality_2005,tanaka_viscoelastic_2022}.
We obtain a similar upper-convected law as typically imposed constitutively \cite{tanaka_viscoelastic_2022} for gel stress, with a time-dependent shear modulus increasing with ongoing intra-gel crosslinking.
As a genuine application of the multi-component formulation \eqref{eq:phases_intro}, we also 
give a continuum treatment of a longstanding problem in stiffness predictions of polymer networks.
Whereas chemical crosslinks between compatible species $\phi_i$ (here, simplified to only self-reaction) contribute to the overall concentration of elastically effective edges, topological entanglements among existing and newly formed links may contribute non-negligibly to the stiffness of the network.
That is, both crosslinks and ensuing entanglements resist deformation.
While the contribution of topological entanglements to the shear modulus at statistical equilibrium has been considered \cite{langley_relation_1974,miller_new_1976}, it appears that the effects of such topological ``locking'' have not been given a dynamic description during polymerization.
Here, we develop, as a simple extension of the underlying polymerization kinetics, a basic hook-and-loop schematic model of topological locking in which ongoing intra-gel crosslinking can pass through already-formed cycles, contributing to the effective (dynamic) shear modulus.
Here we consider the locking effect of chemically distinct gels forming interpenetrating, double-(multi-)networks \cite{zhang_hydrogels_2023}.
We give a continuum description by adding to the free energy \eqref{eq:E_intro} a strain energy of relative deformation between chemically distinct gels $i,j$ whose effective ``shear modulus'' (termed below a \textit{locking modulus}) is the accumulated rate of $i$'s edge-formation through $j$'s independent cycles, and vice versa, resulting in a constitutive relation for locking analogous to that of phantom network theory for a single network \cite{flory_elastic_1982}.
Our intended application is to obtain a more accurate description of phase-separating double-network hydrogels \cite{zhang_hydrogels_2023}: in systems consisting (at minimum) of a hydrophobic polymer network, a hydrophilic polymer network, and water, some degree of topological interpenetration during self-assembly is inevitable and provides a (relative-)strain-based correction to a classical force-balance relation which may only assume drag-induced dissipation due to relative motions of gels.
More generally, in any multi-component system \eqref{eq:E_intro}, inasmuch as energetic effects of mixing are accounted for, the elastic contributions from the newly formed heterogeneous solids should be as well, particularly when the two forces oppose one another, as is the case here.
The resulting dynamics for the gel-gel locking state are once again given by an upper-convected law, now for a rank-4 (relative) strain moment tensor; due to the computational complexity of this representation, we do not perform a thorough numerical analysis here, but provide a software implementation of it in \S~\ref{sec:numerics}.

\begin{figure*}[t]
    \centering
    \includegraphics[width=\textwidth]{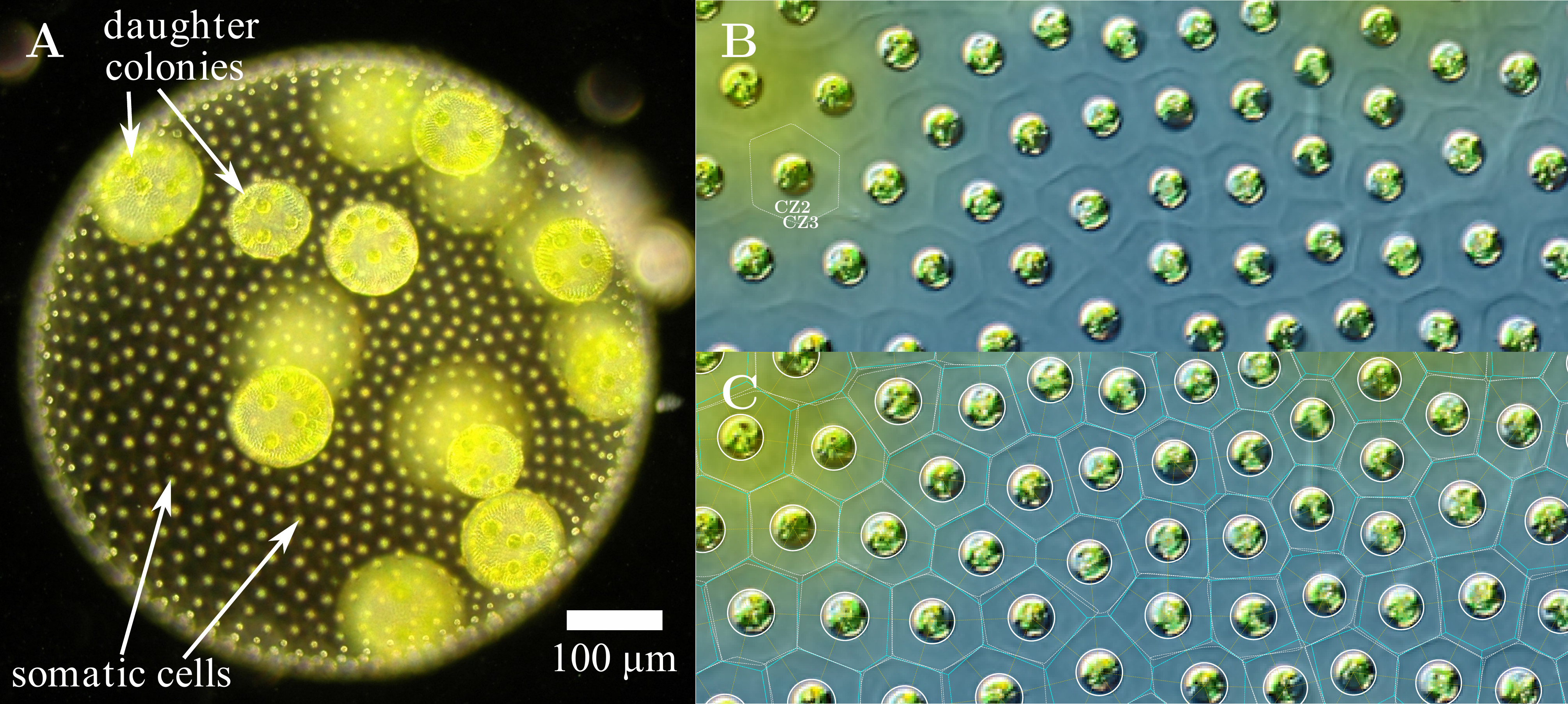}
    \caption{
        A: Darkfield image of \textit{Volvox carteri} adult spheroid, adapted from \cite{day_cellular_2022}.
        B: Top-viewed patch of the somatic cell monolayer and enveloping extracellular matrix structure in differential-interference contrast (Nikon TE300, Plan Apo 20/0.75, no scale bar available, underlying source image reproduced with permission from Rogelio Moreno Gill), with the ECM zones ``Cellular Zone 2'' or CZ2 and CZ3 (compartments) labeled around a single cell.
        C: Image segmentation of the cellular compartments (light blue) showing a striking degree of morphological similarity to the Voronoi tessellation emanating from somatic cells (white), with geometric dual (Delaunay triangulation, orange) illustrating cellular organization.
        }
    \label{fig:volvox_intro}
\end{figure*}

Finally, within this phase-field representation of extracellular space, it is natural to represent cells not as topological inclusions within this bulk, but rather as a separate smooth phase, resulting in an Eulerian system of equations to be solved upon a fixed domain.
This diffuse-domain method \cite{kockelkoren_computational_2003} was introduced precisely to study coupled intra- and extracellular dynamics; in our setting, it facilitates naturally the determination of cell motions by the incorporation of cellular-extracellular drag forces and non-crossing conditions into the system of force balances.
We assume rigid cell motions and discuss extensions invoking membrane elasticity and bulk cellular viscosity at the end.
The resulting system of extracellular species and movable cells (which may act also as sources and sinks for the former) is termed ``Moving-PolyB''.

\begin{figure}[t]
    \centering
    \includegraphics[width=\columnwidth]{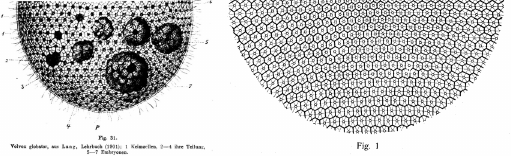}
    \caption{Left: hand illustration of the outer ECM structure of \textit{V. globator} dating back to the early 1900s showing hexagonal-lattice structure with defects as geometrically dual to some intercellular connections, perhaps cytoplasmic bridges, reproduced from \cite{goette_entwicklungsgeschichte_1921}.
    Right: drawing of an approximate minimizer of the second moment functional \eqref{eq:second_moment} showing similar lattice and defect structure, reproduced from \cite{fejes_toth_sur_1959}.}
    \label{fig:historical}
\end{figure}

\reg{\it The Volvox ECM as a case study.}
As a first biological benchmark of this polymerizing phase-field description of extracellular organization, we take the spherical green alga \textit{Volvox carteri} (Fig.~\ref{fig:volvox_intro}).
\textit{Volvox} is one of the model organisms for the development of multicellular, differentiated life \cite{kirk_volvox_1998}.
The mature adult is more than 90\% extracellular matrix by volume fraction \cite{kirk_volvox_1998,von_der_heyde_spatiotemporal_2025}, holding together roughly $2^n$ ($n\sim 10-11$) cells in a coordinated phototactic spheroid.
It achieves this final configuration (i) through $\sim n$ rounds of cell division into a clonal population, $O(10)$ of which differentiate into reproductive cells (Fig.~\ref{fig:volvox_intro}A), (ii) a gastrulation-like event \cite{hohn2015dynamics} in which a sphere inversion is performed (which can be seen in full sequence in autofluorescence, Fig.~\ref{fig:volvox_outro}A), and finally (iii) the development of a highly structured ECM which among other functions mechanically holds the colony together once (in most known species of \textit{Volvox}) the cytoplasmic bridges left over from incomplete cell divisions dissolve \cite{kirk_volvox_1998}.
Both light and electron microscopy \cite{kirk_extracellular_1986} reveal a highly structured matrix, with electron-lucent and dense regions clearly demarcating space around cells at the surface and radially into the bulk of the spheroid.
The surface extracellular structure, which houses all of the motile (somatic) cells, called the ``Cellular Zone'' (CZ) \cite{kirk_extracellular_1986}, is particularly striking, exhibiting a honeycomb-like structure interleaving between cells visible even in light microscopy (see the differential-interference contrast image in Fig.~\ref{fig:volvox_intro}B) that under electron microscopy appears to consist of dense-fibrous walls (``Cellular Zone 3,'' CZ3, Table I \cite{kirk_extracellular_1986}) containing more lucent, likely more highly hydrated amorphous space (CZ2)\textemdash a construction highly evocative of macroscale double networks \cite{king_macroscale_2022}.
The morphology of this structure is not merely visually evocative of a honeycomb (which we recognize as an isoperimetric property \cite{polya_isoperimetric_2016}) but is in fact quantifiably \cite{von_der_heyde_spatiotemporal_2025} so: the walls form very nearly the geometric dual (Voronoi tessellation) of the cellular arrangement itself (Fig.~\ref{fig:volvox_intro}C).
Moreover, prior work \cite{day_cellular_2022} has shown that the Voronoi partitions, taken as computational surrogates for the true (CZ3) cellular compartments, exhibit gamma-distributed areas consistent with maximum-entropy configurations found in granular matter \cite{aste_emergence_2008} and separately realizable from simple point processes \cite{srinivasan_stochastic_2024}.
These morphological statistics provide valuable insight into the population-level organization of the alga, 
but there is no mechanistic explanation of how an extracellular structure of such a striking degree of regularity (Fig.~\ref{fig:volvox_intro}B) might be self-assembled, despite observations dating back over a century 
(Fig.~\ref{fig:historical}).
These structures can be located at considerable distances from cells from which their molecular precursors originate, making the retention of regularity and symmetries during growth and remodeling all the more striking (see \S 5.4.4, \cite{kirk_volvox_1998}: ``ECM deposition: architectural dexterity by remote control'').
While an answer to this question may require an in vitro reconstitution demonstrating self-assembly of this meshwork from purified Cellular Zone components (analogous to earlier studies on components within the deep zone \cite{ender_evidence_2002}), here we take this pattern-forming model ECM as a first paradigm of extracellular organization mediated by simultaneous polymerization and phase separation.

Strong evidence indicates that monomeric precursors to this structure (Fig.~\ref{fig:volvox_intro}B-C), largely composed of hydroxyproline-rich glycoproteins (HRGPs)\textemdash in place of collagen in animal ECM or cellulose in higher plants\textemdash are secreted by cells in a soluble form into the extracellular space where they undergo extensive crosslinking \cite{sumper2000self}.
Certain crosslinking reactions can be selectively blocked by a sulfhydryl-reactive agent \cite{sumper2000self}, leading to precursors remaining soluble within the surrounding growth medium and, most tellingly, a complete loss of cellular organization (Fig. 1, \cite{sumper2000self}).
We therefore hypothesize that in the case of the CZ3, crosslinking is accompanied by, in the intermediate regime leading up to the gel point, an increasingly poor miscibility with the surrounding ECM components and growth medium (which is mostly water by volume fraction, and which we shall refer to as the solvent).
Numerical simulations of PolyB show that this assumption of a PIPS effect, templated by wetting of cell surfaces, is sufficient to produce in final gelled form the striking one-to-one meshwork of Fig.~\ref{fig:volvox_intro}B.

The assumption of decreased translational entropy and miscibility with the solvent leading up to and through gelation is the key driver of the proposed self-assembly mechanism; it appears from existing work \cite{sumper2000self} that blocking crosslinking does not result in the soluble precursors spontaneously forming liquid coacervates 
This is the key assumption that should be tested in future experimental studies. 
Recent work on \textit{Chlamydomonas}, a unicellular relative of \textit{Volvox} thought to share a recent common ancestor and possessing a degree of morphological similarity to \textit{Volvox}'s somatic cells (Fig. 5.2, \cite{kirk_volvox_1998}), shows that its cell wall demonstrates a low-high-low pattern of hydration heterogeneity, radially emanating from the cell across its layers (Fig. 5, \cite{poulhazan_molecular-level_2024}).
This sets a precedent for possible varying levels of water miscibility of ECM components within the much larger structure of \textit{Volvox}, which could be measured using recently developed genetic transformants \cite{von_der_heyde_targeted_2020,von_der_heyde_spatiotemporal_2025} fusing \textit{yfp} to certain ECM proteins.
One of these transformants \cite{von_der_heyde_spatiotemporal_2025}, encoding a \textit{yfp}-fused pherophorin II protein (PhII) whose expression is upregulated by sexual induction and wounding and is thought to polymerize into one of the insoluble fibrous networks comprising the CZ3 meshwork, recently enabled detailed readouts of the morphological changes in this structure during development.
These readouts appeared to show dynamics analogous to hydrated foams.
Features not visible in light microscopy (Fig.~\ref{fig:volvox_intro}) appeared under fluorescence, including, strikingly, the appearance of inner concentric walls (Fig. 5, \cite{von_der_heyde_spatiotemporal_2025}),
suggestive of the concentric-ring patterns characteristic of surface-directed phase separation observed in the presence of particles \cite{karim_transient_1999} (in this case, cells).
A key challenge of future experimental work is therefore to characterize in detail the location and dynamics of PhII and other ECM proteins localizing at the CZ3, at the very early stages of development just after inversion, when the young spheroid is still inside the embryonic vesicle and ECM synthesis has just begun \cite{kirk_volvox_1998}.
Comparisons of time-resolved fluorescence may then be made against the predictions of protein flux made by the model presented here, and simultaneously used to calibrate parameters.
In general, detailed rheological experiments are required to characterize the mechanical properties of these clearly heterogeneous extracellular structures; nevertheless, considering the array of proteins which are secreted into the extracellular space \cite{von2022cell}, it is conceivably the case that their self-assembly into the final structure (Fig.~\ref{fig:volvox_intro}) is best treated physically from the perspective of multiple, dynamically gelling and interpenetrating polymer networks.

\reg{\it Connections to isoperimetric problems.}
Returning to the problem of pattern formation raised at the outset, it is perhaps all the more surprising that such a process of sequential and simultaneous polymerizations may result in a final structure which is so regular (Fig.~\ref{fig:volvox_intro}B), bearing a striking resemblance to classical isoperimetric problems (Fig.~\ref{fig:historical}).
This regularity may be quantified by various energy functionals such as 
\begin{align}
    \label{eq:second_moment}
    E(\{x_i,D_i\}_{i=1}^n) &= \frac{n^{2/d}}{\magn{\Omega}^{1+2/d}}\sum_{i=1}^n\int_{D_i}\magn{x_i-x'}^2dx',
\end{align}
where $\{x_i\}$ are points (e.g. cell centroids) and $\{D_i\}$ an associated set of partitions (e.g. extracellular structures).
The Voronoi tessellation emerges naturally from such functionals \eqref{eq:second_moment} as the minimizing partition set given fixed points \cite{du_centroidal_1999}.
Many parallels have been drawn between such epithelium-like structures and random tessellations \cite{stoyan_stochastic_2013}, from Voronoi tessellations of the Ginibre ensemble and cucumber skin \cite{caer_voronoi_1990} to modern vertex models of confluent tissue \cite{bi_density-independent_2015} in which isoperimetric ratios (perimeter to $\sqrt{\rm area}$) characterize liquid-to-solid transitions.
Some statistical agreement with cellular configurations in \textit{Volvox} has been found by associating to \eqref{eq:second_moment} a Gibbsian distribution of points at finite temperature \cite{srinivasan_stochastic_2024}.
However, applied to the present question of ECM self-assembly, we note that in some form or another all of these descriptions make \textit{a priori} the very morphological assumption which we seek to explain (Fig.~\ref{fig:volvox_intro}).

An explanation from the perspective of reaction-diffusion theory may invoke chemical waves \cite{kuramoto_chemical_1984} emanating radially from cells and meeting at midpoints, a well-known dynamic construction of the Voronoi tessellation.
Yet this raises further questions: what sets the wavelength, and perhaps more importantly, the relative phases, of the waves?
Why do the waves freeze or arrest when they meet?
Even slight phase offsets of such waves would result in far less regular, curved Johnson-Mehl tessellations \cite{stoyan_stochastic_2013}, frequently used as models of random crystal growth.
Moreover, unlike the patterning of animal skin \cite{murray_how_1988}, the patterns of the ECM (Fig.~\ref{fig:volvox_intro}) are not merely chemical or visual as lines drawn in space, but rather mechanical structures whose formation within solution and subsequent response to deformation are unresolved in a purely diffusive description.
On the other hand, as we present below, simple considerations from the thermodynamics of polymer solutions \cite{flory_thermodynamics_1942} accounting for the presence of cell surfaces readily offer an explanation of how such one-to-one structures may arise, while providing a predictive dynamic theory of the solid phase which may be validated against experimental growth data.

\reg{\it Organization of the paper.}
This paper is organized in two major parts.
First, we build up in modular fashion the state space of the multi-component Model B system, with spinodal decomposition and gelation driven by an underlying crosslinking kinetics.
The stages of the theory are (I) incorporation of the time-dependence of entropic and Flory-Huggins interactions \eqref{eq:fe_intro} on the reaction extent, accounting for surface affinities of species, posed in time up to the gel point(s) as in classical PIPS; (II) continuation of the system through the gel point(s) by resolution of the respective sol-gel splits, and incorporation of gel deformation response in the corresponding force-balances; (III) the incorporation of additional stresses arising from topological interpenetration effects of multiple distinct gels crosslinking in a given region of space; and finally (IV) reformulation as a moving-boundary problem in which cells are allowed to move rigidly under drag forces against extracellular sol and gel.
Our aim is to investigate self-assembly of the tessellated structure in Fig.~\ref{fig:volvox_intro}, but future works may leverage the latter formulation to investigate the spontaneous expansion of the assembled structure (Fig.~\ref{fig:volvox_outro}) under osmotic pressure.
The system is described in a modular fashion, incorporating the various effects which may be of separate interest, in Tables~\ref{tab:polyb_pregel},\ref{tab:polyb},\ref{tab:polyb_plus}.
Second, we give a detailed numerical analysis of the crosslinking-induced phase separation phenomena 
by first converting the moving-boundary problem to the diffuse-domain method (DDM) \cite{li_solving_2009}.
A Lie-split numerical scheme is derived in which irreversible crosslinking chemistry and the Onsager variational principle for rates are solved in interleaved fashion.
An energy-stable, minimizing-movement scheme is developed by convex-splitting the free energy of mixing \eqref{eq:E_intro}.
We then implement a finite-element scheme, and find, through numerical simulations across a range of parameters, that a highly regular gelled structure as in Fig.~\ref{fig:volvox_intro} may be self-assembled through crosslinking-induced phase separation.
Lastly, we discuss further experiments, limitations, and extensions of this model.

\section{Background}

\subsection{Setup}

We begin with a review of the multi-component Cahn-Hilliard system and introduce notation.
We use $\Omega \subset \R^d$ to denote the extracellular bulk, which is a bounded domain with inclusions (holes) occupied by cellular domains $\{\Omega_a\}_{a=1}^M$, which are themselves simply connected.
The smooth cell surfaces separating $\Omega$ and $\Omega_a$ are denoted by $\Gamma_a$ and their union by 
$\Gamma := \bigcup_{a=1}^M \Gamma_a$, and we adopt the convention that normal $n$ points outward from the extracellular bulk $\Omega$ into cells. 
Thus, signed normal flux $J \cdot n < 0$ indicates cellular exports into the bulk.
The total bulk of the organism is the union of the extracellular and cellular domains as $\Tilde \Omega := \bigcup_{a=1}^M \Omega_a \cup \Omega$, and the outer boundary is $\Sigma = \partial \Tilde \Omega$.
Unless otherwise noted, all fields (concentrations $c(t, x)$, phase-fields $\phi(t, x)$) are functions defined upon the extracellular bulk $\Omega$.

\subsection{Cahn-Hilliard system from the Onsager variational principle}

The Onsager variational principle (OVP) \cite{doi_onsagers_2011}, corresponding to the energetic variational principle (EnVar) \cite{hyon_energetic_2009,liu_energetic_2019} in the inertialess regime governing our situation, has been used to deduce dynamics for a variety of systems in soft matter \cite{doi_gel_2009,doi_onsagers_2011,doi_onsager_2015} which by construction satisfy a free energy descent (an $H$-theorem) under isolated conditions.
This endows the resulting dynamics with a stronger structure than indicated by the descent, that of a gradient flow of the free energy \cite{liero_microscopic_2017}, which we use throughout in its general multi-component form \cite{e_phase_1997,otto_thermodynamically_1997}, 
\begin{equation} 
    \label{eq:E_bulk}
        E_\Omega[\{\phi_i\}] = \int_\Omega \Big[g(\{\phi_i\}) + \sum_{i=1}^N\frac{\kappa_i}{2}\magn{\nabla \phi_i}^2\Big]\,dx,
\end{equation}
where we have labeled this to hold in the extracellular bulk $\Omega$.
The gradient penalty contribution in \eqref{eq:E_bulk} can be seen as a long-wavelength expansion of a nonlocal interaction analogous to the pointwise $\chi$-term (see Appendix~\eqref{eq:E_nonlocal_appendix}). 
The pointwise contribution in \eqref{eq:E_bulk} is the multi-component Flory-Huggins free energy density
\begin{align}
    \label{eq:g_bulk}
    \frac{g[w, \{N_i\}](\{\phi_i\})}{k_BT} &= \sum_{i=1}^N\frac{\phi_i}{N_i}\log\phi_i + w(\{\phi_i\}),
\end{align} 
where 
\begin{align}
    \label{eq:w_bulk}
    w[\{\omega_i\},\{\chi_{ij}\}](\{\phi_i\}) &= \sum_{i\le j}^N\chi_{ij}\phi_i\phi_j + \sum_{i=1}^N \omega_i\phi_i
\end{align}
with Flory-Huggins interaction coefficients $\chi_{ij}$ and bulk affinities $\omega_i$.
We provide these parameters explicitly as, under later introduction of the polymerization effects, they will be time-dependent.
We now use the Onsager (energetic) variational principle to derive the continuity equations comprising the (multi-component) Cahn-Hilliard system as a gradient flow of $E_\Omega$ \eqref{eq:E_bulk}.

We first express the OVP in a velocity-form as is standard in the soft-matter literature \cite{doi_onsagers_2011}, which is the stationary-rate problem 
\begin{align}
    \label{eq:ovp_intro}
    \frac{\partial \phi_i}{\partial t} + \nabla \cdot (v_i\phi_i) &= 0,\quad \frac{\delta \mathcal R}{\delta v_i} = \frac{\delta \mathcal R}{\delta p} = 0\quad \text{ on } \Omega
\end{align}
with suitable boundary conditions as we shall derive in a moment.
The functional $\mathcal R$ is the \textit{Rayleighian}, which we present here in a general form with rate-constraints
\begin{align}
    \label{eq:R_intro}
    \mathcal R &= \dot E + \Psi + \mathcal C,
\end{align}
where $\dot E$ is the rate of free energy change \eqref{eq:E_bulk}, $\Psi$ is a quadratic form in the rates called the \textit{Rayleigh dissipation function} or simply dissipation potential, and $\mathcal C$ is a constraint potential which includes, e.g. the pressure Lagrange multiplier enforcing incompressibility / saturation of the mixture.
The dissipation potential expresses the Onsager reciprocal relations of the system as 
\begin{align}
    \label{eq:Psi_intro}
    \Psi &= \frac12\sum_{i=1}^N \int_\Omega \frac{|\phi_iv_i|^2}{M_i(\phi_i)}\,dx,
\end{align}
where here and throughout we shall assume zero cross-mobility and the linear mobility relation 
\begin{align}
    \label{eq:mobility_intro}
    M_i(\phi_i) = D_i\phi_i,
\end{align}
where $D_i$ is a diffusion constant.
The constraint potential $\mathcal C$ enforces incompressibility of the mixture as 
\begin{align}
    \label{eq:constr_pot_intro}
    \mathcal C &= \sum_{i=1}^N \int_\Omega p\frac{\partial \phi_i}{\partial t}\,dx,
\end{align}
with $p$ the pressure.
Letting $E = E_\Omega$ consist purely of the bulk free energy \eqref{eq:E_bulk} in this example (extended below), integrating \eqref{eq:E_bulk} by parts yields the variation
\begin{align}
    \label{eq:mu_bulk}
    \begin{split}
        \delta E = \sum_{i=1}^N&\bigg[\int_\Omega \bigg(\underbrace{\frac{\partial g}{\partial \phi_i} - \kappa_i \Delta \phi_i}_{\displaystyle =:\,\mu_i}\bigg)\delta\phi_i\,d\Omega \\
        &+ \int_{\Gamma} \underbrace{\kappa_i(\nabla \phi_i \cdot n)}_{\displaystyle =:\,\mu_i^\Gamma}\,\delta\phi_i\,d\Gamma\bigg],
    \end{split}
\end{align}
where we have defined the bulk and surface chemical potentials $\mu_i, \mu_i^\Gamma$.
We note that these are genuinely distinct quantities, i.e. the extracellular trace $\mu_i\lvert_\Gamma \ne \mu_i^\Gamma$ is not equal in general to the surface chemical potential \cite{zhao_theory_2024}.

From \eqref{eq:R_intro}, the stationarity or \textit{force-balance} condition in the bulk reads, now integrating by parts \eqref{eq:ovp_intro},
\begin{align}
    \label{eq:force_balance_intro}
    0 &= \frac{\delta \mathcal R}{\delta v_i}\bigg\lvert_\Omega = \phi_i\nabla(\mu_i+p) + \frac{\phi_i^2v_i}{M_i(\phi_i)},
\end{align}
recovering that the flux $J_i = \phi_iv_i$ is precisely that of the multi-component Cahn-Hilliard equation \cite{e_phase_1997}
\begin{align}
    \label{eq:ovp_flux_intro}
    J_i &= -D_i\phi_i\nabla(\mu_i + p),
\end{align}
known, due to the presence of pressure, as the ``nonlocal'' model \cite{otto_thermodynamically_1997}.
It is also well-known that the variational formulation \eqref{eq:R_intro} via \eqref{eq:mu_bulk} recovers the effect of surface thermodynamics (which in general will involve a surface free energy, which we introduce shortly), which is seen from the surface force-balance 
\begin{align}
    \label{eq:surf_force_balance_intro}
    0 &= \frac{\delta \mathcal R}{\delta v_i}\bigg\lvert_\Gamma = -\phi_i(\mu_i+p)n + \mu_i^\Gamma\frac{\delta}{\delta v_i}\frac{\partial \phi_i}{\partial t}\bigg\lvert_\Gamma,
\end{align}
with the latter term denoting variations of the bulk transport equation~\eqref{eq:ovp_intro} at the surface.
We note that the variational derivation \eqref{eq:surf_force_balance_intro} directly reveals the modeling choice at the surface: either introduce a genuine surface dynamics $\partial \phi_i/\partial t\lvert_\Gamma$ (the Cahn-Hilliard equation with \textit{dynamic boundary conditions}, see \cite{liu_energetic_2019} and a further discussion in the Appendix), or impose the \textit{equilibrium boundary condition} (assuming infinitely fast equilibration of the underlying surface dynamics) \cite{zhao_theory_2024},
\begin{align}
    \label{eq:contact_angle_intro}
    \mu_i^\Gamma &= \kappa_i \nabla \phi_i \cdot n = 0\quad \text{ on } \Gamma,
\end{align}
i.e. the neutral-contact angle condition.
Owing their origins to \eqref{eq:surf_force_balance_intro}, these are often called the \textit{variational boundary conditions} \cite{liu_energetic_2019}.
We shall assume such equilibrium boundary conditions throughout the main text, with the contact angle itself in general dependent upon the (constant) surface affinity of species $\phi_i$.
Finally, in this example, to demonstrate the energy descent we complete the system with the zero-flux condition 
$J_i\cdot n = 0$ on $\Gamma$,
which will be relaxed to facilitate cellular exports into the bulk (allowing cells to perform work on the system).
Stationarity with respect to pressure yields 
\begin{align}
    \label{eq:incompressibility_intro}
    0 &= \frac{\delta \mathcal R}{\delta p}\bigg\lvert_\Omega = -\nabla \cdot \sum_{i=1}^N J_i =: -\nabla \cdot J_{\rm tot},
\end{align}
the bulk incompressibility condition.
Appendix~\ref{sec:spinodal_appendix} gives a self-contained review of spinodal decomposition in this pressure-driven system \cite{e_phase_1997,otto_thermodynamically_1997} for binary mixtures.

With the system now defined, we see that the free energy descent is unconditional:
\begin{align}
    \label{eq:dotE_intro}
    \dot E &= \sum_{i=1}^N\int_\Omega \nabla \mu_i \cdot J_i\,dx = -\sum_{i=1}^N\int_\Omega\frac{|J_i|^2}{M_i(\phi_i)}\,dx \le 0
\end{align}
using \eqref{eq:mu_bulk}, the equilibrium \eqref{eq:contact_angle_intro} and zero-flux boundary conditions, and incompressibility \eqref{eq:incompressibility_intro}.
Recalling the Rayleigh dissipation potential \eqref{eq:Psi_intro}, we have
\begin{align}
    \label{eq:h_thm_intro}
    \dot E &= -2\Psi
\end{align}
along solutions of \eqref{eq:ovp_intro}, i.e. with the flux \eqref{eq:ovp_flux_intro}.
This is the $H$-theorem claimed earlier: it is the analogue of the de Bruijn identity stating that the rate of change of entropy along solutions to the heat equation is given by the Fisher information functional \cite{bakry_analysis_2014}.

To see formally the claimed gradient flow structure of \eqref{eq:ovp_intro} (see \cite{cances_two-phase_2019} for a
rigorous proof), convert the problem from velocity- to flux-variables as well as the inf-sup saddle-point structure \eqref{eq:R_intro} to a genuine minimization problem as follows.
Define 
\begin{align}
    \label{eq:hat_R_intro}
    \hat {\mathcal R}(\{\phi_i, J_i\}) &= \dot E(\{\phi_i, J_i\}) + \hat \Psi(\{\phi_i, J_i\}),
\end{align}
with $\dot E(\{\phi_i, J_i\})$ simply given by \eqref{eq:dotE_intro} and $\hat \Psi$ the functional eliminating pressure as 
\begin{align}
    \label{eq:hat_psi_intro}
    \hat \Psi &= \sum_{i=1}^N \int_\Omega \frac{|J_i|^2}{2M_i(\phi_i)}\,dx + \underbrace{\sup_p\bigg[\sum_{i=1}^N\int_\Omega \nabla p \cdot J_i\,dx\bigg]}_{\iota_{\mathcal C}},
\end{align}
using the zero-flux condition.
Note that $\hat \Psi$ \eqref{eq:hat_psi_intro} is jointly convex in $\{\phi_i, J_i\}$, and can be expressed via the indicator function $\iota_{\mathcal C}$ of the constraint set represented by \eqref{eq:constr_pot_intro}
\begin{align}
    \label{eq:constr_indicator_intro}
    \iota_{\mathcal C} &:= \begin{cases}
        0 & \sum_{i=1}^N \nabla \cdot J_i \equiv 0\\
        +\infty & \text{otherwise}.
    \end{cases}
\end{align}
This follows prior derivations of the gradient-flow structure \cite{cances_two-phase_2019}, with a minor detail that the indicator \eqref{eq:constr_indicator_intro} enters in the definition of the energy \eqref{eq:E_bulk}; here we impose the constraint at the level of rates, which is equivalent but somewhat more convenient for numerical implementation.
Notably, we shall follow this pattern throughout, ensuring that forces derived from $E$ do physical work, while various constraints (such as non-crossing or flux conditions across cell boundaries) are imposed in the rate-form via $\mathcal C$.
Then, \eqref{eq:ovp_intro} is equivalent to 
\begin{align}
    \label{eq:ovp_flux_form_intro}
    \frac{\partial \phi_i}{\partial t} + \nabla \cdot J_i &= 0,\quad \{J_i\} = \arg\min_{\{\hat J_i\}} \hat {\mathcal R}(\{\phi_i, \hat J_i\}).
\end{align}
Now, let us note that 
\begin{align}
    \label{eq:min_R_intro}
    \begin{split}
        &\min_{\{\hat J_i\}} \hat{\mathcal R}(\{\phi_i, \hat J_i\}) = \\
        &\qquad -\max_{\{\hat J_i\}}\bigg[\sum_{i=1}^N\langle -\nabla \mu_i, \hat J_i\rangle - \hat \Psi(\{\phi_i, \hat J_i\})\bigg],
    \end{split}
\end{align}
where we have defined the inner product $\langle \cdot, \cdot \rangle$ as a shorthand for the integral \eqref{eq:dotE_intro}.
Note that \eqref{eq:min_R_intro} is simply the Legendre transform (convex conjugate) of $\hat \Psi$, denoted by 
\begin{align}
    \min_{\{\hat J_i\}} \hat{\mathcal R}(\{\phi_i, \hat J_i\}) &= -\hat \Psi^*(\{\phi_i, \Xi_i\})\Big\lvert_{\Xi_i = -\nabla \mu_i,}
\end{align}
evaluated at the thermodynamic force $\Xi_i=-\nabla \mu_i$.
The convex conjugate (\textit{dual dissipation potential}) is 
\begin{align}
    \label{eq:psi_dual_intro}
    \begin{split}
        \hat \Psi^*(\{\phi_i, \Xi_i\}) &= \sup_{\{\hat J_i\}}\inf_p\sum_{i=1}^N\bigg[\langle \Xi_i - \nabla p,\hat J_i\rangle - \int_\Omega\frac{|\hat J_i|^2}{2M_i}dx\bigg]\\
        &= \inf_p \frac12 \sum_{i=1}^N \int_\Omega M_i|\Xi_i - \nabla p|^2\,dx.
    \end{split}
\end{align}
Finally, since $\hat \Psi$ is convex and lower semicontinuous, by Proposition 2.1 \cite{liero_microscopic_2017}, the minimal condition \eqref{eq:ovp_flux_form_intro} is equivalent to the differential inclusion
\begin{align}
    J_i &\in D_{\Xi_i} \hat \Psi^*(\{\phi_i, \Xi_i\})\Big\lvert_{\Xi_i = -\nabla \mu_i}
\end{align}
which is an equality if and only if the infimum $p_*$ is realized in \eqref{eq:psi_dual_intro}, in which case 
\begin{align}
    \label{eq:flux_differential_intro}
    J_i &= D_{\Xi_i} \hat \Psi^*\Big\lvert_{\Xi_i = -\nabla \mu_i} = -M_i\nabla(\mu_i + p_*),
\end{align}
which precisely recovers the Cahn-Hilliard flux derived from the force-balance \eqref{eq:ovp_flux_intro} earlier.
The interpretation \eqref{eq:flux_differential_intro}, however, implies the gradient structure of the equation~\eqref{eq:ovp_flux_form_intro}: defining the dual dissipation potential \eqref{eq:psi_dual_intro} in terms of chemical potential variables $\xi_i$ as
\begin{align}
    \Psi^*_{\rm c}(\{\phi_i, \xi_i\}) &:= \hat \Psi^*(\{\phi_i, \nabla \xi_i\}),
\end{align} 
then \eqref{eq:ovp_flux_form_intro} is expressible from \eqref{eq:flux_differential_intro} as 
\begin{align}
    \label{eq:grad_flow_intro}
    \frac{\partial \phi_i}{\partial t} &=-\nabla \cdot J_i = D_{\xi_i}\Psi_{\rm c}^*(\{\phi_i, -\frac{\delta E}{\delta \phi_i}\}),
\end{align}
the (constrained) \textit{gradient flow} of $E$ (in the metric defined by $\hat \Psi$ \eqref{eq:hat_psi_intro}).
Since $\Psi$ is the quadratic form \eqref{eq:Psi_intro} induced by the linear mobility, the metric underlying \eqref{eq:grad_flow_intro} can be shown to be the ($\eta$-weighted) Wasserstein distance \cite{cances_two-phase_2019}, i.e. viewing \eqref{eq:grad_flow_intro} as a \textit{natural gradient flow} \cite{amari_natural_1998}, the metric tensor is informally an inverse (weighted) Laplacian.
In rigorous treatments \cite{cances_two-phase_2019}, care is required when taking the differentials \eqref{eq:grad_flow_intro} where phases vanish.

This constrained gradient flow \eqref{eq:grad_flow_intro} places the multi-component Cahn-Hilliard system within the same wide class as a number of other out-of-equilibrium systems, which began with the celebrated Wasserstein gradient flow formulation of the Fokker-Planck equation \cite{jordan_variational_1998}.
In the inertialess regime we consider throughout, the imposition of an Onsager principle for rates \eqref{eq:ovp_intro} is \textit{equivalent} under some technical conditions to the imposition of such a gradient-flow structure \cite{liero_microscopic_2017}.
Thus, while many variational principles may be compatible with a given flow \eqref{eq:ovp_intro}, there are certain ones which certify the thermodynamic consistency of the resulting equations while providing a geometric interpretation \cite{bakry_analysis_2014} which may prove valuable in understanding pattern formation, self-assembly, and control.
In the biological context such systems are considered ported \cite{mielke_non-equilibrium_2023} as cells in general do work upon the system through chemical synthesis and active transport.
We highlight this gradient flow structure as we invoke the OVP repeatedly to deduce the gel dynamics \cite{doi_gel_2009}, with the combined sol-gel system 
acquiring a chemomechanical gradient-flow structure under the appropriate choice of $\Psi$.
As the underlying crosslinking kinetics \cite{ziff_kinetics_1980} will be assumed to be microscopically irreversible (i.e. monomers join but never leave finite clusters), the sol$\to$gel reaction cannot be incorporated within the gradient-flow structure which has been deduced in a generalized form for reaction kinetics satisfying detailed balance \cite{peletier_cosh_2023}.
Hence, as we discuss at the end, we leave as an open problem the treatment of reversible crosslinking kinetics and deduction of an overarching gradient-flow principle \eqref{eq:grad_flow_intro} for both the reaction and mechanics, which may result in an improved numerical scheme.
In the presentation below, we follow the classical development of PIPS from the energetic point of view \cite{chan_polymerization-induced_1996}, which is that \eqref{eq:grad_flow_intro} is to now be interpreted as the gradient flow of a time-dependent free energy whose parameters depend upon the internal chemical state.
This formulation is reflected in the final numerical scheme, which interleaves (Lie-splits \cite{hundsdorfer_numerical_2003}) the irreversible chemical step and the OVP rate-problem \eqref{eq:ovp_intro}.

We note finally a significant practical benefit of the gradient-flow structure \eqref{eq:grad_flow_intro}: it often corresponds to an underlying path-level large-deviations principle \cite{mielke_relation_2014} whose rate functional is given by time-integrals of the excess Rayleighian $\mathscr L = \mathcal R - \mathcal R_{\min}$ of the OVP \eqref{eq:R_intro}.
Known as the \textit{Onsager-Machlup action} \cite{doi_onsager_2015}, this functional can be used to (i) deduce the probability of observing certain empirical trajectories and therefore (ii) define maximum-likelihood estimation (MLE) procedures for parameters (e.g. Flory-Huggins constants and crosslinking rates) from data and (iii) provide a rigorous basis upon which to score and select approximations \cite{doi_onsager_2015} within limited representations of solutions to the governing equations~\eqref{eq:ovp_intro}.
We use the latter principle \cite{doi_onsager_2015} tacitly throughout, from deliberately introducing restricted representations of certain states to simplify the derivation to the numerical implementation of \eqref{eq:ovp_intro}, in which the resulting discretized rate problem essentially amounts to the imposition of an OVP within a finite element space.

\subsection{Notation and conventions}

Scalars and vectors are both written non-boldfaced ($x \in \R, v \in \R^d$) and $dx$ denotes the standard (Lebesgue) measure on $\R^d$, without explicit declaration of the dimension $d$.
The only distinction we make is for tensor (fields), which are explicitly denoted by sans-serif as ${\sf T}$, e.g. for Cauchy stress.
Roman subscripts and superscripts e.g. $\phi^{\rm c}$, $g_{\rm max}$ are used to disambiguate, neither as indices nor as exponents.
Similarly, partial derivatives are written out explicitly, never using subscripts to denote differentiation.
Only in specific sections where indicated, we will use superscripts ${\sf T}^{aa} = \tr({\sf T})$ to indicate repeated (Einstein) summation, with no meaning assigned to raised or lowered indices (we shall always use summed indices as superscripts). 
We use the nonstandard notation 
\begin{align}
    \evalbelow{f(y)}{y=g(x)} := f(y)\Big\lvert_{y=g(x)}
\end{align}
to denote evaluation of a function $f$ at a particular coordinate $g$, which  prevents many of the equations from overflowing the column width.
As we shall not need to refer explicitly to a metric, $g$ shall in general refer to a free energy density \eqref{eq:g_bulk}.
The Appendix contains expanded arguments where required and referenced from the main text, and follows the exact same chronological order.

\section{Theory of crosslinking-induced phase separation}

The effects of a time-dependent degree of polymerization of a single species upon the dynamics of phase separation are well documented \cite{chan_polymerization-induced_1996} and readily alter the energetic structure (via $\chi$ and $N$ as seen in Fig.~\ref{fig:spinodal_intro}, Appendix~\ref{sec:spinodal_appendix}).
ECM proteins exported into the bulk are already macromolecules, with molecular weights $O(100)$ kDa in \textit{Volvox} \cite{ertl1989extracellular} with the solvent, water, four orders of magnitude lower.
The Flory-Huggins solution theory \eqref{eq:g_bulk} has been applied to describe the process of protein phase separation \cite{boeynaems_protein_2018}, particularly within the cell.
Here we make the fundamental assumption that they undergo crosslinking in the extracellular space, decomposing volumetrically as macromolecules into (i) unreactive, (ii) reactive, and (iii) reacted sites, each with separate Flory-Huggins interaction coefficients with solvent and other species.
As the crosslinking reaction proceeds, the free energy \eqref{eq:g_bulk} becomes time-dependent as the effective miscibility of oligomers changes \cite{zhang_hydrogels_2023}.
We first treat the system up to the gel point, similarly to classical treatments of PIPS \cite{chan_polymerization-induced_1996,chan_polymerization-induced_1997}, and then continue it past while treating the elastic response of the newly formed gel phase.

\subsection{CIPS I: Polymerization-dependent free energy of mixing}
\label{sec:cips_1}

We capture the effects of irreversible step-growth polymerization \cite{miller_new_1976} through a standard kinetic model  
\cite{ziff_kinetics_1980},
\begin{align}
    \frac{\partial c}{\partial t} &= -\gamma c^2,
\end{align}
where $c$ is a concentration of unreacted crosslinking sites and $\gamma\ge 0$ is the rate constant.
As described elsewhere \cite{chan_polymerization-induced_1996,chan_polymerization-induced_1997}, effects of polymerization on the free energy of mixing \eqref{eq:E_bulk} include the increased effective $N_i$ of each species and the time-dependence of the $\chi_{ij}$ and bulk affinities $\omega_i$ of the (now partially reacted) monomers.
We describe the gradient flow of the resulting free energy \eqref{eq:E_bulk} as ``crosslinking-induced phase separation'' (CIPS), discussing the extension to other kinetics (e.g. step copolymerization of multiple species \cite{miller_new_1976}) at the end.
Let $\phi_i(t, x)$ denote the volume fraction of species $i \in \{1\ldots N\}$, related to its concentration by the molecular volume $\nu_i$ as  $\phi_i = \nu_ic_i$.  Its dynamics will be given by the continuity equation \eqref{eq:ovp_intro}
\begin{align}
    \label{eq:phi_i_s_transport}
    \frac{\partial \phi_i}{\partial t} + \nabla \cdot (v_i\phi_i) &= 0\quad \text{ on } \Omega,
\end{align}
without bulk sources and with boundary conditions described below.

In contrast to thermally induced phase separation (TIPS)   
\cite{chan_polymerization-induced_1996}, the time-dependence of the free energy enters through the extent of reaction and the oligomer distribution.
Let $f_i$ be the functionality (number of crosslinking sites) of a monomer of species $i$ and $c_i^{\rm x}(t, x)$ denote the total concentration (in monomers, finite $k$-mers, and later, gel) of unreacted crosslinking sites.
Then the extent of $i$'s reaction is  
\begin{align}
    \label{eq:alpha_i}
    \alpha_i &= 1 - \frac{c_i^{\rm x}}{f_ic_i} = 1 - \frac{\nu_ic_i^{\rm x}}{f_i\phi_i},\quad \alpha_i(0, x) \equiv 0,
\end{align}
where we assume that the initial condition is the fully unreacted state.
The crosslink-site concentration $c_i^{\rm x}$ is a separate dynamic component of the chemical state space \cite{fogelson_framework_2015}, and hence,
\begin{align}
    \label{eq:phi_alpha_deriv}
    \phi_i\frac{\partial \alpha_i}{\partial \phi_i} &= (1-\alpha_i),
\end{align}
yielding the relation
\begin{align}
    \label{eq:alpha_i_dynamics}
    \phi_i\frac{\partial \alpha_i}{\partial t} &= (1-\alpha_i)\frac{\partial \phi_i}{\partial t} - \frac{\nu_i}{f_i}\frac{\partial c_i^{\rm x}}{\partial t}.
\end{align}
We work on the state space $\{\phi_i, c_i^{\rm x}\}$ throughout, even for non-polymerizing species (e.g. solvent) which evolve on the invariant set $\phi_i = \frac{\nu_ic_i^{\rm x}}{f_i}$ with $f_i \ge 3$ arbitrary (which will not appear in the resulting chemical potentials).

We capture the effects of crosslinking reactions on the Flory-Huggins interactions \eqref{eq:w_bulk}
by allowing $\omega_i(\alpha_i)$ and $\chi_{ij}(\alpha_i, \alpha_j)$ to  depend upon extents of reaction as 
\begin{align}
    \label{eq:w_bulk_cross}
    \begin{split}
        &w[\{\omega_i\}, \{\chi_{ij}\}](\{\phi_i, \alpha_i\}) = \\
        &\qquad \sum_{i \le j}^N\chi_{ij}(\alpha_i, \alpha_j)\phi_i\phi_j + \sum_{i=1}^N \omega_i(\alpha_i)\phi_i.
    \end{split}
\end{align}
We express this dependence by treating each monomer of species $i$ as itself a heteropolymer of a volume fraction of reactive sites $r_i \in [0, 1]$.
As an illustrative example, suppose that the system is a binary mixture of solvent ${\rm h}$ and protein ${\rm p}$, with the latter having reactive site-fraction $r$.
Then, given interaction coefficients between solvent and (i) non-reacting sites $\chi_{\rm nh}$, (ii) unreacted sites $\chi_{\rm uh}$, and (iii) reacted sites $\chi_{\rm rh}$\textemdash as well as corresponding other- and self-interaction parameters \textemdash the effective Flory-Huggins parameters \eqref{eq:w_bulk_cross} of the protein volume fraction with reaction extent $\alpha$ are
\begin{align}
    \label{eq:chi_11}
    \begin{split}
        \chi_{11}(\alpha) &= r_{\rm n}r_{\rm u}\chi_{\rm nu} + r_{\rm u}r_{\rm r}\chi_{\rm ur} + r_{\rm n}r_{\rm r}\chi_{\rm nr}\\
        &+ r_{\rm n}^2 \chi_{\rm nn} + r_{\rm u}^2 \chi_{\rm uu} + r_{\rm r}^2 \chi_{\rm rr}
    \end{split}\\
    \chi_{12}(\alpha) &= r_{\rm n}\chi_{\rm nh} + r_{\rm u}\chi_{\rm uh} + r_{\rm r}\chi_{\rm rh}\\
    \label{eq:bulk_affinity_alpha}
    \omega_1(\alpha) &= r_{\rm n}\omega_{\rm n} + r_{\rm u}\omega_{\rm u} + r_{\rm r}\omega_{\rm r}\\
    \label{eq:r_fracs}
    r_{\rm n} &= 1-r,\ r_{\rm u} = r(1-\alpha),\ r_{\rm r} = r\alpha,
\end{align}
with $1$ denoting monomer, $2$ solvent, and $\omega_1$ the effective bulk affinity of a partially reacted monomer.
The assumption underlying such a decomposition \eqref{eq:chi_11}-\eqref{eq:r_fracs} is that the monomer itself is a (possibly random) heteropolymer with roughly equal molecular volume per (nonreacting, unreacted, reacted) site.
This assumption does not hold, e.g. if reacted crosslinking sites have reduced molecular volume (as is the case with cure-shrinkage) in which case the effective coefficients must be modified to accommodate volumetric changes.
For simplicity, throughout we shall assume the monomer's molecular volume is unchanged by the reaction.
Applying \eqref{eq:chi_11}-\eqref{eq:r_fracs} which simply further decomposes the pair-interactions of the general case \eqref{eq:w_bulk}, the interactions $\chi_{ij}$ are therefore bilinear in the $i, j$-reaction extents and the bulk affinities $\omega_i$ are linear in them:
\begin{align}
    \label{eq:chi_alpha}
    \chi_{ij}(\alpha_i, \alpha_j) &= c_{ij}^{00} + c_{ij}^{10}\alpha_i + c_{ij}^{01}\alpha_j + c_{ij}^{11}\alpha_i\alpha_j,\ i\le j\\
    \label{eq:omega_alpha}
    \omega_i(\alpha_i) &= d_i^0 + d_i^1\alpha_i,
\end{align}
where $c_{ij}^{\{00\ldots 11\}},d_i^{\{0,1\}}$ are constants to be calibrated, with the lower triangle defined by the symmetries 
\begin{align}
    \label{eq:c_ij_symmetries}
    c_{ij}^{00} &= c_{ji}^{00},\quad c_{ij}^{10} = c_{ji}^{01},\quad c_{ij}^{11} = c_{ji}^{11}\quad 1\le i,j \le N.
\end{align}
With these (bilinear) choices of interaction coefficients and affinities, it follows from the relation \eqref{eq:phi_alpha_deriv} that the $i$th chemical potentials only depend upon others' $j\ne i$th extents of reaction via 
\begin{align}
    \label{eq:chi_alpha_deriv_expanded}
    \frac{\partial}{\partial \phi_i}[\chi_{ij}\phi_i\phi_j] = (1 + \delta_{ij})\phi_j \big[c_{ij}^{00} + c_{ij}^{10} + (c_{ij}^{01} + c_{ij}^{11})\alpha_j\big]
\end{align}
and only on its own $\alpha_i$ if self-interactions $c_{ii}^{00\ldots 11} \ne 0$.
Then, defining the aggregate constants 
\begin{align}
    \label{eq:bar_c_ij}
    \bar c_{ij}^0 &:= c_{ij}^{00} + c_{ij}^{10} + \delta_{ij}(c_{ij}^{00} + c_{ij}^{01}),\\
    \bar c_{ij}^1 &:= c_{ij}^{01} + c_{ij}^{11} + \delta_{ij}(c_{ii}^{11} + c_{ii}^{10}),
\end{align}
where $\delta_{ij}$ is the Kronecker delta, we have that \eqref{eq:chi_alpha_deriv_expanded} simplifies to
\begin{align}
    \label{eq:chi_deriv}
    \frac{\partial}{\partial \phi_i}[\chi_{ij}\phi_i\phi_j] &= (\bar c_{ij}^0 + \bar c_{ij}^1\alpha_j)\phi_j,\quad j \text{ general}.
\end{align}
Similarly, the contribution from bulk affinity simplifies via \eqref{eq:phi_alpha_deriv} to
\begin{align}
    \label{eq:omega_deriv}
    &\frac{\partial}{\partial \phi_i}[\omega_i\phi_i] = d_i^0 + d_i^1 =: \bar d_i,
\end{align}
for some constant $\bar d_i$.
Also, we note that 
\begin{align}
    \label{eq:chi_deriv_alpha}
    &\frac{\partial}{\partial \alpha_i}[\chi_{ij}\phi_i\phi_j] = \phi_i\phi_j(\Tilde c_{ij}^{0} + \Tilde c_{ij}^1\alpha_j),\\
    \label{eq:tilde_c_ij}
    &\Tilde c_{ij}^{0} = c_{ij}^{10} + \delta_{ij}c_{ij}^{01},\quad \Tilde c_{ij}^1 = (1 + \delta_{ij})c_{ij}^{11},
\end{align}
which will later be useful in determining the effective chemical potentials.

The second effect of crosslinking is a reduction of the translational entropy contribution \eqref{eq:g_bulk} in the free energy of mixing, which as illustrated in Fig.~\ref{fig:spinodal_intro} (Appendix~\ref{sec:spinodal_appendix}) can lead to spinodal decomposition even at mild immiscibility $\chi$.
We shall now explicitly use the Smoluchowski coagulation kinetics adopted in \cite{ziff_kinetics_1980,fogelson_framework_2015} to capture the dynamics of the irreversible step-growth polymerization and cluster-size distributions.
In particular, the (fully mobile, in this section) concentration of species $i$ explicitly decomposes into concentrations of finite $k$-mers as 
\begin{align}
    \label{eq:c_ik}
    c_{i} &= \sum_{k=1}^\infty kc_{i, k}. 
\end{align}
The coagulation kinetics are \cite{ziff_kinetics_1980}
\begin{align}
    \label{eq:c_ik_dynamics}
    \frac{\partial c_{i,k}}{\partial t} &+ \nabla \cdot (v_i c_{i, k}) = -R_{i,k}\\
    \label{eq:R_ik}
    R_{i,k} &= \gamma_i\bigg(f_{i,k}c_{i,k}c_i^{\rm x} - \frac12\sum_{p+q=k}f_{i,p}c_{i,p}f_{i,q}c_{i,q}\bigg),
\end{align}
where $\gamma_i$ is the rate of crosslink formation per pair-reactive site encounter, and $f_k$ is the number of unreacted crosslinking sites on a $k$-mer,
\begin{align}
    \label{eq:f_k}
    f_{i,k} &= 
    \begin{cases}
        kf_i - 2(k-1) & f_i \ge 3\\
        0 & \text{otherwise}.
    \end{cases}
\end{align}
The total concentration of unreacted crosslinking sites is therefore
\begin{align}
    \label{eq:c_ix_sum}
    c_i^{\rm x} &= \sum_{k =1}^\infty f_{i,k} c_{i,k}.
\end{align}
We note that the fundamental assumption underlying the coagulation kinetics \eqref{eq:c_ik_dynamics}-\eqref{eq:f_k} is a graph-theoretic one: new crosslinks always combine smaller $(p, q)$-mers into larger $k$-mers, and hence $k$-mers are always acyclic, i.e. trees consisting of $(k-1)$ edges. 
This is the standard assumption of both the equilibrium statistical \cite{flory_statistical_1943} and kinetic \cite{ziff_kinetics_1980,fogelson_framework_2015,miller_new_1976} models.
The first term in \eqref{eq:R_ik} accounts for loss of $k$-mers to larger oligomers, and the second term accounts for the acquisition from smaller $p,q$-mers.
Using the resulting recurrence relation $f_{i,p+q} = f_{i,p} + f_{i,q}-2$ from \eqref{eq:f_k}, which is of course the acyclicity, the crosslinking sites are therefore transported from \eqref{eq:c_ik_dynamics} and \eqref{eq:R_ik} as
\begin{align}
    \label{eq:c_ix}
    \frac{\partial c_i^{\rm x}}{\partial t} + \nabla \cdot (v_i c_i^{\rm x}) &= -\sum_{k=1}^\infty f_{i,k}R_{i,k} = -\gamma_i(c_i^{\rm x})^2,
\end{align}
with a brief calculation in Appendix~\eqref{eq:sum_f_r_ik_appendix}.
Equation~\eqref{eq:c_ix} now specifies the dynamics of the chemical state $c_i^{\rm x}$ underlying the reaction extent \eqref{eq:alpha_i}. 

The second, perhaps milder, assumption is that all $k$-mers in \eqref{eq:c_ik_dynamics} are slaved to the common velocity $v_i$ \eqref{eq:phi_i_s_transport}.
This is one way to ensure the consistency of \eqref{eq:c_ik} with \eqref{eq:phi_i_s_transport}, which appears overly strong; however, the velocity $v_i$ varies pointwise with the average polymerization degree consistently with the following approximation of the mixing entropy of \eqref{eq:c_ik}.
Defining the volume fractions $\phi_{i,k} = k\nu_ic_{i,k}$ from \eqref{eq:c_ik} (noting as before that we assume fundamentally that polymerization does not change the molecular volume of individual monomers), the full polydisperse entropy of species $i$ is \cite{flory_principles_1992}
\begin{align}
    \label{eq:fh_polydisperse}
    {\rm Ent}^{\rm poly}_i &= \sum_{k=1}^\infty\frac{\phi_{i,k}}{kN_i}\log\phi_{i,k},
\end{align}
where $N_i$ is the base polymerization degree of a monomer.
We shall now make, and use throughout, a monodisperse approximation to \eqref{eq:fh_polydisperse} using the average value of $k$ over the distribution \eqref{eq:c_ik}.
Let us define the moments of the $k$-mer distribution $\{c_{i, k}\}_{k=1}^\infty$ of order $\ell$ as
\begin{align}
    \label{eq:m_l}
    m_{i,\ell} &= \sum_{k=1}^\infty k^\ell c_{i,k},\quad \text{e.g.}\quad c_i = m_{i, 1}.
\end{align}
Then, the average degree of polymerization (\textit{number-average molecular weight}) is
\begin{align}
    \label{eq:k_avg}
    \varpi_i^{\rm n} := \sum_{k=1}^\infty k\varpi_{i,k}^{\rm n} = \frac{m_{i,1}}{m_{i,0}},\quad \varpi_{i,k}^{\rm n} = \frac{c_{i,k}}{m_{i,0}}
\end{align}
using the shorthand $\varpi_i^{\rm n}$ where clear.
Moreover, the ratio at the next level, the \textit{weight-average molecular weight}, is
\begin{align}
    \label{eq:w_avg}
    \varpi_i^{\rm w} &:= \sum_{k=1}^\infty k\varpi_{i,k}^{\rm w} = \frac{m_{i,2}}{m_{i,1}},\quad \varpi_{i,k}^{\rm w} = \frac{kc_{i, k}}{m_{i, 1}}
\end{align}
where $\varpi_{i,k}^{\rm w}$ is the weight fraction of species $i$ which is composed of $k$-mers, or equivalently, the probability that a given monomer of species $i$ is part of a $k$-mer.
Note then that the crosslinking-site concentration is related to the moments from \eqref{eq:f_k} by 
\begin{align}
    \label{eq:c_ix_moments}
    c_i^{\rm x} &= (f_i-2)m_{i,1} + 2m_{i,0} = \frac{\phi_i(f_i-2)}{\nu_i}+ 2m_{i,0}.
\end{align}
It follows then from \eqref{eq:c_ix_moments} that the number-average molecular weight \eqref{eq:k_avg} can be written as 
\begin{align}
    \label{eq:k_avg_derived}
    \varpi_i^{\rm n} &= \frac{2}{2-f_i\alpha_i},
\end{align}
which we recognize as the Carothers equation for branched polymers \cite{flory_principles_1992}, now seen from Smoluchowski kinetics.
Note that by rearranging, $f_i\alpha_i \le 2$ with equality iff $m_{i,0} = 0$ in \eqref{eq:k_avg}, so no finite $k$-mers remain. 
Hence, \eqref{eq:k_avg_derived} is well-defined before the gel point.
We note finally that \eqref{eq:k_avg_derived} changes the effective diffusivity of $\phi_i$ as it polymerizes, even as the ``bare'' Onsager coefficients $D_i$ are kept fixed \eqref{eq:mobility_intro}. 

The behavior of the weight-average molecular weight determines whether the coagulation kinetics conserve the sol mass in \eqref{eq:c_ik_dynamics}, as is well known \cite{flory_principles_1992,ziff_kinetics_1980,fogelson_framework_2015}.
The partial sums of the source terms \eqref{eq:c_ik} satisfy 
\begin{align}
    \label{eq:sum_rik}
    \sum_{k=1}^K kR_{i,k} &= \gamma_i \sum_{k=1}^Kkf_{i,k}c_{i,k}\bigg(c_i^{\rm x} - \sum_{p=1}^{K-k}f_{i,p}c_{i,p}\bigg)
\end{align}
(see Appendix, \eqref{eq:sum_k_r_ik_appendix}).
At fixed $k$, the summand tends to $0$ as $K\to\infty$ by \eqref{eq:c_ix_sum}.
Therefore, the total source term \eqref{eq:sum_rik} is zero, and the kinetics \eqref{eq:c_ik_dynamics} are consistent with the conservation law of sol \eqref{eq:phi_i_s_transport} as long as the sum 
\begin{align}
    \label{eq:y_var}
    Y_i &:= \sum_{k=1}^\infty kf_{i,k}c_{i,k} = (f_i-2)m_{i,2} + 2m_{i,1} < \infty
\end{align}
is finite (denoting the variable $Y_i$ from \cite{fogelson_framework_2015}).
Since $m_{i,1}$ is always finite \eqref{eq:m_l}, $Y_i$ diverges with the second moment and weight-average molecular weight \eqref{eq:w_avg}, which is well known as the gel point \cite{flory_principles_1992,ziff_kinetics_1980,fogelson_framework_2015}, at which the coagulation kinetics \eqref{eq:c_ik_dynamics} lose mass to $k=+\infty$-mers.
We refer, as is conventional, to this mass as the gel phase.
Under the assumption of zero spatial fluxes in \eqref{eq:c_ik}, \eqref{eq:y_var} follows the Riccati equation (see Appendix, \cite{fogelson_framework_2015})
\begin{align}
    \frac{\partial Y_i}{\partial t} &= \gamma_i(f_i-2)Y_i^2
\end{align}
which therefore indicates that the divergence of $m_{i,2}$ occurs at the finite time 
\begin{align}
    \label{eq:tau_gel_fk}
    \tau_{i}^{\rm gel} &= \frac{1}{\gamma_i(f_i-2)Y_i(0)}
\end{align}
known as the gel point \cite{flory_principles_1992,ziff_kinetics_1980,fogelson_framework_2015}.
Beyond this point, the gelled material has zero Onsager mobility and behaves like an elastic solid.
Under nonuniform initial conditions consisting of fully unreacted $i$-monomers, which we shall take throughout, the gel point is heterogeneous in space from \eqref{eq:tau_gel_fk} as
\begin{align}
    \label{eq:tau_gel}
    \tau_{i}^{\rm gel}(x) &= \frac{1}{(f_i-2)\gamma_i c_i^{\rm x}(0,x)} = \frac{\nu_i}{f_i(f_i-2)\gamma_i\phi_i(0,x)},
\end{align}
and therefore, furthermore under nontrivial fluxes following the onset of spinodal decomposition, we expect the gelation of a polymerizing species $i$ to be strongly heterogeneous in time and space.
Thus, the equations in this section (summarized in Table~\ref{tab:polyb_pregel}) are posed in the time interval preceding the earliest gel point \eqref{eq:tau_gel}, with the continuation past $\tau_{\rm gel}$ treated in the next section.

Let us now define the monodisperse approximation of the polydisperse entropy \eqref{eq:fh_polydisperse} by the average polymerization degree determined from \eqref{eq:m_l}, as 
\begin{align}
    \label{eq:ent_n_i_s}
    {\rm Ent}^{\rm mono}_i &= \frac{\phi_i}{N_i^{\rm s}} \log \phi_i = \frac{\nu_i}{N_i}m_{i,0}\log \phi_i,
\end{align}
where $N_i^{\rm s}$ is the effective polymerization degree 
\begin{align}
    \label{eq:N_i_s}
    N_i^{\rm s} := \varpi_i^{\rm n} N_i,
\end{align}
which approximates the polydisperse entropy \eqref{eq:fh_polydisperse} up to distributional shape corrections.
Such approximations by a single effective polymerization degree \eqref{eq:ent_n_i_s} are standard in treatments of PIPS \cite{chan_polymerization-induced_1996,chan_polymerization-induced_1997}.
Then, \eqref{eq:ent_n_i_s} is expressed by the Flory-Huggins potential \eqref{eq:g_bulk} with the time-dependent parameter \eqref{eq:N_i_s} as
\begin{align}
    \label{eq:g_bulk_s}
    g^{\rm s}[\{N_i\}] &= g[w, \{N_i^{\rm s}\}],
\end{align} 
with superscript $s$ denoting the free energy density of polymerizing (but still sol, with gel treated in the next section) species.
The effective polymerization degree \eqref{eq:g_bulk_s} is determined on the state space $\{\phi_i, c_i^{\rm x}\}$ by the relation \eqref{eq:k_avg_derived}, as summarized shortly in Table~\ref{tab:polyb_pregel}.

Upon this state space, the effective chemical potential of $\phi_i$ acquires the contribution
\begin{align}
    \label{eq:g_deriv_bulk_s}
    \frac{1}{k_BT}\frac{\partial g^{\rm s}}{\partial \phi_i} &= \frac{\partial w}{\partial \phi_i} + \frac{1}{N_i^{\rm s}}- \frac{f_i-2}{2N_i}\log\phi_i,\\
    \label{eq:w_deriv_bulk}
    \frac{\partial w}{\partial \phi_i} &= \bar d_i + \sum_{j=1}^N(\bar c_{ij}^0 + \bar c_{ij}^1\alpha_j)\phi_j,
\end{align}
which can be seen directly from \eqref{eq:g_bulk}, \eqref{eq:ent_n_i_s}, \eqref{eq:chi_deriv}, \eqref{eq:omega_deriv} and \eqref{eq:c_ix_moments}, derived in the Appendix~\eqref{eq:pregel_ns_appendix}.
The final time-dependent free energy of mobile species is therefore, using the general form \eqref{eq:E_bulk},
\begin{align}
    \label{eq:E_bulk_s}
    E^{\rm s}_\Omega[\{\kappa_i\}] &= E_\Omega[g^{\rm s}, \{\kappa_i\}],
\end{align}
with parameters provided by the chemical state variables as in \eqref{eq:g_bulk_s}.
Note finally that reaction extents $\alpha_i$ alter the spinodal region via $\chi$ and $N$ exactly as illustrated in Fig.~\ref{fig:spinodal_intro} (Appendix~\ref{sec:spinodal_appendix}).

Having defined the time-dependent free energy of the mixture in the bulk \eqref{eq:E_bulk_s}, let us now define the free energy at the surface $\Gamma$, which is defined analogously to \eqref{eq:E_bulk} as 
\begin{align}
    \label{eq:E_surf}
    E_{\Gamma}[\hat g](\{\phi_i\}) &= \int_{\Gamma} \hat{g}(\{\phi_i\lvert_\Gamma, \alpha_i\lvert_\Gamma\})d\Gamma,
\end{align}
where $\phi_i\lvert_\Gamma$ and $\alpha_i\lvert_\Gamma$ are the \textit{traces} (boundary values, limiting from the extracellular side $\Omega$ towards $\Gamma$) of the bulk fields $\phi_i, \alpha_i$, and $\hat{g}$ is a crosslinking reaction-extent-dependent (via $\alpha_i$) surface free energy density 
\begin{align}
    \label{eq:g_surf}
    \hat g[\{\hat \omega_i\}](\{\phi_i, \alpha_i\}) &= k_BT\sum_{i=1}^N \hat \omega_i(\alpha_i)\phi_i,
\end{align}
with $\hat \omega_i$ the surface affinity of the near-wall bulk phase $\phi_i$.
Notably, as in \cite{zhao_theory_2024}, we shall neglect the gradient penalty $|\nabla_\Gamma \phi_i|^2$ of bulk fields at the surface.
As in the bulk \eqref{eq:bulk_affinity_alpha}, \eqref{eq:omega_alpha}, we shall take the additive decomposition of surface affinity as
\begin{align}
    \label{eq:omega_alpha_surf}
    \hat \omega_i(\alpha_i) &= r_{\rm n} \hat \omega_{\rm n} + r_{\rm u}\hat \omega_{\rm u} + r_{\rm r} \hat \omega_{\rm r} = \hat d_i^0 + \hat d_i^1\alpha_i,
\end{align}
with the reaction extent-dependent coefficients $r_{n}$, etc. defined as in \eqref{eq:r_fracs}, such that
\begin{align}
    \label{eq:omega_alpha_deriv_surf}
    \frac{\partial}{\partial \phi_i} [\hat \omega_i\phi_i] &=\hat d_i^0 + \hat d_i^1 =: \hat{\bar d}_i,
\end{align}
for some constant $\hat{\bar d}_i$.
Then, we define the combined free energy of bulk \eqref{eq:E_bulk_s} and surface \eqref{eq:E_surf} as 
\begin{align}
    \label{eq:E_tot_s}
    E_{\rm tot}^{\rm s} &= E_\Omega^{\rm s} + E_\Gamma.
\end{align}

We shall now deduce the velocities \eqref{eq:phi_i_s_transport} by application of the Onsager variational principle as in the introduction \eqref{eq:ovp_intro}.
From the total free energy of bulk and surface \eqref{eq:E_tot_s}, we define the Rayleighian, 
\begin{align}
    \label{eq:R_s}
    \mathcal R^{\rm s} &= \dot E_{\rm tot}^{\rm s} + \Psi^{\rm s} + \mathcal C^{\rm s},
\end{align}
where the free energy decay in the dynamic state space  $\{(\phi_i, c_i^{\rm x})\}$ capturing both the inhomogeneity of the mixture and the chemical state (Table~\ref{tab:polyb_pregel}) is
\begin{align}
    \label{eq:E_tot_s_dot}
    \begin{split}
    &\dot E_{\rm tot}^{\rm s} = \sum_{i=1}^N \bigg[ \\
    &\int_\Omega \bigg(\bigg(\underbrace{\frac{\partial g^{\rm s}}{\partial \phi_i} - \kappa_i\Delta \phi_i}_{=: \mu_i}\bigg)\frac{\partial \phi_i}{\partial t} + \frac{\partial g^{\rm s}}{\partial c_i^{\rm x}}\frac{\partial c_i^{\rm x}}{\partial t}\bigg)dx
    \end{split}\\
    \label{eq:E_tot_s_dot_2}
    +&\int_\Gamma \bigg(\bigg(\underbrace{\frac{\partial \hat g}{\partial \phi_i} + \kappa_i\nabla \phi_i\cdot n}_{=: \mu_i^\Gamma}\bigg)\frac{\partial \phi_i}{\partial t} + \frac{\partial \hat g}{\partial c_i^{\rm x}}\frac{\partial c_i^{\rm x}}{\partial t}\bigg)d\Gamma\bigg],
\end{align}
the dissipation potential $\Psi^{\rm s}$ is as in the introduction \eqref{eq:Psi_intro},
\begin{align}
    \label{eq:diss_s}
    \Psi^{\rm s} &= \sum_{i=1}^N \int_\Omega \frac{|\phi_iv_i|^2}{2M_i(\phi_i)}\,dx,
\end{align}
and the constraint potential $\mathcal C$ is 
\begin{align}
    \label{eq:constr_pot_s}
    \mathcal C^{\rm s} &= \mathcal C_\Omega + \mathcal C_\Gamma^{\rm s},
\end{align}
where $\mathcal C_\Omega$ is the pressure contribution 
\begin{align}
    \label{eq:C_omega}
    \mathcal C_\Omega &= \sum_{i=1}^N \int_\Omega p\frac{\partial \phi_i}{\partial t}\,dx,
\end{align}
as introduced in \eqref{eq:constr_pot_intro}, and the constraint potential at the surface is 
\begin{align}
    \label{eq:constr_pot_s_surf}
    \mathcal C_\Gamma^{\rm s} &= \sum_{i=1}^N\int_\Gamma \lambda_i(\phi_iv_i\cdot n + \nu_iq_i)\,d\Gamma.
\end{align}
The latter \eqref{eq:constr_pot_s_surf} enforces flux (export $q_i$) of species $i$ from the cells into the bulk, or vice versa. 
With the convention we have taken throughout that $n$ points outwards from the extracellular bulk $\Omega$ into the cells, $q_i > 0$ corresponds to cell export of species $i$ and $q_i < 0$ to uptake. 

Let us now impose the force-balances in the bulk, analogous to the derivation for the original Cahn-Hilliard system \eqref{eq:force_balance_intro}.
First, integrating the transport laws \eqref{eq:phi_i_s_transport} and \eqref{eq:c_ix} by parts, the force-balance
\begin{align}
    \label{eq:pre_force_balance_s}
    \begin{split}
        0 &= \frac{\delta \mathcal R^{\rm s}}{\delta v_i}\bigg\lvert_\Omega= \phi_i\nabla(\mu_i+p) + c_i^{\rm x}\nabla \frac{\partial g^{\rm s}}{\partial c_i^{\rm x}} + \frac{\phi_i^2v_i}{M_i(\phi_i)}
    \end{split}
\end{align}
yields the velocity in the bulk.
Noting that the chemical potential $\mu_i$ is given by the derivation \eqref{eq:g_deriv_bulk_s}, and 
\begin{align}
    \label{eq:c_x_mu_surf_sol}
    \frac{1}{k_BT}\frac{\partial g^{\rm s}}{\partial c_i^{\rm x}} &= \frac{\partial w}{\partial c_i^{\rm x}} + \frac{\nu_i}{2N_i}\log\phi_i,\\
    \label{eq:w_c_ix_deriv}
    \frac{\partial w}{\partial c_i^{\rm x}} &= -\frac{\nu_i}{f_i}\bigg(\sum_{j=1}^N (\Tilde c_{ij}^{0} + \Tilde c_{ij}^{1}\alpha_j)\phi_j + d_i^1\bigg),
\end{align}
using \eqref{eq:chi_deriv_alpha} and \eqref{eq:ent_n_i_s}, we have that \eqref{eq:pre_force_balance_s} becomes
\begin{align}
    \label{eq:force_balance_s}
    \phi_iv_i &= -M_i(\phi_i) s_i,\\
    s_i &= \nabla (p - \kappa_i\Delta\phi_i) + k_BT(s_i^{\rm ent} + s_i^{\rm w}) \\
    s_i^{\rm ent} &= \frac{1}{\phi_i}\nabla \bigg(\frac{\phi_i}{N_i^{\rm s}}\bigg) = \frac{\nu}{N\phi_i} \nabla m_{i,0}\\
    s_i^{\rm w} &= \sum_{j=1}^N\big((\bar c_{ij}^0 - \beta_i\Tilde c_{ij}^0)\nabla \phi_j + (\bar c_{ij}^1 -\beta_i \Tilde c_{ij}^{1}) \nabla (\alpha_j\phi_j)\big)\\
    \beta_i &= \frac{\nu_ic_i^{\rm x}}{f_i\phi_i} = 1 - \alpha_i
\end{align}
with $s_i$ the net force density in the bulk on $\phi_i$, decomposing into $s_i^{\rm ent}$ the force arising from entropy \eqref{eq:ent_n_i_s} (calculated in the Appendix~\eqref{eq:pregel_ns_appendix}-\eqref{eq:ent_s_i_appendix}) and $s_i^{\rm w}$ the force arising from the internal energy $w$ \eqref{eq:w_bulk_cross}.

Next, we impose force-balance at the surface.
As in the introduction \eqref{eq:surf_force_balance_intro}, variations at the surface naturally involve the trace-values of the bulk rates $\partial \phi_i/\partial t\big\lvert_\Gamma$, $\partial c_i^{\rm x}/\partial t\big\lvert_\Gamma$, which comprise the surface contributions in the energy rate \eqref{eq:E_tot_s_dot_2}.
Therefore, naively varying velocities at the surface in \eqref{eq:E_tot_s_dot_2} results in both the contribution of curvature terms and gradient restrictions at the surface on the velocity test class, as derived in the Appendix~\eqref{eq:E_tot_s_surf_var_appendix}.
As is well-known in the bulk-surface Cahn-Hilliard system (see e.g. \cite{fischer_novel_1997,gal_cahnhilliard_2006,goldstein_cahnhilliard_2011,liu_energetic_2019,knopf_phase-field_2021,zhao_theory_2024}), this is remedied by introducing a genuine separate surface dynamics and imposing various (e.g. Dirichlet or Robin) forms of boundary conditions relating the bulk and surface equations.
A common approach to capture wetting phenomena \cite{zhao_theory_2024} is in fact to assume that this underlying surface dynamics relaxes infinitely fast; this is called the ``equilibrium boundary condition'' \cite{zhao_theory_2024}, in which the surface contributions to the energy rate \eqref{eq:E_tot_s_dot_2} vanish by
\begin{align}
    \label{eq:wet_bc_sol}
    0 &= \mu_i^\Gamma = \kappa_i \nabla \phi_i \cdot n + k_BT \hat{\bar d}_i\quad \text{ on } \Gamma, 
\end{align}
in which we have used \eqref{eq:omega_alpha_deriv_surf}.
This is a wetting boundary condition which imposes a static contact angle on $\phi_i$, depending on the constant $\hat{\bar d}_i$.
The notion of ``equilibrium boundary condition'' is that $\frac{\partial \phi_i}{\partial t}$ now produces no contribution to the free energy decay \eqref{eq:E_tot_s_dot}.
It can be formally derived from a genuine surface dynamics by imposing infinitely fast surface Onsager mobility and negligible bulk-surface cross-mobility (see \S 3, \cite{zhao_theory_2024}).
Similarly, equilibrium boundary conditions impose that the surface ``chemical potential'' of $c_i^{\rm x}$ also vanishes:
\begin{align}
    \label{eq:g_surf_c_i_x}
    0 &= \frac{\partial \hat g}{\partial c_i^{\rm x}} = - \frac{\nu_i}{f_i\phi_i}\frac{\partial \hat g}{\partial \alpha_i} = -\frac{k_BT \nu_i \hat d_i^1}{f_i},
\end{align}
which demands that $\hat d_i^1 = 0$, implying that the surface affinity \eqref{eq:omega_alpha_surf} must be independent of the reaction extent (which is consistent with the assumption of equilibrium).
Finally, under these conditions \eqref{eq:wet_bc_sol}, \eqref{eq:g_surf_c_i_x}, force-balance at the surface reads, acquiring terms from integration by parts in the bulk \eqref{eq:pre_force_balance_s}
\begin{align}
    \label{eq:force_balance_surf_s}
    \begin{split}
        0 &= \frac{\delta \mathcal R^{\rm s}}{\delta v_i}\bigg\lvert_\Gamma = \lambda_i \phi_i - \phi_i(\mu_i+p) - c_i^{\rm x} \frac{\partial g^{\rm s}}{\partial c_i^{\rm x}}\bigg\lvert_\Gamma,
    \end{split}
\end{align}
 which is now an equation for the surface Lagrange multiplier, with the latter term as given by \eqref{eq:c_x_mu_surf_sol}.

Lastly, varying $\mathcal R$ with respect to the bulk Lagrange multiplier $p$ yields the rate-form incompressibility condition 
\begin{align}
    \label{eq:incompressibility_s}
    0 &= \frac{\delta \mathcal R^{\rm s}}{\delta p}\bigg\lvert_\Omega = -\sum_{i=1}^N\nabla \cdot (v_i\phi_i).
\end{align}
Similarly, setting $\delta \mathcal R^{\rm s} / \delta \lambda_i\lvert_\Gamma = 0$ yields the aforementioned flux condition,
\begin{align}
    \label{eq:flux_phi_s}
    \phi_iv_i\cdot n &= -\nu_iq_i\quad \text{ on } \Gamma.
\end{align}
We note that, while the crosslink-site concentration $c_i^{\rm x}$ is kinematically slaved at the boundary to \eqref{eq:flux_phi_s}, the coefficient differs based upon the composition of the exported or taken-up material.
Here and throughout, we shall assume that the material flux consists of fully unreacted $i$-monomers (including for example uptake of solvent molecules, which are always monomers), 
\begin{align}
    \label{eq:c_ix_flux_s}
    c_i^{\rm x}v_i\cdot n &= -f_iq_i\quad \text{ on } \Gamma,
\end{align}
with other variations easily possible as long as they are consistent with the acyclic coagulation assumption \eqref{eq:c_ik}, \eqref{eq:R_ik} and the relation \eqref{eq:c_ix_moments}.
Lastly, let us note that compatibility with bulk incompressibility \eqref{eq:incompressibility_s} requires 
\begin{align}
    \label{eq:conservative_surface_flux}
    \sum_{i=1}^N\int_\Gamma \nu_iq_i\,d\Gamma &= 0,
\end{align}
which we shall generally satisfy by imposing cellular export of a (possibly polymerizing) species $i$ as being accompanied by equal volumetric uptake of a non-polymerizing solvent $j$ (containing e.g. unmodeled dissolved nutrients in addition to water).

\begin{table}
    \caption{\label{tab:polyb_pregel}%
    Dynamics of the Cahn-Hilliard system \eqref{eq:ovp_intro} with time-dependent free energy \eqref{eq:E_tot_s} accounting for the effects of polymerization upon Flory-Huggins interactions \eqref{eq:chi_alpha}, \eqref{eq:omega_alpha} and the translational entropy \eqref{eq:ent_n_i_s}.
    The following equations are posed in the extracellular bulk $\Omega$, cell surface $\Gamma$, and in time $t < \min_{i,x}\tau_{i,{\rm gel}}(x)$ prior to the earliest gel point \eqref{eq:tau_gel}.
    The additional variable $c_i^{\rm x}$, the crosslinking site concentration, captures the chemical state necessary to determine the time-dependent coefficients.
    The pressure $p$ is solved quasistatically to ensure incompressibility of the mixture, while the remaining equations are either dynamic or derived quantities.
    We do not generally solve this system as it is invalid beyond the respective gel point(s), but it introduces the additional basic state variables needed to capture crosslinking-induced phase separation.
    }
    \begin{ruledtabular}
    \begin{tabular}{cllc}
      & Name & Field & Type \\ \noalign{\vspace{1pt}} \hline \noalign{\vspace{2pt}}
    \eqref{eq:incompressibility_s}, \eqref{eq:force_balance_s}
      & Pressure
      & $p$
      & Elliptic (incompress.)\\
    \noalign{\vspace{1pt}} \hline \noalign{\vspace{2pt}}
    \eqref{eq:phi_i_s_transport}
      & Phase-field
      & $\phi_i$
      & 4th-order parabolic\\
    \eqref{eq:c_ix}
      & Functional sites
      & $c_i^{\rm x}$
      & 1st-order + reaction\\
    \noalign{\vspace{1pt}} \hline \noalign{\vspace{2pt}}
    \eqref{eq:alpha_i}
      & Reaction extent
      & $\alpha_i$
      & Derived\\
    \eqref{eq:k_avg_derived}
      & Avg. polymerization
      & $\varpi_i^{\rm n}$
      & Derived \\
\end{tabular}
\end{ruledtabular}
\end{table}

\subsection{CIPS II: Beyond the gel point}
\label{sec:cips_2}

In Section \ref{sec:cips_1} (CIPS I), we primarily considered the time-dependence of the free energy of mixing at bulk and surface \eqref{eq:E_tot_s} as a consequence of an underlying chemical state \eqref{eq:c_ix} capturing changes in the effective degree of polymerization \eqref{eq:ent_n_i_s} and Flory-Huggins coefficients \eqref{eq:chi_alpha}.
Both effects contribute to the onset of spinodal decomposition (Fig.~\ref{fig:spinodal_intro}, Appendix~\ref{sec:spinodal_appendix}) and hence capture the early-time effects of polymerization-induced phase separation \cite{chan_polymerization-induced_1997}.
Beyond the gel point, however, at which the weight-average molecular weight $\varpi_i^{\rm w}$ \eqref{eq:w_avg} diverges at a finite time $\tau_{\rm gel}$ \eqref{eq:tau_gel}, the infinite clusters formed by the coagulation kinetics \eqref{eq:c_ik}, \eqref{eq:R_ik} are no longer diffusively mobile and behave as elastic solids.
Moreover, as the effective polymerization degree determined from the number-average molecular weight \eqref{eq:k_avg_derived} is always finite whenever sol species are present, the entropic contribution \eqref{eq:ent_n_i_s} does not in general vanish even as the molecular weight diverges, and hence this early-time description cannot capture the gel dynamics.
The presence of nontrivial spatial fluxes \eqref{eq:phi_i_s_transport}, which in prior studies primarily arose from isotropic diffusion \cite{fogelson_framework_2015} while here may be strongly inhomogeneous due to demixing forces which, in the setting of interest, increase in magnitude with the reaction extent \eqref{eq:chi_alpha}, also indicates that gelation should occur with a strong degree of spatial heterogeneity.
In this section, therefore, we shall (i) adapt the generating-function approach to resolve the sol-gel split \cite{ziff_kinetics_1980,fogelson_framework_2015} to the Cahn-Hilliard system \eqref{eq:ovp_intro}, and (ii) resolve the subsequent finite-strain kinematics of the gel as a balance of thermodynamic forces and elastic stresses.
Complementary to prior studies of phase separation in swelling gels in which the gel is typically in an already-prepared state \cite{hennessy_phase_2020,oudich_phase-field_2026}, here we resolve the elastic response continuously through the gel point by accounting for the fact that intra-gel crosslinking not only contributes to the increasing shear modulus as a static cure but in fact occurs in varying states of strain \cite{flory_elasticity_1960} under continued demixing \eqref{eq:E_tot_s} and therefore accrues reference frames \cite{rajagopal_thermomechanics_2004}.

The volume fraction of species $i$ now splits explicitly into sol and gel phases as $\phi_i = \phi_i^{\rm s} + \phi_i^{\rm g}$, which respectively follow the reaction-transport laws
\begin{align}
    \label{eq:sol_transport}
    \frac{\partial \phi_i^{\rm s}}{\partial t} + \nabla \cdot J_i^{\rm s} &= -\nu_i R_i^{\rm gel},\ J_i^{\rm s} = v_i^{\rm s}\phi_i^{\rm s},\\
    \label{eq:gel_transport}
    \frac{\partial \phi_i^{\rm g}}{\partial t} + \nabla \cdot J_i^{\rm g} &= \nu_i R_i^{\rm gel},\ J_i^{\rm g} = v_i^{\rm g}\phi_i^{\rm g},
\end{align}
where as before we make the simplifying assumption that the molecular volumes $\phi_i^{\rm s} = \nu_i c_i^{\rm s}, \phi_i^{\rm g} = \nu_ic_i^{\rm g}$ remain unchanged through gelation, which can be relaxed through the introduction of suitable coefficients accounting e.g. for crosslinking-induced volumetric shrinkage.
The sol phase $\phi_i^{\rm s}$ now subsumes the role of the finite $k$-mer decomposition from the last section~\eqref{eq:c_ik} as 
\begin{align}
    \label{eq:c_s_ik}
    \phi_i^{\rm s} = \nu_ic_i^{\rm s},\quad c_i^{\rm s} &= \sum_{k=1}^\infty kc_{i, k},  
\end{align}
and the sol $\to$ gel reaction $R_i^{\rm gel}$ in \eqref{eq:sol_transport}, \eqref{eq:gel_transport} is the summation of the individual source terms \eqref{eq:sum_rik}, which we now examine.
Prior studies of the coagulation equations~\eqref{eq:c_ik_dynamics} as a kinetic polymerization model note that the rate of gel-gel and gel-sol crosslinking is a genuine modeling choice.
This choice in fact determines the value of the summation \eqref{eq:sum_rik},
\begin{align}
    \label{eq:R_gel}
    R_i^{\rm gel}  &:= \sum_{k=1}^\infty kR_{i, k} = \gamma_i Y_i (\underbrace{c_i^{\rm x} - c_i^{\rm xs}}_{=c_i^{\rm xg}}).
\end{align}
Note here \eqref{eq:R_gel} that by $c_i^{\rm xs}$ we actually now mean the previous summation over finite $k$-mers \eqref{eq:c_ix_sum}, i.e. the total concentration of sol-bound unreacted sites, which is the convergent value of the second summand in \eqref{eq:sum_rik}.
The difference, denoted by $c_i^{\rm xg}$ in \eqref{eq:R_gel}, is precisely the concentration of gel-bound sites, which is nonzero beyond the gel point.
Therefore, the rate of $c_i^{\rm x}$, which was in the pre-gel regime a direct consequence of the coagulation kinetics \eqref{eq:c_ix} afforded by rearrangements made possible by the finite second moment  (\eqref{eq:y_var} and Appendix~\eqref{eq:sum_f_r_ik_appendix}), is a genuine modeling choice beyond the gel point.
A standard approach which we shall also adopt here is to simply impose the same rate, i.e. 
\begin{align}
    \label{eq:c_ix_sol_gel}
    \frac{\partial c_i^{\rm x}}{\partial t} + \nabla\cdot J_i^{\rm x} &= -\gamma_i(c_i^{\rm x})^2,\quad J_i^{\rm x} = v_i^{\rm s}c_i^{\rm xs} + v_i^{\rm g}c_i^{\rm xg}.
\end{align}
The quadratic source term being identical to that deduced from the pre-gel coagulation kinetics \eqref{eq:c_ix} in fact imposes that gel-gel, gel-sol, and sol-sol crosslinking reactions occur with the same kinetic constants following gelation \cite{ziff_kinetics_1980}.
This is known in \cite{ziff_kinetics_1980} as ``Flory's model'' (in contrast to ``Stockmayer's model'' or the ``third model'' in which, respectively, gel is unreactive with or only reacts with sol).
A smooth interpolation between Flory's and the third model was given in \cite{fogelson_framework_2015}, with stochastic simulations suggesting that the latter is more physically reasonable than Flory's.
We note that, remarkably, Flory's model represents a complete reversal of the acyclic assumption after the gel point: while additions of sol to an already-formed gel phase are acyclic, all further gel-gel reactions add cycles (in fact, independent cycles) to the gel by the birth of edges 
\begin{align}
    \label{eq:e_i_dynamics}
    \begin{split}
        b_i^{\rm e} &= \frac12\gamma_i(c_i^{\rm x})^2 \\
        &= \gamma_i\bigg(\underbrace{\frac12(c_i^{\rm xs})^2}_{\text{sol-sol}} + \underbrace{c_i^{\rm xs}c_i^{\rm xg}}_{\text{sol-gel}} + \underbrace{\frac12(c_i^{\rm xg})^2}_{\text{gel-gel}}\bigg),
    \end{split}
\end{align}
the same decomposition as considered in the smooth interpolation \cite{fogelson_framework_2015}.
This is consistent with the constitutive relation of phantom network theory \cite{flory_elastic_1982}, in which the shear modulus $\vartheta_i$ of the $i$th gel increases from zero beyond this point linearly with the graph-theoretic \textit{circuit rank} $\xi_i$ (referred to historically as \textit{cycle rank}), the number of independent cycles in the graph, as
\begin{align}
    \label{eq:vartheta_i}
    \vartheta_i &= k_BT \xi_i,
\end{align}
which form the elastically effective chains of the network.
The cycle-rank number density $\xi_i$ can be determined in the spatially homogeneous case at statistical equilibrium by arguments from the theory of branching processes \cite{miller_new_1976}; here, in the kinetic approach \cite{ziff_kinetics_1980,fogelson_framework_2015}, the birth rate of independent cycles is simply determined from \eqref{eq:e_i_dynamics} as
\begin{align}
    \label{eq:shear_birth_rate}
    b_i^\vartheta &= k_BT b_i^\xi := \frac{k_BT}{2}\gamma_i (c_i^{\rm xg})^2,
\end{align}
with the former $b_i^\vartheta$ denoting the ``birth rate'' of shear modulus from \eqref{eq:vartheta_i}.
(What we term ``birth rates'' in \eqref{eq:e_i_dynamics}, \eqref{eq:shear_birth_rate} are simply bulk-source terms to be included later in the respective continuity equations.)
Thus, we note that neither Stockmayer's nor the third model considered in \cite{ziff_kinetics_1980} can create a nonzero (phantom-network) shear modulus \eqref{eq:vartheta_i}.
In effect, the coagulation kinetics \eqref{eq:c_ik_dynamics} of the sol phase together with Flory's model through gelation amounts to the assumption that cyclicity is negligible pre-gel and non-negligible post-gel.

To resolve the sol-gel split \eqref{eq:c_s_ik}, we employ the generating function approach of \cite{ziff_kinetics_1980,fogelson_framework_2015}.
This is defined as
\begin{align}
    \label{eq:eta_i}
    \eta_i(t, x, z) &= \sum_{k=1}^\infty c_{i, k}z^{f_{i, k}},
\end{align}
where $f_{i, k}$ is the number of unreacted crosslinking sites on a $k$-mer of species $i$, defined through the acyclic construction as before \eqref{eq:f_k}.
Several quantities of interest can be deduced from \eqref{eq:eta_i}.
First, the concentration of sol-bound reactive sites in \eqref{eq:R_gel} is
\begin{align}
    \label{eq:eta_xs}
    c_i^{\rm xs}(t, x) &= \sum_{k=1}^\infty f_{i, k}c_{i, k} = \frac{\partial \eta_i}{\partial z}(t, x, 1).
\end{align}
Similarly, once again using the definition of $f_{i,k}$ \eqref{eq:f_k} and differentiating \eqref{eq:eta_i}, the total concentration of sol species \eqref{eq:c_s_ik} is
\begin{align}
    \label{eq:eta_s}
    c_i^{\rm s}(t, x) &= \frac{1}{f_i-2}\bigg(\frac{\partial \eta_i}{\partial z}(t, x, 1) - 2\eta_i(t, x, 1)\bigg).
\end{align}
The equations~\eqref{eq:eta_xs}, \eqref{eq:eta_s}, together with the choice of Flory's model \eqref{eq:c_ix_sol_gel}, resolve the split of both state variables of the last section, $\{\phi_i, c_i^{\rm x}\}$ (Table~\ref{tab:polyb_pregel}).

From the coagulation kinetics \eqref{eq:c_ik_dynamics} (denoting velocity of sol species $i$ by $v_i^{\rm s}$ consistently with \eqref{eq:sol_transport}, subsuming the previous $v_i$), $\eta_i$ evolves as 
\begin{align}
    \label{eq:eta_i_dynamics}
    \frac{\partial \eta_i}{\partial t} + \nabla \cdot (v_i^{\rm s}\eta_i) &= \gamma_i\bigg(\frac12\bigg(\frac{\partial \eta_i}{\partial z}\bigg)^2 - c_i^{\rm x}z\frac{\partial \eta_i}{\partial z}\bigg)
\end{align}
(see Appendix~\eqref{eq:eta_expansion}).
Note that at the gel point, the second moment divergence \eqref{eq:y_var} is reflected in a second $z$-derivative singularity $\partial^2 \eta_i / \partial z^2(t, x, 1)$ (Appendix~\eqref{eq:eta_2}).
In principle the Hamilton-Jacobi-type equation~\eqref{eq:eta_i_dynamics} together with $c_i^{\rm x}$ \eqref{eq:c_ix_sol_gel} now closes the chemical state across the gel point.
Following Ziff and Stell \cite{ziff_kinetics_1980}, we shall make a change of variables to express \eqref{eq:eta_i_dynamics} in conservation form. 
Define the Hamiltonian
\begin{align}
    \label{eq:hamiltonian_i}
    H_i(z, \rho) &= \frac12 \rho^2 - c_i^{\rm x}z\rho,
\end{align} 
so that \eqref{eq:eta_i_dynamics} is 
\begin{align}
    \frac{\partial \eta_i}{\partial t} + \nabla \cdot (v_i^{\rm s}\eta_i) &= \gamma_i H_i\bigg(z, \frac{\partial \eta_i}{\partial z}\bigg).
\end{align}
Then, the change of variables
\begin{align}
    \label{eq:u_i}
    u_i &= -\frac{\partial H_i}{\partial \rho}\bigg(z, \frac{\partial \eta_i}{\partial z}\bigg) = zc_i^{\rm x} - \frac{\partial \eta_i}{\partial z}
\end{align}
evolves as the Burgers-type equation
\begin{align}
    \label{eq:u_i_dynamics}
    \frac{\partial u_i}{\partial t} + \gamma_iu_i\frac{\partial u_i}{\partial z} + \nabla \cdot J_i^u &= 0\quad \text{ on } \Omega \times [0, 1],
\end{align}
where the $x$-flux of $u_i$ is 
\begin{align}
    \label{eq:u_i_flux}
    J_i^u &= v_i^{\rm s}(u_i - zc_i^{\rm xg}) + v_i^{\rm g}zc_i^{\rm xg}
\end{align} 
(see Appendix~\eqref{eq:u_i_dynamics_1_appendix}-\eqref{eq:H_z_appendix}).
Then, $u_i$ yields the earlier sol-gel split \eqref{eq:eta_xs}, \eqref{eq:eta_s} from \eqref{eq:u_i} as
\begin{align}
    \label{eq:u_xg}
    c_i^{\rm xg}(t, x) &= u_i(t, x, 1), \\
    \label{eq:u_s}
    c_i^{\rm s}(t, x) &= \frac{1}{f_i-2}\bigg(\int_0^1 2u_i(t, x, z)dz - u_i(t, x, 1)\bigg).
\end{align}
We note as in \cite{ziff_kinetics_1980,fogelson_framework_2015} that the formation of a shock or gradient singularity $\partial u_i/\partial z(t, x, 1)$ at $z=1$ is the gel point as deduced earlier from $\eta_i$ \eqref{eq:eta_i_dynamics}.
Thus, the evaluations in \eqref{eq:u_xg}, \eqref{eq:u_s} are understood as left limits (see e.g. Fig.~\ref{fig:gelation} below).
Since $f_i \ge 3$ by construction \eqref{eq:f_k}, $\eta_i$ \eqref{eq:eta_i} has zero $z$-boundary flux
\begin{align}
    \label{eq:eta_z_0}
    \frac{\partial \eta_i}{\partial z}(t,x,0) &= 0,
\end{align} 
which imposes by \eqref{eq:u_i} that \eqref{eq:u_i_dynamics} is to be solved with the Dirichlet condition at $z=0$
\begin{align}
    \label{eq:dirichlet_z_u_i}
    u_i(t, x, 0) &= 0 \quad \forall\ t, x. 
\end{align}
Similarly, since $f_{i,k} \ge 3$ from \eqref{eq:f_k}, we have by definition~\eqref{eq:u_i} that 
\begin{align}
    \label{eq:u_i_lower_bound}
    u_i &\ge zc_i^{\rm x} - z\sum_{k=1}^\infty f_{i,k}c_{i,k} = z(c_i^{\rm x} - c_i^{\rm xs}) \ge 0,
\end{align}
giving the nonnegative wave velocity $\gamma_iu_i \ge 0$ in the inviscid Burgers term \eqref{eq:u_i_dynamics}, and hence the outflow boundary condition at $z=1$.
We shall henceforth use 
\begin{align}
    \label{eq:bar_u_i}
    \overline u_i(t, x) &= \int_0^1u_i(t, x, z)dz
\end{align}
to denote the integral in $z$, so that with the Dirichlet condition at $z=0$ \eqref{eq:dirichlet_z_u_i},
\begin{align}
    \label{eq:bar_u_i_dot}
    \frac{\partial \overline u_i}{\partial t} + \frac{\gamma_i(u_i\lvert_{z=1})^2}{2} + \nabla \cdot (v_i^{\rm s}(\overline u_i - \frac{c_i^{\rm xg}}{2}) + \frac{v_i^{\rm g}c_i^{\rm xg}}{2}) &= 0.
\end{align}
Finally, the earlier effective polymerization degree of sol species \eqref{eq:N_i_s} now becomes
\begin{align}
    \label{eq:N_i_s_gel}
    N_i^{\rm s} &= \varpi_i^{\rm n} N_i = \frac{m_{i,1}}{m_{i,0}}N_i = \frac{c_i^{\rm s}}{m_{i,0}}N_i,
\end{align}
with $c_i^{\rm s}$ given by \eqref{eq:u_s} and the zeroth moment $m_{i,0}$ given similarly from $u_i$ as 
\begin{align}
    \label{eq:m_i_0}
    m_{i,0}(t, x) &= \eta_i(t, x, 1) = \frac12 c_i^{\rm x}(t, x) - \overline u_i(t, x).
\end{align} 
Let us note therefore from \eqref{eq:u_s} that the state variables are related as 
\begin{align}
    \label{eq:phi_xs_m0_rel}
    \phi_i^{\rm s} &= \nu_i\frac{c_i^{\rm xs} - 2m_{i,0}}{f_i-2},
\end{align}
the analogue of the identity from the last section~\eqref{eq:c_ix_moments}.
Lastly, without explicitly evaluating the sol$\to$gel reaction rate $R_i^{\rm gel}$ \eqref{eq:R_gel}, we shall simply evolve the sum \eqref{eq:sol_transport}, \eqref{eq:gel_transport}
\begin{align}
    \label{eq:solgel_joint_transport}
    \frac{\partial \phi_i}{\partial t} + \nabla \cdot (J_i^{\rm s} + J_i^{\rm g}) &= 0,
\end{align}
which in effect augments the original Cahn-Hilliard system \eqref{eq:ovp_intro} with the internal chemical state $\{c_i^{\rm x}, u_i\}$ given by \eqref{eq:c_ix_sol_gel}, \eqref{eq:u_i_dynamics}.
(Lastly, note that, as in the previous section, these variables will be retained for non-polymerizing species, whose invariant monomer-only state space we give at the end of this section.)
The sol-gel split \eqref{eq:sol_transport}, \eqref{eq:gel_transport} is then recovered from \eqref{eq:solgel_joint_transport} and \eqref{eq:u_s}.

With this in hand, we shall now slightly generalize the Ginzburg-Landau free energy \eqref{eq:E_bulk} to account for the distinct free energies of mixing of sol and gel phases.
The gel phase has no translational entropy:
\begin{align}
    \label{eq:E_bulk_sg}
    \begin{split}
        &E_\Omega^{\rm mix}[g^{\rm mix}, \{\kappa_i\}](\{\phi_i^{\rm s},\phi_i^{\rm g}\}) = \\
        &\qquad \int_\Omega\Big(g^{\rm mix}(\{\phi_i^{\rm s},\phi_i^{\rm g}\}) + \sum_{i=1}^N \frac{\kappa_i}{2}|\nabla \phi_i|^2\Big)d\Omega,
    \end{split}
\end{align}
where $g^{\rm mix}$ is the Flory-Huggins free energy density of (sol+gel) mixing
\begin{align}
    \label{eq:g_bulk_gel}
    &\frac{g^{\rm mix}[w, \{N_i^{\rm s}\}](\{\phi_i^{\rm s},\phi_i^{\rm g}\})}{k_BT} = w(\{\phi_i\}) + \sum_{i=1}^N {\rm Ent}_i^{\rm s},
\end{align}
and the interaction energy $w$ has the general reaction-extent-dependent form as defined in the last section~\eqref{eq:w_bulk_cross}, with ${\rm Ent}_i^{\rm s}$ defined as the monodisperse entropy analogously to the last section~\eqref{eq:ent_n_i_s}, now only for the sol phase:
\begin{align}
    \label{eq:ent_i_s_gel}
    {\rm Ent}_i^{\rm s} &= \frac{\phi_i^{\rm s}}{N_i^{\rm s}} \log \phi_i^{\rm s}.
\end{align}
We note that \eqref{eq:g_bulk_gel} eliminates entropic forces on gel entirely, in addition to the gel phase's zero Onsager mobility; the remaining interactions continue to generate thermodynamic forces upon the gel, to be balanced against elastic stress as we derive shortly.
Moreover, the interfacial penalty in \eqref{eq:E_bulk_sg} still acts upon the total phase-field (generating the Korteweg stress \cite{hennessy_phase_2020}); as both sol and gel of the same species are chemically identical beyond their degree of polymerization, the justification of the gradient energy from considerations of a nonlocal interaction as reviewed in the Appendix~\eqref{eq:E_nonlocal_appendix} remains as-is.
However, we remark that, as the Flory-Huggins parameter $\chi_{ij}$ \eqref{eq:w_bulk_cross} now depends upon the reaction extents, it remains to similarly generalize the parameter $\kappa$ to the extent that it arises from such a nonlocal counterpart. 

Now, following combined theories of large deformation and swelling \cite{hong_theory_2008}, we shall define the total free energy of sol and gel as the sum of mixing \eqref{eq:E_bulk_sg} and strain energy.
As remarked in the introduction of this section~\eqref{eq:e_i_dynamics}, the kinetic approach taken here implies that gel-gel crosslinks, and hence the setting of reference frames, occur dynamically and therefore in varying states of strain \cite{flory_elasticity_1960} and swelling by other sol species.
This amounts to preparation of the gel in solution heterogeneously in time and space, on the timescale of interest of spinodal decomposition \eqref{eq:tau_sp_intro} (Appendix~\ref{sec:spinodal_appendix}), as the same underlying polymerization kinetics \eqref{eq:c_ik_dynamics} initiate both.

For clarity and to introduce notation used throughout, let us give a self-contained setup of the finite-strain kinematics of the gel.
Each gel, which can be chemically distinct, has its own velocity field denoted $v_i^{\rm g}(t, x)$ as in the phase-field representation \eqref{eq:ovp_intro}.
This already marks a departure from some prior studies of phase separation in gels \cite{hennessy_phase_2020,oudich_phase-field_2026}, in which the entire prepared material body has reference and deformed coordinates.
Then, the path of an infinitesimal gel particle of species $i$ is given by $x_i(t) : [0, \infty) \to \Omega$, satisfying the ordinary differential equation 
\begin{align}
    \label{eq:ode_gel}
    \dot{x}_i = v_i^{\rm g}(t, x_i),
\end{align} 
dropping the superscript ${\rm g}$ for quantities which unambiguously refer to the gel phase.
The \textit{flow map} of the complete gel phase of species $i$ is the diffeomorphism $X_{i, t, s} : \Omega \to \Omega$ generating particular solutions of the ODE \eqref{eq:ode_gel} as
\begin{align}
    \label{eq:cocycle}
    X_{i, t, s}(x_i(s)) = x_i(t),\quad \forall s \le t.
\end{align}
By convention, we shall denote by the reversal of time indices $X_{i, s, t} = X_{i, t, s}^{-1}$ the inverse flow map.
It follows from \eqref{eq:ode_gel} that 
\begin{align}
    \label{eq:gel_flow_map}
    \frac{\partial}{\partial t}X_{i, t, s}(y) &= v_i^{\rm g}(t, X_{i, t, s}(y)),\ X_{i, s,s}(y) = y
\end{align}
for all $0 \le s \le t$ and $y \in \Omega$.
Let us denote the deformation gradient of gel $i$ from time $s$ to $t$ by 
\begin{align}
    \label{eq:def_grad_gel}
    {\sf F}_{i, t, s}(y) = \nabla X_{i, t, s}(y),
\end{align}
using as remarked earlier sans-serif characters to distinguish tensor fields, with the vector gradient convention used throughout
\begin{align}
    \label{eq:vector_grad_convention}
    (\nabla v)^{ab} &:= \partial^b v^a,
\end{align}
with $a, b$ denoting indices here.
From \eqref{eq:cocycle}, this obeys the standard multiplicative decomposition with respect to the ``reference'' coordinates $X = X_{i,0,s}(y)$ (which are not necessarily stress-free, and are arbitrarily taken here for illustrative purposes) as 
\begin{align}
    \label{eq:mult_def}
    {\sf F}_{i, t, 0}(X) &= {\sf F}_{i, t, s}(y){\sf F}_{i, s, 0}(X).
\end{align}
Lastly, from \eqref{eq:gel_flow_map} it holds that the strain-rate is
\begin{align}
    \label{eq:strain_rate}
    \frac{\partial}{\partial t}{\sf F}_{i, t, s}(y) &= \nabla v_i^{\rm g}(t, X_{i,t,s}(y)){\sf F}_{i, t, s}(y).
\end{align}
In this system, of course, there is no single stress-free reference configuration as gelation occurs continuously as a result of the reaction \eqref{eq:gel_transport}.

In fact, the constitutive relation for shear modulus \eqref{eq:vartheta_i} from the kinetic equation~\eqref{eq:e_i_dynamics} sets the reference frame for each newly crosslinked cohort of material as follows.
The strain energy is an integral over time of the rate of gel-gel crosslinks \eqref{eq:shear_birth_rate},
\begin{align}
    \label{eq:E_bulk_el_i}
    E_{i, \Omega}^{\rm el} &= \int_0^t\!\int_\Omega b_i^\vartheta(s, y)W({\sf F}_{i, t, s}(y))\,dy\,ds,
\end{align}
where $W$ is a strain energy density, and the birth cohort's reference frame $y$ is simply the Eulerian frame at time $s$.
Since the flow maps \eqref{eq:cocycle} preserve the domain, $y$ is simply a free integration variable over the extracellular domain $\Omega$, with the only requirement being that $s$ is consistent between the two factors.
Following the theory of Gaussian chains (see e.g. Flory, \cite{flory_principles_1992} \S XI-3), we then take the strain energy density $W$ of the crosslinked polymer network to be that of a compressible neo-Hookean solid,
\begin{align}
    \label{eq:Psi_nh}
    W({\sf F}) &= \frac12\left(\tr({\sf F}^\intercal {\sf F}) - d - 2\log |{\sf F}|\right),\ \frac{\partial W}{\partial {\sf F}} = {\sf F} - {\sf F}^{-\intercal},
\end{align}
with $|{\sf F}|$ denoting the determinant.
The volumetric factor arises due to the change in the entropy of subchains upon swelling \cite{flory_principles_1992}.
The strain energy \eqref{eq:E_bulk_el_i} is deliberately ambiguous about its unknown.
Let us resolve this by providing the required history data,
\begin{align}
    \label{eq:history}
    h_{i,t} &= \{b_i^{\vartheta}(s, \cdot), X_{i, s, 0}\}_{s < t},
\end{align}
the history of intra-gel crosslink birth rates (in the respective Eulerian [laboratory] frames) from $s=0$ up to $t$, as well as the corresponding deformations relative to the (arbitrarily chosen) reference frame at $t=0$.
Then, using the decomposition \eqref{eq:mult_def}, we have that, with the history data \eqref{eq:history}, the strain energy \eqref{eq:E_bulk_el_i} is indeed a functional of the unknown reference-to-present deformation:
\begin{align}
    E_{i, \Omega}^{\rm el} &= E_{i, \Omega}^{\rm el}[t, h_{i,t}](X_{i, t, 0}).
\end{align}
In principle, the elastostatics problem
\begin{align}
    \label{eq:elastostatic}
    \delta_{X_{i,t,0}}E_{i, \Omega}^{\rm el} &= f
\end{align} 
with external forces $f$, e.g. arising from the free energy of mixing \eqref{eq:E_bulk_sg}, is then a nonlinear elliptic equation with history-dependent parameters which can be solved at each instant $t$. 
This is the approach commonly taken in equilibrium theories of swelling gels (see e.g. \cite{hong_theory_2008}), sometimes with linearization (assumption of small strains) about a swollen state to capture elastic microphase separation \cite{oudich_phase-field_2026} (though of course in those settings, the gel is already prepared, so there is no history dependence as in \eqref{eq:E_bulk_el_i}). 
However, working directly with the rate-form (stress-power) of \eqref{eq:E_bulk_el_i} is far more natural, for multiple reasons.
First, the OVP formulation \eqref{eq:ovp_intro} is fundamentally a problem of stationary rates, i.e. gel velocities $v_i^{\rm g}$ are the unknowns.
This can in principle be obtained by differentiating solutions of the force-balance \eqref{eq:elastostatic} in time, but this requires at least (i) single-valuedness and (ii) sufficient regularity in $t$ of the elastic equilibrium path, encountering issues in particular with elastic bifurcations. 
Even if these issues are overcome, time-differentiation along the elastic equilibrium path requires second variations of the free energy. 
Moreover, the computational cost of the problem grows with time both in storage of the history \eqref{eq:history} and evaluation of the integral \eqref{eq:E_bulk_el_i}.
Conceptually, moreover, the elastostatics problem \eqref{eq:elastostatic} has no natural reference frame.
Lastly, with multiple polymerizing species naturally present within this phase-field representation and crossing the gel point heterogeneously in space, there is no single global $t=0$ natural reference configuration; the system is most naturally represented and solved in the lab frame.
As we show in the next section, this makes the modeling of multiple coexisting gels with distinct chemistry natural.

Hence, here we invoke the frictional closure standard in soft matter and gel dynamics \cite{doi_gel_2009,doi_onsagers_2011,hennessy_phase_2020} which is essentially the application of the Onsager variational principle using various definitions of the dissipation potential \eqref{eq:Psi_intro} which may be $L^2$- (Darcy-style drag) or $H^1$- (viscous) coercive in the velocity.
The resulting problem, importantly, is linear in the rates, with the Cauchy stress appearing as a constant in the problem.
This formulation therefore naturally accounts for nonzero gel-gel, gel-sol, and gel-cell friction.
As a final note, here we \textit{a priori} expect large deformations for the following fundamental kinetic reason.
At the gel point \eqref{eq:tau_gel}, no intra-gel crosslinks have yet formed \eqref{eq:e_i_dynamics} due to the acyclic kinetics \eqref{eq:c_ik_dynamics}, and hence the newly gelled phase has vanishing shear modulus, i.e. is infinitely soft.
The gel phase stiffens as the crosslinking reaction proceeds \eqref{eq:shear_birth_rate}, but significant demixing forces \eqref{eq:E_bulk_sg} may have existed during this time interval.
\textit{A posteriori}, we in fact find from numerical simulations that gel strain can be large, particularly in the regions which form walls neighboring cells (Fig.~\ref{fig:volvox_intro}), as we originally sought to reproduce.

What remains is to determine a closed Markovian law for the stress rate from \eqref{eq:E_bulk_el_i}, which we do as follows.
From \eqref{eq:E_bulk_el_i} and \eqref{eq:strain_rate}, the elastic power is 
\begin{align}
    \label{eq:E_i_diss}
    \begin{split}
        \frac{dE_{i,\Omega}^{\rm el}}{dt} &= \int_0^t\!\!\int_\Omega b_i^\vartheta(s, y)({\sf B}_{i,t,s}(y) - I)  \\
        &\quad \qquad : \nabla v_i^{\rm g}(t, X_{i,t,s}(y))dsdy,
    \end{split}
\end{align}
where ${\sf A} : {\sf B} = \tr({\sf A}^\intercal {\sf B})$ is the inner product on $\R^{d\times d}$, ${\sf B} = {\sf F}{\sf F}^{\intercal}$ is the left Cauchy-Green deformation tensor, and we used that the upper Leibniz $t$-boundary contribution vanishes since $W({\sf F}_{i,t,t}) = 0$. 
Note that unlike the strain energy \eqref{eq:E_bulk_el_i}, the integrand of the stress power \eqref{eq:E_i_diss} is no longer purely a function of the free integration variable $y$; the strain rate is pushed forward to the current frame $x = X_{i,t,s}(y)$.
Thus, pushing forward the entire integrand \eqref{eq:E_i_diss} to $x := X_{i,t,s}(y)$, we have 
\begin{align}
    \label{eq:E_i_diss_fwd}
    \frac{dE_{i,\Omega}^{\rm el}}{dt} &= \int_\Omega {\sf T}_i(t, x) : \nabla v_i^{\rm g}(t, x)dx,
\end{align}
where ${\sf T}_i$ is the history-dependent Cauchy stress 
\begin{align}
    \label{eq:cauchy_stress}
    {\sf T}_i(t, x) &= \int_0^t b_i^\vartheta(s, X_{i,s,t}(x)){\sf A}_{i,t,s}(X_{i,s,t}(x))ds,
\end{align}
and we have defined the stress-like tensor for convenience 
\begin{align}
    \label{eq:stress_like_A}
    {\sf A}_{i,t,s}(y) = |{\sf F}_{i,t,s}(y)|^{-1}({\sf B}_{i,t,s}(y) - I).
\end{align}    
Let us now define the $i$th gel material derivative, defined by the gel velocity $v_i^{\rm g}$, as
\begin{align}
    \label{eq:gel_mat}
    \frac{D_i^{\rm g}}{Dt} := \frac{\partial}{\partial t} + v_i^{\rm g} \cdot \nabla.
\end{align}
(We shall similarly define the sol material derivative, 
\begin{align}
    \label{eq:sol_mat}
    \frac{D_i^{\rm s}}{Dt} &:= \frac{\partial}{\partial t} + v_i^{\rm s} \cdot \nabla,
\end{align}
to be used later.)
Now, note that for a function $f(t, y)$ composed with the pullback $y = X_{i,s,t}(x)$, we have 
\begin{align}
    \label{eq:f_pullback_deriv}
    \frac{D_i^{\rm g}}{Dt}\Big[f(X_{i,s,t}(x))\Big] = \frac{\partial f}{\partial t}\Big\lvert_{y=X_{i,s,t}(x)}
\end{align}
(see Appendix~\eqref{eq:mat_deriv_func_appendix}).
Thus, we have
\begin{align}
    \label{eq:b_i_material}
    \frac{D_i^{\rm g}}{Dt}b_i^\vartheta(s, y)\big\lvert_{y=X_{i,s,t}(x)} = 0
\end{align}
and shall drop the space arguments $y = X_{i,s,t}(x)$ in the following.
Next, we have
\begin{align}
    \label{eq:A_i_material}
    \begin{split}
        \frac{D_i^{\rm g}}{Dt} {\sf A}_{i,t,s} &= (\nabla v_i^{\rm g}){\sf A}_{i,t,s} + {\sf A}_{i,t,s}(\nabla v_i^{\rm g})^{\intercal} \\
        &\quad \qquad - (\nabla \cdot v_i^{\rm g}){\sf A}_{i,t,s} + 2|{\sf F}_{i,t,s}|^{-1}{\sf D}_i,
    \end{split}
\end{align}
(see Appendix~\eqref{eq:jacobi_inv_appendix}-\eqref{eq:Adot_appendix}), where the strain-rate tensor ${\sf D}_i$ is as usual 
\begin{align}
    {\sf D}_i &= \frac12(\nabla v_i^{\rm g} + (\nabla v_i^{\rm g})^{\intercal}).
\end{align}
Equivalently to \eqref{eq:A_i_material}, we have 
\begin{align}
    \label{eq:A_i_rate}
    \overset{\bigtriangledown_i\quad\,}{{\sf A}_{i,t,s}} + (\nabla \cdot v_i^{\rm g}){\sf A}_{i,t,s} &= 2|{\sf F}_{i,t,s}|^{-1}{\sf D}_i,
\end{align}
where the upper-convected time derivative is defined (see e.g. \cite{hinch_oldroyd_2021}) as
\begin{align}
    \label{eq:upper_convective}
    \overset{\,\, \bigtriangledown_i}{\sf A}&= \frac{D_i^{\rm g}}{Dt}{\sf A} - (\nabla v_i^{\rm g}){\sf A} - {\sf A}(\nabla v_i^{\rm g})^\intercal.
\end{align}
Let us denote the operator accounting for compressible motion as 
\begin{align} 
    \label{eq:upper_convected_lie}
    \mathcal{L}_i {\sf A} &= \overset{\,\, \bigtriangledown_i}{\sf A} + (\nabla \cdot v_i^{\rm g}){\sf A}.
\end{align} 
Then, it follows that the Cauchy stress \eqref{eq:cauchy_stress} evolves from \eqref{eq:A_i_rate} as 
\begin{align}
    \label{eq:cauchy_stress_rate}
    \mathcal{L}_i {\sf T_i} &= 2\vartheta_i {\sf D}_i,
\end{align}
where the Leibniz $t$-boundary contribution from \eqref{eq:cauchy_stress} vanishes as before due to ${\sf A}_{i,t,t} = 0$.
In \eqref{eq:cauchy_stress_rate}, $\vartheta_i$ is 
\begin{align}
    \label{eq:gel_shear_modulus}
    \begin{split}
        &\vartheta_i(t, x) = \int_0^t\evalbelow{b_i^\vartheta(s, y)|{\sf F}_{i,t,s}(y)|^{-1}}{y=X_{i,s,t}(x)}ds,
    \end{split}
\end{align}
which in fact is simply the $i$th gel's time-dependent shear modulus, as seen by its rate (see Appendix~\eqref{eq:shear_rate_appendix})
\begin{align}
    \label{eq:gel_shear_transport}
    \frac{\partial \vartheta_i}{\partial t} + \nabla \cdot (v_i^{\rm g}\vartheta_i) &= b_i^{\vartheta},
\end{align}
with the source term $b_i^\vartheta$ appearing from the Leibniz $t$-boundary contribution in \eqref{eq:gel_shear_modulus}.
This clarifies the comment we made at the beginning \eqref{eq:shear_birth_rate} that $b_i^\vartheta$ is a ``birth rate''; it is the source term in the continuity equation~\eqref{eq:gel_shear_transport}, making clear that $\vartheta_i$ is precisely the $i$th gel's shear modulus in the lab frame, consistent with the phantom network constitutive relation originally posited \eqref{eq:vartheta_i}.
Moreover, the system \eqref{eq:cauchy_stress_rate}, \eqref{eq:gel_shear_transport} is now a pair of transport-source laws on the current Eulerian frame, circumventing the complexity of evaluating the history-dependent strain energy \eqref{eq:E_bulk_el_i} without approximations.

We note that the stress rate \eqref{eq:cauchy_stress_rate} is of upper-convected Maxwell (UCM) form (see e.g. \S 7.2, \cite{bird_dynamics_1987}) if the gel velocity $v_i^{\rm g}$ is restricted to incompressible motions.
In this case, \eqref{eq:cauchy_stress_rate} may be viewed as a formal limit of the standard UCM model \cite{hinch_oldroyd_2021}
\begin{align}
    \label{eq:ucm}
    {\sf T} + \lambda \overset{\bigtriangledown}{\sf T} &= 2\eta {\sf D},
\end{align}
of infinite relaxation time and viscosity $\lambda, \eta \to\infty$, with their ratio $\vartheta = \eta / \lambda$ fixed at the shear modulus \eqref{eq:gel_shear_modulus}.
We note that \eqref{eq:ucm} is the same stress rate as typically imposed as a constitutive relation in viscoelastic phase separation (Eq. 10, \cite{tanaka_viscoelastic_2022}, typically still with some finite relaxation time); here we obtain the compressible version with source term \eqref{eq:cauchy_stress_rate} as an exact consequence of the polymerization-derived strain energy \eqref{eq:E_bulk_el_i}.
The infinite relaxation time can be understood as a fundamental consequence of the polymerization kinetics \eqref{eq:c_ik_dynamics}, \eqref{eq:R_ik}: in this model, crosslinks are irreversible.
As we discuss at the end, an open development direction is to include polymer degradation at the kinetic level \cite{ziff_kinetics_1986}, ``shattering'' or gel$\to$sol transitions \cite{mcgrady_shattering_1987}, and strain-induced damage at the continuum level. 
The latter may perhaps enter as a loss term in the shear modulus equation~\eqref{eq:gel_shear_transport}; however, such loss terms, even if phenomenological, should be thermodynamically consistent, arising from an energy rate \eqref{eq:E_i_diss}, which can be thought of as compatibility with the gradient-flow structure \eqref{eq:grad_flow_intro}.
Damage likely changes the structure of the strain integral \eqref{eq:E_bulk_el_i}; while crosslinks are born in a state of zero stress, they break in a state of maximal stress; this likely changes \eqref{eq:E_bulk_el_i} to a convolution in time.
Lastly, we note that the corresponding compressible operator \eqref{eq:upper_convected_lie} is natural in its own right; viewed instead as acting upon the stress \textit{tensor volume element} as
\begin{align}
    {\sf T}_i dx \mapsto \mathcal L_i({\sf T}_i)dx,
\end{align}
it is precisely the Lie derivative along the gel vector field $v_i^{\rm g}$ (see \S 6.2 \cite{bollada_mathematical_2012}).
Compressible gel motion is expected in the phase-field system \eqref{eq:gel_transport}, naturally corresponding to solvent uptake and expulsion.

Let us now make a note on the compressible neo-Hookean constitutive relation \eqref{eq:Psi_nh}; neglecting the volumetric factor (as is common in some prior works \cite{flory_elastic_1982}) results instead in the incompressible neo-Hookean strain energy \eqref{eq:Psi_nh_incompressible}.
As we show in the Appendix (\eqref{eq:Psi_nh_incompressible}-\eqref{eq:cauchy_stress_rate_incompressible}), this in fact leads to different evolution laws for the stress, resulting in $\mathcal L {\sf T} = b^\vartheta I$ rather than the upper-convected Maxwell form \eqref{eq:ucm} with source term given by the strain-rate.
In the Appendix (\eqref{eq:Psi_nh_compressible_generalized}-\eqref{eq:generalized_stress_rate_appendix}), we give corresponding rates for the stress-like tensor ${\sf A}$ \eqref{eq:stress_like_A} arising from a wider class of compressible neo-Hookean-type strain energies in terms of the operator $\mathcal L$ \eqref{eq:upper_convected_lie}, which may admit similar closed Markovian stress rate laws to \eqref{eq:cauchy_stress_rate} under suitable restrictions. 

Let us now give an alternative construction of the history-dependent strain energy \eqref{eq:E_bulk_el_i} itself, which allows not only reconstruction of the Cauchy stress \eqref{eq:cauchy_stress} and the elastic power \eqref{eq:E_i_diss_fwd}, but also evaluation of the strain energy itself \eqref{eq:E_bulk_el_i}, which is of value in numerical schemes (particularly with regard to timestepping, when evaluation of the free energy $E$ rather than the exact rate $\dot E$ at a particular state is desired).
With compressible neo-Hookean strain energy density \eqref{eq:Psi_nh}, the full history-dependent strain energy \eqref{eq:E_bulk_el_i} can be written as an integral in the current coordinates as 
\begin{align}
    \label{eq:E_el_i_moment}
    E_{i,\Omega}^{\rm el} &= \frac12\int_\Omega (\tr{\sf m}_i - d\vartheta_i - 2\ell_i)dx,
\end{align}
where ${\sf m}_i$ is the history-dependent second moment of strain 
\begin{align}
    \label{eq:m_i_moment}
    {\sf m_i}(t, x) &= \int_0^t \evalbelow{b_i^\vartheta(s, y){\sf B}_{i,t,s}(y)|{\sf F}_{i,t,s}(y)|^{-1}}{y=X_{i,s,t}(x)}ds
\end{align}
with ${\sf B} = {\sf F}{\sf F}^{\intercal}$ the left Cauchy-Green tensor as before, the shear modulus $\vartheta_i$ as defined in \eqref{eq:gel_shear_modulus}, and the volumetric moment $\ell_i$ defined as 
\begin{align}
    \label{eq:ell_i}
    \ell_i(t, x) &= \int_0^t\!\evalbelow{b_i^\vartheta(s, y)\log(|{\sf F}_{i,t,s}(y)|)|{\sf F}_{i,t,s}(y)|^{-1}}{y=X_{i,s,t}(x)}\!ds,
\end{align}
its rate is, applying Jacobi identities (Appendix~\eqref{eq:jacobi_appendix}-\eqref{eq:log_jacobi_appendix}), 
\begin{align}
    \label{eq:ell_i_rate}
    \frac{\partial \ell_i}{\partial t} + \nabla \cdot (v_i^{\rm g}\ell_i) &= \vartheta_i\nabla \cdot v_i^{\rm g},
\end{align}
using again the definition~\eqref{eq:gel_shear_modulus} for the source term.
The Cauchy stress \eqref{eq:cauchy_stress} is then expressible as 
\begin{align}
    \label{eq:cauchy_i_moment}
    {\sf T}_i &= {\sf m}_i - \vartheta_iI.
\end{align}
By an argument nearly identical to \eqref{eq:A_i_material}-\eqref{eq:cauchy_stress_rate}, we have the Lie transport identity (Appendix~\eqref{eq:B_lie_appendix})
\begin{align}
    \mathcal L_i ({\sf B}_{i,t,s}|{\sf F}_{i,t,s}|^{-1}) &= 0
\end{align}
and hence the moment rate law 
\begin{align}
    \label{eq:moment_i_rate}
    \mathcal L_i {\sf m}_i &= b_i^\vartheta I,
\end{align}
with source term now arising from the upper Leibniz $t$-boundary contribution in the material derivative of \eqref{eq:m_i_moment}, since ${\sf B}_{i,t,t} = I$.
The variables $({\sf m}_i, \vartheta_i, \ell_i)$ with rates \eqref{eq:moment_i_rate}, \eqref{eq:gel_shear_transport}, \eqref{eq:ell_i_rate} now allow exact evaluation of both the power \eqref{eq:E_i_diss_fwd} and the strain energy \eqref{eq:E_el_i_moment}, and hence constitute the dynamic state space of gel species $i$.
Note that the moment rate law \eqref{eq:moment_i_rate} is no longer of UCM form as the right-hand side has no strain-rate contribution ${\sf D}_i$.
This in fact simplifies the later numerical implementation, as ${\sf m}_i$ is symmetric positive-definite by construction \eqref{eq:m_i_moment}, while ${\sf T}_i$ is not positive-definite in general, and its rate \eqref{eq:moment_i_rate} is now a genuine Lie transport equation with isotropic source $b_i^\vartheta$, which we recall is the birth rate of cycles within the gel \eqref{eq:shear_birth_rate}.  

Following Flory and Rehner \cite{flory_statistical_1943}, we shall assume that the total free energy in the bulk decomposes additively into that of mixing (at bulk \eqref{eq:E_bulk_sg} and surface \eqref{eq:E_surf}) and stretching \eqref{eq:E_bulk_el_i} as 
\begin{align}
    \label{eq:E_PolyB}
    E_{\rm PB} &= E^{\rm mix}_{\Omega, \Gamma} + E^{\rm el}_\Omega\\
    \label{eq:E_mix}
    E^{\rm mix}_{\Omega, \Gamma} &= E_\Omega^{\rm mix} + E_\Gamma,\quad E^{\rm el}_\Omega = \sum_{i=1}^N E_{i,\Omega}^{\rm el},
\end{align}
a free energy governing the following dynamics which we term ``Polymerizing-Model B,'' extending the classical Model B (Cahn-Hilliard system) from the Hohenberg-Halperin classification \cite{cross_pattern_1993} to account for polymerization of one or more species up to and beyond the respective gel points (which, by the cohort-based strain energy \eqref{eq:E_bulk_el_i}, allows for the gel point to be fully heterogeneous in space).
The surface free energy $E_\Gamma$ is exactly as defined in the last section, \eqref{eq:E_surf}.

We now resolve the sol and gel velocities $v_i^{\rm s}, v_i^{\rm g}$ by application of the Onsager variational principle \eqref{eq:ovp_intro} to the sol-gel system \eqref{eq:solgel_joint_transport}, which yields the force-balance between the elastic stress of gel deformation and thermodynamic forces arising from the free energy of mixing \eqref{eq:E_bulk_sg}.
As in the previous section~\eqref{eq:R_s}, the Rayleighian is
\begin{align}
    \label{eq:R_polyb}
    \mathcal R_{\rm PB} &= \dot E_{\rm PB} + \Psi + \mathcal C,
\end{align}
where the dissipation potential now decomposes as 
\begin{align}
    \label{eq:Psi_polyb}
    \Psi &= \Psi^{\rm s} + \Psi^{\rm g}
\end{align}
with $\Psi^{\rm s}$ that of sol species exactly as defined previously \eqref{eq:diss_s} (now referring to the explicit sol-gel split $\phi^{\rm s}$),
\begin{align}
    \label{eq:Psi_s}
    \Psi^{\rm s} &= \sum_{i=1}^N\int_\Omega \frac12\frac{|\phi_i^{\rm s}v_i^{\rm s}|^2}{M_i(\phi_i^{\rm s})}dx,
\end{align}
accounting for flux $q_i$ of sol species across the cell boundaries as before.
The gel species also has a frictional dissipation potential arising from gel-gel and sol-gel drag,
\begin{align}
    \label{eq:Psi_g}
    \Psi^{\rm g} &= \Psi_\Omega^{\rm g} + \Psi_\Gamma^{\rm g},\\
    \label{eq:Psi_g_bulk}
    \Psi_\Omega^{\rm g} &= \sum_{i,j}\int_\Omega \psi_{ij} dx,\ \Psi_\Gamma^{\rm g}=\sum_{i=1}^N\int_\Gamma \frac{\zeta_i^{\rm cg}}{2}\phi_i^{\rm g}|v_i^{\rm g}|_\parallel^2\,d\Gamma\\
    \label{eq:psi_g_ij_density}
    \psi_{ij} &= \frac{\zeta_{ij}^{\rm gg}}{4}\phi_i^{\rm g}\phi_j^{\rm g}|v_i^{\rm g} - v_j^{\rm g}|^2+ \frac{\zeta_{ij}^{\rm gs}}{2}\phi_i^{\rm g}\phi_j^{\rm s}|v_i^{\rm g} - v_j^{\rm s}|^2.
\end{align}
Here, $\zeta_{ij}^{\rm gg,gs},\zeta_i^{\rm cg} \ge 0$ are various friction constants, and $v_\parallel = (I - n\otimes n)v =: Pv$ is the component parallel to the surface with $|v|_\parallel^2 = v \cdot Pv$ the induced norm.
Finally, the constraint potential $\mathcal C$ in \eqref{eq:R_polyb} is 
\begin{align}
    \label{eq:constr_pot_polyb}
    \mathcal C &= \mathcal C_\Omega + \mathcal C_\Gamma^{\rm s} + \mathcal C_\Gamma^{\rm g}\\
    \mathcal C_\Gamma^{\rm s} &= \sum_{i=1}^N\int_\Gamma \lambda_i^{\rm s}(\phi_i^{\rm s}v_i^{\rm s}\cdot n + \nu_iq_i)d\Gamma\\
    \mathcal C_\Gamma^{\rm g} &= \sum_{i=1}^N \int_\Gamma \lambda_i^{\rm g} \phi_i^{\rm g}v_i^{\rm g}\cdot n\,d\Gamma
\end{align}
with $\mathcal C_\Omega$ the bulk pressure contribution as previously introduced in \eqref{eq:C_omega}, $\mathcal C_\Gamma^{\rm s}$ as defined in \eqref{eq:constr_pot_s_surf}, and $\mathcal C_\Gamma^{\rm g}$ introducing new Lagrange multipliers $\lambda_i^{\rm g}$ enforcing non-crossing of gel across the boundary.

Following the last section~\eqref{eq:E_tot_s_dot}, we shall now express the free energy decay
\begin{align}
    \label{eq:E_PolyB_dot}
    \dot E_{\rm PB} = \dot E^{\rm mix}_{\Omega, \Gamma} + \dot E_\Omega^{\rm el},
\end{align}
which acquires dynamic contributions from the state space $\{\phi_i, c_i^{\rm x}, u_i, \vartheta_i, {\sf m}_i, \ell_i\}$ as summarized in Table~\ref{tab:polyb}, which allows continuation of the pre-gel model (Table~\ref{tab:polyb_pregel}).
First, we have 
\begin{align}
    \label{eq:E_dot_mix}
    \dot E^{\rm mix}_{\Omega, \Gamma} =& \sum_{i=1}^N\bigg[\int_\Omega \bigg(\underbrace{k_BT\frac{\partial w}{\partial \phi_i} -\kappa_i\Delta \phi_i}_{=:\mu_i}\bigg)\frac{\partial \phi_i}{\partial t}\,dx\\
    \label{eq:E_tot_dot_c_ix}
    +&\int_\Omega \underbrace{k_BT\bigg(\frac{\partial w}{\partial c_i^{\rm x}} + \frac{\nu_i}{2N_i}\log\phi_i^{\rm s}\bigg)}_{=:\mu_i^{\rm x}}\frac{\partial c_i^{\rm x}}{\partial t}\,dx\\
    \label{eq:E_tot_dot_u_1}
    +&\int_\Omega \underbrace{k_BT\bigg(\frac{2\nu_i}{N_i^{\rm s}(f_i-2)} - \frac{\nu_i}{N_i}\log\phi_i^{\rm s}\bigg)}_{=:\mu_i^{\rm a}}\frac{\partial \overline u_i}{\partial t}\,dx\\
    \label{eq:E_tot_dot_u_2}
    -&\int_\Omega \underbrace{k_BT\frac{\nu_i}{N_i^{\rm s}(f_i-2)}}_{=:\mu_i^{\rm b}}\frac{\partial u_i\lvert_{z=1}}{\partial t}dx\\
    \label{eq:E_dot_surf}
    +&\int_\Gamma \bigg(\mu_i^\Gamma \frac{\partial \phi_i}{\partial t} + \frac{\partial \hat g}{\partial c_i^{\rm x}}\frac{\partial c_i^{\rm x}}{\partial t}\bigg)d\Gamma\,\bigg],
\end{align}
where we have labeled several chemical potentials for convenience, with $\overline u_i, \partial \overline u_i / \partial t$ defined as in \eqref{eq:bar_u_i}, \eqref{eq:bar_u_i_dot}, and
\begin{align}
    \frac{\partial w}{\partial \phi_i}\ \eqref{eq:w_deriv_bulk},\quad \frac{\partial w}{\partial c_i^{\rm x}}\quad \eqref{eq:w_c_ix_deriv},\quad \mu_i^\Gamma\ \eqref{eq:E_tot_s_dot_2}
\end{align}
remain identical to those of the last section.
The second integrand in \eqref{eq:E_tot_dot_c_ix} is derived in the Appendix~\eqref{eq:c_x_deriv_ent_gel_appendix}.
We note that the entropy contribution in \eqref{eq:g_bulk_gel}, depending on the sol-gel split $\phi_i^{\rm s}$, enters the free energy decay \eqref{eq:E_PolyB_dot} through the generating function $u_i$ (lines \eqref{eq:E_tot_dot_u_1}-\eqref{eq:E_tot_dot_u_2}, derived in Appendix~\eqref{eq:u_phi_s_variation_appendix}) rather than the chemical potential of $\phi_i$ in \eqref{eq:E_PolyB_dot}. 
This is simply a consequence of the chosen state space (Table~\ref{tab:polyb}).
Note finally that $u_i\lvert_{z=1} = c_i^{\rm xg}$ in \eqref{eq:E_tot_dot_u_2} is the concentration of unreacted gel-bound crosslinking sites as in \eqref{eq:u_xg}.
Finally, integrating the elastic power \eqref{eq:E_i_diss_fwd} by parts yields
\begin{align}
    \label{eq:E_dot_el}
    \dot E_\Omega^{\rm el} &= \sum_{i=1}^N \bigg(\int_\Gamma ({\sf T}_in) \cdot v_i^{\rm g}\,d\Gamma - \int_\Omega (\nabla \cdot {\sf T}_i) \cdot v_i^{\rm g}\,dx\bigg).
\end{align}

\begin{table*}
    \caption{\label{tab:polyb}%
    Polymerizing-Model B (``PolyB''), posed in the extracellular bulk $\Omega$ and for all time $t \ge 0$.
    This system accounts for the sol $\to$ gel transition, effectively continuing the earlier one described in Table~\ref{tab:polyb_pregel} up to and through the gel point, which occurs under the crosslinking kinetics \eqref{eq:c_ik_dynamics}, \eqref{eq:R_ik} within a finite time.
    The first panel (including incompressibility and force-balance) consists of equations solved quasistatically, while the second describes the dynamic state space of PolyB.
    The first and third columns denote the relevant domains ($\Omega, \Gamma$) for the equations, while the second and fourth (N.P.) denote the restrictions to the case of non-polymerizing species (e.g. solvent) for convenience.
    }
    \begin{ruledtabular}
        \begin{tabular}{ccccclll}
        & On $\Omega$ & N.P. ($\Omega$) & On $\Gamma$ & N.P. ($\Gamma$) & Name & Type & Field \\ \noalign{\vspace{1pt}} \hline \noalign{\vspace{2pt}}
        \multirow{5}{*}{\rotatebox{90}{Static}}
        & \eqref{eq:R_var_sol_v}, \eqref{eq:R_var_gel_v}
          & $\hookleftarrow$
          & \eqref{eq:lambda_i_sol_surf}, \eqref{eq:lambda_i_gel_surf}
          & $\hookleftarrow$
          & Pressure
          & Elliptic (force-balance)
          & $p$ \\
        & \eqref{eq:incompressibility_sg}, \eqref{eq:R_var_sol_v}
          & \eqref{eq:incompressibility_sg}, \eqref{eq:np_sol_force_balance_bulk}
          & \eqref{eq:R_tot_surf_var_lam}
          & $\hookleftarrow$
          & Sol velocities
          & Linear (force-balance)
          & $v_i^{\rm s}$\\ 
        & \eqref{eq:incompressibility_sg}, \eqref{eq:R_var_gel_v}
          & \textemdash
          & \eqref{eq:R_tot_surf_var_lam}, \eqref{eq:lambda_i_gel_surf}
          & \textemdash
          & Gel velocities
          & Linear (force-balance)
          & $v_i^{\rm g}$\\ 
        & \textemdash
          & \textemdash
          & \eqref{eq:lambda_i_sol_surf}
          & \eqref{eq:np_sol_force_balance_surf}
          & Cell-sol multipliers
          & Linear
          & $\lambda_i^{\rm s}$\\
        & \textemdash
          & \textemdash
          & \eqref{eq:lambda_i_gel_surf}
          & \textemdash
          & Cell-gel multipliers
          & Linear
          & $\lambda_i^{\rm g}$\\
        \noalign{\vspace{1pt}} \hline \noalign{\vspace{2pt}}
        \multirow{6}{*}{\rotatebox{90}{Dynamic}}
        & \eqref{eq:solgel_joint_transport}
          & $\hookleftarrow$
          & \eqref{eq:wet_bc_sol}, \eqref{eq:phi_i_flux_sg}
          & $\hookleftarrow$
          & Phase-field
          & Transport
          & $\phi_i$\\
        & \eqref{eq:c_ix_sol_gel}
          & \eqref{eq:np_c_ix}
          & \eqref{eq:c_ix_flux_sg}
          & \eqref{eq:np_c_ix}
          & Functional sites
          & Reaction-transport
          & $c_i^{\rm x}$\\
        & \eqref{eq:u_i_dynamics}, \eqref{eq:dirichlet_z_u_i}
          & \eqref{eq:np_u_i}
          & \eqref{eq:u_i_flux_sg_condition_2}
          & \eqref{eq:np_u_i}
          & Generating function
          & Transport in $x$, Burgers in $z$
          & $u_i$\\
        & \eqref{eq:gel_shear_transport}
          & \textemdash
          & \eqref{eq:dynamic_gel_noflux}
          & \textemdash
          & Shear modulus 
          & Transport with source
          & $\vartheta_i$\\
        & \eqref{eq:moment_i_rate}
          & \textemdash
          & \eqref{eq:dynamic_gel_noflux}
          & \textemdash
          & Strain moment 
          & Lie transport with source
          & ${\sf m}_i$\\
        & \eqref{eq:ell_i_rate}
          & \textemdash
          & \eqref{eq:dynamic_gel_noflux}
          & \textemdash
          & Volumetric moment
          & Transport with source
          & $\ell_i$\\
        \end{tabular}
    \end{ruledtabular}
\end{table*}
As in the last section, we now vary $\mathcal R_{\rm PB}$ with respect to the bulk Lagrange multiplier $p$, which yields from the joint sol-gel transport equation~\eqref{eq:solgel_joint_transport} the rate-form incompressibility condition 
\begin{align}
    \label{eq:incompressibility_sg}
    0 &= \frac{\delta \mathcal R_{\rm PB}}{\delta p} = -\sum_{i=1}^N \nabla \cdot (J_i^{\rm s} + J_i^{\rm g}).
\end{align}
Let us define the following potential which appears repeatedly,
\begin{align}
    \label{eq:mu_i_c}
    \mu_i^{\rm c} &= k_BT\frac{\partial w}{\partial c_i^{\rm x}}.
\end{align}
Varying $\mathcal R_{\rm PB}$ with respect to the sol velocity in the bulk and integrating by parts yields the balance of thermodynamic forces and friction (from several simplifications, Appendix~\eqref{eq:sol_var_R_appendix}-\eqref{eq:r_sol_simp_2_appendix}), 
\begin{align}
    \label{eq:R_var_sol_v}
    \begin{split}
        0 &= \frac{\delta \mathcal R_{\rm PB}}{\delta v_i^{\rm s}}\bigg\lvert_\Omega = F_i^{\rm s}\\
        &:= \phi_i^{\rm s}\nabla(\mu_i+p) + c_i^{\rm xs}\nabla \mu_i^{\rm c} + k_BT\nabla \bigg(\frac{\phi_i^{\rm s}}{N_i^{\rm s}}\bigg)\\
        &+\frac{(\phi_i^{\rm s})^2v_i^{\rm s}}{M_i(\phi_i^{\rm s})} -\sum_j \zeta_{ji}^{\rm gs}\phi_j^{\rm g}\phi_i^{\rm s}(v_j^{\rm g} - v_i^{\rm s}),
    \end{split}
\end{align}
which contains the same entropic force term as in the previous section~\eqref{eq:force_balance_s}, now correctly as a function of $\phi_i^{\rm s}$.
We have defined the shorthand $F_i^{\rm s}$ for the net force density on sol species.
Similarly, for the bulk gel velocity we obtain the balance of those forces with elastic stress by similar simplifications (Appendix~\eqref{eq:gel_var_R_appendix}-\eqref{eq:gel_var_R_appendix_2})
\begin{align}
    \label{eq:R_var_gel_v}
    \begin{split}
        0 &= \frac{\delta \mathcal R_{\rm PB}}{\delta v_i^{\rm g}}\bigg\lvert_\Omega = F_i^{\rm g} \\
        &:= \phi_i^{\rm g}\nabla(\mu_i+p) + c_i^{\rm xg}\nabla \mu_i^{\rm c} - \nabla \cdot {\sf T}_i\\
        &+ \sum_j\bigg(\zeta_{ij}^{\rm gg}\phi_i^{\rm g}\phi_j^{\rm g}(v_i^{\rm g} - v_j^{\rm g}) + \zeta_{ij}^{\rm gs}\phi_i^{\rm g}\phi_j^{\rm s}(v_i^{\rm g} - v_j^{\rm s})\bigg),
    \end{split}
\end{align} 
with entropic contributions to the gel velocity vanishing as expected from \eqref{eq:g_bulk_gel}.
In \eqref{eq:R_var_gel_v}, we have again defined the net force density $F_i^{\rm g}$ on gel species for later convenience.
We note, finally, that the primary additional energetic contribution to the bulk force-balances \eqref{eq:R_var_sol_v}, \eqref{eq:R_var_gel_v} arises from the chemical potential $\mu_i^{\rm c}$ of the crosslinking site concentration \eqref{eq:mu_i_c}.

Next, as in the last section and following \cite{zhao_theory_2024}, we shall impose the ``equilibrium boundary conditions'' at the surface. 
These are (i) $\mu_i^\Gamma = 0$, which yields the wetting contact angle \eqref{eq:wet_bc_sol}, and (ii) $\partial \hat g / \partial c_i^{\rm x} = 0$, which yields the reaction-extent-independence of the surface affinity \eqref{eq:g_surf_c_i_x}, both identically as before.
Finally, the variations in the surface Lagrange multipliers impose 
\begin{equation}
    \label{eq:R_tot_surf_var_lam}
    \begin{rcases}
        0 = \frac{\delta \mathcal R_{\rm PB}}{\delta \lambda_i^{\rm s}} = \phi_i^{\rm s}v_i^{\rm s} \cdot n + \nu_iq_i \\
        0 = \frac{\delta \mathcal R_{\rm PB}}{\delta \lambda_i^{\rm g}} = \phi_i^{\rm g}v_i^{\rm g} \cdot n
    \end{rcases} \quad \text{on } \Gamma.
\end{equation}
Together, they imply the flux condition for $\phi_i$ \eqref{eq:solgel_joint_transport}
\begin{align}
    \label{eq:phi_i_flux_sg}
    J_i \cdot n &= \phi_i^{\rm s}v_i^{\rm s} \cdot n = -\nu_iq_i\ \text{ on } \Gamma.
\end{align}
Consistently with the gel non-crossing condition on $\Gamma$, we impose the zero-flux condition for the strain moment \eqref{eq:moment_i_rate}, shear modulus \eqref{eq:gel_shear_transport}, and volumetric moment \eqref{eq:ell_i_rate}:
\begin{align}
    \label{eq:dynamic_gel_noflux}
    {\sf m}_i^{ab} v_i^{\rm g}\cdot n &= \vartheta_i v_i^{\rm g} \cdot n = \ell_iv_i^{\rm g}\cdot n = 0\quad \text{ on } \Gamma,
\end{align}
where $a, b$ denote component indices.
Regarding the sol flux condition \eqref{eq:R_tot_surf_var_lam}, we note as before that the bulk incompressibility condition \eqref{eq:incompressibility_sg} imposes a net zero sum-total exchange of species across $\Gamma$, \eqref{eq:conservative_surface_flux}.
Then, also as before \eqref{eq:c_ix_flux_s}, the composition of taken-up or exported sol species imposed by \eqref{eq:R_tot_surf_var_lam} is taken to be that of fully unreacted monomers. 
This corresponds to the $c^{\rm x}$-flux \eqref{eq:c_ix_sol_gel}, incorporating gel non-crossing as
\begin{align}
    \label{eq:c_ix_flux_sg}
    J_i^{\rm x} \cdot n &= c_i^{\rm xs}v_i^{\rm s} \cdot n = -f_iq_i
\end{align}
and the $u$-flux \eqref{eq:u_i_flux}
\begin{align}
    \label{eq:u_i_flux_sg_condition}
    J_i^u \cdot n & = -zq_if_i + \frac{\partial}{\partial z}z^{f_i}q_i
\end{align}
using the definition of $u$ \eqref{eq:u_i}, or in other words, again invoking gel non-crossing,
\begin{align}
    \label{eq:u_i_flux_sg_condition_2}
    v_i^{\rm s}(u_i - zc_i^{\rm xg})\cdot n &= f_iq_i(z^{f_i-1} - z),
\end{align}
recalling from \eqref{eq:u_xg} that $c_i^{\rm xg} = u_i\lvert_{z=1}$.
This closes the boundary conditions for the state space, summarized in Table~\ref{tab:polyb}.
Consistently, if the initial conditions consist of pure monomer $c_{i, 1}(0, x)$, then the initial condition of the generating function \eqref{eq:eta_i} is 
\begin{align}
    \label{eq:eta_i_ic}
    \eta_i(0, x, z) &= c_{i, 1}(0, x)z^{f_i} 
\end{align}
therefore the $u_i$ initial data are
\begin{align}
    \label{eq:u_i_ic}
    u_i(0, x, z) &= f_ic_{i,1}(0, x)(z - z^{f_i-1}).
\end{align}

With the conditions of the surface Lagrange multipliers imposed, we now obtain the force-balance at the surface.
Surface variation of the sol velocity yields 
\begin{align}
    \label{eq:lambda_i_sol_surf}
    \begin{split}
        0 &= \frac{\delta \mathcal R_{\rm PB}}{\delta v_i^{\rm s}}\bigg\lvert_\Gamma = (\hat F_i^{\rm s} + \lambda_i^{\rm s}\phi_i^{\rm s}I)n\\
        \hat F_i^{\rm s}&:= -\bigg[\phi_i^{\rm s}(\mu_i+p) + c_i^{\rm xs}\mu_i^{\rm c} + k_BT\frac{\phi_i^{\rm s}}{N_i^{\rm s}}(1 + \log\phi_i^{\rm s})\bigg]I,
    \end{split}
\end{align}
with the latter term arising from a simplification (Appendix~\eqref{eq:r_sol_surf_simp_1_appendix}-\eqref{eq:r_sol_surf_simp_2_appendix}) of the integration by parts contributions of the bulk transport laws giving rise to \eqref{eq:R_var_sol_v}.
As in the bulk \eqref{eq:R_var_sol_v}, we have defined the net force density at the surface $\hat F_i^{\rm s}$.
This specifies the value of the sol surface Lagrange multiplier $\lambda_i^{\rm s}$.
Similarly, surface variation of the gel velocity yields, now with the surface slip dissipation potential \eqref{eq:Psi_g_bulk},
\begin{align}
    \label{eq:lambda_i_gel_surf}
    \begin{split} 
        0 &= \frac{\delta \mathcal R_{\rm PB}}{\delta v_i^{\rm g}}\bigg\lvert_\Gamma = (\hat F_i^{\rm g} + \lambda_i^{\rm g}\phi_i^{\rm g}I)n + (\zeta_i^{\rm cg}\phi_i^{\rm g}v_i^{\rm g})_\parallel \\
        \hat F_i^{\rm g}&:= {\sf T}_i - (\phi_i^{\rm g}(\mu_i+p) + c_i^{\rm xg}\mu_i^{\rm c})I
    \end{split}
\end{align}
with the latter terms arising similarly from \eqref{eq:R_var_gel_v} (using an identical cancellation as in the bulk, see Appendix~\eqref{eq:gel_var_R_surf_appendix}).
Here, we have defined the force density $\hat F_i^{\rm g}$, up to surface slip dissipation and constraint terms arising from $\lambda_i^{\rm g}$, on gel species at the surface.
Projecting onto the tangential and normal components yields the force balance for $(v_i^{\rm g})_\parallel$ and the value of the surface gel Lagrange multiplier $\lambda_i^{\rm g}$ respectively.
The remaining surface contribution to the free energy decay \eqref{eq:E_dot_el} arising from the elastic power is therefore nonzero in general (by contribution from tangential velocity \eqref{eq:lambda_i_gel_surf}), but by substitution of \eqref{eq:lambda_i_gel_surf} is nonpositive.
This energy decay is assured constructively by the OVP with quadratic dissipation potential \eqref{eq:Psi_g_bulk}.
The resulting complete system is summarized as Polymerizing-Model B (``PolyB'') in Table~\ref{tab:polyb}.
Let us now note some reductions of the state space in the case of a non-polymerizing species $\phi_i$ (e.g. water or other solvent) which are denoted within the columns ``N.P.'' in Table~\ref{tab:polyb}.
This is conceptually useful to avoid constructing separate phase-fields e.g. for solvent in later numerical implementation, and illustrates the recovery of the original (multi-component) Model B dynamics \cite{e_phase_1997,otto_thermodynamically_1997}.
We now discuss for illustration two limiting regimes of the system, the infinitely slow and infinitely fast crosslinking limits.

\paragraph{Non-polymerizing / slow-crosslinking limit.}
With $i$ a fixed index, we suppose that species $i$ is unreactive, or in other words, the rate $\gamma_i = 0$ in the crosslinking reaction \eqref{eq:c_ix_sol_gel}.
This may also be regarded as a \textit{slow-crosslinking} limit.
Then, the components of the state space (Table~\ref{tab:polyb}) with index $i$ evolve on the monomer-only invariant state space 
\begin{align}
    \label{eq:np_phi_i}
    \phi_i(t, x) &= \phi_i^{\rm s}(t, x) = \nu_ic_i^{\rm s}(t, x),\quad \phi_i^{\rm g}(t, x) = 0,
\end{align}
with crosslinking sites fully unreacted for all time,
\begin{align}
    \label{eq:np_c_ix}
    c_i^{\rm x}(t, x) &= c_i^{\rm xs}(t, x) = \frac{f_i}{\nu_i}\phi_i(t, x),
\end{align}
and hence the reaction extent and effective degree of polymerization are fixed at 
\begin{align}
    \label{eq:np_alpha_n_i}
    \alpha_i(t, x) &= 0,\quad N_i^{\rm s}(t, x) = N_i.
\end{align}
Therefore, the generating function \eqref{eq:eta_i} reduces to
\begin{align}
    \label{eq:np_eta_i}
    \eta_i(t, x, z) &= c_i^{\rm s}z^{f_i}
\end{align}
and hence $u_i$ \eqref{eq:u_i}, $\overline u_i$ \eqref{eq:bar_u_i} factor in $x, z$ as 
\begin{align}
    \label{eq:np_u_i}
    u_i &= \frac{f_i}{\nu_i}\phi_i(z - z^{f_i-1}),\quad \overline u_i = \frac{f_i-2}{2\nu_i}\phi_i.
\end{align}
The quantities relating to gel are then identically zero, since from \eqref{eq:shear_birth_rate} we have $b_i^\vartheta(t, x) = 0$, hence 
\begin{align}
    \label{eq:np_gel_i}
    \vartheta_i(t, x) &= \ell_i(t, x) = 0,\quad {\sf m}_i(t, x) = {\bm 0}.
\end{align}
Thus the total free energy of species $i$ reduces to the free energy of mixing at bulk and surface, with the former (see earlier, \eqref{eq:E_bulk_sg}) reducing to a standard Flory-Huggins energy density
\begin{align}
    \label{eq:np_g_i_bulk}
    \frac{g_i^{\rm mix}}{k_BT} &= \sum_{j=1}^N\chi_{ij}(0, \alpha_j)\phi_i\phi_j + \omega_i(0)\phi_i + \frac{\phi_i}{N_i}\log\phi_i,
\end{align}
recalling the earlier definitions of $\chi_{ij}$ \eqref{eq:chi_alpha} and $\omega_i$ \eqref{eq:omega_alpha}.
While the following reduction directly follows from \eqref{eq:np_g_i_bulk}, let us now derive the sol force-balance for non-polymerizing species $i$ from the earlier rate of mixing free energy \eqref{eq:E_dot_mix}.
Applying \eqref{eq:np_phi_i}-\eqref{eq:np_alpha_n_i}, the various terms of the sol force-balance \eqref{eq:R_var_sol_v} become
\begin{align}
    \label{eq:uncrosslinking_part_1}
    &\phi_i^{\rm s}\nabla \mu_i = \phi_i \nabla \bigg(k_BT \sum_{j=1}^N(\bar c_{ij}^0+\bar c_{ij}^1\alpha_j)\phi_j - \kappa_i\Delta \phi_i\bigg),\\
    &\frac{c_i^{\rm xs}\nabla \mu_i^{\rm c}}{k_BT} = -\phi_i\nabla \sum_j(\Tilde c_{ij}^0 + \Tilde c_{ij}^1\alpha_j)\phi_j,\\
    \label{eq:uncrosslinking_part_2}
    &k_BT\nabla \bigg(\frac{\phi_i^{\rm s}}{N_i^{\rm s}}\bigg) = \frac{k_BT}{N_i}\nabla \phi_i.
\end{align}
Hence the force density in bulk \eqref{eq:R_var_sol_v} becomes, by definition of the constants $\bar c_{ij}$ \eqref{eq:bar_c_ij}, $\Tilde c_{ij}$ \eqref{eq:tilde_c_ij},
\begin{align}
    \label{eq:np_sol_force_balance_bulk}
    \begin{split}
        0 &= \phi_i\nabla(\mu_i^{\rm n.p.}+p) + \frac{\phi_i^2 v_i}{M_i(\phi_i)} \\
        &-\sum_{j=1}^N \zeta_{ji}^{\rm gs}\phi_j^{\rm g}\phi_i^{\rm s}(v_j^{\rm g} - v_i^{\rm s})
    \end{split}\\
    \begin{split}
        \mu_i^{\rm n.p.} &= -\kappa_i\Delta \phi_i + k_BT\bigg[\frac{1}{N_i}(1 + \log\phi_i) \\
        &+ \sum_{j=1}^N(1+\delta_{ij})\chi_{ij}(0, \alpha_j)\phi_j+ \omega_i(0)\bigg]
    \end{split}
\end{align}
denoting by $\mu_i^{\rm n.p.}$ the effective chemical potential of non-polymerizing species.
This recovers the standard Cahn-Hilliard diffusive flux from the Flory-Huggins potential \eqref{eq:np_g_i_bulk} (with additional drag against other gelled species).
Similarly, the force density at surface \eqref{eq:lambda_i_sol_surf} becomes 
\begin{align}
    \label{eq:np_sol_force_balance_surf}
    0 &= \phi_i(\lambda_i^{\rm s}-(\mu_i^{\rm n.p.}+p)) \text{ on } \Gamma.
\end{align}
The resulting equations~\eqref{eq:np_phi_i}-\eqref{eq:np_sol_force_balance_surf} for non-polymerizing species are summarized in the columns ``N.P. $(\Omega)$,'' ``N.P. $(\Gamma)$'' in Table~\ref{tab:polyb}.

\paragraph*{Fast-crosslinking limit.}
Next, let us consider for simplicity the case of a single non-polymerizing species $\phi_{\rm s} := \phi_1^{\rm s}$, with $\gamma_1 = 0$ as above (representing e.g. a solvent), and a single species $\phi_{\rm g} = \phi_2^{\rm g}$ which crosslinks infinitely fast, i.e. $\gamma_2 \to \infty$, with  zero monomer fluxes $q_i \equiv 0$.
Then the source term of shear modulus \eqref{eq:gel_shear_transport} for the latter is the delta distribution in time $b_2^\vartheta(t, x) = \vartheta^{\rm eq}\delta(t)$, with $\vartheta^{\rm eq}$ its equilibrium shear modulus, and $\phi_2 = \phi_{\rm g}$ is a gel which is fully prepared at $t=0$, perhaps with varying levels of hydration by $\phi_{\rm s}$ depending upon the initial mixture.
In short, $\phi_1 = \phi_{\rm s}$ evolves on the monomer-only invariant state space \eqref{eq:np_phi_i}-\eqref{eq:np_alpha_n_i} while $\phi_2 = \phi_{\rm g}$ evolves on the fully gelled invariant state space 
\begin{align}
    \label{eq:gelled_iss}
    \phi_2 &= \phi_2^{\rm g},\ c_2^{\rm x} \equiv 0,\ \alpha_2 \equiv 1.
\end{align}
Thus, the Flory-Huggins coefficients \eqref{eq:chi_alpha}, \eqref{eq:omega_alpha} are fixed in time as the crosslinking reaction has proceeded to exhaustion, and the history-dependent strain energy \eqref{eq:E_bulk_el_i} reduces to the standard hyperelastic energy
\begin{align}
    E(X_{t,0}) &= \int_\Omega \vartheta^{\rm eq}W({\sf F}_{t,0}(X))dX 
\end{align}
with Cauchy stress given by compressible neo-Hookean $W$ \eqref{eq:Psi_nh} as ${\sf T}_{\rm g} = \vartheta^{\rm eq}|{\sf F}_{t,0}|^{-1}({\sf F}_{t,0}{\sf F}_{t,0}^\intercal - I)$.
Then, incompressibility yields 
\begin{align}
    \nabla \cdot (\phi_{\rm s}v_{\rm s} + \phi_{\rm g}v_{\rm g}) &= \nabla \cdot (j + v_{\rm g}) = 0,
\end{align}
where $j = \phi_{\rm s}(v_{\rm s} - v_{\rm g})$ is the solvent flux relative to the gel.
The sol phase $\phi_{\rm s}$ evolves on the monomer state space \eqref{eq:np_phi_i}-\eqref{eq:np_alpha_n_i}, hence similarly to \eqref{eq:np_sol_force_balance_bulk} (but accounting for $\alpha_{\rm g} \equiv 1$), the sol force-balance satisfies 
\begin{align}
    \label{eq:sol_fb_fast_crosslink}
    0 &= \phi_{\rm s}\nabla(\mu_{\rm s}^{\rm eff}+p) + \frac{\phi_{\rm s}^2v_{\rm s}}{M_{\rm s}(\phi_{\rm s})} + \zeta\phi_{\rm g}j\\
    \mu_{\rm s}^{\rm eff} &= k_BT\bigg(\frac{\log\phi_{\rm s}}{N_{\rm s}} + 2\chi_{\rm ss}^{\rm eff}\phi_{\rm s} + \chi_{\rm sg}^{\rm eff}\phi_{\rm g}\bigg) - \kappa_{\rm s}\Delta \phi_{\rm s}\\
    \chi_{\rm ss}^{\rm eff} &= c_{\rm ss}^{00},\ \chi_{\rm sg}^{\rm eff} = c_{\rm sg}^{00} + c_{\rm sg}^{01}
\end{align}
again with the two coefficients becoming the effective Flory-Huggins interaction parameters.
Since the gel's reaction is exhausted, its force balance \eqref{eq:R_var_gel_v} reduces to 
\begin{align}
    \label{eq:gel_fb_fast_crosslink}
    0 &= \phi_{\rm g}\nabla(\mu_{\rm g}^{\rm eff}+p) - \nabla \cdot {\sf T}_{\rm g} - \zeta\phi_{\rm g}j\\
    \mu_{\rm g}^{\rm eff} &= k_BT(\bar c_{\rm gs}^0 \phi_{\rm s} + (\bar c_{\rm gg}^{0} + \bar c_{\rm gg}^1)\phi_{\rm g}) - \kappa_{\rm g}\Delta \phi_{\rm g}.
\end{align}
Now we recover the governing equations of gel dynamics \cite{doi_gel_2009} in this already-prepared configuration as follows.
Following Eq. 65 \cite{doi_gel_2009}, let us suppose that the Rayleighian \eqref{eq:R_polyb} is dominated by the free energy decay $\dot E_{\rm tot}$ and sol-gel drag $\Psi^{\rm g}$, in particular implying that the sol dissipation potential $\Psi^{\rm s}$ \eqref{eq:Psi_s} is negligible.
Hence, the sol friction $M_{\rm s}(\phi_{\rm s})^{-1} \to 0$, and the gel \eqref{eq:gel_fb_fast_crosslink} and sol \eqref{eq:sol_fb_fast_crosslink} force-balances reduce to the equations of gel dynamics, Eq. 69-70, \cite{doi_gel_2009}.
Adding the two in this limit eliminates the gel velocity $v_{\rm g}$ from the force balance, yielding
\begin{align}
    \label{eq:gel_dynamics_equivalent}
    \nabla \cdot({\sf T}_{\rm g} -pI) - \phi_{\rm s}\nabla\mu_{\rm s}^{\rm eff} - \phi_{\rm g}\nabla \mu_{\rm g}^{\rm eff} &= 0,
\end{align}
which is similarly the generalization of Eq. 50 \cite{doi_gel_2009}, which reads $\nabla \cdot (\sigma - pI)= 0$. 
Equation~\eqref{eq:gel_dynamics_equivalent} is now a nonlinear elliptic problem to be solved quasistatically for the reference-to-current deformation $X_{t,0}$ of the gel phase; this is the classical approach for phase-field modeling of swelling gels (see \S2, \cite{hennessy_phase_2020}).
On the other hand, including the sol dissipation potential $\Psi_{\rm s}$ and solving the force-balances \eqref{eq:sol_fb_fast_crosslink}, \eqref{eq:gel_fb_fast_crosslink} separately alongside the stress convection \eqref{eq:cauchy_stress_rate} results in a linear problem for the velocities $v_{\rm s}, v_{\rm g}$.
This circumvents the need to linearize elasticity \cite{oudich_phase-field_2026} for practical computations.

\paragraph*{Intermediate regime.}
The system we describe in Table~\ref{tab:polyb} is precisely an intermediate regime between these two limits: finite, nonzero rates of crosslinking are precisely the timescale of interest for biological development, in which tissues can be thought of as being dynamically ``prepared'' in solution, with each cohort of gelled material \eqref{eq:E_bulk_el_i} concurrently undergoing (potentially large) deformations as a consequence of thermodynamic forces.
This intermediate regime is characterized by the following separation of timescales.
We recall that linear stability analysis of the binary Cahn-Hilliard equation (Appendix~\eqref{eq:ls_intro}-\eqref{eq:tau_sp_intro}) shows that the timescale $\tau_{\rm sp}$ of spinodal decomposition, for $g''(\phi) < 0$, is given by \eqref{eq:tau_sp_intro}.
The competing effect to bulk phase separation, elastic stress, develops after the gel point, which we recall, neglecting spatial fluxes in \eqref{eq:c_ix_sol_gel} and assuming that the initial mixture consists of fully unreacted monomers, is from \eqref{eq:tau_gel}
\begin{align}
    \label{eq:tau_gel_da}
    \tau_{\rm gel} &= \frac{\nu}{f(f-2)\gamma\phi_0}.
\end{align}
Then, the intermediate regime between the slow- and fast-crosslinking limits described above is quantified by the Damk\"ohler number
\begin{align}
    \label{eq:damkohler}
    {\rm Da} &= \frac{\tau_{\rm sp}}{\tau_{\rm gel}} = \frac{4\kappa f(f-2)\gamma}{D(1-\phi_0)\nu|g''(\phi_0)|^2}%
\end{align}
(from the effective mobility in the binary case, Appendix~\eqref{eq:M_eff_intro}), i.e. the ratio of the residence time under demixing to the timescale of sol$\to$gel conversion.
We note that \eqref{eq:damkohler} is an estimate under the assumption that $\chi$ \eqref{eq:chi_alpha} is slowly varying in the reaction extent $\alpha$; in genuine polymerization-induced spinodal decomposition, the timescale $\tau_{\rm sp}$ is not a single number, but rather depends upon $\alpha$.
However, it illustrates under this assumption the tradeoff between the kinetic coefficient $\gamma$ and Flory-Huggins parameter $\chi$.
The two regimes above correspond to ${\rm Da} \to 0, +\infty$ respectively; in general we investigate here the case of finite value.
Moreover, here the same mechanism (polymerization) is simultaneously responsible for the onset of spinodal decomposition (as a consequence of reaction-dependent Flory-Huggins coefficients \eqref{eq:chi_alpha}) and for arresting the resulting patterns at finite spatial scales at times when the material crosses the gel point.

\subsection{CIPS III: Topological locking}
\label{sec:cips_3}

As discussed in the introduction and formalized in Section~\ref{sec:cips_2} (CIPS II), in this phase-field description (Table~\ref{tab:polyb}) it is natural to consider the coexistence of multiple polymerizing species.
Moving beyond the description of single swelling gels, therefore, in principle this facilitates the description of double- (or multi-) network hydrogels \cite{zhang_hydrogels_2023}.
As a minimal target example we may consider a ternary system consisting of solvent, a hydrophilic gel, and a hydrophobic gel.
We hypothesize that such a structure comprises the remarkable CZ2/CZ3 patterning observed in \textit{Volvox} (Fig.~\ref{fig:volvox_intro}).
These distinct gels $\phi_i^{\rm g}$ not only have distinct chemical identities, but also experience distinct thermodynamic forces, stresses, and hence kinematics $v_i^{\rm g}$ as formulated in the last section~\eqref{eq:R_var_gel_v}.
In this simplest kinetic description (\cite{ziff_kinetics_1980} and \eqref{eq:c_ik_dynamics}, \eqref{eq:R_ik}), we do not consider copolymerization (an extension we discuss at the end) of chemically distinct gel phases $\phi_i^{\rm g}, \phi_j^{\rm g}$.
Yet, they are each defined by percolated networks and hence possess topological constraints which to varying degrees obstruct them from passing through one another (unlike, say, sol-sol or sol-gel interactions) even at individually low volume fractions.
We may view this as a fundamental consequence of the post-gel cyclization assumption underlying Flory's model \eqref{eq:e_i_dynamics} in the last section.
Thus, we expect some degree of kinematic locking between their velocities $v_i^{\rm g}, v_j^{\rm g}$.
This is the well-known phenomenon of enhanced stiffening by topological ``crosslinks'' or entanglements \cite{miller_new_1976,langley_relation_1974}; in our case, with multiple distinct gels present, this also has a cross-stiffening effect, which is in fact the primary additional stress we seek to capture as it naturally opposes phase separation.
The effects of topological interpenetration are highly non-negligible in general: independently crosslinked networks occupying the same region of space demonstrate dramatically different mechanical properties from their separated counterparts, with highly increased stiffness \cite{zhang_hydrogels_2023}.

This locking effect is especially strong when the two gels have formed and are continuing to crosslink in the same region of space, i.e. each occupy partial volume fractions in some common domain.
Within our continuum finite-strain description, we capture this locking effect as a strain energy of gel $i$ due to relative deformation to gel $j$, given by the \textit{cross-flow map}, which may be viewed as the flow-map kinematics of the single gel \eqref{eq:cocycle} now relative to the reference frame of the other gel:
\begin{align}
    \label{eq:cross_flow_map}
    X_{ij,t,s} = X_{i,t,s} \circ X_{j,s,t}\ \forall i, j, s \le t,
\end{align}
which in particular maps between frames at time $t$ as $X_{ij,t,s}(x_j(t)) = x_i(t)$, although this property does not uniquely define \eqref{eq:cross_flow_map}.
An equivalent, unique definition is 
\begin{align}
    X_{ij,t,s}(X_{j,t,s}(y)) &= X_{i,t,s}(y),\quad y \in \Omega,
\end{align}
where $\Omega$ is the frame of the cohort born at time $s$.
(As earlier \eqref{eq:E_bulk_el_i}, since the flow maps \eqref{eq:cocycle} preserve $\Omega$, this distinction of the birth frame is a moot point where $y$ is simply a free integration variable in the vast majority of factors, except where it appears in velocities \eqref{eq:E_i_diss} which are naturally quantities in the laboratory frame.
Here, there are in fact two distinct pushforwards from the birth frame due to the deformations of distinct gels, which constitutes the entire novelty of this section over the preceding one.)

The cross-deformation gradient \eqref{eq:cross_flow_map} is given by the same multiplicative decomposition as in time \eqref{eq:mult_def},
\begin{align}
    \label{eq:mult_def_space}
    {\sf F}_{ij,t,s}(y) &= {\sf F}_{i,t,s}(y){\sf F}_{j,t,s}^{-1}(y),\quad y \in \Omega.
\end{align}
Let us now define the (fully nonlinear) strain energy of topological locking for gel $i$ against $j$ as
\begin{align}
    \label{eq:E_ij}
    E_{ij,\Omega}^{\rm lock} &= \int_0^t\int_\Omega b_{ij}^\vartheta(s, y)W({\sf F}_{ij,t,s}(y))\,dy\,ds,
\end{align}
where $b_{ij}^\vartheta$ is a birth rate of \textit{locking modulus}, which we will define shortly (it has the same units as the birth rate of shear modulus $b_i^\vartheta$ from the single-gel case, \eqref{eq:shear_birth_rate}).
As in the single-gel case \eqref{eq:history}, let us clarify that \eqref{eq:E_ij} is indeed a genuine functional of the pair of unknown reference-to-current deformations, 
\begin{align}
    \label{eq:history_ij}
    h_{ij,t} &= \{b_{ij}^{\vartheta}(s, \cdot),\ X_{i,s,0},\ X_{j,s,0}\}_{s<t},
\end{align}
so that using \eqref{eq:mult_def_space},
\begin{align}
    {\sf F}_{ij,t,s} &= {\sf F}_{i,t,0}{\sf F}_{i,s,0}^{-1}{\sf F}_{j,s,0}{\sf F}_{j,t,0}^{-1}
\end{align}
and \eqref{eq:E_ij} is genuinely
\begin{align}
    E_{ij,\Omega}^{\rm lock} &= E_{ij,\Omega}^{\rm lock}[t, h_{ij,t}](X_{i,t,0}, X_{j,t,0}).
\end{align}

Going forward, we shall drop the subscripts $t, s$ from ${\sf F}_{ij,t,s}$ where clear, for brevity.
We shall take the compressible neo-Hookean strain energy \eqref{eq:Psi_nh} as in the single-gel case; hence $W$ is not symmetric about ${\sf F} \mapsto {\sf F}^{-1}$, but \eqref{eq:E_ij} will appear symmetrically in the total free energy of locking, defined shortly.
Of course, the two species do not chemically co-crosslink (which had motivated the earlier cycle-rank constitutive definition from phantom network theory in the single-gel case \eqref{eq:vartheta_i}).
Rather, we take a simple ``hook-and-loop'' model for trapped entanglements \cite{langley_relation_1974} in which elastically active edges of network $i$ pass through elastically active cycles of network $j$, and vice versa.
For both quantities, from our kinetic picture of gelation, this is captured through the rate of gel-gel edge formation \eqref{eq:e_i_dynamics} as
\begin{align}
    \label{eq:b_ij_vartheta}
    b_{ij}^\vartheta &= b_{ji}^\vartheta = k_BT\varrho_{ij}(b_i^\xi\xi_j + b_j^\xi\xi_i),
\end{align}
where $b_i^\xi$ is as defined in \eqref{eq:shear_birth_rate} and $\xi_i = \vartheta_i / k_BT$ is the cycle rank number density given by the earlier transport law \eqref{eq:gel_shear_transport}, and $\varrho_{ij}$ has units of capture volume per loop, depending e.g. upon the particular sizes of edges and cycles (hence functionality $f_i, f_j$) of $i, j$.

Following the previous section (see \eqref{eq:E_i_diss_fwd} onward), we shall deduce the stress-power due to locking between gels $i$ and $j$. 
As mentioned, the following derivations are not understood to be symmetric in $i,j$; rather they will appear symmetrically via double-counted summation over ordered pairs in the free energy.
Let us define the pair of frames (pushforwards) at time $t$ by 
\begin{align}
    \label{eq:ij_frame}
    (x_i, x_j) = (X_{i,t,s}(y), X_{j,t,s}(y)) \in \Omega\times \Omega,
\end{align}
and the strain rates 
\begin{align}
    \label{eq:ij_strain_rate_tensors}
    {\sf L}_i(x_i) &= \nabla v_i^{\rm g}(x_i),\quad {\sf L}_j(x_j) = \nabla v_j^{\rm g}(x_j),
\end{align}
which we note are evaluated at different coordinates.
This constitutes the entire difficulty of this section.
Dropping the subscripts $t, s$ (which are always assumed to apply) for brevity as mentioned earlier, we have 
\begin{align}
    \label{eq:ij_strain_rate}
    \frac{\partial}{\partial t}{\sf F}_{ij}(y) &= {\sf L}_i(x_i){\sf F}_{ij}(y) - {\sf F}_{ij}(y){\sf L}_j(x_j),
\end{align}
(from \eqref{eq:strain_rate}, see Appendix~\eqref{eq:mat_deriv_pullback_grad_appendix}).
The elastic power of locking is therefore
\begin{align}
    \label{eq:E_ij_decay}
    \begin{split}
        &\frac{dE_{ij,\Omega}^{\rm lock}}{dt} = \int_0^t\!\!\int_\Omega b_{ij}^\vartheta(s, y)\bigg[({\sf B}_{ij}(y) - I):{\sf L}_i(X_{i,t,s}(y))\\
        &\qquad - ({\sf C}_{ij}(y) - I) : {\sf L}_j(X_{j,t,s}(y))\bigg]dy\,ds,
    \end{split}
\end{align}
by the cyclic property of the trace, with ${\sf A} : {\sf B} = \tr({\sf A}^\intercal {\sf B})$ as before and ${\sf B} = {\sf F}{\sf F}^\intercal$, ${\sf C} = {\sf F}^{\intercal}{\sf F}$  the left and right Cauchy-Green deformation tensors.
As in the single-gel case \eqref{eq:E_i_diss}, the upper Leibniz $t$-boundary contribution vanishes since $W({\sf F}_{ij,t,t}) = W(I) = 0$.

Note that the expression \eqref{eq:E_ij_decay} depends upon the pair-frame \eqref{eq:ij_frame} via the rates ${\sf L}_i, {\sf L}_j$, rather than a single lab frame at time $t$, since each $y$-cohort born at time $s$ \eqref{eq:E_ij} is transported to two different positions $(x_i, x_j)$ \eqref{eq:ij_frame} in the distinct gels at time $t$.
Therefore, to express simultaneous transport by the two velocities, let us promote the system to a true $2d$-dimensional coordinate system, 
\begin{align}
    \label{eq:pair_frame}
    x_{ij} &= (x_i, x_j),\quad v_{ij} = (v_i^{\rm g}(x_i), v_j^{\rm g}(x_j)),
\end{align}
with a block-diagonal operator acting upon the respective $i, j$ frames represented by the two stress-like tensors (which we shall call simply ``first'' and ``second,'' referring to which element of the tuple \eqref{eq:pair_frame} they act upon)
\begin{align}
    \label{eq:sigma_ij}
    \begin{pmatrix}
        \sigma_{ij,t,s}^{\rm fst}(y) \\ 
        \sigma_{ij,t,s}^{\rm snd}(y) 
    \end{pmatrix} &= b_{ij}^\vartheta(s, y)
    \begin{pmatrix}
        {\sf B}_{ij,t,s}(y)-I \\ 
        I-{\sf C}_{ij,t,s}(y)
    \end{pmatrix} 
\end{align}
dropping the superscript ${\rm g}$ where clear as we are referring to only gel quantities in this two-point formulation.
Note that the diagonal contributions $\sigma_{ii}$ vanish, since ${\sf B}_{ii} = {\sf C}_{ii} = I$.
Now, we shall introduce the (mixed) Cauchy stress \textit{tensor volume element} (as alluded to in the last section in discussion of the upper-convected operator as a Lie derivative) analogous to the single-gel case \eqref{eq:cauchy_stress},
\begin{align}
    \label{eq:T_ij}
    \begin{split}
        &{\sf T}_{ij}^{\{{\rm fst,snd}\}}(t, x, x') = \\
        &\quad\int_0^t\!\int_\Omega \sigma_{ij,t,s}^{\{{\rm fst,snd}\}}(y)\Lambda_{y,ij,t,s}(x, x')\,dy\,ds,
    \end{split}
\end{align}
which is the tensor-valued measure (distribution) with
\begin{align}
    \label{eq:Lam_measure}
    &\Lambda_{y,ij,t,s}(x, x') = \delta(x\! -\! X_{i,t,s}(y))\,\delta(x'\! -\! X_{j,t,s}(y)),
\end{align}
such that for a continuous test function $\varphi \in C^0(\Omega\times\Omega)$, the dual pairing
\begin{align}
    \int_{\Omega\times\Omega}\varphi\Lambda_{y,ij,t,s}\,dx\,dx' &= \varphi(X_{i,t,s}(y),X_{j,t,s}(y))
\end{align}
is simply the composition $\varphi \circ (X_{i,t,s}, X_{j,t,s})$.

Fundamentally, the distributional approach \eqref{eq:Lam_measure} simply ensures that, on the extended $2d$-dimensional domain \eqref{eq:pair_frame}, the pullback of the two gel frames is performed correctly: they must agree on the same birth-frame 
\begin{align}
    y = X_{i,s,t}(x) = X_{j,s,t}(x')
\end{align}
of new $i,j$-material respectively, which has now been transported to distinct positions \eqref{eq:pair_frame} at time $t$.
This resolves the issue raised at the stress-power \eqref{eq:E_ij_decay} which refers to velocity gradients evaluated in two distinct coordinate systems.
In particular, the elastic power \eqref{eq:E_ij_decay} cannot be pushed forward as in the single-gel case \eqref{eq:E_i_diss_fwd} to a single frame; rather, the pair of stresses \eqref{eq:sigma_ij} push forward along the pair of trajectories of gels $i, j$ \eqref{eq:pair_frame} as a singular measure, for each birth cohort $s$, on $\Omega\times\Omega$ supported on the $d$-dimensional graph
\begin{align}
    \label{eq:pushforward_graph}
    \Omega_{t,s} &:= \{(X_{i,t,s}(y), X_{j,t,s}(y))\ |\ y \in \Omega\} \subset \Omega\times\Omega
\end{align}
reflecting the fact that, while there are two different pushforwards, the set of positions at time $t$ is not the Cartesian product.
When deriving a closed-form rate law for the stress \eqref{eq:T_ij} (more precisely, a strain moment analogous to \eqref{eq:m_i_moment} from which it can be reconstructed), we will see that \eqref{eq:Lam_measure} implies a source term on the ``diagonal'' $x=x'$ for $(x, x') \in \Omega\times\Omega$, i.e. the commonly agreed-upon laboratory frame at time $t$.

With this construction in hand, the elastic power \eqref{eq:E_ij_decay} correctly pushes forward to $\Omega\times \Omega$ as 
\begin{align}
    &\frac{dE_{ij,\Omega}^{\rm lock}}{dt} = \int_{\Omega\times\Omega}\!\! \big[{\sf T}_{ij}^{\rm fst} : {\sf L}_i + {\sf T}_{ij}^{\rm snd} : {\sf L}_j\big]\,dx\,dx'\\
    \label{eq:E_ij_diss_fwd}
    &= \int_\Omega\! \tau_{ij}^{\rm fst}(x) : {\sf L}_i(x)\, dx + \int_\Omega\! \tau_{ij}^{\rm snd}(x') : {\sf L}_j(x')\, dx',
\end{align}
analogously to the single-gel case \eqref{eq:E_i_diss_fwd}.
The latter integrals are given by the marginalizations of the distributional stresses ${\sf T}_{ij}^{\{{\rm fst,snd}\}}$ as
\begin{align}
    \label{eq:T_ij_marginals}
    \begin{split}
        \tau_{ij}^{\rm fst}(t,x) &= \int_\Omega {\sf T}_{ij}^{\rm fst}(t,x,x')\,dx'\\
        &= \int_0^t \evalbelow{\sigma_{ij}^{\rm fst}(y)|{\sf F}_{i,t,s}(y)|^{-1}}{y=X_{i,s,t}(x)}ds
    \end{split}\\
    \begin{split}
        \tau_{ij}^{\rm snd}(t,x') &= \int_\Omega {\sf T}_{ij}^{\rm snd}(t, x, x')\,dx\\
        &= \int_0^t \evalbelow{\sigma_{ij}^{\rm snd}(y)|{\sf F}_{j,t,s}(y)|^{-1}}{y=X_{j,s,t}(x')}ds,
    \end{split}
\end{align}
recalling \eqref{eq:sigma_ij}; these marginals are now functions (standard tensor fields in the Eulerian frame).
(The integral \eqref{eq:E_ij_diss_fwd} is understood as a distributional pairing.)
We next show that the marginal stresses \eqref{eq:T_ij_marginals} cannot be evolved separately as they are fundamentally contractions of a larger rank-4 tensor, due to the different strain rates \eqref{eq:ij_strain_rate_tensors}.

From here, the rate for the mixed distributional stress ${\sf T}_{ij}$ may be derived directly as in the last section~\eqref{eq:cauchy_stress_rate} for the single gel case, as we discuss in the Appendix (\eqref{eq:D_ij_appendix} onwards).
As a closed rate law, this ultimately requires defining the second-moment of strain tensor (dropping the subscripts on $\Lambda$ \eqref{eq:Lam_measure} as well as $t, s$ on ${\sf F}_{ij,t,s}$, which are always understood to apply),
\begin{align}
    \label{eq:M_tensor}
    \begin{split}
        &{\sf M}_{ij}(t, x, x') = \\
        &\quad\int_0^t\!\!\int_\Omega b_{ij}^\vartheta(s, y) ({\sf F}_{ij}\otimes {\sf F}_{ij})(y)\Lambda(x, x')\,dy\,ds,
    \end{split}
\end{align}
where we take the convention
\begin{align}
    \label{eq:A_squared}
   ({\sf A}\otimes {\sf A})^{abcd} &:= {\sf A}^{ac}{\sf A}^{bd},
\end{align}
using superscripts to denote tensorial indices.
Here and elsewhere, unless otherwise clearly noted, as mentioned in the introduction, we shall use the usual convention that repeated tensorial indices indicate summation.
As in the single-gel case \eqref{eq:m_i_moment}, \eqref{eq:cauchy_i_moment}, the Cauchy stress \eqref{eq:T_ij} (see also \eqref{eq:sigma_ij}) is then recovered from \eqref{eq:M_tensor} as
\begin{align}
    \label{eq:T_ij_M}
    \begin{pmatrix}
        {\sf T}_{ij}^{{\rm fst},ab}\\
        {\sf T}_{ij}^{{\rm snd},cd}
    \end{pmatrix}
    &= 
    \begin{pmatrix}
        {\sf M}_{ij}^{abcc} - \vartheta_{ij}\delta^{ab} \\ 
        \vartheta_{ij}\delta^{cd} - {\sf M}_{ij}^{aacd}
    \end{pmatrix},
\end{align}
where $\delta^{ab}$ is the Kronecker delta and 
\begin{align}
    \label{eq:vartheta_ij_int}
    \vartheta_{ij}(x, x') &= \int_0^t\!\int_\Omega b_{ij}^\vartheta(s, y) \Lambda(x, x')dyds
\end{align}
is the $i$-$j$ locking modulus as mentioned earlier (with the same units, per volume $x'$, as shear modulus).
Note similarly that, defining the volumetric moment (analogously to the single-gel case \eqref{eq:ell_i})
\begin{align}
    \label{eq:ell_ij}
    \ell_{ij}(x, x') &= \int_0^t\!\int_\Omega b_{ij}^\vartheta(s, y) \log |{\sf F}_{ij}(y)|\Lambda(x, x')dyds,
\end{align}
the strain energy of locking \eqref{eq:E_ij} with compressible neo-Hookean density \eqref{eq:Psi_nh} can be expressed in terms of the moments as 
\begin{align}
    \label{eq:E_ij_M}
    E_{ij,\Omega}^{\rm lock} &= \frac12\int_{\Omega\times\Omega}({\sf M}_{ij}^{aacc} - d\vartheta_{ij} - 2\ell_{ij})dxdx',
\end{align}
with $d$ the dimension of $\Omega$.

Now, analogously to the previous section~\eqref{eq:gel_mat}, let us define the two-gel material derivative
\begin{align}
    \label{eq:ij_gel_mat}
    \frac{D_{ij}}{Dt} &:= \frac{\partial}{\partial t} + v_i^{\rm g}(x)\cdot \nabla_x + v_j^{\rm g}(x')\cdot \nabla_{x'}
\end{align}
for a function $\varphi(t, x, x') \in C^1((0, T)\times\Omega^2)$.
Integrating by parts against $\varphi$ promotes this to the distributional derivative (dropping subscripts again on $\Lambda$ for brevity; see Appendix~\eqref{eq:lambda_transport_appendix})
\begin{align}
    \label{eq:lambda_ij_rate}
    \frac{D_{ij}}{Dt} \Lambda(x, x') &= -(\nabla \cdot v_{ij})(x, x')\Lambda(x, x'),
\end{align}
where we have defined the divergence of a pair-velocity \eqref{eq:pair_frame} as
\begin{align}
    (\nabla \cdot v_{ij})(x, x') &:= (\nabla_x\cdot v_i^{\rm g})(x) + (\nabla_{x'}\cdot v_j^{\rm g})(x').
\end{align}
Thus, since the birth rate $b_{ij}^\vartheta$ does not depend on $t$, using \eqref{eq:lambda_ij_rate}, we have 
\begin{align}
    \label{eq:vartheta_ij_transport_pre}
    \frac{D_{ij}}{Dt}\vartheta_{ij} &= -(\nabla \cdot v_{ij})\vartheta_{ij} + \int_\Omega b_{ij}^\vartheta(t, y) \Lambda_{y,ij,t,t}(x, x')dy,
\end{align}
with the last term the upper $t$-Leibniz boundary contribution.
From \eqref{eq:Lam_measure}, this is simply the transport equation on  $\Omega \times \Omega$ with distributional source on the diagonal
\begin{align}
    \label{eq:vartheta_ij_transport}
    \frac{\partial \vartheta_{ij}}{\partial t}(t, x, x') + \nabla \cdot (v_{ij}\vartheta_{ij}) &= b_{ij}^\vartheta(t, x) \delta(x-x').
\end{align}
Hence, note that the marginals of \eqref{eq:vartheta_ij_transport} 
\begin{align}
    \label{eq:vartheta_ij_marginals}
    \vartheta_{ij}^{\rm fst} &= \int_\Omega \vartheta_{ij}\,dx',\ \vartheta_{ij}^{\rm snd} = \int_\Omega \vartheta_{ij}\,dx
\end{align}
separately close (unlike ${\sf T}_{ij}$ \eqref{eq:T_ij}, as noted earlier) with the classical transport laws
\begin{align}
    \label{eq:vartheta_ij_marginal_dynamics}
    \begin{rcases}
        \frac{\partial \vartheta_{ij}^{\rm fst}}{\partial t} + \nabla \cdot (v_i^{\rm g}\vartheta_{ij}^{\rm fst}) = b_{ij}^\vartheta  \text{ using } v_j^{\rm g}\cdot n = 0\\
        \frac{\partial \vartheta_{ij}^{\rm snd}}{\partial t} + \nabla \cdot (v_j^{\rm g}\vartheta_{ij}^{\rm snd}) = b_{ij}^\vartheta  \text{ using } v_i^{\rm g}\cdot n = 0,
    \end{rcases}   
\end{align}
which we note satisfy $\vartheta_{ij}^{\rm fst} = \vartheta_{ji}^{\rm snd}$. Hence, the upper label is in fact redundant and we shall refer henceforth, by abuse of notation, to the one-point function $\vartheta_{ij} := \vartheta_{ij}^{\rm fst}$ with the rate 
\begin{align}
    \label{eq:vartheta_ij_rate}
    \frac{\partial \vartheta_{ij}}{\partial t} + \nabla \cdot (v_i^{\rm g}\vartheta_{ij}) = b_{ij}^\vartheta,
\end{align}
which is the mixed analogue of the law for the shear modulus \eqref{eq:gel_shear_transport} from the single-gel case.
We now close the system with a rate law for ${\sf M}_{ij}$ \eqref{eq:M_tensor} and application of the Onsager variational principle, first as an exact two-point distributional theory and second as a classical theory by assuming small strain-rate drift in space (an approximation we shall make precise) between two topologically crosslinked gels $i,j$.
We use the latter in practice for numerical simulations and analysis.

\paragraph*{Exact distributional dynamics.}
Using the strain-rate identity \eqref{eq:ij_strain_rate}, the measure transport \eqref{eq:lambda_ij_rate}, and the pullback identity on the graph \eqref{eq:pushforward_graph} analogous to the single-gel identity \eqref{eq:f_pullback_deriv},
\begin{align}
    \label{eq:ij_pullback_identity}
    \begin{split}
        &\frac{D_{ij}}{Dt} \evalbelow{\phi(s, t, y)}{y=X_{i,s,t}(x)}(x, x') = \frac{D_{ij}}{Dt} \evalbelow{\phi(s, t, y)}{y=X_{j,s,t}(x')}(x, x')\\
        &\qquad = \evalbelow{\frac{\partial \phi}{\partial t}(s,t,y)}{y=X_{i,s,t}(x)=X_{j,s,t}(x')}\ \text{ on } \Omega_{t,s}
    \end{split}
\end{align} 
(Appendix~\eqref{eq:mat_deriv_func_ij_appendix}), we have that ${\sf M}$ obeys the transport law with distributional source
\begin{align}
    \label{eq:M_ij_rate}
    \begin{split}
        &\frac{\partial}{\partial t}{\sf M}^{abcd}_{ij} + \nabla \cdot (v_{ij}{\sf M}^{abcd}_{ij}) = {\sf M}^{aecd}_{ij}{\sf L}_i^{be} - {\sf M}^{abce}_{ij}{\sf L}_j^{ed} \\
        &+ {\sf M}^{ebcd}_{ij}{\sf L}_i^{ae} - {\sf M}^{abed}_{ij}{\sf L}_j^{ec} + b_{ij}^\vartheta ({\sf I}\otimes {\sf I})^{abcd}\delta(x-x'),
    \end{split}
\end{align}
which we note is a Lie transport-type equation (as in the single-gel case, \eqref{eq:moment_i_rate}), now on the product space with two respective vector fields \eqref{eq:pair_frame}.
(To be more precise, it is upper-convected in the first two indices and lower-convected in the last two, corresponding to the blocks of \eqref{eq:sigma_ij}, see Appendix~\eqref{eq:mixed_stress_rate_appendix_1}-\eqref{eq:mixed_stress_rate_appendix_2} onwards.)
The final term in \eqref{eq:M_ij_rate} arises from the Leibniz $t$-boundary contribution as in \eqref{eq:vartheta_ij_transport_pre}.
Note that, unlike the locking modulus \eqref{eq:vartheta_ij_rate}, the moment dynamics \eqref{eq:M_ij_rate} cannot be marginalized due to ${\sf L}_i, {\sf L}_j$ contributing products of quantities evaluated in different frames \eqref{eq:ij_strain_rate_tensors}, and hence \eqref{eq:M_ij_rate} remains a genuine distributional law in this exact description.
Similarly, since from \eqref{eq:ij_pullback_identity},
\begin{align}
    &\frac{D_{ij}}{Dt}\evalbelow{\log |{\sf F}_{ij}(y)|}{y = X_{i,s,t}(x)=X_{j,s,t}(x')}(x,x') = \nabla_x \cdot v_i^{\rm g}(x) - \nabla_{x'} \cdot v_j^{\rm g}(x')
\end{align}
from the rate \eqref{eq:ij_strain_rate}, it follows that the volumetric moment \eqref{eq:ell_ij} has the rate 
\begin{align}
    \label{eq:ell_ij_rate}
    \frac{\partial \ell_{ij}}{\partial t} + \nabla \cdot (v_{ij}\ell_{ij}) &= \vartheta_{ij}\big[\nabla_x\cdot v_i^{\rm g}(x) - \nabla_{x'} \cdot v_j^{\rm g}(x')\big].
\end{align}
Together, \eqref{eq:vartheta_ij_transport}, \eqref{eq:M_ij_rate}, and \eqref{eq:ell_ij_rate} close the exact two-point dynamics.

Invoking the Flory-Rehner decomposition \cite{flory_statistical_1943,hong_theory_2008} as in \eqref{eq:E_PolyB}, we define the total free energy of mixing and stretching additively as
\begin{align}
    \label{eq:E_PolyB_prime}
    E_{\rm PB'} &= E_{\rm PB} + \frac12\sum_{i,j=1}^N E_{ij,\Omega}^{\rm lock},
\end{align}
noting that the diagonal terms vanish since $W(I) = 0$.
Defining the net stress due to topological locking in gel $i$'s frame as  
\begin{align}
    \label{eq:tau_ij_lock}
    \tau_i^{\rm lock} &= \frac12\sum_{j=1}^N (\tau_{ij}^{\rm fst} + \tau_{ji}^{\rm snd})
\end{align}
and integrating \eqref{eq:E_ij_diss_fwd} by parts, and noting the deliberate double-counting induced by summation over ordered $i,j$ pairs (resolving the asymmetry in \eqref{eq:E_ij} as promised), we have 
\begin{align}
    \label{eq:E_PolyB_prime_dot}
    \begin{split}
        \dot E_{\rm PB'} &= \dot E_{\rm PB} - \sum_{i=1}^N\int_\Omega (\nabla \cdot \tau_i^{\rm lock}) \cdot v_i^{\rm g}\,dx\\
        &+ \sum_{i=1}^N\int_\Gamma (\tau_i^{\rm lock}n)\cdot v_i^{\rm g}\,d\Gamma,
    \end{split}
\end{align}
with $\dot E_{\rm PB}$ as previously computed in \eqref{eq:E_PolyB_dot}.
This demonstrates the inherent symmetry \eqref{eq:tau_ij_lock} in the elastic power \eqref{eq:E_ij_decay} as alluded to earlier.
Then, we define the Rayleighian 
\begin{align}
    \label{eq:R_polyb_prime}
    \mathcal R_{\rm PB'} &= \dot E_{\rm PB'} + \Psi + \mathcal C
\end{align}
with the dissipation and constraint potentials $\Psi, \mathcal C$ as previously defined in \eqref{eq:Psi_polyb}, \eqref{eq:constr_pot_polyb}.
The gel force-balance in the bulk reads 
\begin{align}
    \label{eq:R_var_gel_polyb_prime_bulk}
    0 &= \frac{\delta \mathcal R_{{\rm PB}'}}{\delta v_i^{\rm g}}\bigg\lvert_\Omega = F_i^{\rm g} - \nabla \cdot \tau_i^{\rm lock},
\end{align}
with $F_i^{\rm g}$ the force density defined in \eqref{eq:R_var_gel_v}.
Similarly, the surface force-balance reads
\begin{align}
    \label{eq:R_var_gel_polyb_prime_surf}
    0 &= \frac{\delta \mathcal R_{{\rm PB}'}}{\delta v_i^{\rm g}}\bigg\lvert_\Gamma = (\hat F_i^{\rm g} + \tau_i^{\rm lock} + \lambda_i^{\rm g}\phi_i^{\rm g}I)n + (\zeta_i^{\rm cg}\phi_i^{\rm g}v_i^{\rm g})_\parallel 
\end{align}
using \eqref{eq:lambda_i_gel_surf}.
Consistently with the gel non-crossing condition, as for the shear modulus \eqref{eq:dynamic_gel_noflux}, we shall impose the zero-flux condition for \eqref{eq:vartheta_ij_rate}
\begin{align}
    \label{eq:vartheta_ij_flux}
    \vartheta_{ij}v_i^{\rm g}\cdot n &= 0\quad \forall j.
\end{align}
The resulting two-point distributional theory \eqref{eq:vartheta_ij_rate}, \eqref{eq:M_ij_rate}, \eqref{eq:ell_ij_rate}, together with the phase-field system of the last section, is termed ``Polymerizing-Model B$'$'' and is not implemented in practice but rather establishes the reference for the following classical approximate form.

\paragraph*{Diagonal-ansatz classical dynamics.}
We now take a diagonally supported reduced state space in which the moment dynamics \eqref{eq:M_ij_rate} marginalizes, like the locking modulus \eqref{eq:vartheta_ij_marginal_dynamics}.
First, let us define the $i$-marginal
\begin{align}
    \label{eq:M_marginal}
    {\sf m}_{ij}(t, x) &= \int_\Omega {\sf M}_{ij}(t, x, x')\,dx'.
\end{align}
Then from \eqref{eq:M_ij_rate}, and gel $j$'s non-crossing condition $v_j^{\rm g}\cdot n = 0$ from \eqref{eq:R_tot_surf_var_lam},
\begin{align}
    \label{eq:m_ij_rate}
    \begin{split}
        &\frac{\partial {\sf m}_{ij}^{abcd}}{\partial t} + \nabla \cdot (v_i^{\rm g}{\sf m}_{ij}^{abcd})- {\sf m}_{ij}^{aecd}{\sf L}_i^{be} - {\sf m}_{ij}^{ebcd}{\sf L}_i^{ae}= \\
        & -\int_\Omega ({\sf M}_{ij}^{abce}{\sf L}_j^{ed}+ {\sf M}_{ij}^{abed}{\sf L}_j^{ec})dx' + b_{ij}^\vartheta({\sf I}\otimes{\sf I})^{abcd},
    \end{split}
\end{align}
in which now the upper-convected time derivative appears clearly in the first two indices.
As noted throughout, the evaluation of ${\sf L}_j(x')$ is the obstruction.
We shall below introduce the following restricted kinematic state, a \textit{diagonal} ansatz upon which imposition of the Onsager variational principle is to be understood as a variational approximation in the sense of Doi \cite{doi_onsager_2015}.
We emphasize that the OVP holds exactly on this state space, with the approximation being at the level of function spaces, which we make precise shortly.
The approximate state variable is the restriction of ${\sf M}_{ij}$ to diagonal support:
\begin{align}
    \label{eq:approx_M}
    \Tilde{{\sf M}}_{ij}(t, x, x') &:= \Tilde{{\sf m}}_{ij}(t, x)\delta(x-x').
\end{align} 
By construction, \eqref{eq:approx_M} obeys the same relation as \eqref{eq:M_marginal}.
Using the marginal convention \eqref{eq:M_marginal} and \eqref{eq:approx_M} which corresponds to the force on gel $i$, let us define the approximate strain-rate tensor of gel $j$
\begin{align}
    \Tilde{\sf L}_j(t, x) &:= \nabla v_j^{\rm g}(t, x),
\end{align}
which is an approximation of ${\sf L}_j$ in that the gradient is being evaluated at $x$ (along $i$'s trajectory) instead of $x'$ ($j$'s trajectory).
Then, the marginal dynamics of the approximation \eqref{eq:approx_M}, analogous to the exact law \eqref{eq:m_ij_rate}, in fact closes as 
\begin{align}
    \label{eq:m_ij_tilde_rate}
    \begin{split}
        \frac{\partial \Tilde{\sf m}_{ij}^{abcd}}{\partial t} + \nabla \cdot (v_i^{\rm g}\Tilde{\sf m}_{ij}^{abcd}) &- \Tilde{\sf m}_{ij}^{aecd}{\sf L}_i^{be} - \Tilde{\sf m}_{ij}^{ebcd}{\sf L}_i^{ae} \\
        + \Tilde{\sf m}_{ij}^{abce}\Tilde{\sf L}_j^{ed} + \Tilde{\sf m}_{ij}^{abed}\Tilde{\sf L}_j^{ec} &=: (\mathcal L_{ij}(\Tilde{\sf m}_{ij}))^{abcd}\\
        &= b_{ij}^\vartheta({\sf I}\otimes{\sf I})^{abcd}
    \end{split}
\end{align}
which is now again upper-convected by $v_i^{\rm g}$ in the first two indices and lower-convected by $v_j^{\rm g}$ in the last two, a Lie-type transport equation with source, analogous to the exact distributional theory \eqref{eq:M_ij_rate}, but is now a classical equation.
(We have also defined the shorthand for the two-gel Lie-type derivative $\mathcal L_{ij}$, acting upon the rank-4 tensor $\Tilde{\sf m}_{ij}$, in \eqref{eq:m_ij_tilde_rate}.)
Consistent with gel non-crossing \eqref{eq:R_tot_surf_var_lam}, this is given the zero-flux boundary condition 
\begin{align}
    \label{eq:tilde_m_zero_flux}
    \Tilde{\sf m}_{ij}^{abcd}v_i^{\rm g} \cdot n &= 0\quad \forall j.
\end{align}
In order to invoke the OVP as in the exact theory, it remains to show that the dynamics \eqref{eq:m_ij_tilde_rate} is consistent with the rate of a lower-bounded free energy $\Tilde E_{ij}^{\rm lock}$.
First, let us define the approximate relative strain tensor $\Tilde{\sf F}_{ij}$ by its rate 
\begin{align}
    \label{eq:approx_rel_strain_rate}
    \frac{D_i^{\rm g}}{Dt}\Tilde{\sf F}_{ij,t,s}(y) &= \evalbelow{{\sf L}_i(x)\Tilde{\sf F}_{ij,t,s}(y) - \Tilde{\sf F}_{ij,t,s}(y)\Tilde{\sf L}_j(x)}{y=X_{i,s,t}(x)},\\
    \label{eq:approx_rel_strain_init}
    \Tilde {\sf F}_{ij,s,s}(y) &= {\sf I}\quad \forall s,
\end{align}
which differs from the exact relative strain-rate law \eqref{eq:ij_strain_rate} by $\Tilde{\sf L}_j$, which is the evaluation of ${\sf L}_j$ along $x_i$'s trajectory.
This is the physical content of the diagonal moment approximation \eqref{eq:approx_M}, which is not a small-(relative-)strain theory: it is the assumption of small strain-rate drift 
\begin{align}
    {\sf L}_j(x_j) &\approx {\sf L}_j(x_i) = \Tilde{\sf L}_j,
\end{align}
while the strains themselves are finite.
The approximation error is controlled by the Lipschitz constant of the velocity gradient, 
\begin{align}
    \label{eq:diagonal_approx_error}
    |{\sf L}_j(x_j) - {\sf L}_j(x_i)| &\le {\rm Lip}({\sf L}_j, \Omega)|x_j - x_i|,
\end{align}
hence controlled by the second derivative of velocity, giving zero approximation error whenever $j$'s motion is rigid (regardless of the magnitude of relative strain).
(We note that it is neither true from \eqref{eq:approx_rel_strain_rate} nor required that ${\sf F}_{ij}$ be a gradient; here it is merely an illustrative dynamic variable to demonstrate that the resulting strain energy is indeed a second moment.)
Once again dropping subscripts $t, s$ from \eqref{eq:approx_rel_strain_rate}, which are always assumed to apply, the law of $\Tilde{\sf m}_{ij}$ \eqref{eq:m_ij_tilde_rate} is indeed consistent with its definition as the second moment of approximate strain, as 
\begin{align}
    \label{eq:tilde_m_ij_moment}
    \begin{split}
        &\Tilde{\sf m}_{ij}(t, x) = \\
        &\quad\int_0^t\evalbelow{b_{ij}^\vartheta(s, y)(\Tilde{\sf F}_{ij}\otimes \Tilde{\sf F}_{ij})(y)|{\sf F}_{i,t,s}(y)|^{-1}}{y=X_{i,s,t}(x)}ds,
    \end{split}
\end{align}
which we see by application of the pullback property of the $i$th material derivative \eqref{eq:gel_mat} as in the last section (see Appendix~\eqref{eq:mat_deriv_func_appendix}) and direct computation of $D_i^{\rm g}\Tilde{\sf m}_{ij}/Dt$ using the law \eqref{eq:approx_rel_strain_rate}.
(Hence, consistently we see that the source term $b_{ij}^\vartheta$ in \eqref{eq:m_ij_tilde_rate} once again arises from the upper Leibniz $t$-boundary contribution in \eqref{eq:tilde_m_ij_moment}.)

Then we shall define the free energy of topological locking $\Tilde E_{ij}^{\rm lock}$, as in the exact theory, as a history-dependent compressible neo-Hookean energy density, now of the \textit{approximate} relative strain tensor \eqref{eq:approx_rel_strain_rate} 
\begin{align}
    \label{eq:Tilde_E_ij_nh}
    \Tilde E_{ij}^{\rm lock} &= \int_\Omega\!\int_0^tb_{ij}^\vartheta(s, y)W(\Tilde{\sf F}_{ij}(y))\,ds\,dy\\
    \label{eq:Tilde_E_ij_m}
    &= \frac12\int_\Omega(\Tilde{\sf m}_{ij}^{aacc} - d\vartheta_{ij} - 2\Tilde\ell_{ij})\,dx,
\end{align}
which is the analogue of the exact formula \eqref{eq:E_ij_M}, now evaluated on the reduced state space $\Tilde{\sf m}_{ij}$ \eqref{eq:approx_M}, where 
\begin{align}
    \label{eq:tilde_ell}
    \Tilde \ell_{ij}(t, x) &= \int_0^t\! \evalbelow{b_{ij}^\vartheta(s, y)\log(|\Tilde{\sf F}_{ij}(y)|)|{\sf F}_{i,t,s}(y)|^{-1}}{y=X_{i,s,t}(x)}ds
\end{align}
is the volumetric moment of relative deformation, analogous to the single-gel case \eqref{eq:ell_i}.
Noting from Jacobi formulas (Appendix~\eqref{eq:jacobi_appendix}-\eqref{eq:log_jacobi_appendix}) and the rate \eqref{eq:approx_rel_strain_rate} that
\begin{align}
    \begin{split}
        \frac{D_i^{\rm g}}{Dt} \log|\Tilde{\sf F}_{ij}(y)|\Big\lvert_{y=X_{i,s,t}(x)} &= \tr {\sf L}_i - \tr \Tilde{\sf L}_j \\
        &= (\nabla \cdot (v_i^{\rm g} - v_j^{\rm g}))(x)
    \end{split}
\end{align}
by the cyclic property of the trace, then $\Tilde \ell_{ij}$ follows the transport law 
\begin{align}
    \label{eq:tilde_ell_ij_rate}
    \frac{\partial \Tilde\ell_{ij}}{\partial t} + \nabla \cdot (v_i^{\rm g} \Tilde\ell_{ij}) &= \vartheta_{ij}\nabla\cdot(v_i^{\rm g} - v_j^{\rm g}),
\end{align}
using the marginal dynamics \eqref{eq:vartheta_ij_rate} of $\vartheta_{ij}$ transported by $v_i^{\rm g}$.
We note that the relative volumetric moment \eqref{eq:tilde_ell_ij_rate} is transported analogously to that of the single-gel case \eqref{eq:ell_i_rate}, simply with a relative drift given by $v_j^{\rm g}$, gel $j$'s motion.
Again consistently with gel non-crossing \eqref{eq:R_tot_surf_var_lam}, we impose the zero-flux condition 
\begin{align}
    \label{eq:tilde_ell_zero_flux}
    \Tilde \ell_{ij}v_i^{\rm g} \cdot n &= 0\quad \forall j.
\end{align}
Finally, the elastic power due to locking within the approximation \eqref{eq:approx_M} is, using the moment definition of strain energy \eqref{eq:Tilde_E_ij_m}, the moment rate \eqref{eq:m_ij_tilde_rate}, and applying the zero-flux conditions \eqref{eq:tilde_m_zero_flux}, \eqref{eq:tilde_ell_zero_flux},
\begin{align}
    \label{eq:dot_tilde_E_rel_1}
    \begin{split}
        &\dot{\Tilde E}_{ij}^{\rm lock} = \int_\Omega \Big[\frac12(\Tilde{\sf m}_{ij}^{aecd}{\sf L}_i^{be} + \Tilde{\sf m}_{ij}^{ebcd}{\sf L}_i^{ae}\\
        & - \Tilde{\sf m}_{ij}^{abce}\Tilde{\sf L}_j^{ed} - \Tilde{\sf m}_{ij}^{abed}\Tilde{\sf L}_j^{ec})^{aacc} - \vartheta_{ij}\nabla\cdot(v_i^{\rm g} - v_j^{\rm g})\Big]dx,
    \end{split}
\end{align}
noting the cancellation of the source term in \eqref{eq:m_ij_tilde_rate} with $d\vartheta_{ij}$ in the strain energy \eqref{eq:Tilde_E_ij_m}.
Then, \eqref{eq:dot_tilde_E_rel_1} is expressible as
\begin{align}
    \label{eq:dot_E_tilde_ij_rel}
    \dot{\Tilde E}_{ij}^{\rm lock} &= \int_\Omega (\Tilde \tau_{ij}^{\rm fst}(x):\nabla v_i^{\rm g}(x) + \Tilde \tau_{ij}^{\rm snd}(x):\nabla v_j^{\rm g}(x))\,dx,
\end{align}
noting the key consequence of the approximation \eqref{eq:approx_M}, which is that the velocities $v_i^{\rm g}, v_j^{\rm g}$ are evaluated at the same coordinate.
In \eqref{eq:dot_E_tilde_ij_rel}, we have defined the stresses 
\begin{align}
    \label{eq:tau_ij_fst_tilde}
    \big(\Tilde \tau_{ij}^{\rm fst}\big)^{ab} &= \frac12(\Tilde{\sf m}_{ij}^{abcc} + \Tilde{\sf m}_{ij}^{bacc}) - \vartheta_{ij}\delta^{ab},\\
    \label{eq:tau_ij_snd_tilde}
    \big(\Tilde \tau_{ij}^{\rm snd}\big)^{cd} &= \vartheta_{ij}\delta^{cd} - \frac12(\Tilde{\sf m}_{ij}^{aacd} + \Tilde{\sf m}_{ij}^{aadc}),
\end{align}
using outer superscripts to indicate tensorial indices; note that these mirror in form the Cauchy stresses from the exact distributional theory \eqref{eq:T_ij_M}.
Let us note that, as expected of the exact theory, diagonal contributions vanish; this is because the subspace 
\begin{align}
    \label{eq:m_tilde_diagonal_invariant}
    \Tilde{\sf m}_{ii}(t, x) &= \vartheta_{ii}(t, x)({\sf I}\otimes {\sf I})
\end{align}
is invariant under \eqref{eq:m_ij_tilde_rate}, since substitution of \eqref{eq:m_tilde_diagonal_invariant} yields
\begin{align}
    \bigg[\frac{\partial \vartheta_{ii}}{\partial t} + \nabla \cdot (v_i^{\rm g}\vartheta_{ii}) - b_{ii}^\vartheta\bigg]\delta^{ac}\delta^{bd} &= 0,
\end{align}
which is just the transport law \eqref{eq:vartheta_ij_rate}.
Hence from \eqref{eq:tau_ij_fst_tilde}-\eqref{eq:tau_ij_snd_tilde},
\begin{align}
    \Tilde \tau_{ii}^{\rm fst} &= \Tilde \tau_{ii}^{\rm snd} = 0. 
\end{align}
Let us make a note here about symmetrization at the level of strain energy density \eqref{eq:E_ij} versus the ordered-pair functionals \eqref{eq:E_PolyB_prime} as discussed earlier.
In the exact two-point theory \eqref{eq:E_PolyB_prime}, these coincide because the relative strain tensor \eqref{eq:mult_def_space} is exact, satisfying
\begin{align}
    \label{eq:strain_sym_W}
    W({\sf F}_{ij}^{-1}(y)) &= W({\sf F}_{ji}(y)).
\end{align}
However, the approximate relative strain \eqref{eq:approx_rel_strain_rate} no longer satisfies this relation, since the evolution laws are asymmetric precisely due to the evaluation of velocity gradients $\Tilde{\sf L}_i$ in different coordinates.
Thus, in an approximate theory such as this, the contribution must be symmetrized at the level of ordered-pair contributions to the free energy; we define this full free energy of topological locking as 
\begin{align}
    \label{eq:tilde_E_rel}
    \Tilde E^{\rm lock}_\Omega &= \frac12\sum_{i,j=1}^N\Tilde E_{ij}^{\rm lock}.
\end{align}
We have from \eqref{eq:dot_E_tilde_ij_rel} that
\begin{align}
    \label{eq:dot_tilde_E_rel}
    \dot{\Tilde E}^{\rm lock}_\Omega &= \sum_{i=1}^N \int_\Omega \Tilde \tau_i^{\rm lock}(x) : \nabla v_i^{\rm g}(x)\,dx,
\end{align}
where the net stress upon $i$ is the symmetrized 
\begin{align}
    \label{eq:tau_ij_lock_tilde}
    \Tilde \tau_i^{\rm lock} &= \frac12\sum_{j=1}^N (\Tilde \tau_{ij}^{\rm fst} + \Tilde \tau_{ji}^{\rm snd}),
\end{align}
again as in the exact case \eqref{eq:tau_ij_lock}.

\begin{table}
    \caption{\label{tab:polyb_plus}%
    Polymerizing-Model~B$^+$ (``PolyB$^+$'').
    This system augments PolyB (Table~\ref{tab:polyb}) with the elastic stress of relative deformation between chemically distinct, co-located crosslinking gels which produces topological locking in a simple hook-and-loop model. 
    The exact two-point distributional theory \eqref{eq:M_ij_rate} is approximated by assuming small strain-rate drifts \eqref{eq:diagonal_approx_error} within a reduced state space \eqref{eq:approx_M}, which amounts to a diagonal approximation of the relative strain rate, \eqref{eq:approx_rel_strain_rate}.
    The static (first panel) equations are inherited from PolyB, with replacements where indicated. 
    Similarly, the dynamic (second panel) equations augment PolyB with additional quantities required to resolve the topological locking stresses between \textit{ordered} pairs of gels $(i, j)$.
    Notably, $\Tilde{\sf m}_{ij}$ is a rank-4 tensor, the second moment of approximate relative strain.
    As for single-gel stresses (Table~\ref{tab:polyb}), the triplet ($\Tilde{\sf m}_{ij}, \vartheta_{ij}, \Tilde \ell_{ij}$) allows evaluation of both the relative strain energy \eqref{eq:Tilde_E_ij_m} and the elastic power \eqref{eq:dot_E_tilde_ij_rel}.
    The locking modulus $\vartheta_{ij}$ has the same units as shear modulus.
    The additional columns of Table~\ref{tab:polyb} for non-polymerizing species apply identically, while the additional quantities listed here are zero.
    }
\begin{ruledtabular}
    \begin{tabular}{cccll}
    & On $\Omega$ & On $\Gamma$ & Name & Field \\ \noalign{\vspace{1pt}} \hline \noalign{\vspace{2pt}}
    \multirow{3}{*}{\rotatebox{90}{Static+}}
    & \eqref{eq:R_var_sol_v}, \eqref{eq:R_pb_plus_gel_force_balance_bulk}
      & \eqref{eq:lambda_i_sol_surf}, \eqref{eq:R_pb_plus_gel_force_balance_surf}
      & Pressure
      & $p$ \\
    & \eqref{eq:incompressibility_sg}, \eqref{eq:R_pb_plus_gel_force_balance_bulk}
      & \eqref{eq:R_tot_surf_var_lam}, \eqref{eq:R_pb_plus_gel_force_balance_surf}
      & Gel velocities
      & $v_i^{\rm g}$ \\
    & \textemdash
      & \eqref{eq:R_pb_plus_gel_force_balance_surf}
      & Cell-gel multipliers
      & $\lambda_i^{\rm g}$ \\
    \noalign{\vspace{1pt}} \hline \noalign{\vspace{2pt}}
    \multirow{3}{*}{\rotatebox{90}{Dyn.+}}
    & \eqref{eq:vartheta_ij_rate}
      & \eqref{eq:vartheta_ij_flux}
      & Locking modulus
      & $\vartheta_{ij}$ \\
    & \eqref{eq:m_ij_tilde_rate}
      & \eqref{eq:tilde_m_zero_flux}
      & Rel. strain moment
      & $\Tilde{\sf m}_{ij}$ \\
    & \eqref{eq:tilde_ell_ij_rate}
      & \eqref{eq:tilde_ell_zero_flux}
      & Rel. volumetric moment
      & $\Tilde \ell_{ij}$ \\
    \end{tabular}
\end{ruledtabular}
\end{table}

Noting finally that $\Tilde E_{ij}^{\rm lock} \ge 0$ by construction \eqref{eq:Tilde_E_ij_nh}, we shall now define a thermodynamically consistent theory on the reduced state space \eqref{eq:approx_M} by application of the Onsager variational principle.
This is an instance of Doi's approximation principle \cite{doi_onsager_2015}, where the class of strain functions has been restricted to particular solutions of the law \eqref{eq:approx_rel_strain_rate}.
Following the Flory-Rehner split once again \cite{flory_statistical_1943} and defining the total free energy of mixing and deformation as 
\begin{align}
    \label{eq:E_poly_b_plus}
    E_{{\rm PB}^+} &= E_{\rm PB} + \Tilde E^{\rm lock}_\Omega,
\end{align} 
we define the Rayleighian as 
\begin{align}
    \label{eq:R_poly_b_plus}
    \mathcal R_{{\rm PB}^+} &= \dot E_{{\rm PB}^+} + \Psi + \mathcal C,
\end{align}
which we refer to as ``Polymerizing-Model B$^+$,'' accounting for both gelation and subsequent topological locking of co-located, crosslinking gels, within a computationally tractable, single laboratory-frame description (see Table~\ref{tab:polyb_plus}).
As in the exact theory, integrating \eqref{eq:dot_tilde_E_rel} by parts yields the gel force-balance in bulk and surface
\begin{align}
    \label{eq:R_pb_plus_gel_force_balance_bulk}
    0 = \frac{\delta \mathcal R_{{\rm PB}^+}}{\delta v_i^{\rm g}}\bigg\lvert_\Omega &= F_i^{\rm g} - \nabla \cdot \Tilde \tau_i^{\rm lock},\\
    \label{eq:R_pb_plus_gel_force_balance_surf}
    \begin{split}
        0 = \frac{\delta \mathcal R_{{\rm PB}^+}}{\delta v_i^{\rm g}}\bigg\lvert_\Gamma &= (\hat F_i^{\rm g} + \Tilde \tau_i^{\rm lock} + \lambda_i^{\rm g}\phi_i^{\rm g}I)n \\
        &+ (\zeta_i^{\rm cg}\phi_i^{\rm g}v_i^{\rm g})_\parallel,
    \end{split}
\end{align}
which is simply the correction of PolyB's velocity force-balance at bulk \eqref{eq:R_var_gel_v} and surface \eqref{eq:lambda_i_gel_surf} by additional stresses introduced by topological locking, re-using the force densities $F_i^{\rm g}$, $\hat F_i^{\rm g}$ defined there.
Lastly, 
let us note that, since $\Tilde{\sf m}_{ij}$ is a true second moment by \eqref{eq:tilde_m_ij_moment}, we have the symmetries
\begin{align}
    \Tilde{\sf m}_{ij}^{abcd} &= \Tilde{\sf m}_{ij}^{badc},
\end{align}
reducing the number of unknowns from $d^4$ to $(d^2(d^2+1))/2$, which is preserved by the rate law \eqref{eq:m_ij_tilde_rate}.
The final system, termed Polymerizing-Model B$^+$, is summarized in Table~\ref{tab:polyb_plus}.

\subsection{CIPS IV: Co-moving cells}
\label{sec:cips_4}

In CIPS I-III (Sections~\ref{sec:cips_1}-\ref{sec:cips_3}), we have treated the dynamics of extracellular species, both sol and gel \eqref{eq:solgel_joint_transport}, while assuming that the cells themselves are fixed holes in space.
In other words, as we recall the setup from the introduction, the combined cellular and extracellular configuration is described upon the (fixed) extended domain 
\begin{align}
    \label{eq:omega_tot}
    \Tilde \Omega &= \Omega(t) \cup \Omega^{\rm c}(t) \subseteq \R^d,\quad \Omega^{\rm c}(t) = \bigcup_{a=1}^M \Omega_a(t),
\end{align}
recalling that the subsets $\Omega_a$ represent cells with membrane surfaces $\Gamma_a$.
As we allude to in \eqref{eq:omega_tot}, thus far this assumption of static cell positions has essentially served to restrict the admissible class of velocities (rates) in the Onsager variational principle \eqref{eq:ovp_intro}.
However, it is interesting and practically useful to consider the dynamics of the system when the cells $\Omega_a(t)$ and hence internal boundaries $\Gamma_a(t)$ are allowed to move. 
In principle, and as we show below, the motion of the boundaries is simply once again deduced from force-balance, now relaxing the admissible rates to allow for cell motions. 
In fact, such motions are a key developmental phase of the biological benchmark organism we consider here; \textit{Volvox}'s body, and hence its extracellular structures, undergoes an enormous dilation (swelling) by a radial factor of $\sim 4$ during its \textit{expansion} phase, when the structures of interest have been largely formed but now undergo massive deformation (Fig.~\ref{fig:volvox_outro}A-B).
More generally, phase separation can drive continued solvent uptake or swelling into polymerized ECM species, radically changing the cellular configuration.
Conversely, cell surfaces, as mentioned in the introduction, can exhibit wetting phenomena that strongly alter the course of phase separation; hence, their motions are not negligible from the perspective of pattern formation.

The motions of cells are naturally captured within this phase-field representation by an indicator function $\phi^{\rm c}$ representing all cells at once as 
\begin{align}
    \label{eq:cell_indicator}
    \phi^{\rm c} &:= \sum_{a=1}^M \mathds{1}_a,\quad \mathds{1}_a(t, x) = \begin{cases}
    1 & x \in \Omega_a\\
    0 & \text{otherwise}.
    \end{cases}
\end{align}
General cell motions under considerations of cytoplasmic or bulk viscosity and membrane energy \cite{zhong-can_instability_1987} are of interest.
However, to simplify the theory, we shall restrict to the finite-dimensional subspace of rigid motions 
\begin{align}
    \label{eq:rigid_cell_velocity}
    v^{\rm c}(t, x) &= \sum_{a=1}^M v_a^{\rm c}(t)\mathds{1}_a(t, x),
\end{align}
with imposed zero angular velocity, $\omega_a^{\rm c} = 0$.
This assumption happens to coincide well with \textit{Volvox} development: its somatic cells remain roughly spherical (and relative to ECM dilation, constant-volume \cite{von_der_heyde_spatiotemporal_2025}) throughout expansion, Fig.~\ref{fig:volvox_outro}A.
More generally, the assumption of rigid motions may be sufficient to capture the essential dynamics of a bulk-swelling ECM which is far softer than the cells themselves.
We shall assume throughout spherical symmetry of the cell body $\Omega_a$ and isotropy of secretion and wetting.

Within the inertialess regime we consider here, the forces driving cell motions are the incompressibility constraints and tangential drag against extracellular species.
The latter is already captured by the surface dissipation potentials, e.g. \eqref{eq:Psi_g_bulk}.
We shall now develop the extensions of PolyB \eqref{eq:R_polyb} and PolyB$^+$ \eqref{eq:R_poly_b_plus} through imposition of the Onsager variational principle with the relaxed class of rates allowing for cell motions.
This may be considered as a ``sharp-interface'' formulation in which cell boundaries are indeed genuine moving $(d-1)$-dimensional surfaces within the bulk.
In the later section on numerical treatment, we shall in fact pose and implement what is arguably the more natural representation of cells within the phase-field system, which is to use a diffuse-domain approximation \cite{li_solving_2009}, which was originally developed for coupled cellular-extracellular dynamics \cite{kockelkoren_computational_2003}.

\paragraph*{Sharp-interface formulation.}
In the following, we now define the extracellular fields $\phi_i(t, x), v_i^{\rm s}(t, x)$, etc. on the moving domain $\Omega(t)$, whose boundary $\Gamma(t)$, decomposing as earlier \eqref{eq:omega_tot} into individual cell boundaries 
\begin{align}
    \label{eq:boundary_decomp}
    \Gamma(t) &= \bigcup_{a=1}^M \Gamma_a(t),
\end{align} 
moves with normal (rigid) cell velocity $v_a^{\rm c} \cdot n$.
This motion can be interpreted as a \textit{distributional} transport equation (Appendix~\eqref{eq:cell_adv_dist_appendix}) for the cell phase on the total domain $\Tilde \Omega$ as
\begin{align}
    \label{eq:cell_adv_dist}
    \frac{\partial \phi^{\rm c}}{\partial t} + \nabla \cdot (v^{\rm c}\phi^{\rm c}) &= 0\quad \text{on } \Tilde \Omega;
\end{align}
in the below sharp-interface formulation, we require only knowledge of the boundary normal velocity, and hence will not explicitly solve \eqref{eq:cell_adv_dist}.
However, we will take the diffuse-interface regularization of \eqref{eq:cell_adv_dist} in the numerical section, and hence this section can be considered a sharp-interface limit.

\paragraph*{Sharp-interface formulation, PolyB.}
Let us first adapt PolyB, i.e. the sol-gel system without topological locking effects.
The free energy \eqref{eq:E_PolyB} in this moving-domain setting becomes 
\begin{align}
    \label{eq:E_polyb_t}
    E_{{\rm PB}(t)} &= E^{\rm mix}_{\Omega(t), \Gamma(t)} + \sum_{i=1}^N E_{i,\Omega(t)}^{\rm el},
\end{align}
with $E^{\rm mix}$ as defined in \eqref{eq:E_mix} and $E_i^{\rm el}$ the strain energy of the $i$th gel \eqref{eq:E_bulk_el_i}, with moving domains now made explicit in both.
The free energy rate acquires two moving-domain transport contributions, one in the bulk and one at the surface,
\begin{align}
    \label{eq:E_dot_mix_t}
    &\frac{d}{dt}E_{\Omega(t),\Gamma(t)}^{\rm mix} = \evalbelow{\dot E^{\rm mix}_{\Omega, \Gamma}}{\Omega = \Omega(t)} \\
    \label{eq:E_dot_bulk_transport}
    &\quad + \int_{\Gamma(t)} \bigg(g^{\rm mix} + \sum_{i=1}^N \frac{\kappa_i}{2}|\nabla \phi_i|^2\bigg)v^{\rm c}\cdot n\, d\Gamma\\
    \label{eq:E_dot_surf_transport}
    &\quad + \int_{\Gamma(t)}(2H \hat g + \nabla \hat g \cdot n)v^{\rm c} \cdot n\,d\Gamma,
\end{align}
with $\dot E^{\rm mix}_{\Omega, \Gamma}$ the static-domain contribution as previously derived \eqref{eq:E_dot_mix}, $g^{\rm mix}$ the bulk free energy density of mixing \eqref{eq:g_bulk_gel}, and $\hat g$ the surface free energy density \eqref{eq:g_surf}.
The first is the Reynolds transport contribution of the bulk free energy, while the second \eqref{eq:E_dot_surf_transport} arises from the moving surface by an application of the surface transport theorem (see the identities leading to Appendix~\eqref{eq:surf_transport_appendix} onward) to the surface free energy density $\hat g$.
(As a note, $\nabla \hat g \cdot n$ is well-defined since we recall that $\hat g$ is simply a linear function of the phase-fields $\phi_i$, and in fact the value is a constant given by the contact-angle condition \eqref{eq:wet_bc_sol}.
Since furthermore $v_a^{\rm c}$ is a constant on each boundary $\Gamma_a$, the final contribution in \eqref{eq:E_dot_surf_transport} in fact vanishes, although we shall leave it in the general form there.)

Next we consider the stress-power term in the rate of \eqref{eq:E_polyb_t}. 
Recalling the moment-representation of the strain energy \eqref{eq:E_el_i_moment}, letting $\rho_i = \frac12(\tr{\sf m}_i - d\vartheta_i - 2\ell_i)$, we have the Reynolds transport
\begin{align}
    \label{eq:E_dot_el_t}
    \frac{d}{dt}E^{\rm el}_{i,\Omega(t)} &= \int_{\Omega(t)}\frac{\partial \rho_i}{\partial t}\, dx + \int_{\Gamma(t)}\rho_i v^{\rm c} \cdot n\,d\Gamma.
\end{align}
Applying the divergence theorem to the transport contributions of the corresponding rate laws \eqref{eq:moment_i_rate}, \eqref{eq:gel_shear_transport}, \eqref{eq:ell_i_rate} by parts, we find that the total surface contribution in \eqref{eq:E_dot_el_t} reads 
\begin{align}
    \int_{\Gamma(t)} \rho_i(v^{\rm c} - v_i^{\rm g}) \cdot n\, d\Gamma = 0,
\end{align}
which vanishes by the gel-cell non-crossing condition in the moving-cell case, enforced analogously to \eqref{eq:R_tot_surf_var_lam} by suitably adapted constraint potentials introduced in a moment.
Hence,
\begin{align}
    \label{eq:E_dot_el_tot_t}
    \frac{d}{dt}E^{\rm el}_{i,\Omega(t)} &= \evalbelow{\dot E^{\rm el}_{i,\Omega}}{\Omega = \Omega(t)}.
\end{align}
(Note that the same reduction does not apply immediately to the moving-domain mixing rate \eqref{eq:E_dot_mix_t}, as unlike the strain energy \eqref{eq:E_el_i_moment}, the free energy density of mixing is not in general a linear function of the state variables, and moreover contains flux contributions from the sol velocities $v_i^{\rm s}$.)

The moving-domain contributions are therefore explicitly collected from \eqref{eq:E_dot_mix_t}-\eqref{eq:E_dot_surf_transport} as, specializing to rigid cell motions as imposed in $v_a^{\rm c}$ \eqref{eq:rigid_cell_velocity}, 
\begin{align}
    \label{eq:E_pb_t_dot}
    \begin{split}
        &\frac{d}{dt}E_{{\rm PB}(t)} = \dot E_{\rm PB}\Big\lvert_{\Omega=\Omega(t), \Gamma=\Gamma(t)} \\
        &\qquad+ \sum_{a=1}^M \int_{\Gamma_a(t)}f^{\rm c}(v_a^{\rm c}\cdot n)d\Gamma,
    \end{split}\\
    \label{eq:f_c}
    &f^{\rm c} := g^{\rm mix} + \sum_{i=1}^N \frac{\kappa_i}{2}|\nabla \phi_i|^2 + 2H\hat g + \nabla \hat g\cdot n,
\end{align}
where we have defined the force-like density $f^{\rm c}$ for later convenience.

Next, we adapt the constraint potentials of sol and gel \eqref{eq:constr_pot_polyb} species for the moving cell boundaries as
\begin{align}
    \label{eq:constr_pot_t}
    \mathcal C_{t} &:= \mathcal C_{\Omega(t)} + \mathcal C^{\rm s}_{\Gamma(t)} + \mathcal C^{\rm g}_{\Gamma(t)}\\
    \label{eq:constr_pot_omega_t}
    \mathcal C_{\Omega(t)} &= \sum_{i=1}^N \int_{\Omega(t)}p\frac{\partial \phi_i}{\partial t}\,dx\\
    \label{eq:constr_pot_s_t}
    \mathcal C^{\rm s}_{\Gamma(t)} &= \sum_{i=1}^N\int_{\Gamma(t)} \lambda_i^{\rm s}(\phi_i^{\rm s}(v_i^{\rm s} - v^{\rm c})\cdot n + \nu_iq_i)\,d\Gamma\\
    \label{eq:constr_pot_g_t}
    \mathcal C^{\rm g}_{\Gamma(t)} &= \sum_{i=1}^N\int_{\Gamma(t)} \lambda_i^{\rm g}\phi_i^{\rm g}(v_i^{\rm g} - v^{\rm c}) \cdot n\,d\Gamma.
\end{align}
Lastly, we adapt the dissipation potential \eqref{eq:Psi_polyb}; the bulk contributions are unchanged, 
\begin{align}
    \label{eq:psi_polyb_t}
    \Psi_{t} &:= (\Psi^{\rm s} + \Psi_\Omega^{\rm g})\Big\lvert_{\Omega = \Omega(t)} + \Psi^{\rm g}_{\Gamma(t)}
\end{align}
with $\Psi^{\rm s}$ as defined in \eqref{eq:Psi_s} and $\Psi_\Omega^{\rm g}$ as in \eqref{eq:Psi_g_bulk}, and the surface slip dissipation now accounting for cell motion,
\begin{align}
    \label{eq:Psi_g_surf_t}
    \Psi^{\rm g}_{\Gamma(t)} &:= \sum_{i=1}^N\int_{\Gamma(t)} \frac{\zeta_i^{\rm cg}}{2}\phi_i^{\rm g}|v_i^{\rm g} - v^{\rm c}|_\parallel^2\,d\Gamma.
\end{align}
Lastly, the Rayleighian is
\begin{align}
    \label{eq:rayleighian_polyb_t}
    \mathcal R_{{\rm PB}(t)} &= \frac{d}{dt}E_{{\rm PB}(t)} + \Psi_t + \mathcal C_t.
\end{align}
The bulk sol and gel force-balances for $v_i^{\rm s}$ \eqref{eq:R_var_sol_v} and $v_i^{\rm g}$ \eqref{eq:R_var_gel_v} remain unchanged, and the surface variations are the only modifications to PolyB. 

We now impose the Onsager variational principle in the moving-domain formulation as follows.
First, varying with respect to pressure yields the rate-form incompressibility, now on the moving domain
\begin{align}
    \label{eq:bulk_incomp_t}
    0 &= \frac{\delta \mathcal R_{\rm PB(t)}}{\delta p} = -\sum_{i=1}^N \nabla \cdot (J_i^{\rm s} + J_i^{\rm g})\ \text{ on } \Omega(t).
\end{align}
Next, varying with respect to the Lagrange multipliers $\lambda_i^{\rm s}, \lambda_i^{\rm g}$ as in \eqref{eq:R_tot_surf_var_lam} yields 
\begin{equation}
    \label{eq:R_tot_surf_var_lam_t}
    \begin{rcases}
        0 = \frac{\delta \mathcal R_{{\rm PB}(t)}}{\delta \lambda_i^{\rm s}} = \phi_i^{\rm s}(v_i^{\rm s} - v^{\rm c}) \cdot n + \nu_iq_i \\
        0 = \frac{\delta \mathcal R_{{\rm PB}(t)}}{\delta \lambda_i^{\rm g}} = \phi_i^{\rm g}(v_i^{\rm g} - v^{\rm c}) \cdot n
    \end{rcases} \quad \text{on } \Gamma(t).
\end{equation}
Summing these over $\{s, g\}$ for each $i$ yields the flux condition for the total phase-field $\phi_i$ as 
\begin{align}
    \label{eq:phi_i_flux_sg_t}
    (J_i - \phi_i v^{\rm c})\cdot n &= -\nu_iq_i \quad \text{ on } \Gamma(t),
\end{align}
and summing this furthermore over all $i$ yields 
\begin{align}
    \bigg(\sum_{i=1}^N J_i - v^{\rm c}\bigg) \cdot n &= -\sum_{i=1}^N\nu_iq_i \quad \text{ on } \Gamma(t).
\end{align}
Note that satisfiability of the bulk incompressibility condition \eqref{eq:bulk_incomp_t} requires the integral of the right-hand side to vanish, which we shall achieve with the stronger pointwise imposition
\begin{align}
    \label{eq:sum_null_cell_flux}
    \sum_{i=1}^N \nu_i q_i(t, x) = 0\quad \forall x \in \Gamma_a(t).
\end{align}
(We note that condition \eqref{eq:sum_null_cell_flux} still allows for cell-to-cell variations of the fluxes $q_i$, e.g. heterogeneity of monomer secretion rates.)

Second, we impose the same equilibrium boundary condition for the surface chemical potential $\mu_i^\Gamma$ \eqref{eq:wet_bc_sol} and similarly $\partial \hat g/\partial c_i^{\rm x} = 0$ \eqref{eq:g_surf_c_i_x}, now on the moving domain $\Gamma(t)$.
Surface variations in sol velocity yield the same force-balance $0 = \frac{\delta \mathcal R_{\rm PB}}{\delta v_i^{\rm s}}\big\lvert_\Gamma$ as before \eqref{eq:lambda_i_sol_surf} for the sol multiplier $\lambda_i^{\rm s}$, while the surface force-balance for gel reads
\begin{align}
    \label{eq:lambda_i_gel_surf_t}
    \begin{split}
        0 &= \frac{\delta \mathcal R_{{\rm PB}(t)}}{\delta v_i^{\rm g}}\bigg\lvert_\Gamma \\
        &= (\hat F_i^{\rm g} + \lambda_i^{\rm g}\phi_i^{\rm g}I)n + \zeta_i^{\rm cg}\phi_i^{\rm g}(v_i^{\rm g} - v^{\rm c})_\parallel,
    \end{split}
\end{align}
again using the force density $\hat F_i^{\rm g}$ defined in \eqref{eq:lambda_i_gel_surf}.
Third, in accordance with the sol and gel surface conditions \eqref{eq:R_tot_surf_var_lam_t}, we have consistent boundary conditions on the various other elements of the state space.
First, the laws for shear modulus \eqref{eq:gel_shear_transport}, strain moment \eqref{eq:moment_i_rate}, and volumetric moment \eqref{eq:ell_i_rate} are given zero relative flux, 
\begin{align}
    \label{eq:gel_quantities_flux_t}
    \begin{split}
        0 &= \vartheta_i (v_i^{\rm g} - v^{\rm c}) \cdot n \\
        &= {\sf m}_i^{ab} (v_i^{\rm g} - v^{\rm c}) \cdot n \\
        &= \ell_i (v_i^{\rm g} - v^{\rm c}) \cdot n\quad \text{ on } \Gamma(t).        
    \end{split}
\end{align}
Analogously to \eqref{eq:c_ix_flux_sg} the crosslinking site transport \eqref{eq:c_ix_sol_gel} is closed with the flux condition 
\begin{align}
    \label{eq:c_ix_flux_sg_t}
    c_i^{\rm xs}(v_i^{\rm s} - v^{\rm c}) \cdot n &= -f_iq_i\ \text{ on } \Gamma(t),
\end{align}
as is the $u$-flux as in \eqref{eq:u_i_flux_sg_condition},
\begin{align}
    \label{eq:u_i_flux_sg_condition_t}
    (J_i^u - u_iv^{\rm c})\cdot n &= f_iq_i(z^{f_i-1} - z)\ \text{ on } \Gamma(t),
\end{align}
or in other words, using gel non-crossing \eqref{eq:R_tot_surf_var_lam_t} as in \eqref{eq:u_i_flux_sg_condition_2},
\begin{align}
    \label{eq:u_i_flux_sg_condition_t_2}
    (u_i - zc_i^{\rm xg})(v_i^{\rm s} - v^{\rm c})\cdot n &= f_iq_i(z^{f_i-1} - z)\text{ on } \Gamma(t),
\end{align}
which closes the boundary conditions for extracellular species under cell motion.
Lastly, the rigid motions $v_a^{\rm c}$ themselves are given by the finite-dimensional force-balances, for each cell $a$,
\begin{align}
    \label{eq:rigid_cell_fb}
    0 &= \frac{\partial \mathcal R_{{\rm PB}(t)}}{\partial v_a^{\rm c}} =\int_{\Gamma_a(t)}\!\big[(f^{\rm c} - \lambda^{\rm c})n - \psi_a^{\rm c}\big]d\Gamma,\\
    \label{eq:lambda_c}
    \lambda^{\rm c} &:= \!\sum_{i=1}^N(\lambda_i^{\rm s}\phi_i^{\rm s} + \lambda_i^{\rm g}\phi_i^{\rm g})\\
    \label{eq:psi_a_c}
    \psi_a^{\rm c} &= \sum_{i=1}^N\zeta_i^{\rm cg}\phi_i^{\rm g}(v_i^{\rm g} - v_a^{\rm c})_\parallel
\end{align}
where we have defined the constraint force-like density $\lambda^{\rm c}$, which balances against $f^{\rm c}$ as defined earlier in \eqref{eq:f_c}.
Note that \eqref{eq:rigid_cell_fb}-\eqref{eq:psi_a_c} can be written as the linear equation (to be jointly solved with Lagrange multipliers and extracellular velocities)
\begin{align}
    \label{eq:rigid_cell_fb_2}
    \begin{split}
        T_a v_a^{\rm c} &= b_a,\quad T_a = \int_{\Gamma_a(t)}\zeta_a(I-n\otimes n)d\Gamma,\\
        \zeta_a &= \sum_{i=1}^N\zeta_i^{\rm cg}\phi_i^{\rm g}\\
        b_a &= \int_{\Gamma_a(t)}\big[\sum_{i=1}^N\zeta_i^{\rm cg}\phi_i^{\rm g}(v_i^{\rm g})_\parallel-(f^{\rm c} - \lambda^{\rm c})n\big]d\Gamma.
    \end{split}
\end{align}
Hence, while \eqref{eq:rigid_cell_fb}-\eqref{eq:psi_a_c} only includes the tangential velocity $(v_a^{\rm c})_\parallel$, the operator is nevertheless $T_a \succ 0$ positive-definite as long as drag is nonzero, $\zeta_a > 0$, since $\Gamma_a$ is a closed surface enclosing nonzero volume and hence cannot have $|e \cdot n|=1$ almost everywhere.
The resulting system, adapting PolyB (originally Table~\ref{tab:polyb}) to account for moving cells $\Omega_a$, is summarized in the composite Table~\ref{tab:moving_polyb}, called ``Moving-PolyB.''

\paragraph*{Sharp-interface formulation, PolyB$^+$.}
We now analogously extend Moving-PolyB to account for stresses generated by topological locking between gels, as in PolyB$^+$ (see Table~\ref{tab:polyb_plus}).
Under the assumption of rigid cell motion \eqref{eq:rigid_cell_velocity} as before, we define 
\begin{align}
    \label{eq:E_pb_t_plus}
    E_{{\rm PB}^+(t)} &= E_{{\rm PB}(t)} + \Tilde E_{\Omega(t)}^{\rm lock},
\end{align}
with $E_{{\rm PB}(t)}$ as defined in the last part~\eqref{eq:E_polyb_t} and $\Tilde E_{\Omega}^{\rm lock}$ the relative strain energy as defined previously \eqref{eq:tilde_E_rel}.
Recalling the latter's representation as a moment of \textit{approximate} strain \eqref{eq:Tilde_E_ij_m}, the analogous identity to \eqref{eq:E_dot_el_t} holds with $\rho_{ij} = \frac12(\Tilde{\sf m}_{ij}^{aacc} - d\vartheta_{ij} - 2\Tilde\ell_{ij})$, and hence, applying the non-crossing conditions \eqref{eq:R_tot_surf_var_lam_t}, we have 
\begin{align}
    \frac{d}{dt}\Tilde E_{\Omega(t)}^{\rm lock} &= \evalbelow{\dot{\Tilde E}_\Omega^{\rm lock}}{\Omega = \Omega(t)}.
\end{align}
Then the Rayleighian is, as earlier \eqref{eq:rayleighian_polyb_t},
\begin{align}
    \label{eq:rayleighian_polyb_plus_t}
    \mathcal R_{{\rm PB}^+(t)} &= \frac{d}{dt}E_{{\rm PB}^+(t)} + \Psi_t + \mathcal C_t,
\end{align}
with $\Psi_t, \mathcal C_t$ as previously defined \eqref{eq:psi_polyb_t}, \eqref{eq:constr_pot_t}.
The augmentation of Moving-PolyB to Moving-PolyB$^+$ therefore occurs identically as in Table~\ref{tab:polyb_plus}.

In short, the bulk sol and gel force-balances for $v_i^{\rm s}$ \eqref{eq:R_var_sol_v} and $v_i^{\rm g}$ \eqref{eq:R_pb_plus_gel_force_balance_bulk} are unchanged from before (note the latter is different from Moving-PolyB, \eqref{eq:R_var_gel_v}).
Everything else is also unchanged from Moving-PolyB, with the exception of the gel force-balance at the surface, which now reads 
\begin{align}
    \label{eq:R_pb_plus_gel_force_balance_surf_t}
    \begin{split}
        0 &= \frac{\delta \mathcal R_{{\rm PB}^+(t)}}{\delta v_i^{\rm g}}\bigg\lvert_{\Gamma(t)} \\
        &= (\hat F_i^{\rm g} + \Tilde \tau_i^{\rm lock} + \lambda_i^{\rm g}\phi_i^{\rm g}I)n + \zeta_i^{\rm cg}\phi_i^{\rm g}(v_i^{\rm g} - v^{\rm c})_\parallel,
    \end{split}
\end{align}
accounting for gel-cell drag.
Comparing to \eqref{eq:lambda_i_gel_surf_t}, we obtain the stress correction $\Tilde \tau_i^{\rm lock}$ arising from topological locking as derived earlier \eqref{eq:tau_ij_lock_tilde}.
Finally, the augmented state space is endowed with boundary conditions implied by the gel non-crossing condition \eqref{eq:R_tot_surf_var_lam_t}, for the locking modulus \eqref{eq:vartheta_ij_rate} (analogously to \eqref{eq:vartheta_ij_flux}), relative strain moment \eqref{eq:m_ij_tilde_rate}, and relative volumetric moment \eqref{eq:tilde_ell_ij_rate},
\begin{align}
    \label{eq:locking_fluxes_t}
    \begin{split}
        0&= \vartheta_{ij}(v_i^{\rm g}-v^{\rm c})\cdot n \\
        &= \Tilde{\sf m}_{ij}^{abcd}(v_i^{\rm g} - v^{\rm c}) \cdot n \\
        & = \Tilde \ell_{ij}(v_i^{\rm g} - v^{\rm c}) \cdot n  \quad \forall j\quad \text{ on }\Gamma(t).
    \end{split}
\end{align}
The resulting system is summarized by the ``$+$'' augmenting panels in Table~\ref{tab:moving_polyb}.

\begin{table}
    \caption{\label{tab:moving_polyb}%
    Polymerizing-Model B with rigidly moving cells, capturing the dynamics of extracellular sol and gel species $\phi_i^{\rm s}, \phi_i^{\rm g}$ originally described by PolyB (Table~\ref{tab:polyb}), now with cellular domains which move by drag force-balance against the extracellular environment.
    The system is posed on a fixed total domain, $\Tilde \Omega$, dynamically subdivided into a multiply-connected extracellular domain $\Omega(t)$ bounded by cell surfaces $\Gamma_a(t)$.
    As in prior derivations, both the dynamics of extracellular species and motion of the boundaries are deduced by application of the Onsager variational principle.
    Extensions to non-rigid cell motions are discussed at the end.
    Many equations of PolyB (Table~\ref{tab:polyb}) and PolyB$^+$ (Table~\ref{tab:polyb_plus}) remain unchanged, but boundary conditions change significantly, so we re-state the system here in its entirety for clarity.
    The first panel refers to the quasistatically solved quantities of Moving-PolyB; the second, denoted by ``$+$'', refers to fields whose governing equations are replaced by the introduction of topological locking stresses (CIPS III).
    Similarly, the third (and corresponding ``$+$'') refers to the dynamic quantities of Moving-PolyB.
    This system is stated as a reference; in numerical simulations, we use the diffuse-domain method (Table~\ref{tab:moving_polyb_eps}).
    }
    \begin{ruledtabular}
    \begin{tabular}{cccll}
    & On $\Omega(t)$ & On $\Gamma(t)$ & Name & Field \\ \noalign{\vspace{1pt}} \hline \noalign{\vspace{2pt}}
    \multirow{6}{*}{\rotatebox{90}{Static}}
    & \eqref{eq:R_var_sol_v}, \eqref{eq:R_var_gel_v}
      & \eqref{eq:lambda_i_sol_surf}, \eqref{eq:lambda_i_gel_surf_t}
      & Pressure
      & $p$ \\
    & \textemdash
      & \eqref{eq:R_tot_surf_var_lam_t}, \eqref{eq:rigid_cell_fb_2}
      & Cell velocities
      & $v_a^{\rm c}$ \\
    & \eqref{eq:incompressibility_sg}, \eqref{eq:R_var_sol_v}
      & \eqref{eq:R_tot_surf_var_lam_t}
      & Sol velocities
      & $v_i^{\rm s}$ \\
    & \eqref{eq:incompressibility_sg}, \eqref{eq:R_var_gel_v}
      & \eqref{eq:R_tot_surf_var_lam_t}, \eqref{eq:lambda_i_gel_surf_t}
      & Gel velocities
      & $v_i^{\rm g}$ \\
    & \textemdash
      & \eqref{eq:lambda_i_sol_surf}
      & Cell-sol multipliers
      & $\lambda_i^{\rm s}$ \\
    & \textemdash
      & \eqref{eq:lambda_i_gel_surf_t}
      & Cell-gel multipliers
      & $\lambda_i^{\rm g}$ \\
    \noalign{\vspace{1pt}} \hline \noalign{\vspace{2pt}}
    \multirow{3}{*}{\rotatebox{90}{$+$}}
    & \eqref{eq:R_var_sol_v}, \eqref{eq:R_pb_plus_gel_force_balance_bulk}
      & \eqref{eq:lambda_i_sol_surf}, \eqref{eq:R_pb_plus_gel_force_balance_surf_t}
      & Pressure
      & $p$ \\
    & \eqref{eq:incompressibility_sg}, \eqref{eq:R_pb_plus_gel_force_balance_bulk}
      & \eqref{eq:R_tot_surf_var_lam_t}, \eqref{eq:R_pb_plus_gel_force_balance_surf_t}
      & Gel velocities
      & $v_i^{\rm g}$ \\
    & \textemdash
      & \eqref{eq:R_pb_plus_gel_force_balance_surf_t}
      & Cell-gel multipliers
      & $\lambda_i^{\rm g}$ \\
    \noalign{\vspace{1pt}} \hline \noalign{\vspace{2pt}}
    \multirow{6}{*}{\rotatebox{90}{Dynamic}}
    & \eqref{eq:solgel_joint_transport}
      & \eqref{eq:wet_bc_sol}, \eqref{eq:phi_i_flux_sg_t}
      & ECM phase-fields
      & $\phi_i$ \\
    & \eqref{eq:c_ix_sol_gel}
      & \eqref{eq:c_ix_flux_sg_t}
      & Functional sites
      & $c_i^{\rm x}$ \\
    & \eqref{eq:u_i_dynamics}, \eqref{eq:dirichlet_z_u_i}
      & \eqref{eq:u_i_flux_sg_condition_t_2}
      & Generating function
      & $u_i$ \\
    & \eqref{eq:gel_shear_transport}
      & \eqref{eq:gel_quantities_flux_t}
      & Shear modulus 
      & $\vartheta_i$\\
    & \eqref{eq:moment_i_rate}
      & \eqref{eq:gel_quantities_flux_t}
      & Strain moment 
      & ${\sf m}_i$\\
    & \eqref{eq:ell_i_rate}
      & \eqref{eq:gel_quantities_flux_t}
      & Volumetric moment
      & $\ell_i$\\
    \noalign{\vspace{1pt}} \hline \noalign{\vspace{2pt}}
    \multirow{3}{*}{\rotatebox{90}{$+$}}
     & \eqref{eq:vartheta_ij_rate}
      & \eqref{eq:locking_fluxes_t} 
      & Locking modulus
      & $\vartheta_{ij}$ \\
    & \eqref{eq:m_ij_tilde_rate}
      & \eqref{eq:locking_fluxes_t}
      & Rel. strain moment
      & $\Tilde{\sf m}_{ij}$ \\
    & \eqref{eq:tilde_ell_ij_rate}
      & \eqref{eq:locking_fluxes_t}
      & Rel. vol. moment
      & $\Tilde \ell_{ij}$ \\
    \end{tabular}
    \end{ruledtabular}
\end{table}

\section{Numerical analysis of Polymerizing-Model B}
\label{sec:numerics}

We now proceed to a numerical treatment of Polymerizing-Model B(+), by first taking a diffuse-domain regularization of the sharp-interface problem described in the last section, and subsequently by discretizing the Onsager variational principle \eqref{eq:ovp_intro}.

\subsection{Diffuse-domain approximation}

In the preceding section, we gave a sharp-interface formulation of Polymerizing-Model B(+) in which (rigid) cell motion is allowed, with velocities determined by drag against extracellular species.
The direct numerical implementation of this moving-boundary problem can be accomplished with a number of well-developed approaches from the fluid-structure interaction literature, from directly re-meshing, to immersed-boundary methods \cite{peskin_immersed_2002}, arbitrary Lagrangian-Eulerian methods \cite{hirt_arbitrary_1974}, or the level-set method \cite{osher_level_2001}.
Here, we shall adopt the phase-field approach to representing cells which is most closely related to the latter, in which the sharp-interface form \eqref{eq:cell_adv_dist} is regularized to an $\varepsilon$-diffuse interface, known as the diffuse-domain method \cite{kockelkoren_computational_2003,ratz_pdes_2006,li_solving_2009}.
In \cite{kockelkoren_computational_2003}, this was developed precisely to treat coupled intra- and extracellular dynamics.
We shall once again deduce the governing dynamics by application of the Onsager variational principle, such that the resulting dynamics exactly satisfy respective force-balance laws and hence unconditional energy descent \eqref{eq:h_thm_intro}.
Accordingly, we may view the diffuse-domain formulation as another instance of Doi's approximation principle \cite{doi_onsager_2015}, in which the approximating state space is not (as is classical) of reduced dimension but rather of increased regularity.
Lastly, a computational benefit of the approach is that all fields are now defined and solved upon a fixed Eulerian domain (mesh).

We now review and develop the diffuse-domain approximation (see e.g. \cite{li_solving_2009}) of the sharp-interface formulation of Moving-PolyB(+) (Table~\ref{tab:moving_polyb}).
This method replaces the sharp cell boundaries $\Gamma_a$ of the extracellular domain $\Omega$, which we represented earlier using the indicator function $\phi^{\rm c}$ \eqref{eq:cell_indicator}, with a regularized phase-field $\phi_\varepsilon^{\rm c}$.
In effect, the resulting initial-boundary-value problem for $\Gamma(t)$ becomes an initial value problem on the fixed total domain $\Tilde \Omega$.
Following standard approaches \cite{li_solving_2009,lervag_analysis_2015}, we determine the $a$th cell's initial profile by 
\begin{align}
    \label{eq:single_cell_phase}
    \phi_{\varepsilon,a}^{\rm c}(0, x) &= \frac12\bigg(1-\tanh\frac{3r_a(x)}{\varepsilon}\bigg) = \frac{1}{1 + e^{\frac{6r_a(x)}{\varepsilon}}},
\end{align}
with $r_a$ the signed distance function to the $a$th initial cell boundary $\Gamma_a(0)$, 
\begin{align}
    \label{eq:b_dist_func}
    r_a(x) &= \inf_{y \in \Gamma_a(0)}|x - y| \cdot \begin{cases}
        +1 & x \not\in \Omega_a(0) \\
        -1 & x \in \Omega_a(0),
    \end{cases}
    \ x \in \Tilde\Omega
\end{align}
with sign convention reflecting that $\phi_{\varepsilon,a}^{\rm c}$ approximates the indicator function \eqref{eq:cell_indicator} of the cell domain $\Omega_a$.
The interface width is $2\varepsilon$, given by the quartic energy barrier $B$ 
\begin{align}
    \label{eq:diffuse_width}
    |\nabla \phi_{\varepsilon,a}^{\rm c}| &= \frac{1}{\varepsilon}\sqrt{B(\phi_{\varepsilon,a}^{\rm c})},\ B(\phi) = 36\phi^2(1-\phi)^2
\end{align}
(see Appendix~\eqref{eq:cell_phase_double_well}, and compare to the Cahn-Hilliard interface width with logarithmic potential, Appendix~\eqref{eq:eps_int_width_intro}).

In this section and throughout, we shall specialize to rigid cell velocities with zero angular velocity, as in the sharp-interface formulation \eqref{eq:rigid_cell_velocity}.
With this rigid velocity $v_a^{\rm c}(t)$ at time $t$ given (by force-balance, as described shortly), the $a$th cell phase-field is transported as 
\begin{align}
    \label{eq:rigid_cell_ode}
    \dot x_a^{\rm c}(t) &= v_a^{\rm c},\quad \phi_{\varepsilon, a}^{\rm c}(t, x) = \phi_{\varepsilon, a}^{\rm c}(0, x - x_a^{\rm c}(t))
\end{align}
which satisfies
\begin{align}
    \label{eq:diffuse_cell_transport}
    \frac{\partial \phi_{\varepsilon,a}^{\rm c}}{\partial t} + v_a^{\rm c} \cdot \nabla \phi_{\varepsilon,a}^{\rm c} &= 0,\quad \nabla \cdot v_a^{\rm c} = 0,
\end{align}
with the constant $v_a^{\rm c}(t, x) := v_a^{\rm c}(t)$ extended to $\Tilde \Omega$.
Finally, the total cell phase-field is defined as 
\begin{align}
    \label{eq:total_cell_phase}
    \phi_\varepsilon^{\rm c} &= \sum_{a=1}^M \phi_{\varepsilon,a}^{\rm c},\quad \frac{\partial \phi_\varepsilon^{\rm c}}{\partial t} + \sum_{a=1}^M v_a^{\rm c}\cdot \nabla \phi_{\varepsilon, a}^{\rm c} = 0.
\end{align}
The transport of total cell phase \eqref{eq:total_cell_phase} can be expressed consistently with \eqref{eq:diffuse_cell_transport} by defining a barycentric velocity 
\begin{align}
    \label{eq:total_cell_phase_transport}
    \frac{\partial \phi_\varepsilon^{\rm c}}{\partial t} + \nabla \cdot (v^{\rm c} \phi_\varepsilon^{\rm c}) &=0,\quad v^{\rm c}\phi_\varepsilon^{\rm c} = \sum_{a=1}^M v_a^{\rm c}\phi_{\varepsilon, a}^{\rm c}
\end{align}
to establish a correspondence with the sharp-interface form \eqref{eq:cell_adv_dist}, but \eqref{eq:total_cell_phase_transport} does not uniquely determine $v^{\rm c}$ in extracellular regions (as expected, neglecting the exponentially small tails of \eqref{eq:single_cell_phase}) and will not be used in the rest of this section, as we have for rigid motions the exact solution \eqref{eq:rigid_cell_ode}.

With this in hand, letting $\Tilde x \in \Tilde \Omega$ denote fixed coordinates on the total domain to avoid confusion with earlier derivations and $\chi_\varepsilon := (1-\phi_\varepsilon^{\rm c})$ be the approximate indicator function of the extracellular domain $\Omega(t)$, we define the extracellular bulk and cell surface approximate measures, 
\begin{align}
    \label{eq:diffuse_measures}
    dx_\varepsilon &:= \chi_\varepsilon\,d\Tilde x,\quad d\Gamma_\varepsilon := |\nabla \phi_\varepsilon^{\rm c}|\,d\Tilde x,
\end{align}
as is standard in level-set methods \cite{osher_level_2001}, with the latter approximating the surface delta measure, the distributional derivative $\delta_\Gamma = |D\phi^{\rm c}|$.
We shall also approximate the surface normal and gradient as
\begin{align}
    \label{eq:diffuse_normal}
    n_\varepsilon &:= \frac{\nabla \phi_\varepsilon^{\rm c}}{|\nabla \phi_\varepsilon^{\rm c}|},\quad \nabla_\varepsilon := P_\varepsilon\nabla,\quad P_\varepsilon := I - n_\varepsilon \otimes n_\varepsilon,
\end{align}
noting that our sign convention for $n_\varepsilon$, as taken throughout, is consistent with the normal vector pointing \textit{outward} from the extracellular domain \textit{into} cells.
(Similarly, for individual cell-phases \eqref{eq:single_cell_phase}, we shall define $n_{\varepsilon, a}$ and $P_{\varepsilon, a}$.)
We accordingly define the diffuse mean curvature 
\begin{align}
    \label{eq:diffuse_mean_curvature}
    2H_\varepsilon &:= \nabla \cdot n_\varepsilon = \nabla \cdot \bigg(\frac{\nabla \phi_\varepsilon^{\rm c}}{|\nabla \phi_\varepsilon^{\rm c}|}\bigg),
\end{align}
and similarly the single-cell quantities $n_{\varepsilon, a}$ and $H_{\varepsilon,a}$, also consistent with standard level-set methods (see e.g. \S 3, \cite{osher_level_2001}).
These definitions yield the diffuse integration-by-parts identity used heavily throughout this section,
\begin{align}
    \label{eq:diffuse_ibp}
    \begin{split}
        \int_{\Tilde \Omega}(u \cdot \nabla \varphi) dx_\varepsilon =& \int_{\Tilde \Omega} \varphi u \cdot n_\varepsilon d\Gamma_\varepsilon -  \int_{\Tilde\Omega} \varphi (\nabla \cdot u) dx_\varepsilon\\
        +&\int_{\Sigma} \chi_\varepsilon \varphi u \cdot n_\Sigma\, d\Sigma,
    \end{split}
\end{align} 
for a $C^1$ vector field $u$ and a scalar field $\varphi$.
Identity \eqref{eq:diffuse_ibp} similarly holds for individual cell phases, analogously with $dx_{\varepsilon, a}$ and $n_{\varepsilon, a}d\Gamma_{\varepsilon, a}$.
We note the additivity 
\begin{align}
    \label{eq:diffuse_normal_additivity}
    n_\varepsilon\, d\Gamma_\varepsilon = \sum_{a=1}^M n_{\varepsilon, a}\, d\Gamma_{\varepsilon, a}.
\end{align}
However, the surface measure $d\Gamma_\varepsilon$ itself \eqref{eq:diffuse_measures} does not decompose in this sense; this quantifies the approximation error (beyond the diffuse-domain approximation itself) introduced by the summative cell phase-field \eqref{eq:total_cell_phase}, whose level set acquires a distortion
\begin{align}
    \label{eq:diffuse_level_set_distortion}
    \Gamma_\varepsilon(t) = \{x \in \R^d\ |\ \phi_\varepsilon^{\rm c}(t, x) = \frac12\} \approx \Gamma(t)
\end{align}
due to the non-compact exponential tails \eqref{eq:single_cell_phase}.
This distortion subsequently affects the normal \eqref{eq:diffuse_normal} and mean curvature \eqref{eq:diffuse_mean_curvature}, although not the product \eqref{eq:diffuse_normal_additivity}.
The distortion is exponentially small in the separation between cells as follows.
Defining the individual level sets $\Gamma_{\varepsilon, a}(t)$ similarly to \eqref{eq:diffuse_level_set_distortion}, for a distance of separation $\ell$ between cells, the total cell phase-field has distortion
\begin{align}
    \delta = \left|\phi_\varepsilon^{\rm c} - \frac12\right| &\le (M-1)e^{-6\ell/\varepsilon}\quad \text{ on } \Gamma_a(t)
\end{align} 
from \eqref{eq:single_cell_phase}, and hence with maximal slope $3/2\varepsilon$ from \eqref{eq:diffuse_width}, \eqref{eq:single_cell_phase}, the distortion of the level set itself is $O(\varepsilon\delta) = O(\varepsilon e^{-6\ell/\varepsilon})$.
This is dominated at distances $\ell > \varepsilon$ of a few interface widths by the $O(\varepsilon^2)$ error introduced by the diffuse-domain approximation itself \cite{lervag_analysis_2015}.
Finally, consistent with the pattern followed throughout this paper, despite these two approximations introduced by the specified state space \eqref{eq:total_cell_phase} (diffuse-domain representation and level-set distortion of cells), the Onsager variational principle is imposed exactly upon this state space, resulting in a thermodynamically consistent rate law which is to be considered an instance of Doi's approximation principle \cite{doi_onsager_2015}.
Lastly, we leave open for future work rigorous convergence proofs of the $\varepsilon$-diffuse-domain model presented in this section to the sharp-interface Moving-PolyB(+) (Table~\ref{tab:moving_polyb}).
 
Let us now review the generic route to transformation of a sharp-interface $\Omega(t)$ formulation to a diffuse-domain analogue within our setting, which we shall make use of several times below.
Suppose that we have a sharp-interface transport law with bulk source $s$
\begin{align}
    \label{eq:ddm_sharp_example}
    \frac{\partial \varphi}{\partial t} + \nabla \cdot (v\varphi) &= s\quad \text{ on }\Omega(t)
\end{align}
and flux boundary condition $q_a$ at the $a$th moving interface 
\begin{align}
    \label{eq:ddm_sharp_example_bc}
    \varphi(v - v_a^{\rm c})\cdot n_a + q_a &= 0\quad \text{ on } \Gamma_a(t).
\end{align}
In the diffuse-domain approximation, we shall simply pose \eqref{eq:ddm_sharp_example} on the extended domain as 
\begin{align}
    \label{eq:ddm_sharp_example_extended}
    \frac{\partial \varphi}{\partial t} + \nabla \cdot (v\varphi) &= s\quad \text{ on }\Tilde \Omega,
\end{align} 
with $v, s$ also re-defined on $\Tilde\Omega$, and appropriate (typically isolated) boundary conditions on the true boundary $\Sigma$, along with the diffuse-domain equivalent of the sharp-interface boundary condition \eqref{eq:ddm_sharp_example_bc},
\begin{align}
    \label{eq:ddm_diffuse_example_bc}
    \varphi(v - v_a^{\rm c}) \cdot \nabla \phi^{\rm c}_{\varepsilon, a} + q_a|\nabla \phi^{\rm c}_{\varepsilon, a}| &= 0\quad \text{ on } \Tilde \Omega,
\end{align}
where $\phi_{\varepsilon, a}^{\rm c}$ is the cell phase as defined in \eqref{eq:single_cell_phase}, and $\nabla \phi^{\rm c}_{\varepsilon, a} / |\nabla \phi^{\rm c}_{\varepsilon, a}| = n_{\varepsilon, a}$ its normal as in \eqref{eq:diffuse_normal}.
Then, multiplying the extended equation~\eqref{eq:ddm_sharp_example_extended} with the diffuse extracellular indicator $\chi_\varepsilon$ \eqref{eq:diffuse_measures}, we have the equivalent form
\begin{align}
    \label{eq:ddm_diffuse_example_conv}
    \begin{split}
        0&=\chi_\varepsilon\bigg(\frac{\partial \varphi}{\partial t} + \nabla \cdot (v\varphi) - s\bigg)\\
        &=\frac{\partial (\chi_\varepsilon\varphi)}{\partial t} + \nabla \cdot (\chi_\varepsilon\varphi v)+\varphi\frac{D_v}{Dt}\phi_\varepsilon^{\rm c} - \chi_\varepsilon s\ \text{ on } \Tilde \Omega,
    \end{split}
\end{align}
where $D_v/Dt$ is the $v$-material derivative 
\begin{align}
    \frac{D_v}{Dt} &:= \bigg(\frac{\partial}{\partial t} + v \cdot \nabla\bigg).
\end{align}
Lastly, substituting the cell-phase transport law \eqref{eq:total_cell_phase},
\begin{align}
    \frac{D_v}{Dt}\phi_\varepsilon^{\rm c} &= \sum_{a=1}^M (v - v_a^{\rm c}) \cdot \nabla \phi_{\varepsilon, a}^{\rm c}
\end{align}
and the diffuse-domain flux boundary condition \eqref{eq:ddm_diffuse_example_bc}, we have that \eqref{eq:ddm_diffuse_example_conv} becomes the bulk source term
\begin{align}
    \label{eq:ddm_diffuse_example}
    \frac{\partial (\chi_\varepsilon\varphi)}{\partial t} + \nabla \cdot (\chi_\varepsilon\varphi v) &= \chi_\varepsilon s + \sum_{a=1}^M q_a|\nabla \phi_{\varepsilon, a}^{\rm c}| \text{ on } \Tilde \Omega
\end{align}
which is now in a standard DDM form (see e.g. ``BC1,'' \cite{lervag_analysis_2015} or ``Approximation 2,'' \cite{li_solving_2009}).
This form is logically equivalent to \eqref{eq:ddm_sharp_example_extended}, \eqref{eq:ddm_diffuse_example_bc}, due to \eqref{eq:ddm_diffuse_example_conv} and the unbounded support of the phase field \eqref{eq:single_cell_phase}.
However, \eqref{eq:ddm_sharp_example_extended} can be recovered from \eqref{eq:ddm_diffuse_example} only after division by $\chi_\varepsilon$, which is approximately zero on the cellular domains $\Omega^{\rm c}$.
Hence, we shall use the weighted form \eqref{eq:ddm_diffuse_example} exclusively in numerical simulation, as is standard in DDM \cite{li_solving_2009}, which is also a more compact single equation rather than the pair \eqref{eq:ddm_sharp_example_extended}, \eqref{eq:ddm_diffuse_example_bc}.
The convergence of \eqref{eq:ddm_diffuse_example} as $\varepsilon \to 0$ to \eqref{eq:ddm_sharp_example}, \eqref{eq:ddm_sharp_example_bc} in the distributional sense has been studied \cite{li_solving_2009,lervag_analysis_2015} and may offer a route to the sharp-interface limit discussed earlier.

Finally, as noted in the introduction we shall take the total domain $\Tilde \Omega$ to be a closed and bounded $d$-dimensional set (the unit disk or ball in our case) for purposes of numerical analysis, with outer fixed boundary $\Sigma := \partial \Tilde \Omega$ and outward normal $n_\Sigma$.
In the spherical case, this outer boundary $\Sigma$ represents the \textit{embryonic vesicle}, which we shall simply refer to as the ``eggshell,'' of juvenile \textit{Volvox} colonies (an optically invisible feature enveloping daughter colonies, Fig.~\ref{fig:volvox_intro}A).
We shall impose the neutral-contact angle conditions with the eggshell for all mixing species and cell phases 
\begin{align}
    \label{eq:eggshell_contact_angles}
    \begin{split}
        \nabla \phi_i^{\rm s} \cdot n_\Sigma &= \nabla \phi_i^{\rm g} \cdot n_\Sigma = 0\text{ on } \Sigma\\ 
        \nabla \phi_{\varepsilon,a}^{\rm c} \cdot n_\Sigma &= O(\varepsilon^{-1}e^{-6d(\Gamma_a,\Sigma)/\varepsilon}) \approx 0 \text{ on } \Sigma
    \end{split}
\end{align}
which amounts to neglecting the surface free energy, and in particular wetting effects, of the outer boundary $\Sigma$.
The approximate neutral-contact angle of $\phi_{\varepsilon,a}^{\rm c}$ arises from the non-compact tails, estimated from \eqref{eq:diffuse_width} as in Appendix~\eqref{eq:cell_phase_grad_est_appendix}; we shall use zero as its value when integrating by parts in the following.
We note that in fact ECM proteins do exhibit localization at the boundaries of the embryonic vesicle (Fig. 4C, \cite{von_der_heyde_spatiotemporal_2025}), while for our purposes this is a theoretical simplification that can be relaxed by introducing a surface free energy on $\Sigma$.

\paragraph*{Diffuse-domain formulation, Moving-PolyB.}

Analogously to the sharp-interface forms \eqref{eq:E_surf} and \eqref{eq:E_bulk_sg}, the (diffuse-domain) free energy of mixing is 
\begin{align}
    \label{eq:diffuse_E_mixing}
    \begin{split}
        &E^{\rm mix}_\varepsilon =\int_{\Tilde\Omega} \hat g\, d\Gamma_\varepsilon + \int_{\Tilde \Omega}\!\Big(g^{\rm mix} + \sum_{i=1}^N\frac{\kappa_i}{2}|\nabla \phi_i|^2\Big)dx_\varepsilon,
    \end{split}
\end{align}
where we have incorporated the surface \eqref{eq:E_surf} and bulk \eqref{eq:E_bulk_sg} contributions at once, dropping domain subscripts $\Omega(t), \Gamma(t)$ in favor of $\varepsilon$, as all integrals are now defined with respect to the Lebesgue measure $d\Tilde x$ via the domain approximations \eqref{eq:diffuse_measures}.
The free energy densities $\hat g$ \eqref{eq:g_surf} and $g^{\rm mix}$ \eqref{eq:g_bulk_gel} are as previously defined.

Invoking the diffuse integration by parts formula \eqref{eq:diffuse_ibp} and the neutral-contact angle conditions \eqref{eq:eggshell_contact_angles}, we define the diffuse surface chemical potential, analogous to the earlier definition~\eqref{eq:E_tot_s_dot_2},
\begin{align}
    \label{eq:diffuse_surf_potential}
    \mu_{\varepsilon,i}^\Gamma &:= \frac{\partial \hat g}{\partial \phi_i} + \kappa_i \nabla \phi_i \cdot n_\varepsilon,
\end{align}
which is now a bulk field on $\Tilde \Omega$.
Using \eqref{eq:diffuse_surf_potential} and applying the diffuse Reynolds transport (Appendix~\eqref{eq:diffuse_reynolds_total_appendix}) and the surface transport or level-set (Appendix~\eqref{eq:diffuse_surface_transport_appendix_total_2}) identities for the total cell-phase \eqref{eq:total_cell_phase}, we obtain the free energy rate of mixing
\begin{align}
    \label{eq:diffuse_E_dot_mix}
    &\dot E_\varepsilon^{\rm mix} = \sum_{i=1}^N\bigg[\\
    \label{eq:diffuse_E_dot_mix_bulk}
    &\int_{\Tilde \Omega}\bigg(\mu_i\frac{\partial \phi_i}{\partial t} + \mu_i^{\rm x}\frac{\partial c_i^{\rm x}}{\partial t} + \mu_i^{\rm a} \frac{\partial \overline u_i}{\partial t} - \mu_i^{\rm b}\frac{\partial u_i\lvert_{z=1}}{\partial t}\bigg)dx_\varepsilon\\
    \label{eq:diffuse_E_dot_surf}
    &+\int_{\Tilde \Omega}\bigg(\mu_{\varepsilon,i}^\Gamma\frac{\partial \phi_i}{\partial t} + \frac{\partial \hat g}{\partial c_i^{\rm x}}\frac{\partial c_i^{\rm x}}{\partial t}\bigg)d\Gamma_\varepsilon\bigg]\\
    \label{eq:diffuse_E_dot_bulk_surf_transport}
    &+\!\!\int_{\Tilde \Omega}\!\bigg(\!\!\underbrace{g^{\rm mix} + \sum_{i=1}^N\frac{\kappa_i}{2}|\nabla \phi_i|^2 + 2H_\varepsilon \hat g + \nabla \hat g \cdot n_\varepsilon}_{=:f_\varepsilon^{\rm c}}\!\!\bigg)d\dot\Gamma_\varepsilon
\end{align} 
where we have defined the (signed) surface-sweeping measure 
\begin{align}
    \label{eq:diffuse_surface_transport_measure}
    d\dot\Gamma_\varepsilon &:= \sum_{a=1}^M(v_a^{\rm c}\cdot n_{\varepsilon,a}) d\Gamma_{\varepsilon,a} = -\frac{\partial \phi_\varepsilon^{\rm c}}{\partial t}d\Tilde x
\end{align}
for convenience, with the last identity following from \eqref{eq:total_cell_phase}.
Note that the summation over cells in \eqref{eq:diffuse_surface_transport_measure} reflects the sharp-interface construction \eqref{eq:boundary_decomp} of $\Gamma(t)$ as the union of individual cell boundaries $\Gamma_a(t)$.
Part~\eqref{eq:diffuse_E_dot_mix_bulk} is the diffuse analogue of the earlier \eqref{eq:E_dot_mix}-\eqref{eq:E_tot_dot_u_2}, with the chemical potentials $\mu$ as defined without change from there.
Part~\eqref{eq:diffuse_E_dot_surf} is the diffuse analogue of the surface free energy rate \eqref{eq:E_dot_surf}, and will be similarly made to vanish shortly by the imposition of ``equilibrium boundary conditions'' as in \cite{zhao_theory_2024}.
Part~\eqref{eq:diffuse_E_dot_bulk_surf_transport} contains the diffuse analogues of the bulk- and surface-transport contributions in Moving-PolyB, \eqref{eq:E_dot_bulk_transport}, \eqref{eq:E_dot_surf_transport}.

Next, the history-dependent strain energy \eqref{eq:E_bulk_el_i} becomes in the diffuse-domain formulation, consistently with the definition of the approximate domain measures \eqref{eq:diffuse_measures}, the $\chi_\varepsilon$-history weighted
\begin{align}
    \label{eq:diffuse_E_el_i}
    E^{\rm el}_{\varepsilon,i} &= \int_0^t\!\int_{\Tilde\Omega}\chi_\varepsilon(s, y)b_i^\vartheta(s, y)W({\sf F}_{i,t,s}(y))dyds.
\end{align}
The ensuing analysis (see \eqref{eq:E_bulk_el_i} onward for details) develops identically; the diffuse-domain elastic power is  
\begin{align}
    \label{eq:diffuse_E_el_i_dot}
    \dot E_{\varepsilon,i}^{\rm el} &= \int_{\Tilde \Omega} {\sf T}_{\varepsilon,i}(t, \Tilde x) : \nabla v_i^{\rm g}(t, \Tilde x)d\Tilde x
\end{align}
where ${\sf T}_{\varepsilon,i}$ is the diffuse Cauchy stress
\begin{align}
    \label{eq:diffuse_cauchy_stress}
    {\sf T}_{\varepsilon,i}(t, \Tilde x) &= \int_0^t \evalbelow{\chi_\varepsilon(s, y)b_i^\vartheta(s, y){\sf A}_{i,t,s}(y)}{y=X_{i,s,t}(\Tilde x)}\,ds
\end{align}
with the tensor ${\sf A}_{i,t,s}$ as in \eqref{eq:stress_like_A}.
Analogously to \eqref{eq:b_i_material}, 
\begin{align}
    \frac{D_i^{\rm g}}{Dt}\evalbelow{\chi_\varepsilon(s, y) b_i^\vartheta(s, y)}{y=X_{i,s,t}(\Tilde x)} &= 0,
\end{align}
hence as in \eqref{eq:A_i_material}-\eqref{eq:cauchy_stress_rate}, the diffuse stress rate is 
\begin{align}
    \label{eq:diffuse_cauchy_stress_rate}
    \mathcal L_i {\sf T}_{\varepsilon,i} &= 2\vartheta_{\varepsilon,i}{\sf D}_i,
\end{align}
where $\mathcal L_i$ is the Lie derivative-like operator as previously defined \eqref{eq:upper_convected_lie}, and $\vartheta_{\varepsilon,i}$ is the (diffuse) shear modulus
\begin{align}
    \label{eq:diffuse_shear_modulus}
    \begin{split}
        &\vartheta_{\varepsilon, i}(t, \Tilde x) = \int_0^t \evalbelow{\chi_\varepsilon(s, y)b_i^\vartheta(s, y)|{\sf F}_{i,t,s}(y)|^{-1}}{y=X_{i,s,t}(\Tilde x)}ds
    \end{split}
\end{align}
whose rate is the transport law with diffuse source 
\begin{align}
    \label{eq:diffuse_shear_transport}
    \frac{\partial \vartheta_{\varepsilon,i}}{\partial t} + \nabla \cdot (v_i^{\rm g}\vartheta_{\varepsilon,i}) &= \chi_\varepsilon b_i^\vartheta,
\end{align}
from a calculation identical to that in \eqref{eq:gel_shear_transport}.
Also analogously to the moment construction of the strain energy \eqref{eq:E_el_i_moment} earlier derived (which allowed us to directly evaluate $E_{i,\Omega}^{\rm el}$ \eqref{eq:E_bulk_el_i}, later crucial for the numerical scheme), let us define the diffuse-domain second moment of strain, analogous to \eqref{eq:m_i_moment}, as 
\begin{align}
    \label{eq:diffuse_m_i_moment}
    \begin{split}
        &{\sf m}_{\varepsilon, i}(t, \Tilde x) = \\
        &\quad\int_0^t \evalbelow{\chi_\varepsilon(s, y)b_i^\vartheta(s, y){\sf B}_{i,t,s}(y)|{\sf F}_{i,t,s}(y)|^{-1}}{y=X_{i,s,t}(\Tilde x)}ds.
    \end{split}
\end{align}
Defining also the diffuse-domain volumetric moment analogous to \eqref{eq:ell_i} as
\begin{align}
    \label{eq:diffuse_ell_i}
    \begin{split}
        &\ell_{\varepsilon, i}(t, \Tilde x) = \\
        &\!\int_0^t \evalbelow{\chi_\varepsilon(s, y)b_i^\vartheta(s, y)\log(|{\sf F}_{i,t,s}(y)|)|{\sf F}_{i,t,s}(y)|^{-1}}{y=X_{i,s,t}(\Tilde x)}ds
    \end{split}
\end{align}
whose rate is, by identical Jacobi formulas leading to \eqref{eq:ell_i_rate} using the newly defined \eqref{eq:diffuse_shear_modulus},
\begin{align}
    \label{eq:diffuse_ell_i_rate}
    \frac{\partial \ell_{\varepsilon, i}}{\partial t} + \nabla \cdot (v_i^{\rm g}\ell_{\varepsilon, i}) &= \vartheta_{\varepsilon, i}\nabla \cdot v_i^{\rm g},
\end{align}
we have the moment representation of the diffuse strain-energy $E_{\varepsilon,i}^{\rm el}$ \eqref{eq:diffuse_E_el_i}
\begin{align}
    \label{eq:diffuse_E_el_i_moment}
    E_{\varepsilon,i}^{\rm el} &= \frac12\int_{\Tilde \Omega}(\tr {\sf m}_{\varepsilon, i} - d\vartheta_{\varepsilon, i} - 2\ell_{\varepsilon, i})d\Tilde x.
\end{align}
Again by calculations identical to \eqref{eq:A_i_material}-\eqref{eq:cauchy_stress_rate}, we have the rate law for the diffuse moment 
\begin{align}
    \label{eq:diffuse_moment_i_rate}
    \mathcal L_i {\sf m}_{\varepsilon, i} &= \chi_\varepsilon b_i^\vartheta I
\end{align}
with $\mathcal L_i$ the Lie derivative-type operator previously defined in \eqref{eq:upper_convected_lie}, and the source term arising from the upper Leibniz $t$-boundary contribution upon time differentiation of the definition~\eqref{eq:diffuse_m_i_moment}.
Together, the system $\{{\sf m}_{\varepsilon, i}, \vartheta_{\varepsilon, i}, \ell_{\varepsilon, i}\}$ is a Markovian evolution law on the fixed domain $\Tilde \Omega$ allowing exact evaluation of both the strain energy \eqref{eq:diffuse_E_el_i_moment} and stress power \eqref{eq:diffuse_E_el_i_dot} via ${\sf T}_{\varepsilon,i} = {\sf m}_{\varepsilon,i} - \vartheta_{\varepsilon,i}I$.

We now develop the dissipation potentials as in \eqref{eq:Psi_s}, \eqref{eq:Psi_g_bulk}, and \eqref{eq:Psi_g_surf_t}, with 
\begin{align}
    \label{eq:diffuse_Psi}
    \Psi_\varepsilon &= \Psi_\varepsilon^{\rm s} + \Psi_\varepsilon^{\rm g} + \Psi_\Sigma^{\rm g}.
\end{align}
For sol species, we have 
\begin{align}
    \label{eq:diffuse_Psi_s}
    \Psi_\varepsilon^{\rm s} &= \sum_{i=1}^N \int_{\Tilde \Omega} \frac{|v_i^{\rm s}\phi_i^{\rm s}|^2}{2M_i(\phi_i^{\rm s})}\,dx_\varepsilon,
\end{align}
and for gel species 
\begin{align}
    \label{eq:diffuse_Psi_g}
    \begin{split}
        \Psi_\varepsilon^{\rm g} &= \sum_{i,j}\int_{\Tilde \Omega}\psi_{ij}dx_\varepsilon \\
        &+ \sum_{a=1}^M\sum_{i=1}^N \int_{\Tilde \Omega}\frac{\zeta_i^{\rm cg}}{2}\phi_i^{\rm g}|(v_i^{\rm g} - v_a^{\rm c})|_{\parallel,\varepsilon,a}^2\,d\Gamma_{\varepsilon, a},
    \end{split}\\
    |w|_{\parallel, \varepsilon, a}^2 &:= w \cdot P_{\varepsilon, a} w
\end{align}
with $\psi_{ij}$ as previously defined \eqref{eq:psi_g_ij_density}, and $P_{\varepsilon, a}$ the tangential projector to the $a$th cell surface as in \eqref{eq:diffuse_normal}.
We lastly have dissipation due to gel slip relative to the outer boundary,
\begin{align}
    \label{eq:Psi_g_sigma}
    \Psi_\Sigma^{\rm g} &= \sum_{i=1}^N \int_{\Sigma} \frac{\zeta_i^{\rm eg}}{2}\phi_i^{\rm g}|v_i^{\rm g}|_{\parallel, \Sigma}^2\,d\Sigma,\\
    \label{eq:P_parallel_sigma}
    |w|_{\parallel,\Sigma}^2 &:= w \cdot P_\Sigma w,\quad P_\Sigma =I-n_\Sigma\otimes n_\Sigma,
\end{align}
with $\zeta_i^{\rm eg}$ the friction coefficients between gels and the outer boundary and the latter $\Sigma$-tangential projector.

Finally, the constraint potentials are defined at the diffuse surface, analogously to \eqref{eq:constr_pot_t}-\eqref{eq:constr_pot_g_t}, as
\begin{align}
    \label{eq:diffuse_C_pot}
    &\mathcal C_\varepsilon := \mathcal C_{\varepsilon,\Omega} + \mathcal C_{\varepsilon,\Gamma}^{\rm s} + \mathcal C_{\varepsilon,\Gamma}^{\rm g} + \mathcal C_\Sigma^{\rm s} + \mathcal C_\Sigma^{\rm g},
\end{align}
constraining the fluxes of sol and gel at (i) the diffuse bulk $\Omega_\varepsilon$, to ensure extracellular incompressibility, (ii) the diffuse cell surfaces $\Gamma_\varepsilon$ and (iii) the outer eggshell boundary $\Sigma$.
The first is defined as 
\begin{align}
    \label{eq:diffuse_C_omega}
    \mathcal C_{\varepsilon, \Omega} &= \sum_{i=1}^N \int_{\Tilde \Omega} p\frac{\partial \phi_i}{\partial t}\,dx_\varepsilon,
\end{align}
noting that the usual integral \eqref{eq:C_omega} is now weighted by the diffuse extracellular density $\chi_\varepsilon$.
For later convenience, we have specified the per-cell fluxes $q_{i,a}$ of species $i$ per cell $a$, which will generally be spatially constant (isotropic).
For the former, let us define for convenience the flux density of (sol) species $i$ across the diffuse cell surfaces,
\begin{align}
    q_{\varepsilon,i} &:= \sum_{a=1}^M q_{i,a} |\nabla \phi_{\varepsilon, a}^{\rm c}|,\quad q_{\varepsilon,i}d\Tilde x = \sum_{a=1}^M q_{i,a}d\Gamma_{\varepsilon,a},
\end{align} 
with the latter defining the flux density-weighted surface measure.
These fluxes are imposed by the sol constraint potential,
\begin{align}
    \begin{split}
        \label{eq:diffuse_C_pot_s}
        &\mathcal C^{\rm s}_{\varepsilon,\Gamma} = \\
        &\sum_{a=1}^M\sum_{i=1}^N\!\int_{\Tilde \Omega}\!\lambda_i^{\rm s}(\phi_i^{\rm s}(v_i^{\rm s} - v_a^{\rm c})\cdot n_{\varepsilon, a} + \nu_iq_{i,a})\,d\Gamma_{\varepsilon, a}\\
        &=\sum_{i=1}^N\!\int_{\Tilde \Omega}\!\lambda_i^{\rm s}(\phi_i^{\rm s}(v_i^{\rm s} \cdot n_\varepsilon d\Gamma_\varepsilon - d\dot \Gamma_\varepsilon) + \nu_iq_{\varepsilon,i}d\Tilde x),
    \end{split}
\end{align}
where we have used the additivity \eqref{eq:diffuse_normal_additivity} and definition of the surface-sweeping measure \eqref{eq:diffuse_surface_transport_measure}.
Similarly, we impose non-crossing of gel across the diffuse cell boundaries by the gel constraint potential
\begin{align}
    \begin{split}
        \label{eq:diffuse_C_pot_g}
        \mathcal C^{\rm g}_{\varepsilon,\Gamma} &= \sum_{a=1}^M\sum_{i=1}^N\int_{\Tilde \Omega} \lambda_i^{\rm g}\phi_i^{\rm g}(v_i^{\rm g} - v^{\rm c}_a) \cdot n_{\varepsilon, a}\,d\Gamma_{\varepsilon, a}\\
        &= \sum_{i=1}^N \int_{\Tilde \Omega}\lambda_i^{\rm g}\phi_i^{\rm g}(v_i^{\rm g} \cdot n_\varepsilon d\Gamma_\varepsilon - d\dot \Gamma_\varepsilon),
    \end{split}
\end{align}
in which $\lambda_i^{\rm s}, \lambda_i^{\rm g}$ are now in fact bulk Lagrange multipliers.
This is essentially the distributed Lagrange multiplier approach developed in \cite{glowinski_distributed_1999} to enforce motions of immersed bodies.
These single Lagrange multipliers are used at once for all cells $a=1\ldots M$, as in the extracellular region there is vanishing (exponentially small in distance) support as noted earlier.

We additionally impose the flux and non-crossing conditions at the outer boundary
\begin{align}
    \label{eq:C_sigma_s}
    \mathcal C_\Sigma^{\rm s} &= \sum_{i=1}^N \int_{\Sigma} \Lambda_i^{\rm s}(\phi_i^{\rm s}v_i^{\rm s} \cdot n_\Sigma + \nu_i Q_i)\,d\Sigma,\\
    \label{eq:C_sigma_g}
    \mathcal C_\Sigma^{\rm g} &= \sum_{i=1}^N \int_{\Sigma} \Lambda_i^{\rm g}\phi_i^{\rm g}v_i^{\rm g} \cdot n_\Sigma\, d\Sigma,
\end{align}
introducing genuine surface Lagrange multipliers $\Lambda_i^{\rm s}, \Lambda_i^{\rm g}$ and sol fluxes $Q_i$ on $\Sigma$.
In summary, the (diffuse) free energy of mixing and stretching is 
\begin{align}
    \label{eq:diffuse_E}
    E_\varepsilon &= E_\varepsilon^{\rm mix} + E_\varepsilon^{\rm el},\quad E_\varepsilon^{\rm el} = \sum_{i=1}^N E_{\varepsilon,i}^{\rm el},
\end{align}
from which we define the diffuse-domain Rayleighian
\begin{align}
    \label{eq:diffuse_R}
    \mathcal R_\varepsilon &= \dot E_\varepsilon + \Psi_\varepsilon + \mathcal C_\varepsilon.
\end{align}
We shall now deduce the corresponding diffuse-domain laws for velocity by application of the Onsager variational principle \eqref{eq:ovp_intro}.

First, let us state the transport laws.
The cell phases $\phi_{\varepsilon, a}^{\rm c}$ are transported analytically by solution of the ODEs \eqref{eq:rigid_cell_ode}, and the total cell phase $\phi_\varepsilon^{\rm c}$ is defined as their sum \eqref{eq:total_cell_phase}. 
The total phase-field of species $i$, $\phi_i = \phi_i^{\rm s} + \phi_i^{\rm g}$, is transported as previously \eqref{eq:sol_transport}, \eqref{eq:gel_transport}, and \eqref{eq:solgel_joint_transport}, now with all fields defined on the total domain $\Tilde \Omega$, as in the example \eqref{eq:ddm_sharp_example_extended}.
The same applies to the two other history-independent fields of Polymerizing-Model B (Table~\ref{tab:polyb}): crosslink site concentration $c_i^{\rm x}$ and generating function $u_i$.
Meanwhile, the history-dependent diffuse-domain Cauchy stress ${\sf T}_{\varepsilon,i}$ is transported by the diffuse UCM-type law \eqref{eq:diffuse_cauchy_stress_rate} and the shear modulus $\vartheta_{\varepsilon,i}$ by the transport equation with diffuse source \eqref{eq:diffuse_shear_transport}.

Next, we impose the constraints or quasistatic conditions.
The following conditions hold on $\Tilde \Omega$ unless otherwise stated.
Varying pressure yields from \eqref{eq:diffuse_C_omega} the (extracellular) bulk incompressibility condition 
\begin{align}
    \label{eq:diffuse_incompressibility}
    0 &= \frac{\delta \mathcal R_\varepsilon}{\delta p} = -\chi_\varepsilon \sum_{i=1}^N \nabla \cdot(J_i^{\rm s} + J_i^{\rm g}).
\end{align}
(As we note in the later numerical implementation, \eqref{eq:diffuse_incompressibility} only determines the pressure on the support of $\chi_\varepsilon$, which vanishes exponentially fast within cells.
The pressure has no meaning within cells undergoing rigid motion without any extracellular species present within them, so within the cells the pressure is suitably regularized; such regularizations are common in implementations of the diffuse-domain method \cite{lervag_analysis_2015}.)
Next, varying with respect to sol Lagrange multipliers $\lambda_i^{\rm s}$ yields analogously to \eqref{eq:R_tot_surf_var_lam}, 
\begin{align}
    \label{eq:diffuse_sol_noncrossing}
    \begin{split}
        0 = \frac{\delta \mathcal R_\varepsilon}{\delta \lambda_i^{\rm s}} &= \sum_{a=1}^M\big[\phi_i^{\rm s}(v_i^{\rm s} - v_a^{\rm c})\cdot \nabla \phi_{\varepsilon,a}^{\rm c}\big] + \nu_iq_{\varepsilon,i}\\
        &= \phi_i^{\rm s}\bigg(v_i^{\rm s} \cdot \nabla \phi_\varepsilon^{\rm c} + \frac{\partial \phi_\varepsilon^{\rm c}}{\partial t}\bigg) + \nu_iq_{\varepsilon,i}\\
        &= \phi_i^{\rm s}\frac{D_i^{\rm s}}{Dt}\phi_\varepsilon^{\rm c} + \nu_iq_{\varepsilon,i},
    \end{split}
\end{align}
where we have used the additivity \eqref{eq:total_cell_phase}, recalling the definition of the sol material derivative $D_i^{\rm s}/Dt$ \eqref{eq:sol_mat}.
Similarly, for gel, using the definition of the surface-sweeping measure \eqref{eq:diffuse_surface_transport_measure},
\begin{align}
    \label{eq:diffuse_gel_noncrossing}
    0 &= \frac{\delta \mathcal R_\varepsilon}{\delta \lambda_i^{\rm g}} =  \phi_i^{\rm g}\bigg(v_i^{\rm g} \cdot \nabla \phi_\varepsilon^{\rm c} + \frac{\partial \phi_\varepsilon^{\rm c}}{\partial t}\bigg) = \phi_i^{\rm g}\frac{D_i^{\rm g}}{Dt}\phi_\varepsilon^{\rm c},
\end{align}
recalling the definition of the gel material derivative $D_i^{\rm g}/Dt$ \eqref{eq:gel_mat}.
Note that \eqref{eq:diffuse_gel_noncrossing} corresponds precisely to the diffuse-domain zero-flux boundary condition as in the initial example, \eqref{eq:ddm_diffuse_example_bc}; this is of course precisely the condition enforced by the gel constraint potential \eqref{eq:diffuse_C_pot_g}.
Then, consistently, we have
\begin{align}
    \label{eq:diffuse_gel_quantities_fluxes}
    0 &= \vartheta_{i}\frac{D_i^{\rm g}}{Dt}\phi_\varepsilon^{\rm c} = {\sf m}_i^{ab}\frac{D_i^{\rm g}}{Dt} \phi_\varepsilon^{\rm c} = \ell_i\frac{D_i^{\rm g}}{Dt} \phi_\varepsilon^{\rm c},
\end{align}
which are the diffuse-domain analogues of \eqref{eq:gel_quantities_flux_t}.

Now, let us make some important physical observations as consequences of the diffuse non-crossing conditions \eqref{eq:diffuse_gel_noncrossing}-\eqref{eq:diffuse_gel_quantities_fluxes}.
First, from \eqref{eq:diffuse_gel_noncrossing}, we have the pullback property of the extracellular indicator along each gel's trajectory (enforced by the Lagrange multipliers \eqref{eq:diffuse_C_pot_g} at the diffuse cell surfaces),
\begin{align}
    \label{eq:chi_eps_gel_pullback}
    \chi_\varepsilon(s, X_{i,s,t}(\Tilde x)) &= \chi_\varepsilon(t, \Tilde x)\quad \phi_i^{\rm g}-{\rm a.e.},\ \forall s \le t,
\end{align}
and hence the factorization of diffuse Cauchy stress into 
\begin{align}
    \label{eq:diffuse_cauchy_stress_factorization}
    {\sf T}_{\varepsilon,i}(t, \Tilde x) &= \chi_\varepsilon(t, \Tilde x)\int_0^t\evalbelow{b_i^\vartheta(s, y){\sf A}_{i,t,s}(y)}{y=X_{i,s,t}(\Tilde x)}ds \\
    &= \chi_\varepsilon(t, \Tilde x){\sf T}_i(t, \Tilde x)\quad \phi_i^{\rm g}-{\rm a.e.},
\end{align}
with ${\sf T}_i$ the true (sharp-interface) Cauchy stress \eqref{eq:cauchy_stress}, defined by the UCM-type law as before \eqref{eq:cauchy_stress_rate} now posed on the total domain $\Tilde \Omega$ as in the initial example \eqref{eq:ddm_sharp_example_extended}.
Hence, the diffuse elastic power \eqref{eq:diffuse_E_el_i_dot} is indeed the correct physical quantity: it becomes the integral of (true) Cauchy stress over the diffuse domain:
\begin{align}
    \label{eq:diffuse_elastic_power_ibp}
    \begin{split}
        \dot E_{\varepsilon,i}^{\rm el} &= \int_{\Tilde \Omega}{\sf T}_i(t, \Tilde x) : \nabla v_i^{\rm g}(t, \Tilde x) dx_\varepsilon\\
        &= \int_{\Tilde \Omega}v_i^{\rm g} \cdot {\sf T}_i n_\varepsilon d\Gamma_\varepsilon - \int_{\Tilde \Omega} (\nabla \cdot {\sf T}_i)\cdot v_i^{\rm g}dx_\varepsilon\\
        &+ \int_\Sigma \chi_\varepsilon v_i^{\rm g} \cdot {\sf T}_in_\Sigma\, d\Sigma,
    \end{split}
\end{align}
which clearly yields the separate diffuse bulk and cell-surface traction contributions by application of the diffuse integration-by-parts formula \eqref{eq:diffuse_ibp}.

Then, identically to \eqref{eq:diffuse_cauchy_stress_factorization}, we have the factorizations as a consequence of \eqref{eq:diffuse_gel_quantities_fluxes}
\begin{align}
    \label{eq:diffuse_gel_quant_factorizations}
    \vartheta_{\varepsilon, i} &= \chi_\varepsilon \vartheta_i,\ {\sf m}^{ab}_{\varepsilon, i} = \chi_\varepsilon {\sf m}^{ab}_i,\ \ell_{\varepsilon, i} = \chi_\varepsilon \ell_i\ \text{ on } \Tilde\Omega
\end{align}
and hence the diffuse elastic energy \eqref{eq:diffuse_E_el_i_moment} is indeed the correct physical quantity 
\begin{align}
    \label{eq:diffuse_strain_energy}
    E_{\varepsilon, i}^{\rm el} &= \frac12 \int_{\Tilde \Omega} (\tr {\sf m}_i - d\vartheta_i - 2\ell_i)dx_\varepsilon.
\end{align} 
Conversely, applying the diffuse-domain transformation \eqref{eq:ddm_diffuse_example_conv} of the sharp-interface equations, e.g. 
\begin{align}
    \label{eq:diffuse_gel_quantity_consistency}
    \begin{split}
        0 &= \chi_\varepsilon\bigg(\frac{\partial \ell_i}{\partial t} + \nabla \cdot (v_i^{\rm g}\ell_i) - \vartheta_i\nabla \cdot v_i^{\rm g}\bigg)\\
        &= \frac{\partial(\chi_\varepsilon \ell_i)}{\partial t} + \nabla \cdot (\chi_\varepsilon \ell_i v_i^{\rm g}) - \chi_\varepsilon \vartheta_i \nabla \cdot v_i^{\rm g},
    \end{split}
\end{align}
where we have used the relevant non-crossing condition \eqref{eq:diffuse_gel_quantities_fluxes}, results in a law consistent with the factorization \eqref{eq:diffuse_gel_quant_factorizations} and the originally derived rate for the diffuse quantity \eqref{eq:diffuse_ell_i_rate}.

Next, the flux conditions \eqref{eq:diffuse_sol_noncrossing} and \eqref{eq:diffuse_gel_noncrossing} imply the diffuse flux condition for the phase-field $\phi_i$
\begin{align}
    \label{eq:diffuse_phi_i_flux}
    0 &= \sum_{a=1}^M \Big[(J_i - \phi_iv_a^{\rm c})\cdot \nabla \phi_{\varepsilon,a}^{\rm c}\Big] + \nu_iq_{\varepsilon,i}.
\end{align}
Then, similarly applying the diffuse-domain transformation \eqref{eq:ddm_diffuse_example_conv}-\eqref{eq:ddm_diffuse_example} of the original sharp-interface equation for the phase-field \eqref{eq:solgel_joint_transport}, we obtain using the flux condition \eqref{eq:diffuse_phi_i_flux}
\begin{align}
    \label{eq:diffuse_phi_i_transport}
    \frac{\partial (\chi_\varepsilon\phi_i)}{\partial t} + \nabla \cdot (\chi_\varepsilon(J_i^{\rm s} + J_i^{\rm g})) &= \nu_iq_{\varepsilon,i}.
\end{align}
Summing in $i$ and imposing incompressibility further yields 
\begin{align}
    0 &= \sum_{a=1}^M \bigg(\sum_{i=1}^N J_i - v_a^{\rm c}\bigg) \cdot \nabla \phi_{\varepsilon,a}^{\rm c} + \sum_{i=1}^N\nu_iq_{\varepsilon,i}.
\end{align}
As in the sharp-interface section~\eqref{eq:sum_null_cell_flux}, satisfiability of the diffuse incompressibility condition \eqref{eq:diffuse_incompressibility} requires the integral of the second term to vanish, which we shall impose via the stronger pointwise condition 
\begin{align}
    \label{eq:sum_q_i_eps}
    0 &= \sum_{i=1}^N \nu_iq_{\varepsilon,i}(t, \Tilde x)\quad \text{ on }\Tilde \Omega,
\end{align}
which as noted earlier still allows cell-to-cell variation of fluxes.
Next, consistently with sol \eqref{eq:diffuse_sol_noncrossing} and gel \eqref{eq:diffuse_gel_noncrossing}, we have the flux conditions for sol- and gel-bound functional sites
\begin{align}
    \label{eq:diffuse_c_xs_flux}
    \begin{split} 
        0 &= \sum_{a=1}^M\big[c_i^{\rm xs}(v_i^{\rm s} - v_a^{\rm c}) \cdot \nabla \phi_{\varepsilon,a}^{\rm c}\big] + f_iq_{\varepsilon,i}\\
        &= c_i^{\rm xs}\frac{D_i^{\rm s}}{Dt}\phi_\varepsilon^{\rm c} + f_iq_{\varepsilon,i},
    \end{split}\\
    \label{eq:diffuse_c_xg_flux}
    0 &= c_i^{\rm xg}\frac{D_i^{\rm g}}{Dt}\phi_\varepsilon^{\rm c},
\end{align}
and hence the corresponding diffuse-domain transformation of the sharp-interface law \eqref{eq:c_ix_sol_gel} as 
\begin{align}
    \label{eq:diffuse_c_ix_sol_gel}
    \frac{\partial(\chi_\varepsilon c_i^{\rm x})}{\partial t} + \nabla \cdot (\chi_\varepsilon J_i^{\rm x}) &= -\chi_\varepsilon \gamma_i(c_i^{\rm x})^2 + f_iq_{\varepsilon,i}.
\end{align}
Similarly, the diffuse-domain spatial flux of the generating function $u_i$ \eqref{eq:u_i} reads, as the analogue of the sharp-interface formulation \eqref{eq:u_i_flux_sg_condition_t_2},
\begin{align}
    \label{eq:diffuse_u_flux}
    \begin{split}
        0 &= \sum_{a=1}^M\big[(J_i^{\rm u} - v_a^{\rm c} u_i)\cdot \nabla \phi_{\varepsilon,a}^{\rm c}\big] + f_iq_{\varepsilon,i}(z-z^{f_i-1})\\
        &= (u_i - zc_i^{\rm xg})\frac{D_i^{\rm s}}{Dt}\phi_\varepsilon^{\rm c}+ f_iq_{\varepsilon,i}(z-z^{f_i-1})
    \end{split}
\end{align}
where we have used the diffuse gel non-crossing condition \eqref{eq:diffuse_gel_noncrossing} to make the last simplification (see Appendix~\eqref{eq:diffuse_u_flux_appendix}).
It follows that the diffuse-domain transformation of the $u_i$ dynamics \eqref{eq:u_i_dynamics} is, expressed in conservation form,
\begin{align}
    \label{eq:diffuse_u_i_dynamics}
    \begin{split}
        &\frac{\partial (\chi_\varepsilon u_i)}{\partial t} + \frac{\partial}{\partial z}\bigg(\chi_\varepsilon\gamma_i\frac{u_i^2}{2}\bigg) + \nabla \cdot (\chi_\varepsilon J_i^u) \\
        &\qquad = f_iq_{\varepsilon,i}(z-z^{f_i-1}),
    \end{split}
\end{align}
where the flux $J_i^u$ is as previously defined in \eqref{eq:u_i_flux}, and the $z$-boundary condition is as before \eqref{eq:dirichlet_z_u_i}:
\begin{align}
    \label{eq:diffuse_dirichlet_u_z}
    (\chi_\varepsilon u_i)(t, \Tilde x, 0) &= 0.
\end{align}
We shall now impose the ``equilibrium boundary conditions'' (using terminology from \cite{zhao_theory_2024}, \S 3) at the diffuse surface $\Gamma_\varepsilon$,
\begin{align}
    \label{eq:diffuse_wet_bc}
    0 &= \mu_{\varepsilon,i}^\Gamma |\nabla \phi_\varepsilon^{\rm c}| = \frac{\partial \hat g}{\partial \phi_i}|\nabla \phi_\varepsilon^{\rm c}| + \kappa_i\nabla \phi_i \cdot \nabla \phi_\varepsilon^{\rm c}\ \text{ on } \Tilde\Omega,
\end{align}
which is the diffuse analogue of the wetting boundary condition \eqref{eq:wet_bc_sol},
as well as 
\begin{align}
    \label{eq:diffuse_g_c_ix_eq}
    0 &= \frac{\partial \hat g}{\partial c_i^{\rm x}} |\nabla \phi_\varepsilon^{\rm c}|\ \text{ on } \Tilde\Omega,
\end{align}
which as noted in \eqref{eq:g_surf_c_i_x} is simply equivalent to setting the parameter $\hat d_i^1 = 0$ in the surface affinity \eqref{eq:omega_alpha_surf}.
Together, \eqref{eq:diffuse_wet_bc} and \eqref{eq:diffuse_g_c_ix_eq} imply that the surface contribution \eqref{eq:diffuse_E_dot_surf} vanishes.
Lastly, variations in the outer surface Lagrange multipliers yield the boundary conditions 
\begin{align}
    \label{eq:solgel_noncrossing_sigma}
    \begin{rcases}
        0 = \frac{\delta \mathcal R_\varepsilon}{\delta \Lambda_i^{\rm s}} = \phi_i^{\rm s}v_i^{\rm s}\cdot n_\Sigma + \nu_iQ_i\\
        0 = \frac{\delta \mathcal R_\varepsilon}{\delta \Lambda_i^{\rm g}} = \phi_i^{\rm g}v_i^{\rm g}\cdot n_\Sigma 
    \end{rcases}\ \text{ on } \Sigma.
\end{align}
Again, their sum yields 
\begin{align}
    0 &= J_i \cdot n_\Sigma + \nu_iQ_i\ \text{ on } \Sigma,
\end{align}
and satisfiability of bulk incompressibility \eqref{eq:diffuse_incompressibility} requires the sum-integral of the latter term on $\Sigma$ to vanish, which we shall achieve by the stronger pointwise condition
\begin{align}
    \label{eq:sum_nu_Q_sigma}
    \sum_{i=1}^N \nu_iQ_i &= 0\ \text{ on } \Sigma.
\end{align}
Finally, consistent with sol and gel conditions on $\Sigma$ \eqref{eq:solgel_noncrossing_sigma}, the consistent boundary conditions on $\Sigma$ for the state space $\{\vartheta_i, c_i^{\rm xs}, u_i\}$ are 
\begin{align}
    \label{eq:gel_quant_flux_sigma}
    0 &= \vartheta_i v_i^{\rm g}\cdot n_\Sigma = {\sf m}_i^{ab} v_i^{\rm g}\cdot n_\Sigma = \ell_i v_i^{\rm g}\cdot n_\Sigma \\
    \label{eq:c_xs_flux_sigma}
     &= c_i^{\rm xs} v_i^{\rm s} \cdot n_\Sigma + f_iQ_i\\
    \label{eq:u_flux_sigma}
     &= (u_i - zc_i^{\rm xg})v_i^{\rm s}\cdot n_\Sigma + f_iQ_i(z-z^{f_i-1})\ \text{ on } \Sigma.
\end{align}
This completes the quasistatic conditions in the bulk $\Tilde \Omega$ (consisting of diffuse extracellular bulk and diffuse cellular surface) and surface $\Sigma$.

We now proceed to derive the force-balance laws for sol and gel.
Note in general that the contributions \eqref{eq:diffuse_E_dot_mix_bulk},\eqref{eq:diffuse_E_dot_surf} to the diffuse-domain free energy rate of mixing \eqref{eq:diffuse_E_dot_mix}-\eqref{eq:diffuse_E_dot_bulk_surf_transport} are simply those of their sharp-interface counterparts \eqref{eq:E_dot_mix}-\eqref{eq:E_dot_surf} weighted by the diffuse extracellular measure $dx_\varepsilon$.
Thus, the same calculations apply, and using the diffuse-domain integration by parts formula \eqref{eq:diffuse_ibp} for \eqref{eq:diffuse_E_dot_mix_bulk}, \eqref{eq:diffuse_C_omega}, we obtain now a force-balance for sol species 
\begin{align}
    \label{eq:diffuse_sol_force_balance}
        0 &= \frac{\delta \mathcal R_\varepsilon}{\delta v_i^{\rm s}}\bigg\lvert_{\Tilde\Omega} = F_i^{\rm s}\chi_\varepsilon + (\hat F_i^{\rm s} + \lambda_i^{\rm s}\phi_i^{\rm s}I)\nabla \phi_\varepsilon^{\rm c}
\end{align}
which contains simultaneously the diffuse-domain analogues of the bulk \eqref{eq:R_var_sol_v} and surface \eqref{eq:lambda_i_sol_surf} sharp-interface contributions (where we have used the net bulk and surface force densities $F_i^{\rm s}, \hat F_i^{\rm s}$ as defined there, which are now supported on the total domain $\Tilde \Omega$).
Identically, the diffuse-domain gel force-balance reads 
\begin{align}
    \label{eq:diffuse_gel_force_balance}
    \begin{split}
        0 &= \frac{\delta \mathcal R_\varepsilon}{\delta v_i^{\rm g}}\bigg\lvert_{\Tilde\Omega} = F_i^{\rm g}\chi_\varepsilon + (\hat F_i^{\rm g} + \lambda_i^{\rm g}\phi_i^{\rm g}I)\nabla \phi_\varepsilon^{\rm c}\\
        &+ \sum_{a=1}^M \zeta_i^{\rm cg}\phi_i^{\rm g}(v_i^{\rm g} - v_a^{\rm c})_{\parallel,\varepsilon,a}|\nabla \phi_{\varepsilon, a}^{\rm c}|,
    \end{split}
\end{align}
with again the bulk \eqref{eq:R_var_gel_v} and surface \eqref{eq:lambda_i_gel_surf} contributions from the sharp-interface case appearing simultaneously, weighted by the extracellular and surface measures as expected (using once again the densities $F_i^{\rm g}$, $\hat F_i^{\rm g}$ defined there).
We note as earlier that force-balances at the diffuse surface agree with their sharp-interface counterparts \eqref{eq:lambda_i_gel_surf} up to the level-set distortion \eqref{eq:diffuse_level_set_distortion}.
Finally, we have the force-balances at the eggshell surface, 
\begin{align}
    \label{eq:sol_force_balance_sigma}
    0 = \frac{\delta \mathcal R_\varepsilon}{\delta v_i^{\rm s}}\bigg\lvert_{\Sigma} &= (\hat F_i^{\rm s}\chi_\varepsilon + \Lambda_i^{\rm s}\phi_i^{\rm s}I)n_\Sigma,\\
    \label{eq:gel_force_balance_sigma}
    0 = \frac{\delta \mathcal R_\varepsilon}{\delta v_i^{\rm g}}\bigg\lvert_{\Sigma} &= (\hat F_i^{\rm g}\chi_\varepsilon + \Lambda_i^{\rm g}\phi_i^{\rm g}I)n_\Sigma + (\zeta_i^{\rm eg}\phi_i^{\rm g}v_i^{\rm g})_{\parallel,\Sigma},
\end{align}
recalling that $\chi_\varepsilon \approx 1$ on $\Sigma$ since it approximates the indicator function of extracellular space \eqref{eq:cell_indicator}.

Lastly, we derive the finite-dimensional force balance laws for rigid cell velocities, \eqref{eq:rigid_cell_ode}.
Analogously to the sharp-interface formulation \eqref{eq:rigid_cell_fb}, this reads
\begin{align}
    \label{eq:diffuse_cell_fb}
    0 &= \frac{\partial \mathcal R_\varepsilon}{\partial v_a^{\rm c}} = \int_{\Tilde \Omega}\big[(f_\varepsilon^{\rm c} - \lambda^{\rm c})n_{\varepsilon,a} - \psi_{\varepsilon,a}^{\rm c}\big]d\Gamma_{\varepsilon,a},\\
    \label{eq:diffuse_psi_a_c}
    \psi_{\varepsilon, a}^{\rm c} &= \sum_{i=1}^N \zeta_i^{\rm cg}\phi_i^{\rm g}P_{\varepsilon,a}(v_i^{\rm g} - v_a^{\rm c}),
\end{align}
with $f_\varepsilon^{\rm c}$ arising from the surface-sweeping term \eqref{eq:diffuse_E_dot_bulk_surf_transport}, $\lambda^{\rm c}$ the constraint density exactly as defined previously \eqref{eq:lambda_c}, and $\psi_{\varepsilon, a}^{\rm c}$ the diffuse-domain tangential friction force density between gel and cell, analogous to \eqref{eq:psi_a_c}. 
Note that the cell surface integrals \eqref{eq:rigid_cell_fb} are replaced by bulk integrals against the diffuse cell surface measures \eqref{eq:diffuse_cell_fb}.
Rewriting the finite-dimensional force balance \eqref{eq:diffuse_cell_fb} as a linear problem as in \eqref{eq:rigid_cell_fb_2},
\begin{align}
    \label{eq:diffuse_cell_fb_2}
    \begin{split}
        Q_{\varepsilon,a}v_a^{\rm c} &= b_{\varepsilon,a},\quad Q_{\varepsilon,a} = \int_{\Tilde\Omega} \zeta_a(I - n_{\varepsilon,a}\otimes n_{\varepsilon,a})\,d\Gamma_{\varepsilon,a}\\
        b_{\varepsilon,a} &= \int_{\Tilde \Omega}\Big[\sum_{i=1}^N \zeta_i^{\rm cg}\phi_i^{\rm g}P_{\varepsilon,a} v_i^{\rm g} - (f_\varepsilon^{\rm c} - \lambda^{\rm c})n_{\varepsilon,a}\Big]d\Gamma_{\varepsilon,a},
    \end{split}
\end{align}
with $\zeta_a$ as defined in \eqref{eq:rigid_cell_fb_2}, we have once again that $Q_{\varepsilon,a} \succ 0$ is positive-definite as long as $\zeta_a > 0$ since the level-set $\Gamma_{\varepsilon,a}$ is a closed surface.
Finally, we refer to the resulting system as Moving-PolyB$_\varepsilon$, summarized in Table~\ref{tab:moving_polyb_eps}.

\paragraph*{Diffuse-domain formulation, Moving-PolyB$^+$.}

We now extend the diffuse-domain approximation of Moving-PolyB to account for additional stresses generated by topological locking, see \eqref{eq:E_pb_t_plus}.
As in the single-gel case \eqref{eq:diffuse_E_el_i}, the diffuse-domain relative strain energy between gels \eqref{eq:Tilde_E_ij_nh} becomes 
\begin{align}
    \label{eq:diffuse_E_rel_ij}
    &\Tilde E_{\varepsilon, ij}^{\rm lock} = \int_{\Tilde \Omega}\int_0^t \chi_\varepsilon(s, y)b_{ij}^\vartheta(s, y)W(\Tilde{\sf F}_{ij}(y))\,dsdy,
\end{align}
with $b_{ij}^\vartheta$ the hook-and-loop locking rate as earlier \eqref{eq:b_ij_vartheta}, and the total contribution as in the sharp-interface case \eqref{eq:tilde_E_rel} given by 
\begin{align}
    \label{eq:diffuse_E_rel}
    \Tilde E_\varepsilon^{\rm lock} &= \frac12\sum_{i,j=1}^N\Tilde E_{\varepsilon, ij}^{\rm lock}.
\end{align}
Now, define the diffuse second moment $\Tilde{\sf m}_{\varepsilon,ij}(t, \Tilde x)$ by weighting the sharp-interface definition~\eqref{eq:tilde_m_ij_moment} with the extracellular phase $\chi_\varepsilon$ as 
\begin{align}
    \label{eq:diffuse_tilde_m_ij_moment}
    \begin{split}
        &\Tilde{\sf m}_{\varepsilon, ij}(t, \Tilde x) = \\
        &\int_0^t\!\evalbelow{\chi_\varepsilon(s, y)b_{ij}^\vartheta(s, y)(\Tilde{\sf F}_{ij}\otimes \Tilde{\sf F}_{ij})(y)|{\sf F}_{i,t,s}(y)|^{-1}}{y=X_{i,s,t}(\Tilde x)}ds
    \end{split}
\end{align}
whose rate is, by a calculation identical to that in \eqref{eq:m_ij_tilde_rate},
\begin{align}
    \label{eq:diffuse_tilde_m_ij_moment_rate}
    \mathcal L_{ij}(\Tilde{\sf m}_{\varepsilon, ij}) &= \chi_\varepsilon b_{ij}^\vartheta (I\otimes I).
\end{align}
Similarly, defining the diffuse locking modulus $\vartheta_{\varepsilon,ij}$ analogous to \eqref{eq:vartheta_ij_rate} weighted by the extracellular indicator
\begin{align}
    \label{eq:diffuse_vartheta_ij}
    \begin{split}
        \vartheta_{\varepsilon,ij}(t, \Tilde x) &= \int_0^t\evalbelow{\chi_\varepsilon(s, y)b_{ij}^\vartheta(s, y)|{\sf F}_{i,t,s}(y)|^{-1}}{y=X_{i,s,t}(\Tilde x)}ds
    \end{split}
\end{align}
whose rate is, as in \eqref{eq:vartheta_ij_rate}, 
\begin{align}
    \label{eq:diffuse_vartheta_ij_rate}
    \frac{\partial\vartheta_{\varepsilon, ij}}{\partial t} + \nabla \cdot (v_i^{\rm g}\vartheta_{\varepsilon, ij}) &= \chi_\varepsilon b_{ij}^\vartheta,
\end{align}
and the volumetric moment $\Tilde \ell_{\varepsilon, ij}$ as in \eqref{eq:tilde_ell}
\begin{align}
    \label{eq:diffuse_tilde_ell}
    \begin{split}
        &\Tilde \ell_{\varepsilon, ij}(t, \Tilde x) = \\
        &\int_0^t \evalbelow{\chi_\varepsilon(s, y)b_{ij}^\vartheta(s, y)\log(|\Tilde{\sf F}_{ij}(y)|)|{\sf F}_{i,t,s}(y)|^{-1}}{y=X_{i,s,t}(\Tilde x)}ds,
    \end{split}
\end{align}
whose rate is, by a calculation identical to \eqref{eq:tilde_ell_ij_rate} and using the newly defined \eqref{eq:diffuse_vartheta_ij},
\begin{align}
    \label{eq:diffuse_tilde_ell_rate}
    \frac{\partial \Tilde \ell_{\varepsilon, ij}}{\partial t} + \nabla \cdot (v_i^{\rm g}\Tilde \ell_{\varepsilon, ij}) &= \vartheta_{\varepsilon, ij}\nabla \cdot (v_i^{\rm g} - v_j^{\rm g})
\end{align}
we finally have the diffuse-domain analogue of the moment representation of strain energy \eqref{eq:Tilde_E_ij_m},
\begin{align}
    \label{eq:diffuse_E_ij_moment}
    \Tilde E_{\varepsilon, ij}^{\rm lock} &= \frac12\int_{\Tilde\Omega}(\Tilde{\sf m}_{\varepsilon, ij}^{aacc} - d\vartheta_{\varepsilon,ij} - 2\Tilde\ell_{\varepsilon,ij})\,d\Tilde x.
\end{align}
Consistently with the diffuse gel non-crossing condition \eqref{eq:diffuse_gel_noncrossing} as in \eqref{eq:diffuse_gel_quantities_fluxes}, we have  
\begin{align} 
    \label{eq:diffuse_zero_fluxes_plus}
    0 &= \vartheta_{ij} \frac{D_i^{\rm g}}{Dt} \phi_\varepsilon^{\rm c} = \Tilde{\sf m}_{ij}^{abcd} \frac{D_i^{\rm g}}{Dt} \phi_\varepsilon^{\rm c} = \Tilde \ell_{ij}\frac{D_i^{\rm g}}{Dt} \phi_\varepsilon^{\rm c} \quad \forall j.
\end{align}
It follows that, as in the earlier factorization of diffuse Cauchy stress \eqref{eq:diffuse_cauchy_stress_factorization}, these diffuse formulations also factor identically to \eqref{eq:diffuse_gel_quant_factorizations} as
\begin{align}
    \label{eq:diffuse_rel_factorizations}
    \vartheta_{\varepsilon,ij} & =\chi_\varepsilon\vartheta_{ij},\ \Tilde{\sf m}_{\varepsilon,ij}^{abcd} = \chi_\varepsilon\Tilde{\sf m}_{ij}^{abcd},\ \Tilde{\ell}_{\varepsilon,ij}  =\chi_\varepsilon\Tilde{\ell}_{ij}
\end{align}
for all $j$.
These factorizations, similarly to the single-gel case \eqref{eq:diffuse_strain_energy}, establish that \eqref{eq:diffuse_E_ij_moment} is indeed the correct physical functional
\begin{align}
    \Tilde E_{\varepsilon, ij}^{\rm lock} &= \frac12\int_{\Tilde\Omega}(\Tilde{\sf m}_{ij}^{aacc} - d\vartheta_{ij} - 2\Tilde\ell_{ij})\,dx_\varepsilon.
\end{align}
Let us note that, as a further consequence of this consistency, as in the single-gel case, \eqref{eq:diffuse_gel_quantity_consistency}, the rates \eqref{eq:diffuse_tilde_m_ij_moment_rate}, \eqref{eq:diffuse_vartheta_ij_rate}, and \eqref{eq:diffuse_tilde_ell_rate} automatically preserve the gel non-crossing condition \eqref{eq:diffuse_gel_noncrossing}.

\begin{table}
    \caption{\label{tab:moving_polyb_eps}%
    Moving-PolyB$_\varepsilon$(+).
    Diffuse-domain approximation of Moving-PolyB (Table~\ref{tab:moving_polyb}) in which cell boundaries $\Gamma_a(t), a=1\ldots M$, are represented implicitly by the level-sets of smooth phase-fields $\phi_{\varepsilon, a}^{\rm c}$ of interface width order $\varepsilon$, \eqref{eq:single_cell_phase}.
    Extracellular dynamics of the original Polymerizing-Model B (Table~\ref{tab:polyb}) are now weighted by the diffuse measure of the moving extracellular domain, defined by the complement of cell phase-fields, \eqref{eq:diffuse_measures}.
    Thus cell boundary contributions become additional terms in bulk equations $(\Tilde \Omega)$ while true surface equations $(\Sigma=\partial \Tilde\Omega)$ express contributions at the outer simulation boundary, as in the diffuse-domain method \cite{kockelkoren_computational_2003,ratz_pdes_2006,li_solving_2009,lervag_analysis_2015}.
    We explicitly disambiguate when the product $(\chi_\varepsilon \varphi)$ is evolved as in the classical DDM approximation \cite{li_solving_2009} (with $\chi_\varepsilon$ the diffuse extracellular measure \eqref{eq:diffuse_measures}), retaining unweighted fields e.g. $\phi$, versus pre-$\chi_\varepsilon$-weighted fields which are denoted by $\varepsilon$ subscripts.
    We note for both analytical and numerical purposes that the two have distinct advantages, with the former being more appropriate for nonlinear state functionals such as the free energy of mixing \eqref{eq:diffuse_E_mixing} which would otherwise require perspective transforms, and the latter vastly simplifying the implementation of linear state functionals such as the strain energies \eqref{eq:diffuse_E_el_i_moment}, \eqref{eq:diffuse_E_ij_moment}.
    }
    \begin{ruledtabular}
    \begin{tabular}{cccll}
    & On $\Tilde \Omega$ & On $\Sigma$ & Name & Field \\ \noalign{\vspace{1pt}} \hline \noalign{\vspace{2pt}}
    \multirow{8}{*}{\rotatebox{90}{Static}}
    & \eqref{eq:diffuse_sol_force_balance}, \eqref{eq:diffuse_gel_force_balance}
      & \eqref{eq:sol_force_balance_sigma}, \eqref{eq:gel_force_balance_sigma}
      & Pressure
      & $p$ \\
    & \eqref{eq:diffuse_phi_i_flux}, \eqref{eq:diffuse_cell_fb_2}
      & \textemdash
      & Cell velocities
      & $v_a^{\rm c}$ \\
    & \eqref{eq:diffuse_incompressibility}, \eqref{eq:diffuse_sol_noncrossing}, \eqref{eq:diffuse_sol_force_balance}
      & \eqref{eq:solgel_noncrossing_sigma}
      & Sol velocities
      & $v_i^{\rm s}$ \\
    & \eqref{eq:diffuse_incompressibility}, \eqref{eq:diffuse_gel_noncrossing}, \eqref{eq:diffuse_gel_force_balance}
      & \eqref{eq:solgel_noncrossing_sigma}, \eqref{eq:gel_force_balance_sigma}
      & Gel velocities
      & $v_i^{\rm g}$ \\
    & \eqref{eq:diffuse_sol_force_balance}
      & \textemdash
      & Cell-sol multipliers
      & $\lambda_i^{\rm s}$ \\
    & \eqref{eq:diffuse_gel_force_balance}
      & \textemdash
      & Cell-gel multipliers
      & $\lambda_i^{\rm g}$ \\
    & \textemdash
      & \eqref{eq:sol_force_balance_sigma}
      & Ext-sol multipliers
      & $\Lambda_i^{\rm s}$ \\
    & \textemdash
      & \eqref{eq:gel_force_balance_sigma}
      & Ext-gel multipliers
      & $\Lambda_i^{\rm g}$ \\
    \noalign{\vspace{1pt}} \hline \noalign{\vspace{2pt}}
    \multirow{4}{*}{\rotatebox{90}{+}}
    & \eqref{eq:diffuse_sol_force_balance}, \eqref{eq:diffuse_gel_force_balance_plus}
      & \eqref{eq:sol_force_balance_sigma}, \eqref{eq:gel_force_balance_sigma_plus}
      & Pressure
      & $p$ \\
    & \eqref{eq:diffuse_incompressibility}, \eqref{eq:diffuse_gel_noncrossing}, \eqref{eq:diffuse_gel_force_balance_plus}
      & \eqref{eq:solgel_noncrossing_sigma}, \eqref{eq:gel_force_balance_sigma_plus}
      & Gel velocities
      & $v_i^{\rm g}$ \\
    & \eqref{eq:diffuse_gel_force_balance_plus}
      & \textemdash
      & Cell-gel multipliers
      & $\lambda_i^{\rm g}$ \\
    & \textemdash
      & \eqref{eq:gel_force_balance_sigma_plus}
      & Ext-gel multipliers
      & $\Lambda_i^{\rm g}$ \\
    \noalign{\vspace{1pt}} \hline \noalign{\vspace{2pt}}
    \multirow{8}{*}{\rotatebox{90}{Dynamic}}
    & \eqref{eq:rigid_cell_ode}
      & \textemdash
      & Cell positions
      & $x_a^{\rm c}$ \\
    & \eqref{eq:rigid_cell_ode}
      & \eqref{eq:eggshell_contact_angles}
      & Cell phase-fields
      & $\phi_{\varepsilon,a}^{\rm c}$ \\
    & \eqref{eq:diffuse_phi_i_transport}, \eqref{eq:diffuse_wet_bc}
      & \eqref{eq:eggshell_contact_angles}
      & ECM phase-fields
      & $\chi_\varepsilon\phi_i$ \\
    & \eqref{eq:diffuse_c_ix_sol_gel}
      & \eqref{eq:c_xs_flux_sigma}
      & Functional sites
      & $\chi_\varepsilon c_i^{\rm x}$ \\
    & \eqref{eq:diffuse_u_i_dynamics}, \eqref{eq:diffuse_dirichlet_u_z}
      & \eqref{eq:u_flux_sigma}
      & Generating function
      & $\chi_\varepsilon u_i$ \\
    & \eqref{eq:diffuse_shear_transport}
      & \eqref{eq:gel_quant_flux_sigma}
      & Shear modulus
      & $\vartheta_{\varepsilon, i}$ \\
    & \eqref{eq:diffuse_moment_i_rate}
      & \eqref{eq:gel_quant_flux_sigma}
      & Strain moment
      & ${\sf m}_{\varepsilon, i}$ \\
    & \eqref{eq:diffuse_ell_i_rate}
      & \eqref{eq:gel_quant_flux_sigma}
      & Volumetric moment
      & $\ell_{\varepsilon, i}$ \\
    \noalign{\vspace{1pt}} \hline \noalign{\vspace{2pt}}
    \multirow{3}{*}{\rotatebox{90}{+}}
    & \eqref{eq:diffuse_vartheta_ij_rate}
      & \eqref{eq:zero_fluxes_sigma_plus}
      & Locking modulus
      & $\vartheta_{\varepsilon, ij}$ \\
    & \eqref{eq:diffuse_tilde_m_ij_moment_rate}
      & \eqref{eq:zero_fluxes_sigma_plus}
      & Rel. strain moment
      & $\Tilde{\sf m}_{\varepsilon, ij}$ \\
    & \eqref{eq:diffuse_tilde_ell_rate}
      & \eqref{eq:zero_fluxes_sigma_plus}
      & Rel. vol. moment
      & $\Tilde \ell_{\varepsilon, ij}$
    \end{tabular}
    \end{ruledtabular}
\end{table}

Finally, we shall use these facts in computing the diffuse elastic power; note that differentiation of the history integral \eqref{eq:diffuse_E_rel_ij} in $t$ does not produce terms from the additional weight $\chi_\varepsilon$ (only from the strain tensor $\Tilde{\sf F}_{ij}$, which yields gel velocity gradients by the rate law \eqref{eq:approx_rel_strain_rate}).
Then by calculations identical to the earlier section~\eqref{eq:dot_tilde_E_rel_1}-\eqref{eq:dot_tilde_E_rel} and using the factorizing property \eqref{eq:diffuse_rel_factorizations}, we obtain the simple expression for diffuse locking power
\begin{align}
    \label{eq:diffuse_E_dot_rel}
    \begin{split}
        \dot{\Tilde E}_\varepsilon^{\rm lock} &= \sum_{i=1}^N \dot{\Tilde E}_{\varepsilon,i}^{\rm lock}\\
        \dot{\Tilde E}_{\varepsilon,i}^{\rm lock} &= \int_{\Tilde \Omega}\!\Tilde \tau_i^{\rm lock}(x) : \nabla v_i^{\rm g}(x)\,dx_\varepsilon,
    \end{split}
\end{align}
with the symmetrized locking stresses $\Tilde \tau_i^{\rm lock}$ exactly as defined in the sharp-interface section~\eqref{eq:tau_ij_lock_tilde}.
Applying the diffuse integration by parts formula \eqref{eq:diffuse_ibp} to \eqref{eq:diffuse_E_dot_rel} correctly yields the diffuse bulk and surface tractions as 
\begin{align}
    \label{eq:diffuse_E_dot_rel_ibp}
    \begin{split}
        \dot{\Tilde E}_{\varepsilon,i}^{\rm lock} &= \int_{\Tilde \Omega} v_i^{\rm g} \cdot \Tilde \tau_i^{\rm lock}n_\varepsilon d\Gamma_\varepsilon - \int_{\Tilde \Omega}(\nabla \cdot \Tilde \tau_i^{\rm lock}) \cdot v_i^{\rm g}dx_\varepsilon\\
        &+ \int_\Sigma \chi_\varepsilon v_i^{\rm g} \cdot \Tilde \tau_i^{\rm lock}n_\Sigma d\Sigma.
    \end{split}
\end{align}
Hence, defining the diffuse-domain free energy of mixing and stretching of Moving-PolyB$^+$ (compare to \eqref{eq:diffuse_E}) as
\begin{align}
    \label{eq:diffuse_E_plus}
    E_\varepsilon^+ &= E_\varepsilon^{\rm mix} + E_\varepsilon^{\rm el} + \Tilde E_\varepsilon^{\rm lock},
\end{align}
with $E_\varepsilon^{\rm mix}$ \eqref{eq:diffuse_E_mixing} and $E_\varepsilon^{\rm el}$ \eqref{eq:diffuse_E} as defined earlier, we obtain the Rayleighian 
\begin{align}
    \label{eq:diffuse_R_plus}
    \mathcal R_\varepsilon^+ &= \dot E_\varepsilon^+ + \Psi_\varepsilon + \mathcal C_\varepsilon,
\end{align}
with the latter functionals again as defined earlier \eqref{eq:diffuse_Psi}, \eqref{eq:diffuse_C_pot}.
Thus, the only changes over Moving-PolyB$_\varepsilon$ are in the gel force-balances at (diffuse bulk, diffuse surface), from \eqref{eq:diffuse_E_dot_rel_ibp},
\begin{align}
    \label{eq:diffuse_gel_force_balance_plus}
    \begin{split}
        0 &= \frac{\delta \mathcal R_\varepsilon^+}{\delta v_i^{\rm g}}\bigg\lvert_{\Tilde \Omega} = (F_i^{\rm g} - \nabla \cdot \Tilde \tau_i^{\rm lock})\chi_\varepsilon\\
        &+ (\hat F_i^{\rm g} + \Tilde \tau_i^{\rm lock} + \lambda_i^{\rm g}\phi_i^{\rm g}I)\nabla \phi_\varepsilon^{\rm c}\\
        &+ \sum_{a=1}^M \zeta_i^{\rm cg}\phi_i^{\rm g}(v_i^{\rm g} - v_a^{\rm c})_{\parallel,\varepsilon,a}|\nabla \phi_{\varepsilon, a}^{\rm c}|
    \end{split}
\end{align}
and (true surface)
\begin{align}
    \label{eq:gel_force_balance_sigma_plus}
    \begin{split}
        0 &= \frac{\delta \mathcal R_\varepsilon^+}{\delta v_i^{\rm g}}\bigg\lvert_\Sigma = ((\hat F_i^{\rm g} + \Tilde \tau_i^{\rm lock})\chi_\varepsilon + \Lambda_i^{\rm g}\phi_i^{\rm g}I)n_\Sigma \\
        &+ (\zeta_i^{\rm eg}\phi_i^{\rm g}v_i^{\rm g})_{\parallel,\Sigma}.
    \end{split}
\end{align}
Lastly, the boundary conditions on $\Sigma$ consistent with gel non-crossing \eqref{eq:solgel_noncrossing_sigma} are 
\begin{align}
    \label{eq:zero_fluxes_sigma_plus}
    0 &= \vartheta_{ij} v_i^{\rm g}\cdot n_\Sigma = \Tilde{\sf m}_{ij}^{abcd} v_i^{\rm g} \cdot n_\Sigma = \Tilde \ell_{ij}v_i^{\rm g}\cdot n_\Sigma\ \text{ on } \Sigma.
\end{align}
The resulting final system, denoted ``Moving-PolyB$_\varepsilon^+$,'' is summarized by the ``$+$'' augmenting panels in Table~\ref{tab:moving_polyb_eps}; this is the diffuse-domain implementation of the sharp-interface form referenced in Table~\ref{tab:moving_polyb}.

\subsection{Numerical solution by finite element method}
\label{sec:fe_scheme}

We now present a numerical implementation of the diffuse-domain Moving-PolyB$_\varepsilon$(+) (Table~\ref{tab:moving_polyb_eps}) via the finite element method.
The following system is defined upon a fixed (Euclidean) mesh, 
\begin{align}
    \label{eq:fe_mesh}
    \mathcal M &= (\Tilde \Omega, \Sigma)
\end{align}
which in our case will be a discretization of either the unit disk or the three-dimensional unit ball.
Let us also gather the static elements (``rates'') of the function space (Table~\ref{tab:moving_polyb_eps}) as 
\begin{align}
    \label{eq:fe_static}
    \mathcal S &= \{p, v_a^{\rm c}, v_i^{\rm s}, v_i^{\rm g}, \lambda_i^{\rm s}, \lambda_i^{\rm g}, \Lambda_i^{\rm s}, \Lambda_i^{\rm g}\}_{a=\{1\ldots M\},\{i=1\ldots N\}}
\end{align}
for $M$ cells and $N$ chemically distinct species.
The function space $\mathcal S$ \eqref{eq:fe_static} is now specialized to a space of finite elements on $\mathcal M$, which we will define later on a case-by-case basis. 
(Recall that rigid cell velocities $v_a^{\rm c}$ are merely $d$-dimensional vectors.)
Similarly, the dynamic state space (``states'') is defined by 
\begin{align}
    \label{eq:fe_dynamic}
    \mathcal D &=\{x_a^{\rm c}, \phi_i, c_i^{\rm x}, \ldots\}_{a=\{1\ldots M\},\{i=1\ldots N\}},
\end{align}
also specialized to the mesh $\mathcal M$.
The generating function $u_i(t, x, z)$ \eqref{eq:u_i}, which is in fact supported on the spatial domain $\Tilde \Omega \times [0, 1]$, shall be discretized in $z$ using a finite-volume scheme whose partition averages will therefore form a part of the final dynamic state \eqref{eq:fe_dynamic}, as discussed shortly.

The Onsager variational principle \eqref{eq:ovp_intro} imposes the various force-balance relations for rates upon the mesh \eqref{eq:fe_mesh} exactly (up to solver tolerance), and hence in continuous time and discrete space, the resulting scheme is to be interpreted as yet another instance of Doi's approximation principle \cite{doi_onsager_2015}, now within the respective finite element spaces.
In practice we further time-discretize, which results in a minimizing-movement scheme (see e.g. \cite{ambrosio_gradient_2008}) 
\begin{align}
    \mathcal D_{k+1} &\in \argmin_{\mathcal D}\bigg[E(\mathcal D) + \frac{1}{2\Delta t}d_\Psi(\mathcal D, \mathcal D_k)^2\bigg]
\end{align} 
in the metric induced by the dissipation potential \eqref{eq:Psi_intro}.
At each timestep, this is a fully implicit (backward Euler) coupled problem for rates (e.g. $v_i^{\rm s}, v_i^{\rm g}$) and states (e.g. $\phi_i$).
In our case, this rate problem is in general nonconvex, in particular due to the Flory-Huggins potential \eqref{eq:w_bulk}.
Thus, we shall relax the fully implicit nature of the minimizing-movement scheme, whose primary benefit is unconditional energy descent (in which energy barriers obviate CFL conditions), to a semi-implicit convex problem for rates (on the constraint set; off-constraints, a saddle-point problem) in which a convex part of the free energy is evaluated implicitly while the corresponding concave part is evaluated explicitly (i.e. with mobilities using lagged states).
This is known as the convex-splitting method, pioneered for the Cahn-Hilliard equation by Eyre \cite{eyre_unconditionally_1998} and now standard in modern numerical treatments (see e.g. \cite{chen_positivity-preserving_2019}). 
While it re-introduces a CFL condition for transport (which we refer to not in the sense of a classical hyperbolic CFL, but rather generically ensuring $\phi_{k+1} \in (0, 1)$ and hence in the domain of the logarithm), it retains the physically desirable unconditional energy descent property.
The approach is developed abstractly, applicable equally to PolyB or PolyB$^+$, and we specialize the timestepping methods for individual dynamic equations subsequently.

Second, as we noted in the introduction, the polymerization kinetics \eqref{eq:c_ik_dynamics}, \eqref{eq:R_ik} introduces an irreversible part to the dynamics which is not governed by the OVP gradient structure \eqref{eq:grad_flow_intro}.
Thus, we find it natural to split the two steps into (1) irreversible crosslinking kinetics which enter pointwise on the mesh as source terms, and (2) an OVP gradient step in which spatial fluxes are determined.
This is an operator-splitting scheme (Lie split) standard in treatments of advection-diffusion-reaction systems (see e.g., \S IV.1 \cite{hundsdorfer_numerical_2003}).
This drastically reduces the number of unknowns in the OVP step, as the auxiliary $u_i$-variable \eqref{eq:u_i}, which is in principle defined upon the $(d+1)$-dimensional domain $\mathcal M \times [0, 1]$, can be evolved separately using well-known explicit schemes for the inviscid Burgers equation, which we introduce and adopt below.
In short, the evolution law of the state is split schematically as 
\begin{align}
    \label{eq:abs_cont_fe}
    \frac{\partial \mathcal D}{\partial t} &= \mathcal F^{\rm chem}(\mathcal D) + \mathcal F^{\rm mech}(\mathcal D;\mathcal S),\ \frac{\delta \mathcal R}{\delta \mathcal S} = 0,
\end{align}
where $\mathcal R$ is the Rayleighian of the OVP \eqref{eq:ovp_intro}.
Next, abbreviating as $\mathcal F^{\rm c} = \mathcal F^{\rm chem}$, $\mathcal F^{\rm m} = \mathcal F^{\rm mech}$, the discrete-time Lie-split scheme is 
\begin{align}
    \label{eq:abs_chem_timestep}
    \mathcal D_{k_*} &= \mathcal F_{\Delta t}^{\rm c}(\mathcal D_{k}),
\end{align}
the explicit chemical timestep, which is to be regarded as advancing a system of ODEs supported pointwise upon the mesh $\mathcal M$ (hence is independent of the rates $\mathcal S$), and 
\begin{align}
    \label{eq:abs_mech_timestep}
    \begin{split}
        \mathcal D_{k+1} &= \mathcal F_{\Delta t}^{\rm m}(\mathcal D_{k_*}; \mathcal S),\ \frac{D \mathcal R_{\Delta t}}{D \mathcal S}(\mathcal D_{k+1}, \mathcal D_{k_*}, \mathcal S) = 0\\
        \mathcal F_{\Delta t}^{\rm m}(\mathcal D; \mathcal S) &= \mathcal D + \Delta t\mathcal A(\mathcal D, \mathcal S)
    \end{split}
\end{align}
the OVP rate step, which is semi-implicit (implicit in the rates $\mathcal S$, and explicit in the state $\mathcal D_k$), where $\mathcal A$ is an operator which is affine in its arguments (at \textit{fixed cell positions}, as we note shortly; in general it is bilinear in the state $\mathcal D$), following \cite{eyre_unconditionally_1998}.
The rate step~\eqref{eq:abs_mech_timestep} is determined jointly with the stationarity condition for $\mathcal S$ (which we shall describe shortly) and is first-order accurate in time.
(The notation $D / D\mathcal S$ is used explicitly to denote a total derivative, which also differentiates the next state $\mathcal D_{k+1}$ through the timestepping scheme \eqref{eq:abs_mech_timestep}.)
The global accuracy is therefore not increased by Strang-splitting the timesteps \eqref{eq:abs_chem_timestep}, \eqref{eq:abs_mech_timestep}, although it may be implemented in practice, since as we note later the chemical timestep \eqref{eq:abs_chem_timestep} is very computationally cheap.
We shall drop the explicit parameter $\mathcal S$ from \eqref{eq:abs_mech_timestep} where clear from context, as the rates $\mathcal S$ are always quasistatically determined and hence implicit.
In the following, we specify the action of the operators $\mathcal F_{\Delta t}^{\rm c}$, $\mathcal F_{\Delta t}^{\rm m}$ for the individual state variables.

\subsection{The chemical timestep}
\label{sec:chem_timestep}
We now specify the chemical substeps $\mathcal F_{\Delta t}^{\rm c}$, which as noted before are pointwise operations in space with no transport component.
In practice, we therefore use a compatible finite element (discontinuous Galerkin, \texttt{DG0}) in which pointwise spatial values can be directly advanced while remaining within the space.
We summarize the elements in Section~\ref{sec:fe_elements} and discuss their details later, and within this part specify said pointwise-advancing schemes.
First, we treat the generating function $u_i$ \eqref{eq:diffuse_u_i_dynamics}, which deserves special care as it is an inviscid Burgers equation in the $z$-coordinate whose value at $z=1$ both determines the sol-gel split \eqref{eq:u_s} and is the location of the gradient singularity; this was treated originally with a Beam-Warming scheme in \cite{fogelson_framework_2015}.
As noted there, due to spatial fluxes applied during the OVP step~\eqref{eq:abs_mech_timestep}, the waveform is time-inhomogeneous and we cannot treat it using the method of characteristics.
From \eqref{eq:diffuse_u_i_dynamics}, with the extracellular weight $\chi_\varepsilon = \chi_\varepsilon(t, \Tilde x)$ a constant for each mesh node $\Tilde x$, the chemical timestep of $u_i$ is the inviscid Burgers equation
\begin{align}
    \label{eq:hat_u_i}
    \mathcal F^{\rm c}(\chi_\varepsilon u_i) + \frac{\partial}{\partial z}\bigg(\chi_\varepsilon\gamma_i\frac{ u_i^2}{2}\bigg) &= 0\ \text{ on } z \in [0, 1]
\end{align}
with Dirichlet condition \eqref{eq:dirichlet_z_u_i} and initial data given by the monomer concentration \eqref{eq:u_i_ic}.
We use the \textit{monotone upstream-centered scheme for conservation laws} (MUSCL) \cite{van_leer_towards_1979} to solve \eqref{eq:hat_u_i}, an explicit second-order in space finite-volume method.
It is a high-resolution method suitable for shock resolution in hyperbolic conservation laws, with oscillations reduced by its total-variation diminishing (TVD) property which is preserved by selecting a strong-stability-preserving timestepping method.
Concretely, we represent $u_i$ by its finite-volume discretization 
\begin{align}
    \label{eq:u_i_b_fv}
    u_{i,b},\quad [z_{b-\frac12}, z_{b+\frac12}] =: I_b,\quad b=1\ldots B,
\end{align}
where $u_{i,b}$ are the average values on the partitions $I_b$, and, as noted earlier, now comprise separate dynamic state variables in \eqref{eq:fe_dynamic}.
We give the details of this scheme in a self-contained manner, along with its CFL condition, in the Appendix~\eqref{eq:u_burgers_appendix}-\eqref{eq:u_fv_cfl}.
The timestepping of \eqref{eq:hat_u_i} by $\mathcal F_{\Delta t}^{\rm c}$ across an interval $\Delta t$ is subdivided according to this CFL condition as needed, such that ${\rm CFL} \le 0.5$.
We demonstrate good agreement with the method of characteristics, up to and through the gel point (see Appendix~\eqref{eq:u_characteristics}-\eqref{eq:u_z_char_roots} and Fig.~\ref{fig:gelation}).
For each CFL-limited substep (subdividing $\Delta t$ from $k-1$ to $k$ as simply $\Delta t_n$ here and below), we use the SSP-RK3 scheme \cite{gottlieb_total_1998}
\begin{align}
    \label{eq:fe_ssp_rk3}
    \begin{split}
         u_{i,b,n}^{(1)} &= \mathcal F_{\Delta t_n}^{\rm eul}( u_{i,b,n}),\\
         u_{i,b,n}^{(2)} &= \frac{3}{4} u_{i,b,n}
            + \frac{1}{4}\mathcal F_{\Delta t_n}^{\rm eul}( u_{i,b,n}^{(1)}),\\
         u_{i,b,n+1} &= \frac{1}{3} u_{i,b,n}
            + \frac{2}{3}\mathcal F_{\Delta t_n}^{\rm eul}( u_{i,b,n}^{(2)}),
    \end{split}
\end{align}
which is a convex combination of forward Euler steps $F_{\Delta t_n}^{\rm eul}$.

Synchronously with the CFL-subdivided timestepping \eqref{eq:fe_ssp_rk3}, we shall take substeps $\Delta t_n$ in the other chemical contributions as follows.
First, we have the Riccati equation underlying Flory's model \eqref{eq:c_ix_sol_gel},
\begin{align}
    \label{eq:hat_c_i_x}
    \mathcal F^{\rm c}(\chi_\varepsilon c_i^{\rm x}) &:= -\chi_\varepsilon \gamma_i(c_i^{\rm x})^2
\end{align}
which is solved exactly as $\hat c_i^{\rm x}(t, x) = (t\gamma_i+ \hat c_{i,0}^{\rm x}(x)^{-1})^{-1}$, giving the update across the substep $\Delta t_n$ as 
\begin{align}
    \label{eq:hat_c_i_x_discrete}
    c_{i,n+1}^{\rm x} = \mathcal F_{\Delta t_n}^{\rm c}(c_{i,n}^{\rm x}) &:= \frac{c_{i,n}^{\rm x}}{\gamma_i c_{i,n}^{\rm x}\Delta t_n + 1},
\end{align}
which also naturally preserves the positivity of the concentration $ c_{i,n}^{\rm x} \ge 0$.
Next, recalling that the phantom network constitutive relation \eqref{eq:shear_birth_rate} defines the source term of shear modulus
\begin{align}
    \label{eq:hat_b_i}
    b_{i,n}^\vartheta &= \frac{k_BT}{2}\gamma_i(c_{i,n}^{\rm xg})^2 = \frac{k_BT}{2}\gamma_i(u_{i,n}\lvert_{z=1})^2,
\end{align}
where $\hat u_i\lvert_{z=1}$ is the left-trace upwind value as defined by the MUSCL scheme \eqref{eq:u_muscl_left_trace} at substep $n$.
The source term then contributes to the shear modulus rate \eqref{eq:diffuse_shear_transport} as
\begin{align}
    \label{eq:hat_vartheta_i}
    \mathcal F^{\rm c}(\vartheta_{\varepsilon, i}) &:= \chi_\varepsilon b_i^\vartheta\\
    \label{eq:hat_vartheta_i_discrete}
    \vartheta_{\varepsilon, i, n+1} = \mathcal F_{\Delta t_n}^{\rm c}(\vartheta_{\varepsilon, i, n}) &:= \vartheta_{\varepsilon, i, n} + \Delta t_n\chi_\varepsilon b_{i,n}^\vartheta
\end{align}
and identically to the moment rate \eqref{eq:diffuse_moment_i_rate} as
\begin{align}
    \label{eq:hat_m_i}
    \mathcal F^{\rm c}({\sf m}_{\varepsilon, i}) &:= \chi_\varepsilon b_i^\vartheta I\\
    \label{eq:hat_m_i_discrete}
    {\sf m}_{\varepsilon, i, n+1} = \mathcal F_{\Delta t_n}^{\rm c}({\sf m}_{\varepsilon, i, n}) &:= {\sf m}_{\varepsilon, i, n} + \Delta t_n\chi_\varepsilon b_{i,n}^\vartheta I.
\end{align}
Next, the source term of topological entanglements \eqref{eq:b_ij_vartheta} at substep $n$ is defined by (in $\chi_\varepsilon$-weighted form, as a result of \eqref{eq:hat_vartheta_i})
\begin{align}
    \label{eq:hat_b_ij}
    \begin{split}
        b_{\varepsilon,ij,n}^\vartheta &= \chi_\varepsilon k_BT\varrho_{ij}( b_{i,n}^\xi \xi_{j,n} +  b_{j,n}^\xi \xi_{i,n}) \\
        &= \frac{\varrho_{ij}}{k_BT}( b_{i,n}^\vartheta \vartheta_{\varepsilon, j,n} +  b_{j,n}^\vartheta  \vartheta_{\varepsilon, i,n})
    \end{split}
\end{align}
where $ b_i^\vartheta, \vartheta_{\varepsilon, i}$ are as defined in \eqref{eq:hat_b_i}, \eqref{eq:hat_vartheta_i}.
Analogously to \eqref{eq:hat_vartheta_i}, the diffuse locking modulus \eqref{eq:diffuse_vartheta_ij_rate} is therefore stepped by its source as
\begin{align}
    \label{eq:hat_vartheta_ij}
    \mathcal F^{\rm c}(\vartheta_{\varepsilon, ij}) &:= \chi_\varepsilon b_{ij}^\vartheta\\
    \label{eq:hat_vartheta_ij_discrete}
    \vartheta_{\varepsilon, ij, n+1} = \mathcal F_{\Delta t_n}^{\rm c}(\vartheta_{\varepsilon, ij, n}) &:= \vartheta_{\varepsilon, ij, n} + \Delta t_n b_{\varepsilon,ij,n}^\vartheta
\end{align}
and similarly the diffuse relative moment rate \eqref{eq:diffuse_tilde_m_ij_moment_rate} by
\begin{align}
    \label{eq:hat_tilde_m_ij}
    \mathcal F^{\rm c}(\Tilde{{\sf m}}_{\varepsilon,ij}) &= \chi_\varepsilon b_{ij}^\vartheta (I\otimes I), \\
    \label{eq:hat_tilde_m_ij_discrete}
    \Tilde{{\sf m}}_{\varepsilon,ij,n+1} = \mathcal F^{\rm c}_{\Delta t_n}(\Tilde{{\sf m}}_{\varepsilon,ij,n}) &:= \Tilde{{\sf m}}_{\varepsilon,ij,n} + \Delta t_n b_{\varepsilon,ij,n}^\vartheta (I\otimes I).
\end{align}
The system \eqref{eq:hat_u_i}-\eqref{eq:hat_tilde_m_ij} completes the chemical timestep \eqref{eq:abs_chem_timestep}, which we again note is fully explicit with all quantities advanced synchronously at substep $n$ alongside the $u$-CFL-limited step~\eqref{eq:fe_ssp_rk3}. 

\subsection{The mechanical timestep: the convex-split Rayleighian}
Next, we shall specify the stationary-rate problem $\delta\mathcal R/\delta S = 0$ of the mechanical timestep \eqref{eq:abs_mech_timestep}, which will form a contribution to the finite element residual for this step.
We will show that the resulting timestep satisfies, under conditions of no external work, an unconditional discrete-time energy descent, the characteristic feature of minimizing-movement schemes \cite{ambrosio_gradient_2008}.
(We note that this descent property holds for each individual rate-step $k_* \mapsto k+1$ \eqref{eq:abs_mech_timestep}; the irreversible crosslinking chemistry $k \mapsto k_*$ \eqref{eq:abs_chem_timestep} effectively introduces a time-dependence of the free energy, so the global sequence is not necessarily energy-descending.)
We define the discrete-time Rayleighian (representing e.g. $\mathcal R_\varepsilon$ \eqref{eq:diffuse_R}, $\mathcal R_\varepsilon^+$ \eqref{eq:diffuse_R_plus}, or any other presented in this manuscript) by the triple (free energy $E$, dissipation potential $\Psi$, constraint potential $\mathcal C$) as 
\begin{align}
    \label{eq:fe_rayleighian}
    \begin{split}
        &\mathcal R_{\Delta t}(\mathcal D_{k+1}, \mathcal D_k, \mathcal S) = \frac{\Delta E(\mathcal D_{k+1}, \mathcal D_k)}{\Delta t}\\
        &\quad + \Psi(\mathcal D_{k+1}, \mathcal S) + \mathcal C(\mathcal D_{k+1}, \mathcal S).
    \end{split}
\end{align}
As noted earlier, the challenge with using the free energy increment $\Delta E$
\begin{align}
    \label{eq:fe_delta_E_naive}
    \underset{\rm naive}{\Delta E}(\mathcal D_{k+1}, \mathcal D_k) &:= E(\mathcal D_{k+1}) - E(\mathcal D_{k})
\end{align}
is that $E$ is in general nonconvex, posing difficulties in the minimization of \eqref{eq:fe_rayleighian} for nonlinear solvers using Newton's method, which empirically struggle with the spurious minima \cite{eyre_unconditionally_1998}.
The nonconvex contribution arises from the free energy of mixing $E^{\rm mix}$ \eqref{eq:E_mix}.
We therefore adopt the \textit{convex-splitting} approach originally developed for the Cahn-Hilliard equation as noted earlier \cite{eyre_unconditionally_1998}, in which a convex problem for rates \eqref{eq:abs_mech_timestep} is obtained by expressing the free energy as a (non-unique) sum of convex and concave parts, treating the convex part implicitly and the concave part explicitly (i.e. with lagged parameters).
This amounts to changing the definition of the energy increment $\Delta E$ \eqref{eq:fe_rayleighian} as follows.

Let us first recall some standard properties of convex functions; first, if $\varphi \in C^2$ is a twice continuously differentiable function with bounded Hessian, it can be expressed in the difference of convex (DC) form \cite{boyd_convex_2004}
\begin{align}
    \label{eq:fe_dc}
    \varphi &= \varphi_{\rm cvx} - \varphi_{\rm ccv},
\end{align}
where each is an individually convex function.
Next, let us recall the Bregman divergence of a convex function $f$,
\begin{align}
    \label{eq:breg_div}
    D_f(u, v) &= f(u) - f(v) - \langle \nabla f(v), u-v\rangle \ge 0,
\end{align}
where $u, v \in {\rm Dom}(f)$ are in the domain of $f$ and $\langle \cdot, \cdot\rangle$ is the dual pairing of the space (in our FEM, simply the inner product on the underlying mesh $\mathcal M$).
The \textit{convex-splitting} procedure is as follows: we estimate the difference \eqref{eq:fe_delta_E_naive} of such a $C^2$ function $\varphi$, given its convex-concave split \eqref{eq:fe_dc} (which is not in general unique), by the \textit{Bregman-stabilized} difference
\begin{align}
    \label{eq:breg_stab}
    \begin{split}
        &\underset{\rm breg}{\Delta \varphi}(u, v) := \underset{\rm naive}{\Delta\varphi}(u, v) + D_{\varphi_{\rm ccv}}(u, v) \\
        &\qquad = \varphi_{\rm cvx}(u) - \varphi_{\rm cvx}(v) - \langle \nabla \varphi_{\rm ccv}(v), u-v\rangle\\
        &\qquad \ge \underset{\rm naive}{\Delta\varphi}(u, v),
    \end{split}
\end{align}
which has the simultaneously desirable properties that (i) it is now a convex function of the unknown $u$, and (ii) it upper-bounds the naive increment, due to the convexity of $\varphi_{\rm ccv}$ \eqref{eq:breg_div}.
The second (\textit{majorizing}) property is required for the unconditional energy-stability, as we show shortly.
Note finally that the stationarity condition for the Bregman-stabilized increment \eqref{eq:breg_stab} reads 
\begin{align}
    \label{eq:breg_diff_stationary}
    0 = \delta_u\underset{\rm breg}{\Delta \varphi}(u, v) &= \langle\nabla \varphi_{\rm cvx}(u) - \nabla \varphi_{\rm ccv}(v),\delta u\rangle,
\end{align}
which we shall use in solving the discretized Onsager variational principle \eqref{eq:fe_rayleighian}.

We first give a convex split of the free energy density of mixing $g^{\rm mix}$ \eqref{eq:g_bulk_gel}, which we recall is
\begin{align}
    \label{eq:fe_g_mix}
    \frac{g^{\rm mix}}{k_BT} &= w(\{\alpha_i\},\{\phi_i\}) + \sum_{i=1}^N \frac{\phi_i^{\rm s}}{N_i^{\rm s}}\log\phi_i^{\rm s}\\
    w(\{\alpha_i\},\{\phi_i\}) &= \sum_{i\le j}\chi_{ij}(\alpha_i, \alpha_j)\phi_i\phi_j + \sum_{i=1}^N \omega_i(\alpha_i)\phi_i
\end{align}
with the Flory-Huggins interactions $\chi_{ij}$ and bulk affinities $\omega_i$ dependent upon the reaction extents $\alpha_i$.
Recalling that these are defined by the linear forms \eqref{eq:chi_alpha}, \eqref{eq:omega_alpha}, the pair-interactions can therefore be written as 
\begin{align}
    \label{eq:g_mix_ij}
    \begin{split}
        &g_{ij}^{\rm mix} := \chi_{ij}(\alpha_i,\alpha_j)\phi_i\phi_j =\\
        &\qquad c_{ij}^{00}\phi_i\phi_j + c_{ij}^{10}r_i\phi_j + c_{ij}^{01}r_j\phi_i + c_{ij}^{11}r_ir_j,
    \end{split}
\end{align}
where $r_i$ is the product of the phase-field and reaction extent, given from \eqref{eq:alpha_i} as 
\begin{align}
    r_i &= \phi_i\alpha_i = \phi_i - \frac{\nu_i}{f_i}c_i^{\rm x}.
\end{align}
It follows that \eqref{eq:g_mix_ij} is a quadratic form on the full state space $\{\phi_i\}, \{c_i^{\rm x}\}$, with fixed Hessian $H^{\rm FH}$ whose $(\phi_i, c_i^{\rm x}) \times (\phi_j, c_j^{\rm x})$-blocks are easily determined by the constants \eqref{eq:g_mix_ij} and $\nu_i, f_i$ (which we recall are the molecular volumes and functionalities).
Similarly, since the bulk affinities $\omega_i(\alpha_i)$ are affine functions of the reaction extents $\alpha_i$ \eqref{eq:omega_alpha}, they are also affine on this state space since 
\begin{align}
    \omega_i(\alpha_i)\phi_i &= d_i^0\phi_i + d_i^1r_i
\end{align}
and hence contribute zero Hessian.
Next, in a classical Flory-Huggins solution theory, the entropic contribution in \eqref{eq:fe_g_mix} is convex; here, the crosslinking reaction \eqref{eq:c_ik}, \eqref{eq:R_ik} leads to a true polydisperse entropic contribution \eqref{eq:fh_polydisperse} whose contribution is dynamic in time (even pointwise); our monodisperse approximation \eqref{eq:ent_n_i_s} using the average degree of polymerization $N_i^{\rm s}$ allows the entropic contribution to be written as
\begin{align}
    \label{eq:fe_ent_expansion}
    \frac{\phi_i^{\rm s}}{N_i^{\rm s}}\log \phi_i^{\rm s} &= \frac{\nu_im_{i,0}}{N_i}\bigg[\log(\nu_im_{i,0}) + \log\frac{m_{i,1}}{m_{i,0}}\bigg],
\end{align}
recalling that the moments of the $k$-mer distribution \eqref{eq:m_l} satisfy the identities 
\begin{align}
    \frac{\phi_i^{\rm s}}{N_i^{\rm s}} &= \frac{\nu_i}{N_i}m_{i,0},\quad m_{i,1} = \frac{\phi_i^{\rm s}}{\nu_i}.
\end{align}
(Note that the second term \eqref{eq:fe_ent_expansion} is simply the $m_{i,0}$-perspective of the concave function $\log x$, and that the latter argument $m_{i,1} / m_{i,0} = \varpi_i^{\rm n}$ is just the \textit{number-average molecular weight} \eqref{eq:k_avg}.)
They are in turn expressed in terms of the state-space variables $\mathcal D$ as, recalling \eqref{eq:m_i_0} and \eqref{eq:u_s},
\begin{align}
    \label{eq:fe_moment_state_space}
    m_{i,0} &= \frac{c_i^{\rm x}}{2} - \overline u_i,\quad m_{i,1} = \frac{2\overline u_i - u_i\lvert_{z=1}}{f_i-2},
\end{align}
which are now each affine functions of the state space $\{c_i^{\rm x}, \{u_{i,b}\}_{b=1}^B\}$, with the latter corresponding to the set of finite-volume cell averages of the MUSCL scheme (see Appendix~\eqref{eq:u_z_averages} onwards) via the quadrature rule \eqref{eq:fv_quadrature} and left-trace \eqref{eq:u_muscl_left_trace}:
\begin{align}
    \label{eq:u_overline_trace_fv}
    \overline u_i &:= \sum_{b=1}^B |I_b|u_{i,b},\quad u_i\lvert_{z=1} := u_{i,B}.
\end{align}
Then from \eqref{eq:fe_ent_expansion}, the dynamic entropy contribution can be written as the difference of entropy and relative entropy of moments as
\begin{align}
    \label{eq:convex_split_entropy}
    \begin{split}
        \frac{\phi_i^{\rm s}}{N_i^{\rm s}}\log\phi_i^{\rm s} &= {\rm ent}_i^{\rm cvx} - {\rm ent}_i^{\rm ccv}\\
        {\rm ent}_i^{\rm cvx} &:= \frac{\nu_i}{N_i}m_{i,0}\log(\nu_im_{i,0})\\
        {\rm ent}_i^{\rm ccv} &:= \frac{\nu_i}{N_i}m_{i,0}\log\frac{m_{i,0}}{m_{i,1}},
    \end{split}
\end{align}
which are each jointly convex functions (on the domain $m_{i,0},\ m_{i,1} > 0$) while the moments themselves are affine functions of the state sub-space $\{c_i^{\rm x}, \{u_{i,b}\}_{b=1}^B\}$.
We shall refer to this as the ``FH subspace.''
Finally, since we showed earlier that the Hessian of the potential \eqref{eq:g_mix_ij} is constant on the FH subspace, i.e. 
\begin{align}
    H^{\rm FH}(\bm{y}) &= H^{\rm FH} \quad \forall \bm{y} = \{\phi_i, c_i^{\rm x}\}_{i=1}^N,
\end{align}
letting $\bm{y}$ be a shorthand for a vector representation of it, there exists a fixed symmetric positive-definite $S$ such that
\begin{align}
    \label{eq:fe_S_fh}
    S - H^{\rm FH} &\succ 0.
\end{align}
Then, the following is a convex-concave split of the full free energy density \eqref{eq:fe_g_mix}:
\begin{align}
    \label{eq:g_mix_convex_split}
    g^{\rm mix} &= g_{\rm cvx}^{\rm mix} - g_{\rm ccv}^{\rm mix},\\
    \frac{g_{\rm cvx}^{\rm mix}}{k_BT} &= \sum_{i=1}^N\big({\rm ent}_i^{\rm cvx} + \omega_i(\alpha_i)\phi_i\big) + \frac12{\bm y}^\intercal S{\bm y},\\
    \frac{g_{\rm ccv}^{\rm mix}}{k_BT} &= \frac12{\bm y}^\intercal (S - H^{\rm FH}){\bm y} + \sum_{i=1}^N {\rm ent}_i^{\rm ccv}.
\end{align}
Now, for a given variable $\rho$, if $g^{\rm mix}$ is a function of $\rho$ with the convex-split \eqref{eq:g_mix_convex_split} (e.g. $c_i^{\rm x}$ or $\overline u_i$, \eqref{eq:fe_moment_state_space}), then defining the ``chemical potentials'' 
\begin{align}
    \mu_{\rm cvx} &= \frac{\partial g_{\rm cvx}^{\rm mix}}{\partial \rho},\quad \mu_{\rm ccv} = \frac{\partial g_{\rm ccv}^{\rm mix}}{\partial \rho},
\end{align}
it follows that the stationarity condition \eqref{eq:breg_diff_stationary} is expressible in terms of the chemical potentials as
\begin{align}
    \label{eq:g_mix_chemical_potential_lag}
    \frac{\partial}{\partial\rho_{k+1}}\underset{\rm breg}{\Delta} g^{\rm mix}(\rho_{k+1},\rho_k) &= \mu_{{\rm cvx},k+1} - \mu_{{\rm ccv},k},
\end{align} 
making clear that, as is usual in the convex-splitting procedure, the concave part is lagged.
With this convex split, we shall use the Bregman-stabilized increment \eqref{eq:breg_stab} of total free energy as follows.

First, let us express the total diffuse-domain free energy of mixing \eqref{eq:diffuse_E_mixing} in the compact form
\begin{align}
    E_\varepsilon^{\rm mix} &= \int_{\Tilde \Omega} (g^{\rm mix} + g^{\rm dir})\, dx_\varepsilon + \int_{\Tilde \Omega} \hat g\,d\Gamma_\varepsilon,
\end{align}
where for convenience we have defined the Dirichlet energy density
\begin{align}
    \label{eq:fe_g_dir}
    g^{\rm dir} &= \sum_{i=1}^N\frac{\kappa_i}{2}|\nabla\phi_i|^2.
\end{align}
Then, using the Bregman-stabilized increment of $g^{\rm mix}$ using the convex-concave split \eqref{eq:g_mix_convex_split}, the total free energy increment reads, noting the difference arising from the moving extracellular measure $\chi_\varepsilon$ \eqref{eq:diffuse_measures},
\begin{align}
    \label{eq:fe_delta_E_mix}
    \begin{split}
        &\Delta E_\varepsilon^{\rm mix}(\mathcal D_{k+1},\mathcal D_k) := \\
        &\qquad\int_{\Tilde \Omega}\underset{\rm breg}{\Delta} g^{\rm mix}(\mathcal D_{k+1},\mathcal D_k)dx_{\varepsilon,k+1}\ +\\
        &\qquad\int_{\Tilde \Omega}g^{\rm mix}(\mathcal D_k)(dx_{\varepsilon,k+1}-dx_{\varepsilon,k})\ +\\
        &\qquad\int_{\Tilde \Omega}g^{\rm dir}(\mathcal D_{k+1})dx_{\varepsilon, k+1} - \int_{\Tilde\Omega}g^{\rm dir}(\mathcal D_k)dx_{\varepsilon,k}\ +\\
        &\qquad\int_{\Tilde \Omega}\hat g(\mathcal D_{k+1})d\Gamma_{\varepsilon, k+1} - \int_{\Tilde \Omega}\hat g(\mathcal D_k)d\Gamma_{\varepsilon, k}.
    \end{split}
\end{align}
Noting that the elastic energies of single-gel strain \eqref{eq:diffuse_E_el_i_moment} and relative-gel strain \eqref{eq:diffuse_E_ij_moment} are fully linear in the state space $\mathcal D$, their respective energy increments are simply the usual ones:
\begin{align}
    \label{eq:delta_E_elastic}
    \Delta E_{\varepsilon}^{\rm el} &= \underset{\rm naive}{\Delta E_{\varepsilon}^{\rm el}},\quad \Delta E_{\varepsilon}^{\rm lock} = \underset{\rm naive}{\Delta E_{\varepsilon}^{\rm lock}},
\end{align}
which in fact motivated the moment representation of elastic strain energy in both the single-gel and cross-gel locking cases (Table~\ref{tab:moving_polyb_eps}) in CIPS II-III.
Accordingly, we shall define the total free energy increments 
\begin{align}
    \label{eq:fe_delta_E_total}
    \Delta E_\varepsilon = \Delta E_\varepsilon^{\rm mix} + \Delta E_\varepsilon^{\rm el},\ \ \Delta E_\varepsilon^+ = \Delta E_\varepsilon + \Delta E_\varepsilon^{\rm lock}.
\end{align}
Then from \eqref{eq:breg_stab}, we have the majorizing property 
\begin{align}
    \label{eq:fe_delta_E_majorization}
    \Delta E_\varepsilon(\mathcal D_{k+1}, \mathcal D_k) &\ge \underset{\rm naive}{\Delta E_\varepsilon}(\mathcal D_{k+1}, \mathcal D_k),
\end{align}
with deficit entirely due to the Bregman divergence 
\begin{align}
    \label{eq:fe_bregman_def}
    \int_{\Tilde\Omega} D_{g^{\rm mix}_{\rm ccv}}(\mathcal D_{k+1}, \mathcal D_k)dx_{\varepsilon, k+1} \ge 0,
\end{align}
and identically for $\Delta E_\varepsilon^+$ \eqref{eq:diffuse_E_plus}.
Let us note that the final energy increment \eqref{eq:fe_delta_E_mix}, after the Bregman stabilization \eqref{eq:breg_stab}, is still merely biconvex in the state  sub-spaces $(\mathcal D_{k+1}\setminus \{x_a^{\rm c}\}, \{x_a^{\rm c}\})$, with the latter being the cell positions.
This is due to the moving measures $dx_{\varepsilon, k+1}, d\Gamma_{\varepsilon,k+1}$ representing the cell motions in the diffuse-domain approximation \eqref{eq:diffuse_measures}.
In this first numerical implementation, we shall therefore fix the cell positions in space, while further developments may use e.g. alternate convex search (ACS) in which these two state sub-spaces are alternately frozen and separately solved as convex problems.

Fixing the cell positions $\{x_a^{\rm c}\}$ results in a jointly convex problem \eqref{eq:fe_delta_E_total} in rates $\mathcal S$, and in this case we have the following important consequence of the majorization property \eqref{eq:fe_delta_E_majorization}.
Suppose that all imposed fluxes vanish,
\begin{align}
    \label{eq:fe_zero_flux}
    q_{i,a} = Q_i = 0,
\end{align}
i.e. there is no external work being done upon the system, and the previous state $\mathcal D_k$ is admissible (i.e. within the constraint set, which forms the induction hypothesis).
Then, the no-movement update
\begin{align}
    \label{eq:fe_no_motion}
    \mathcal D_{k+1} &= \mathcal D_k,\quad \mathcal S = 0
\end{align}
is always admissible, recalling that the constraint potentials (e.g. \eqref{eq:diffuse_C_pot}) are homogeneous in the rates under zero-flux conditions \eqref{eq:fe_zero_flux}.
In this case \eqref{eq:fe_no_motion}, with the free-energy increment as defined \eqref{eq:fe_delta_E_total},
\begin{align}
    \Delta E_\varepsilon = \Delta E_{\varepsilon}^+ = \Psi = 0
\end{align}
up to tolerance.
Thus, for a closed system \eqref{eq:fe_zero_flux}, the consequence of the majorizing property \eqref{eq:fe_delta_E_majorization} is that a general update $(\mathcal D_{k+1}, \mathcal S)$ given by the mechanical timestep \eqref{eq:abs_mech_timestep} will be stationary at a value upper-bounded by the no-movement value \eqref{eq:fe_no_motion} due to the convexity of the increment \eqref{eq:fe_delta_E_total}.
Hence, the next step~\eqref{eq:abs_mech_timestep} satisfies the unconditional discrete energy dissipation law 
\begin{align}
    \label{eq:fe_unconditional_descent}
    E(\mathcal D_{k+1}) &\le E(\mathcal D_k) - \Delta t \Psi(\mathcal D_{k+1}, \mathcal S),
\end{align}
with additional (nonnegative) numerical dissipation arising purely from the Bregman deficit \eqref{eq:fe_bregman_def}.

\subsection{The mechanical timestep: semi-implicit schemes}
Let us now specify the individual timestepping schemes comprising \eqref{eq:abs_mech_timestep}.
The first is the simplest; we advance cell positions by implicit Euler 
\begin{align}
    \label{eq:mech_cell_pos_discrete}
    x_{a,k+1}^{\rm c} &= \mathcal F_{\Delta t}^{\rm m}(x_{a,k}^{\rm c}) := x_{a,k}^{\rm c} + v_{a,k+1}^{\rm c}\Delta t
\end{align}
and exactly advect the cell phase-field $\phi_{\varepsilon,a}^{\rm c}$ as in \eqref{eq:rigid_cell_ode}.
This defines the bulk $dx_{\varepsilon,k}$ and surface measures $d\Gamma_{\varepsilon, k}$ at discrete times $k$ through \eqref{eq:diffuse_measures}.
Next, we have the mechanical step of the generating function $u_i$ \eqref{eq:diffuse_u_i_dynamics},
\begin{align}
    \label{eq:mech_u_i}
    \mathcal F^{\rm m}(\chi_\varepsilon u_{i,b}) + \nabla \cdot (\chi_\varepsilon J_{i,b}^{\rm u}) &= f_iq_{\varepsilon,i}s_{i,b},
\end{align}
which is determined by integrating the continuum law \eqref{eq:u_i_dynamics} over the finite-volume discretization \eqref{eq:u_i_b_fv}, giving the flux and source terms 
\begin{align}
    J_{i,b}^{\rm u} &= \frac{1}{|I_b|}\int_{I_b}J_i^{\rm u}dz = v_i^{\rm s}(u_{i,b} - z_bc_i^{\rm xg}) + v_i^{\rm g}z_bc_i^{\rm xg},\\
    \label{eq:s_i_b_fv}
    s_{i,b} &= \frac{1}{|I_b|}\int_{I_b}(z - z^{f_i-1})dz = z_b - \frac{z_{b+\frac12}^{f_i}-z_{b-\frac12}^{f_i}}{f_i|I_b|},
\end{align}
where the flux $J_i^{\rm u}$ is as defined in \eqref{eq:u_i_flux}, $z_b$ are the partition midpoints (Appendix~\eqref{eq:z_b_midpoints}), and the source term arises from the DDM law \eqref{eq:diffuse_u_i_dynamics}. 
In discrete time, we use the semi-implicit scheme as abstractly described in \eqref{eq:abs_mech_timestep},
\begin{align}
    \label{eq:mech_u_i_discrete}
    \begin{split}
        &(\chi_\varepsilon u_{i,b})_{k+1} = \mathcal F_{\Delta t}^{\rm m}((\chi_\varepsilon u_{i,b})_{k}) := \\
        & (\chi_\varepsilon u_{i,b})_k + \Delta t\bigg[(f_iq_{\varepsilon,i})_ks_{i,b}\ - \\
        & \nabla \cdot \Big[\chi_{\varepsilon, k}(v_{i,k+1}^{\rm s}(u_{i,b} - z_bc_{i}^{\rm xg})_k + v_{i,k+1}^{\rm g}z_bc_{i,k}^{\rm xg})\Big]\bigg],
    \end{split}
\end{align}
in which the velocities (stationary variables of the OVP \eqref{eq:fe_rayleighian}) are implicit, while the Onsager mobilities giving rise to the final flux are lagged (explicit).
This ensures the resulting expression is convex (affine) in the rates $\mathcal S$.
Recalling the definitions \eqref{eq:u_overline_trace_fv} from the finite-volume scheme $u_{i,b}$, the effective timestep of the average is therefore 
\begin{align}
    \begin{split}
        &(\chi_{\varepsilon}\overline u_i)_{k+1} = (\chi_{\varepsilon}\overline u_i)_k + \Delta t\bigg[\frac{f_i-2}{2}q_{\varepsilon,i,k}\ - \\
        &\nabla \cdot \Big[\chi_{\varepsilon,k}(v_{i,k+1}^{\rm s}(\overline u_i - \frac{c_i^{\rm xg}}{2})_k + v_{i,k+1}^{\rm g}\frac{c_{i,k}^{\rm xg}}{2})\Big]\bigg]
    \end{split}
\end{align}
noting that $\sum_b |I_b|z_b = \frac12$ and $\sum_b |I_b|s_{i,b} = \frac12 - \frac{1}{f_i}$ from \eqref{eq:s_i_b_fv}, resulting in an expression which exactly matches the continuum case \eqref{eq:bar_u_i_dot}.
On the other hand, the left-trace value \eqref{eq:u_overline_trace_fv} has the $O(\Delta z_B)$ error over the continuum case \eqref{eq:u_i_flux},
\begin{align}
    \label{eq:mech_utrace_discrete}
    \begin{split}
        &(\chi_\varepsilon u_i\lvert_{z=1})_{k+1} = (\chi_\varepsilon u_i\lvert_{z=1})_k + \Delta t\bigg[(f_iq_{\varepsilon,i})_ks_{i,B}\ - \\
        &\nabla \cdot \Big[\chi_{\varepsilon,k}(v_{i,k+1}^{\rm s}(u_i\lvert_{z=1} - z_Bc_i^{\rm xg})_k + v_{i,k+1}^{\rm g}z_Bc_{i,k}^{\rm xg})\Big]\bigg]
    \end{split}
\end{align}
which we shall diminish by clustering the partitions \eqref{eq:u_i_b_fv} towards $z=1$, using the scheme in the Appendix~\eqref{eq:u_node_bias}.

We continue the semi-implicit pattern abstractly described in \eqref{eq:abs_mech_timestep}, starting with the crosslinking site concentration 
\begin{align}
    \label{eq:mech_c_i_x}
    \mathcal F^{\rm m}(\chi_\varepsilon c_i^{\rm x}) + \nabla \cdot (\chi_\varepsilon J_i^{\rm x}) &= f_iq_{\varepsilon,i},
\end{align}
whose flux $J_i^{\rm x}$ is as previously defined \eqref{eq:c_ix_sol_gel}.
Similarly to \eqref{eq:mech_u_i_discrete},
\begin{align}
    \label{eq:mech_c_i_x_discrete}
    \begin{split}
        &(\chi_\varepsilon c_i^{\rm x})_{k+1} = \mathcal F_{\Delta t}^{\rm m}((\chi_\varepsilon c_i^{\rm x})_k) := (\chi_\varepsilon c_i^{\rm x})_k\ + \\
        &\Delta t\bigg[(f_iq_{\varepsilon,i})_k - \nabla \cdot \Big[\chi_{\varepsilon,k}(v_{i,k+1}^{\rm s}c_{i,k}^{\rm xs} + v_{i,k+1}^{\rm g}c_{i,k}^{\rm xg})\Big]\bigg]
    \end{split}
\end{align}
with the sol-gel split of functional sites $c_i^{\rm xg} = u_i\lvert_{z=1}$ in \eqref{eq:mech_c_i_x_discrete} and \eqref{eq:mech_u_i_discrete} read off from the left-trace MUSCL value (Appendix~\eqref{eq:u_muscl_left_trace}).
Identically, the phase-fields are transported as (without restating the continuous time equation, which is preserved verbatim from \eqref{eq:diffuse_phi_i_transport}, as it has no source term from the crosslinking reaction):
\begin{align}
    \label{eq:mech_phi_i_discrete}
    \begin{split}
        &(\chi_\varepsilon \phi_i)_{k+1} = \mathcal F_{\Delta t}^{\rm m}((\chi_\varepsilon \phi_i)_k) := (\chi_\varepsilon \phi_i)_k\ + \\
        &\Delta t\bigg[(\nu_iq_{\varepsilon,i})_k - \nabla \cdot \Big[\chi_{\varepsilon, k}(v_{i,k+1}^{\rm s}\phi_{i,k}^{\rm s} + v_{i,k+1}^{\rm g}\phi_{i,k}^{\rm g})\Big]\!\bigg] 
    \end{split}
\end{align}
once again with the sol-gel split $\phi_i^{\rm s} / \nu_i = c_i^{\rm s} = (2\overline u_i - u_i\lvert_{z=1}) / (f_i - 2)$ (recalling \eqref{eq:u_s}) read off from the MUSCL quadrature rule \eqref{eq:fv_quadrature} and left-trace \eqref{eq:u_muscl_left_trace}.

Next, we arrive at the gel mechanical state, which as noted previously \eqref{eq:diffuse_gel_quant_factorizations} is resolved in already-$\chi_\varepsilon$-weighted form.
Let us note that the gel transport scheme \eqref{eq:mech_phi_i_discrete} implies the implicit Euler step (consistently with cell motions \eqref{eq:mech_cell_pos_discrete})
\begin{align}
    \label{eq:map_step_elastic}
    X_{k+1} &= X_k + \Delta t v_{k+1}(X_k),
\end{align}
under which the strain tensor transforms as 
\begin{align}
    {\sf F}_{k+1}(X_{k+1}) = \underbrace{(I + \Delta t {\sf L}_{k+1}(X_k))}_{=: {\sf G}(X_k)}{\sf F}_k(X_k)
\end{align}
dropping species subscripts for clarity, where as before the velocity gradient has convention \eqref{eq:vector_grad_convention}, 
\begin{align}
    {\sf L}^{ab} := (\nabla v)^{ab} = \partial^b v^a,
\end{align}
(using index notation as superscripts here only).
Hence, $dX_{k+1} = |{\sf G}|dX_k$, and the strain moment \eqref{eq:diffuse_m_i_moment}, shear modulus \eqref{eq:diffuse_shear_modulus}, and volumetric moment \eqref{eq:diffuse_ell_i} map as 
\begin{align}
    \label{eq:map_step_moments}
    \begin{split}
        {\sf m}_{\varepsilon, i, k+1}^*(X_{k+1})\,dX_{k+1} &= ({\sf G}\,{\sf m}_{\varepsilon, i, k}\,{\sf G}^\intercal)(X_{k})\,dX_k,\\
        \vartheta_{\varepsilon, i, k+1}^*(X_{k+1})\,dX_{k+1} &= \vartheta_{\varepsilon, i, k}(X_{k})\,dX_k,\\                       
        \ell_{\varepsilon, i, k+1}^*(X_{k+1})\,dX_{k+1} &= \big(\ell_{\varepsilon, i, k} + \vartheta_{\varepsilon, i, k}\log|{\sf G}|\big)(X_{k})\,dX_k.
    \end{split}
\end{align}
Since \eqref{eq:map_step_elastic} maps $\Tilde \Omega \to \Tilde \Omega$, the elastic energy \eqref{eq:diffuse_E_el_i_moment} increment is, using \eqref{eq:map_step_moments},
\begin{align}
    \label{eq:map_el_i_increment}
    \begin{split}
        &\Delta E^{\rm el}_{\varepsilon,i} := E^{\rm el}_{\varepsilon,i}(\mathcal D_{k+1}) - E^{\rm el}_{\varepsilon,i}(\mathcal D_k) = \\
        &\quad \int_{\Tilde\Omega}\Big[\tfrac12{\sf m}_{\varepsilon,i,k}:({\sf
    G}^\intercal{\sf G}-I) - \vartheta_{\varepsilon,i,k}\log|{\sf G}|\Big]dX_k
    \end{split}
\end{align}
(with $dX_k = d\Tilde x$ just the original fixed grid measure).
Note immediately that the volumetric moment $\ell_{\varepsilon, i}$ is not necessary to evolve.
Moreover, the stationarity condition for \eqref{eq:map_el_i_increment} at $v_{k+1} = 0$ is 
\begin{align}
    D\Delta E_{\varepsilon, i}^{\rm el}[\delta v](0) &= \int_{\Tilde \Omega} (\underbrace{{\sf m}_{\varepsilon,i,k} - \vartheta_{\varepsilon,i,k}I}_{=: {\sf T}_{\varepsilon, i, k}}) : \nabla \delta v\,d\Tilde x
\end{align}
which is simply the discrete semi-implicit form of the continuous-time stress power \eqref{eq:diffuse_elastic_power_ibp}.
However, the increment \eqref{eq:map_el_i_increment} is not convex at general $v_{k+1}$; its second variation reads
\begin{align}
    \label{eq:map_el_i_second_variation}
    \begin{split}
        &D^2\Delta E_{\varepsilon, i}^{\rm el}[\delta v, \delta v]  = \Delta t^2\int_{\Tilde\Omega}\Big[{\sf m}_{\varepsilon,i,k} : (\nabla\delta
v)^\intercal\nabla\delta v \\
        &\quad + \vartheta_{\varepsilon,i,k}\tr\big(({\sf G}^{-1}\nabla\delta v)^2\big)\Big]d\Tilde x
    \end{split}
\end{align}
from standard formulas \cite{matrixcookbook}.
We take the Rayleighian of the $i$th gel phase (dropping cross-interactions for this analysis) to be viscoelastic as
\begin{align}
    \label{eq:gel_viscoelastic_rayleighian}
    \mathcal R_{\Delta t, i}^{\rm viscoel} &= \frac{\Delta E_{\varepsilon, i}^{\rm el}}{\Delta t} + \frac{\eta}{2}\int_{\Tilde \Omega}|\nabla v_{i,k+1}^{\rm g}|^2 \rho_\varepsilon d\Tilde x
\end{align}
(with viscosity $\eta > 0$ as we shall add later \eqref{eq:fe_psi_visc} to screen mesh-scale gradients).
From \eqref{eq:map_el_i_second_variation}, using ${\sf A} : {\sf B} \ge \lambda_{\min}({\sf A})\tr({\sf B})$ for ${\sf A}, {\sf B} \succeq 0$, and 
\begin{align}
    \tr(({\sf A}{\sf B})^2) &\ge -{\sf A}{\sf B} : {\sf A}{\sf B} \ge -\lambda_{\max}({\sf A}^\intercal {\sf A}){\sf B} : {\sf B}
\end{align}
for ${\sf A},{\sf B} \in \R^{d\times d}$, the Rayleighian \eqref{eq:gel_viscoelastic_rayleighian} is convex in $v_{i,k+1}^{\rm g}$ if
\begin{align}
    \label{eq:el_inc_convex_pre}
    \Delta t\big[\lambda_{\rm min}({\sf m}_{\varepsilon, i, k}) - \vartheta_{\varepsilon, i, k}\lambda_{\rm min}({\sf G}^\intercal {\sf G})^{-1}\big] + \eta\rho_\varepsilon \ge 0
\end{align}
(recalling that ${\sf m}_\varepsilon, \vartheta_\varepsilon$ are $\chi_\varepsilon$-weighted, as is $\rho_\varepsilon$, making this satisfiable).
We obtain an \textit{a priori} bound for the unknown ${\sf G}$ in \eqref{eq:el_inc_convex_pre} by enforcing the CFL-like condition on the strain rate
\begin{align}
    \label{eq:cfl_stretch}
    \Delta t\, \lambda_{\min}({\sf D}) &\ge -{\rm CFL}_{\nabla v},\quad {\sf D} = \tfrac12({\sf L} + {\sf L}^\intercal),
\end{align}
with ${\rm CFL}_{\nabla v} \in (0, 1)$ a condition on the strain-rate tensor ${\sf D}$, which implies 
\begin{align}
    \lambda_{\min}({\sf G}^\intercal {\sf G}) &\ge (1 + \Delta t\, \lambda_{\min}({\sf D}) )^2\ge (1 - {\rm CFL}_{\nabla v})^2
\end{align}
under which \eqref{eq:el_inc_convex_pre} finally becomes the condition on $\Delta t$ with known coefficients
\begin{align}
    \label{eq:el_inc_convex}
    \Delta t\big[\lambda_{\rm min}({\sf m}_{\varepsilon, i, k}) - \vartheta_{\varepsilon, i, k}(1 - {\rm CFL}_{\nabla v})^{-2}\big] + \eta\phi_{i,k}^{\rm g}\chi_\varepsilon \ge 0.
\end{align}

Finally, it remains to approximate the timestep \eqref{eq:map_step_moments} in the original grid coordinates $X_k$.
Let each of the stepped quantities \eqref{eq:map_step_moments} be abstractly represented by ${\sf A}_{k+1}^*(X_{k+1}) = {\sf B}(X_k)dX_k$.
For any compactly supported test function $f \in C_c^\infty(\Tilde\Omega)$, we have 
\begin{align}
    \label{eq:test_fn_remap_1}
    \begin{split}
        &\int_{\Tilde \Omega} f(X_{k+1}){\sf A}_{k+1}^*(X_{k+1})\,dX_{k+1} \\
        &\qquad \qquad - \int_{\Tilde \Omega}f(X_k){\sf B}(X_k)\,dX_k\\
        &= \int_{\Tilde \Omega} (f(X_{k+1}) - f(X_k)){\sf B}(X_k)\,dX_k\\
        &= \int_{\Tilde \Omega} (\nabla f(X_k) \cdot \Delta t v_{k+1}(X_k)){\sf B}(X_k)dX_k + O(\Delta t^2)\\
        &= -\int_{\Tilde \Omega} \Delta t f\,\nabla\cdot(v_{k+1}{\sf B})d\Tilde x + O(\Delta t^2),
    \end{split}
\end{align}
where we have Taylor expanded $f$ about $X_k$ in the second step.
Hence, localizing, the step approximating the pullback \eqref{eq:map_step_moments} to $O(\Delta t^2)$ is 
\begin{align}
    \label{eq:gel_mech_step}
    {\sf A}_{k+1} &= {\sf B} - \Delta t \nabla \cdot (v_{k+1}{\sf B}).
\end{align}
Note that $\int_{\Tilde \Omega} {\sf A_{k+1}}\,d\Tilde x = \int_{\Tilde \Omega} {\sf B}\,d\Tilde x$ by the divergence theorem and zero-flux conditions on the outer surface $\Sigma$, hence the strain energy \eqref{eq:map_el_i_increment} is unchanged by this truncation.
Then, the timestepping schemes for the strain moment and shear modulus are
\begin{align}
    \label{eq:mech_m_i_discrete}
    {\sf m}_{\varepsilon, i, k+1} &={\sf G}{\sf m}_{\varepsilon, i, k}{\sf G}^\intercal - \Delta t \nabla \cdot (v_{i,k+1}^{\rm g}{\sf G}{\sf m}_{\varepsilon, i, k}{\sf G}^\intercal)\\
    \label{eq:mech_vartheta_i_discrete}
    \vartheta_{\varepsilon, i, k+1} &= \vartheta_{\varepsilon, i, k} - \Delta t\nabla \cdot (v_{i,k+1}^{\rm g} \vartheta_{\varepsilon, i, k}).
\end{align}
This \eqref{eq:mech_m_i_discrete}-\eqref{eq:mech_vartheta_i_discrete} completes the timestepping scheme, retaining energy descent \eqref{eq:fe_unconditional_descent} under the timestep restrictions \eqref{eq:cfl_stretch}, \eqref{eq:el_inc_convex}.
We note that the step \eqref{eq:mech_m_i_discrete} preserves the PSD cone under the following upwinding scheme we use for the transport term.
In this initial numerical analysis, we do not derive a similar positivity-preserving kinematic step for the rank-four strain moments $\Tilde{\sf m}_{\varepsilon, ij, k+1}$ underlying the stress rate due to topological locking \eqref{eq:diffuse_E_dot_rel}.

\subsection{Finite element spaces and positivity-preserving transport}
\label{sec:fe_elements}

For all state variables $\mathcal D$, we use degree-zero discontinuous Galerkin (\texttt{DG0}) elements, giving effectively a finite-volume scheme for their transport.
We choose the space and its degree for two reasons: (i) positivity-preserving transport via upwinding can be enforced under a timestep (CFL) condition, and (ii) the irreversible gelation half-step acts pointwise in space, which can require re-interpolation when the space is of higher regularity.
This re-interpolation would in general break the key algebraic invariants among the internal chemical state variables underlying the gelation kinetics, such as \eqref{eq:m_i_0}, \eqref{eq:phi_xs_m0_rel}.

While \texttt{P1} phase-fields $\phi$ as are standard in Cahn-Hilliard schemes allow standard integration by parts, \texttt{DG0} elements are piecewise-constant (representing partition averages), hence their distributional gradient is supported on facets (partition boundaries).
Hence, two modifications over the usual scheme are in order.
First, we introduce an auxiliary \texttt{DG0} variable $\omega$ to capture the Korteweg stress, as is usual,
\begin{align}
    \chi_\varepsilon \omega_{i,k+1} &= -\kappa_i \nabla \cdot \chi_\varepsilon \nabla \phi_{i,k+1} + \frac{\partial \hat g}{\partial \phi_i}d\Gamma_\varepsilon
\end{align}
with $\Delta \phi$ the standard finite-volume Laplacian in the following expansion, enforced weakly:
\begin{align}
    \omega_{i,k+1} &= -\kappa_i \Delta \phi_{i,k+1} + \frac{1}{\chi_\varepsilon}C_{\varepsilon, i}\\
    C_{\varepsilon, i} &= \kappa_i \nabla \phi_{i,k+1}\cdot \nabla \phi_\varepsilon^{\rm c} + \frac{\partial \hat g}{\partial \phi_i}d\Gamma_\varepsilon,
\end{align}
where we recognize $C_{\varepsilon, i} = 0$ as the wetting boundary condition \eqref{eq:diffuse_wet_bc}.

Second, integration by parts of a \texttt{DG0} function $\mu_k$, at step $k$, is expressed by a partition-wise divergence theorem as 
\begin{align}
    \label{eq:dg0_pre_upwind_flux}
    \begin{split}
        \int_{\Tilde \Omega} \mu_k (\nabla \cdot J)d\Tilde x &= \sum_{K\in\mathcal M} \mu_{k,K}\int_{\partial K\setminus \Sigma}J\cdot n dS \\
        &+ \int_\Sigma \mu_k J\cdot n\,dS,
    \end{split}
\end{align}
where $J$ is a generic flux decomposing into velocity-density pairs as $J = \sum_\alpha v_{k+1,\alpha} \rho_{k,\alpha}$, $K$ are the \texttt{DG0} finite-volume partitions, $\partial K$ are their polyhedral facets, and $\mu_{k,K}$ is the constant value of $\mu_k$ on the partition $K$.
Then, we choose the upwinding scheme
\begin{align}
    \label{eq:dg0_upwind_flux}
    \int_{\partial K\setminus\Sigma} J \cdot n dS &:= \sum_{F \subset \partial K\setminus \Sigma}\int_F \sum_\alpha (v_{k+1,\alpha}\cdot n) \rho_{k,\alpha}^{K\uparrow}\,dS
\end{align}
with $F$ denoting \textit{interior} facets of cell $K$ (i.e. those not incident with the outer boundary $\Sigma$) and $\rho_{k,\alpha}^{K\uparrow}$ denoting the upwind selector
\begin{align}
    \label{eq:dg0_upwind_selector}
    \rho_{k,\alpha}^{K\uparrow} &= 
    \begin{cases}
        \rho_{k,\alpha}(K) & v_{k,\alpha} \cdot n > 0\\
        \rho_{k,\alpha}(K'),\ K'\overset{F}{\sim} K & v_{k,\alpha} \cdot n < 0\\
        \text{consistent} & v_{k,\alpha} \cdot n = 0
    \end{cases}
\end{align}
where $K'$ is the neighbor to $K$ across facet $F$.
(``Consistent'' indicates that, in the case of ties, a single choice $K_{\rm tie}$ is chosen out of each pair $(K, K')$ shared by $F$.)
Note that we intentionally use \textit{lagged} velocities for the selector $\sign(v_{k,\alpha}\cdot n)$; consistent with the rest of the scheme, this is what ensures the upwind flux remains affine in velocities, and hence the overall OVP step remains convex.
At the same time, the flux $J$ itself still uses unknown velocities $v_{k+1,\alpha}$ for transport, ensuring that $\mathcal D_{k+1} = \mathcal D_k$ when $\mathcal S = 0$.
These are two of the necessary conditions required for energy descent \eqref{eq:fe_unconditional_descent}.

Finally, for \texttt{DG0} fields $f$ which require positivity-preserving transport (e.g., the phase field $\phi$ and all internal chemomechanical states of PolyB) under $\partial_t f + \nabla \cdot J = 0$, the upwind rule \eqref{eq:dg0_upwind_selector} is used to enforce the discrete-time transport weakly via $\langle f_{k+1} - f_k + \Delta t_k(\nabla \cdot J), \delta f\rangle = 0$, with $\delta f$ the test function paired to $f$.
This is complemented with the following timestep (CFL) condition 
\begin{align}
    \label{eq:phi_dg0_cfl}
    \begin{split}
        \Delta t_k &\le {\rm CFL}_{\texttt{DG0}} \cdot \min_{K \in \mathcal M}\frac{1}{O_{K}}\int_Kf_k\,d\Tilde x,\\
        O_{K} &= \int_{\partial K\setminus\Sigma}\max\bigg(0,\sum_\alpha (v_{k+1,\alpha}\cdot n)\rho_{k,\alpha}^{K\uparrow}\bigg)\, dS,
    \end{split}
\end{align}
where $O_K$ is the rate of outflow of partition $K$ under \eqref{eq:dg0_upwind_flux}.
(The densities $f_k$ and $\rho_{k,\alpha}$ cancel where related, giving a purely kinematic condition on $v_{k+1}$ in this case.)
Of course, the bound \eqref{eq:phi_dg0_cfl} depends upon the unknown velocity $v_{k+1}$ and is hence checked after the OVP step; in the case of failure, the step is re-tried with a constant fraction of the maximum value (Table \ref{tab:ecm_parameters}) permitted by \eqref{eq:phi_dg0_cfl}, with the \textit{upwind selector} \eqref{eq:dg0_upwind_selector} \textit{now using this solved velocity as non-differentiated data} to improve the likelihood of satisfaction upon the retry. 
This push-back is performed only once, however, so subsequent retries are guaranteed to eventually terminate (and not oscillate for small velocities). 
The same logic is used in enforcement of the strain-rate CFL condition \eqref{eq:cfl_stretch}.

Lastly, the rate variables $\mathcal S$ are given the elements:
\begin{align}
    \label{eq:ovp_rate_elements}
    v_i^{\rm s}, v_i^{\rm g}&\in\texttt{P2}(\Tilde\Omega),\quad p, \lambda_i^{\rm s}, \lambda_i^{\rm g} \in \texttt{DG0}(\Tilde\Omega),\quad \Lambda_i^{\rm s}, \Lambda_i^{\rm g} \in \texttt{P1}(\Sigma).
\end{align}
The velocities and pressure form an inf-sup / LBB stable pair 
to avoid oscillations in the pressure.
We stabilize the bulk Lagrange multipliers $\lambda_i^{\rm s}, \lambda_i^{\rm g}$ enforcing the diffuse-domain flux boundary conditions by a dissipative relaxation as follows.

\begin{table}
	\caption{\label{tab:ecm_parameters}%
	Complete list of parameters for the finite-element implementation of Polymerizing-Model B(+).
    Nominal values are listed in the column N.v.
	Initial conditions of the respective fields are understood to be supplied.
	}
	\begin{ruledtabular}
	\begin{tabular}{llll}
	Symbol & Parameter & N.v. & Range \\ \noalign{\vspace{1pt}} \hline \noalign{\vspace{2pt}}
	\multicolumn{4}{l}{Parameters for chemically distinct species $i=1\ldots N$}\\
	\noalign{\vspace{2pt}} \hline \noalign{\vspace{2pt}}
		$\kappa_i$ & Interfacial-energy coefficient & $10^{-3}$ & $\mathbb R_{>0}$ \\
		$N_i$ & Base polymerization degree & $1$ & $\mathbb R_{>0}$ \\
		$\nu_i$ & Molecular volume [$\phi_i=\nu_i c_i$] & $1$ & $\mathbb R_{>0}$ \\
		$D_i$ & Sol phase diffusivity & $1$ & $\mathbb R_{\ge 0}$ \\
		$d_i^0$ & Bulk affinity coefficient & $0$ & $\mathbb R$ \\
		$\hat d_i^0$ & Cell-surf. affinity coefficient & $0$ & $\mathbb R$ \\
		$\zeta_i^{\rm cs}$ & Cell-sol drag coefficient & $1$ & $\mathbb R_{\ge 0}$ \\
		$Q_i$ & Sol flux through boundary & $0$ & $\mathbb R$, \eqref{eq:sum_nu_Q_sigma} \\
	\noalign{\vspace{2pt}} \hline \noalign{\vspace{2pt}}
	\multicolumn{4}{l}{For polymerizing phases $i$}\\
	\noalign{\vspace{2pt}} \hline \noalign{\vspace{2pt}}
		$f_i$ & Monomer functionality & $3$ & $\mathbb N_{\ge 3}$ \\
		$\gamma_i$ & Crosslinking reaction rate & $O(10)$ & $\mathbb R_{>0}$ \\
		$G_0$ & Cycle shear modulus & $O(1)$ & $\mathbb R_{>0}$ \\
		$d_i^1$ & Rxn-dependent bulk affinity & $0$ & $\mathbb R$ \\
		$\zeta_i^{\rm cg}$ & Cell-gel drag coefficient & $1$ & $\mathbb R_{\ge 0}$ \\
		$\zeta_i^{\rm eg}$ & Boundary-gel drag coefficient & $0$ & $\mathbb R_{\ge 0}$ \\
	\noalign{\vspace{2pt}} \hline \noalign{\vspace{2pt}}
	\multicolumn{4}{l}{Cross-interaction parameters among extracellular sp. and cells}\\
	\noalign{\vspace{2pt}} \hline \noalign{\vspace{2pt}}
		$c_{ij}^{\{00\ldots 11\}}$ & Flory-Huggins coefficients & $O(1)$ & $\mathbb R^4$, \eqref{eq:c_ij_symmetries} \\
		$\zeta_{ij}^{\rm gg}$ & Gel-gel drag coefficient & $1$ & $\mathbb R_{\ge 0}$ \\ 
		$\zeta_{ij}^{\rm gs}$ & Gel-sol drag coefficient & $1$ & $\mathbb R_{\ge 0}$ \\
		$\varrho_{ij}$ & Hook-loop capture volume & $1$ & $\mathbb R_{\ge 0}$, \eqref{eq:b_ij_vartheta} \\
		$q_{i,a}$ & Flux of species $i$ across cell $a$ & $0$ & $\mathbb R$, \eqref{eq:sum_q_i_eps} \\
		$\eta_b$ & Dilatational viscosity & $10^5$ & $\mathbb R_{>0}$, \eqref{eq:cvx_pressure} \\
        \noalign{\vspace{2pt}} \hline \noalign{\vspace{2pt}}
	\multicolumn{4}{l}{Cell phase parameters for cells $a=1\ldots M$}\\
	\noalign{\vspace{2pt}} \hline \noalign{\vspace{2pt}}
		$x_a^{\rm c}(0)$ & Initial center of cell $a$ & \textemdash & $\Tilde\Omega$ \\
		$R_a$ & Radius of cell $a$ & \textemdash & $\mathbb R_{>0}$ \\
		$\varepsilon$ & Diffuse-domain width & $3h$ & $\mathbb R_{>0}$ \\
		$\varsigma\varepsilon$ & Membrane permeability & $10^{-8}$ & $\mathbb R_{> 0}$, \eqref{eq:crossing_dissipation} \\
        \noalign{\vspace{2pt}} \hline \noalign{\vspace{2pt}}
	\multicolumn{4}{l}{Global solver parameters}\\
	\noalign{\vspace{2pt}} \hline \noalign{\vspace{2pt}}
		$k_BT$ & Temperature & $1$ & $\mathbb R_{>0}$ \\
        $h$ & Mesh scale in bulk & \textemdash & $\R_{>0}$ \\
        $n_\varepsilon$ & Num refining elements per $\varepsilon$ & 5 & $\R_{>0}$ \\
        $\mathcal M$ & Finite-element mesh & \textemdash & \eqref{eq:fe_mesh}\\
		$\Delta t$ & Max timestep size at step $k$ & $10^{-3}$ & $\mathbb R_{>0}$ \\
		${\rm CFL}_u$ & CFL value for $u_i$ $z$-transport & $0.5$ & $(0,1]$ \\
		${\rm CFL}_{\texttt{DG0}}$ & CFL for n.n. \texttt{DG0}-transport & $0.7$ & $(0,1]$ \\
		${\rm CFL}_{\nabla v}$ & CFL for strain rate & $0.7$ & $(0,1]$ \\
		${\rm retry}$ & CFL bound retry fraction & $0.8$ & $(0,1)$, \eqref{eq:phi_dg0_cfl} \\
		$\{I_b\}_{b=1}^B$ & Finite-volume partition in $z$ & $r=1.05$ & \eqref{eq:u_node_bias}\\
		$S$ & F-H majorant matrix & \textemdash & \eqref{eq:fe_S_fh} \\
		$\delta$ & Log-regularization floor & $10^{-4}$ & $\mathbb R_{>0}$, \eqref{eq:log_reg_delta} \\
		$\chi_*$ & Domain-indicator floor & $10^{-6}$ & $\mathbb R_{>0}$, \eqref{eq:fe_chi_floor} \\
		$\ell_{\eta}^{\rm s}$ & Sol viscous screening length & $2h$ & $[h,\varepsilon)$, \eqref{eq:fe_psi_visc} \\
		$\ell_{\eta}^{\rm g}$ & Gel viscous screening length & $2h$ & $[h,\varepsilon)$, \eqref{eq:fe_psi_visc} \\
		$(\chi\phi)_*$ & Dissipation floor & $10^{-3}$ & $\mathbb R_{>0}$, \eqref{eq:dissipation_floor} \\
		${\rm rtol}_{\mathcal R}$ & Tolerance for OVP step & $10^{-5}$ & $\mathbb R_{> 0}$\\
	\end{tabular} 
	\end{ruledtabular}
\end{table}

\subsection{Regularization and well-posedness of the OVP}
We use the following regularizations to ensure well-posedness of the Rayleighian \eqref{eq:fe_rayleighian} in the velocities and Lagrange multipliers.

\paragraph{Floors.}
In mixing entropies of $g^{\rm mix}$, i.e. \eqref{eq:convex_split_entropy}, we shall use the $C^1$ regularized logarithm 
\begin{align}
    \label{eq:log_reg_delta}
    \log_\delta(\phi) &:= \begin{cases}
        \log \phi & \delta < \phi\\
        \log \delta + \frac{\phi - \delta}{\delta} & \delta \ge \phi,
    \end{cases}
\end{align}
as is standard in numerical treatments of the Cahn-Hilliard equation \cite{chen_positivity-preserving_2019}.
(Importantly, \eqref{eq:log_reg_delta} is evaluated on arguments in the convex-split entropy \eqref{eq:convex_split_entropy} on ratios as written, without expanding into differences, which preserves the joint convexity.)
Next, to ensure that the diffuse-domain equations (\eqref{eq:fe_rayleighian} and the timestepping schemes) are well-posed in the entire domain $\Tilde\Omega$, we shall add a floor to the extracellular measure as 
\begin{align}
    \label{eq:fe_chi_floor}
    \chi_\varepsilon &\mapsto \chi_\varepsilon + \chi_*,\quad \chi_* \ll1
\end{align}
as is standard in numerical treatments of the diffuse domain method \cite{li_solving_2009,lervag_analysis_2015}.

\paragraph{Coercivity in velocity.}
The dissipation potentials underlying the rate problem \eqref{eq:abs_mech_timestep}, \eqref{eq:fe_rayleighian} are only $L^2$-coercive (Darcy-type drag) in velocities.
However, there is no $H^1$ coercivity, which we find empirically can lead to large velocity gradients; as noted in the earlier section deriving the gel mechanical step \eqref{eq:gel_viscoelastic_rayleighian}-\eqref{eq:mech_m_i_discrete}, we introduce the following viscous regularization via the dissipation potentials (added to \eqref{eq:fe_rayleighian}),
\begin{align}
    \label{eq:fe_psi_visc}
    \Psi_\eta^{\rm visc}(\phi, v)
      &= \frac{\eta}{2}\int_{\Tilde\Omega}|\nabla v|^2(\phi\,dx_{\varepsilon})^+,\ \eta = \frac{\ell_\eta^2}{D},
\end{align}
where $\ell_\eta$ is a viscous screening length of (sol / gel phases of) species $\phi$ with velocity $v$, typically set to a small multiple of the mesh characteristic lengthscale (Table~\ref{tab:ecm_parameters}).
We use a dissipation floor to ensure well-posedness (accounting for vanishing $\phi$, in addition to \eqref{eq:fe_chi_floor}) using the smooth-maximum function
\begin{align}
    (\phi\chi_\varepsilon)^+ &:= \sqrt{(\phi\chi_\varepsilon)^2 + (\phi\chi_\varepsilon)_*^2},
\end{align}
with $(\phi\chi_\varepsilon)_*$ the imposed floor value (Table \ref{tab:ecm_parameters}).

\paragraph{Well-posedness in vanishing supports.}
Similarly, $L^2$ coercivity only holds on the support of $\phi$, hence linearized solves of \eqref{eq:fe_rayleighian} (e.g. via Newton's method) will encounter large nullspaces corresponding to the DOFs on which this density vanishes.
Therefore, in Darcy-type dissipation potentials such as \eqref{eq:diffuse_Psi_s}, we shall also impose the floor 
\begin{align}
    \label{eq:dissipation_floor}
    \Psi_{\varepsilon^*}(\phi, v) &= \int_{\Tilde \Omega} \frac{|v|^2}{2D} (\phi\, dx_\varepsilon)^+,
\end{align}
where generically $\phi$ is a phase-field, $v$ its velocity, $D$ its diffusion constant defining the linear mobility \eqref{eq:mobility_intro}, and $\chi_\varepsilon$ is the diffuse extracellular measure as before.

\paragraph{Stabilization of Lagrange multipliers.}
Let us briefly recall the distributed Lagrange multipliers enforcing cell-surface flux conditions \eqref{eq:diffuse_C_pot_s}, \eqref{eq:diffuse_C_pot_g} (here specialized to the stationary-cell case, hence $d\dot\Gamma_\varepsilon = 0$), which define constraint potentials of the general form
\begin{align}
    \label{eq:C_lambda_penalty}
    \mathcal C_{\lambda} &= \int_{\Tilde \Omega}\lambda h\, d\Tilde x,\ h = \phi v\cdot n_\varepsilon d\Gamma_\varepsilon + \nu q_{\varepsilon}
\end{align}
with $\nu q_\varepsilon$ the imposed flux into the extracellular bulk.
(In this subsection, as throughout the scheme \eqref{eq:mech_cell_pos_discrete}-\eqref{eq:mech_vartheta_i_discrete}, densities $\phi = \phi_k$ are lagged and $v = v_{k+1}$ are live.)
With $h$ the normal flux per unit volume $(d\Tilde x)$, we can define, similarly to the bulk dissipation potentials \eqref{eq:diffuse_Psi_s}, \eqref{eq:diffuse_Psi_g}, the membrane-crossing potential due to poroelastic drag
\begin{align}
    \label{eq:crossing_dissipation}
    \Psi_\lambda(h) &= \int_{\Tilde \Omega} \frac{h^2}{2M_\lambda(\phi)}d\Tilde x,\quad M_\lambda(\phi) = \varsigma \phi,
\end{align}
with $\varsigma$ a membrane permeability.
(We make the membrane effectively impermeable, up to actively transported species given the specified flux values (Table~\ref{tab:ecm_parameters}), by setting a low permeability $\varsigma \ll 1$.)
Notice that by definition $\mathcal C_\lambda = \langle \lambda, h\rangle$ and therefore $\Psi_\lambda$ is the convex conjugate (Legendre transform)
\begin{align}
    \label{eq:crossing_dissipation_cvx} 
    \Psi_\lambda(h) &= \sup_{\lambda}\Big[\mathcal C_\lambda - \Psi_\lambda^*(\lambda)\Big],
\end{align}
where 
\begin{align}
    \Psi_\lambda^*(\lambda) = \frac12\int_{\Tilde \Omega} M_\lambda(\phi)\lambda^2\,d\Tilde x.
\end{align}
Notice that \eqref{eq:crossing_dissipation} is now a genuine dissipation potential; it is the power dissipated due to normal poroelastic drag of species crossing the cell surface, with $\varsigma\varepsilon$ having units of permeability, i.e. length$\cdot$(pressure$\cdot$time)$^{-1}$.

\begin{figure*}[t]
    \includegraphics[width=\textwidth]{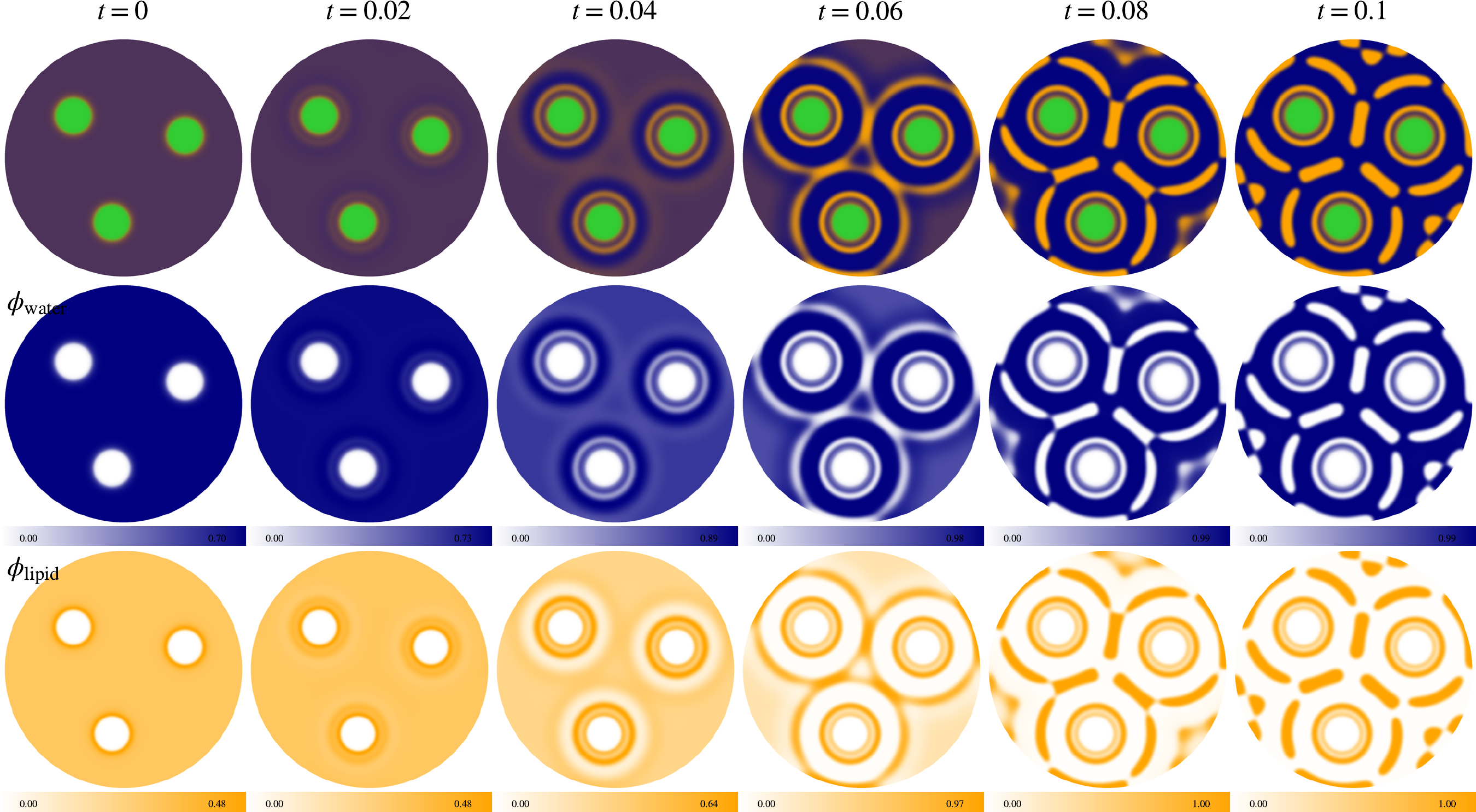} 
    \caption{
        Surface-directed spinodal decomposition of non-polymerizing species around cells followed by coarsening and breakup into droplets, over 100 timesteps in the interval $[0, 0.1]$.
        Phases are denoted as green (cells), gold (``lipid,'' a hydrophobic phase), and blue (``water,'' the solvent).
        Row 1 shows the joint configuration with overlaid phases with fixed range $[0, 1]$ for all phases, with transparency set by phase value.
        Row 2 is the water phase, with ranges dynamically sized for each panel, and similarly Row 3 isolates the lipid phase.
        Mild cell-surface affinity coefficients $\hat d_{\rm l}^0 = -0.01, \hat d_{\rm w}^0 = 0.01$ set the respective contact angles with cells as seen at $t=0$ (left column).
        Spinodal decomposition is thermally induced with $\chi=5$ throughout, with all species non-polymerizing.
        Gradient penalty coefficient is $\kappa = 5 \times 10^{-4}$ for both.
        As seen at $t=0.04$, a secondary ring forms close to cell surfaces with an exclusion zone of the hydrophobic phase extending to the inter-cell midpoints, forming a transient structure ($t=0.06$) reminiscent of a Plateau border.
        By $t=0.08$, this structure has begun breaking up into droplets and tending towards bulk phase separation by $t=0.1$.
        Other parameters are $k_BT=D=1$ with mesh lengthscale $h=0.01$.
    }
    \label{fig:llps}
\end{figure*}

Similarly, recall that pressure enforces incompressible motion \eqref{eq:diffuse_incompressibility} via 
\begin{align}
    \label{eq:constr_p_suppl}
    \mathcal C_p &= \int_{\Tilde\Omega} pf\, d\Tilde x,\ f=-\sum_i \nabla \cdot (\chi_\varepsilon J_i),
\end{align}
recalling that the source terms $\sum_i \nu_iq_{\varepsilon,i} = 0$ must sum to zero \eqref{eq:sum_q_i_eps}.
Let us associate to the compressible motion $f$ a dilatational viscosity $\eta_{\rm b}$,
\begin{align}
    \Psi_p (f) &= \int_{\Tilde \Omega} \frac{f^2}{2M_p(\Phi)}d\Tilde x,\quad M_p(\Phi) = \eta_{\rm b}^{-1}\Phi,
\end{align}
where $\Phi = \sum_i \chi_\varepsilon \phi_i$ is the bulk volume fraction and $\Psi_p$ is the power dissipated by its rate of change.
Then, as in \eqref{eq:crossing_dissipation_cvx} this power is the Legendre transform
\begin{align}
    \label{eq:cvx_pressure}
    \Psi_p(f) &= \sup_p \Big[\mathcal C_p - \Psi_p^*(p)\Big]
\end{align}
where 
\begin{align}
    \Psi_p^*(p) &= \frac12\int_{\Tilde\Omega} M_p(\Phi) p^2\,d\Tilde x.
\end{align}
Finally, we shall use \eqref{eq:cvx_pressure} over \eqref{eq:constr_p_suppl} in practice, which is a stabilization similar to that used for pressure in Stokes-type equations \cite{hackbusch_stabilization_1984}.
An important implication in our case is that pressure is now well-posed throughout the domain $\Tilde\Omega$.

\paragraph{Diagnostics.}
Lastly, let us recall from the introduction \eqref{eq:hat_R_intro}-\eqref{eq:psi_dual_intro} the \textit{excess Rayleighian}
\begin{align}
    \label{eq:exc_rayleighian}
    \mathscr L &= \hat{\mathcal R} - \hat{\mathcal R}_{\min},\quad \hat{\mathcal R}_{\min} = - \hat \Psi^*,
\end{align}
where $\hat{\mathcal R}$ indicates the (fully equivalent) rewriting of $\mathcal R$ \eqref{eq:fe_rayleighian} in terms of flux variables as in \eqref{eq:hat_R_intro}, $\hat \Psi$ is the convex functional defined by subsuming constraints via their indicator functions as in \eqref{eq:hat_psi_intro}, and $\hat \Psi^*$ is its convex conjugate or \textit{dual dissipation potential} \eqref{eq:psi_dual_intro}.
Since in the continuous-time OVP, \eqref{eq:exc_rayleighian} vanishes precisely at force-balance, it is therefore the correct tolerance to use for nonlinear solvers (e.g. for stopping Newton iterations).
Standard tolerances are expressed as unweighted norms in the element's coefficient space; \eqref{eq:exc_rayleighian} is the physical error, i.e. the square error of velocity in the \textit{Onsager metric} defined by the dissipation potential $\Psi$ (e.g. Wasserstein, in the unconstrained case) which underlies the gradient-flow structure \eqref{eq:grad_flow_intro}.
We note that this excess Rayleighian \eqref{eq:exc_rayleighian} is precisely the Lagrangian density of the Onsager-Machlup integral, which was argued on the same basis by Doi \cite{doi_onsager_2015} as the correct selection principle for the choice of an underlying approximant space.
(Here we fix the underlying finite-element spaces, and rather use \eqref{eq:exc_rayleighian} to define a natural, physical tolerance for the variational problem.)
In practice, we implement this as a stopping criterion for Newton iterations via
\begin{align}
    \hat R &\le -(1 - {\rm rtol}_{\mathcal R})\hat \Psi^*,
\end{align}
where ${\rm rtol}_{\mathcal R}$ is a specified relative tolerance (Table~\ref{tab:ecm_parameters}).

\subsection{Numerical studies}

\begin{figure*}[t]
    \includegraphics[width=\textwidth]{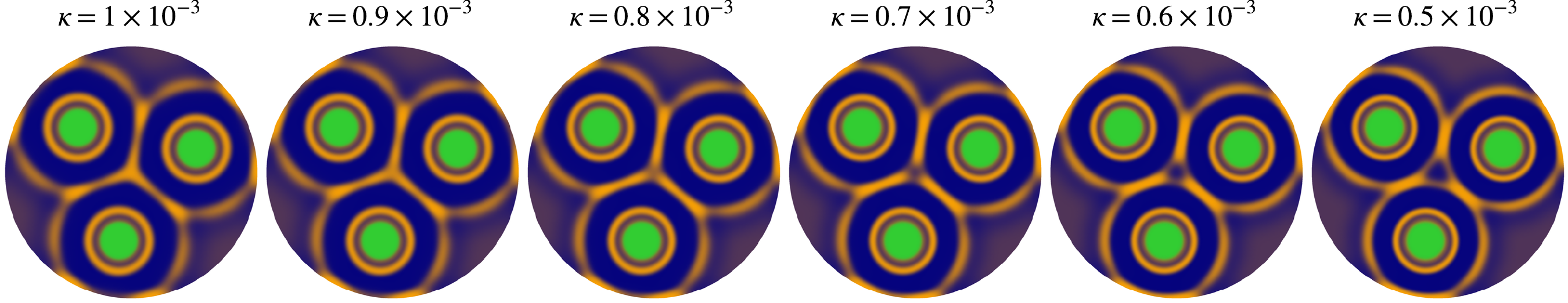} 
    \includegraphics[width=\textwidth]{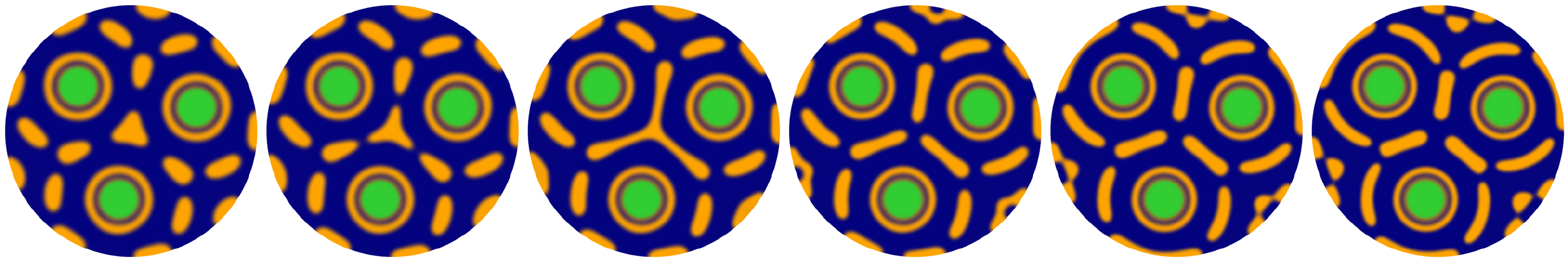} 
    \caption{
        Surface-directed spinodal decomposition over the sweep of $\kappa = (1 \ldots 0.5) \times 10^{-3}$ shows similar tessellation-like morphologies at $t=0.06$ (top) while coarsening into distinct droplet patterns by $t=0.1$ (bottom). 
        Parameters are otherwise identical to Fig.~\ref{fig:llps}.
        Droplet breakup patterns appear to stabilize, from left to right, the vertices or edges of the tessellation.
    }
    \label{fig:llps_sweep}
\end{figure*}

We use the above energy-stable, positivity-preserving finite element scheme to study the diffuse-domain approximation PolyB$_\varepsilon$ (Table~\ref{tab:moving_polyb_eps}) in Section~\ref{sec:numerics}.
A detailed enumeration of all parameters, including physical constants, is given above in Table \ref{tab:ecm_parameters}.
As discussed there, in these initial numerical studies, we do not solve for the moving-cell case (Moving-PolyB and variants) as the resulting problem is not jointly convex in the state variables, leaving this to future extensions of the scheme to moving domains.
The software is released as an open-source package under the MIT license at \url{https://github.com/asrvsn/ovpsolver}.

\paragraph{Cell triplet in the unit disk.}

For the purposes of this numerical study, we consider perhaps the simplest cellular configuration of three cells, placed roughly equidistant in the unit disk (Fig.~\ref{fig:llps}).
The radii of the cells are roughly one-tenth that of the disk, which are endowed with diffuse-interface lengthscale $\varepsilon$ set to a few multiples of the mesh lengthscale $h$ (Table~\ref{tab:ecm_parameters}).
As noted before, neutral contact-angle wetting conditions are imposed at the outer disk edge \eqref{eq:eggshell_contact_angles}.
Additionally, a contact angle of each species is imposed at the cell surface by solving for an initial condition satisfying \eqref{eq:diffuse_wet_bc} on the support of the diffuse surface $d\Gamma_\varepsilon$.
This imposes the respective gradients in phase-fields at the cell surface at $t=0$, seen in the left column of Fig.~\ref{fig:llps}, particularly in the thin accumulation zone of the species denoted ``lipid'' (bottom row).
In these initial studies, we impose zero fluxes of species across the cell boundary, primarily to examine the dynamics of coarsening.

\paragraph{Model B (thermally induced phase separation).}

In Fig.~\ref{fig:llps}, we consider the dynamics of two extracellular species, one hydrophilic and mildly cell-surface repellent (``water,'' volume fraction $\approx 0.7$), and one hydrophobic and mildly cell-surface attractive (``lipid,'' volume fraction $\approx 0.3$).
The parameters of the study are noted in the caption there; here we highlight the qualitative features.
First, in early stages, we observe the formation of multiple concentric rings concentrated at the cell surface (Column 2, Fig.~\ref{fig:llps}), characteristic of surface-directed spinodal decomposition.
Second, two inner rings remain strongly localized near the cell (Column 3) while coarsening in the far-field bulk proceeds, leaving a traveling depletion zone of water nearly meeting at the midpoints between cells.
Third, the depletion rings have increased in amplitude (Column 4) and meet precisely at inter-cell midpoints, forming a triple Plateau-like border in the lipid phase (Row 3).
Fourth and lastly, these rings coarsen further in a classical $d=2$ instability (see e.g. \cite{kumar_effect_2025}) in which triple-junctions are the first to break up, resulting in droplet configurations which continue to coarsen (Columns 5-6).
By $t=0.1$, as seen by the ranges (colorbars below panels), the gradient between phases is approaching a maximum.
 
In Fig.~\ref{fig:llps_sweep}, we show that the dynamics of coarsening exhibit a strong dependence at late times upon the value of the interfacial penalty $\kappa$, as expected from the dispersion relation (Appendix~\eqref{eq:dispersion_intro}).
As noted in the caption, we have selected two distinct times of interest displayed in Rows 1-2, corresponding to the case $t=0.06$ when depletion rings have just started to meet (Fig.~\ref{fig:llps}, Column 4) and the final time $t=0.1$. 
Each column corresponds to a different value of $\kappa$.
The morphology of phases is remarkably similar at $t=0.06$, the meeting time of the water depletion rings, while by $t=0.1$ the pinching instability results in broken droplets in which a smooth interpolation is observed between favoring vertices (leftmost column, $\kappa=10^{-3}$) and edges (rightmost column, $\kappa=0.5\times 10^{-3}$).

\paragraph{Polymerizing-Model B.}

\begin{figure*}[t]
    \includegraphics[width=\textwidth]{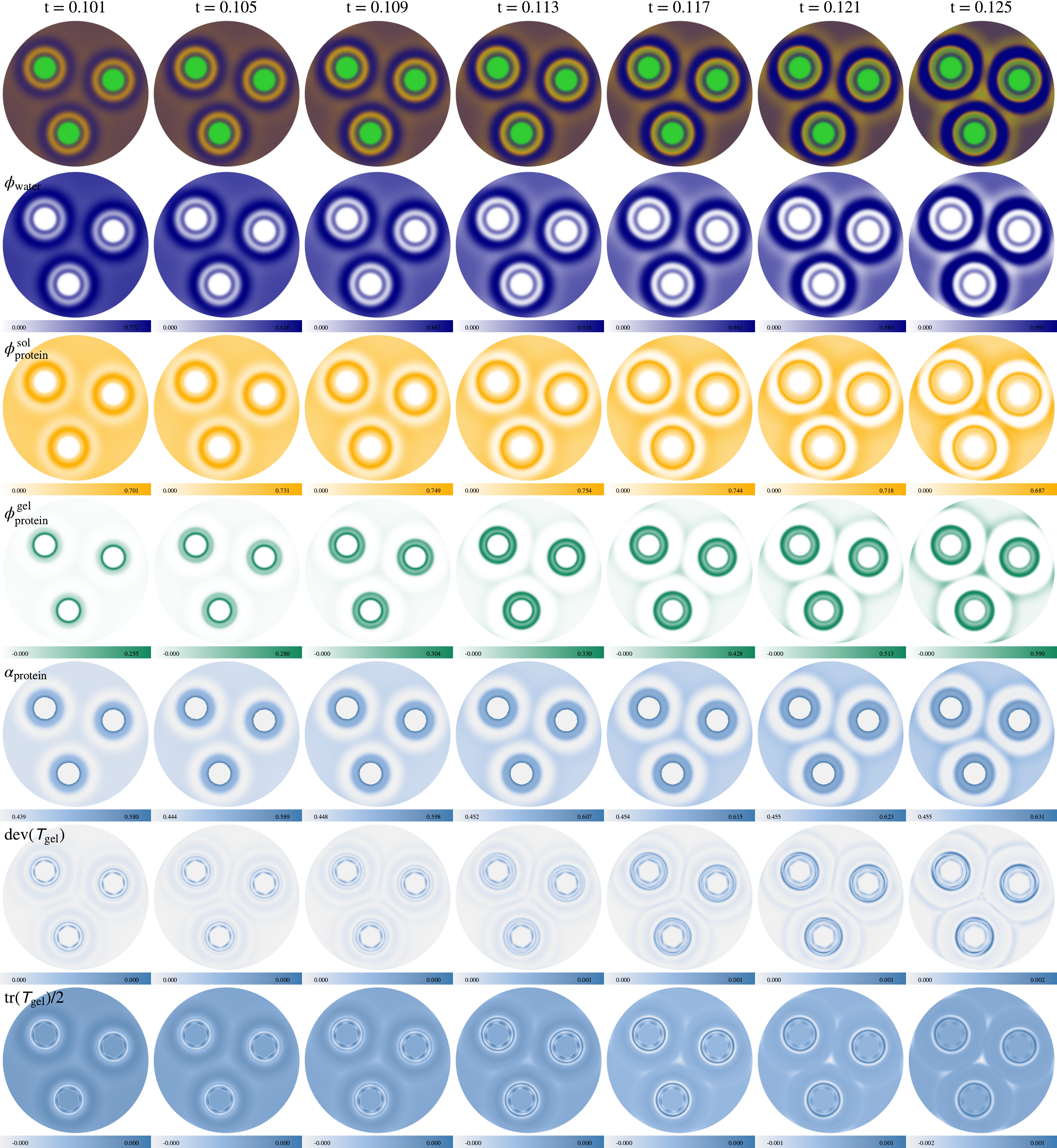}
    \caption{
        Polymerization-induced phase separation of a solvent (``water,'' Row 2) and a polymerizing species (``protein,'' Rows 3-7) via the diffuse-domain implementation of Polymerizing-Model B (Table~\ref{tab:moving_polyb_eps}); see main text for parameters and discussion.
    }
    \label{fig:pips} 
\end{figure*}

\begin{figure*}[t]
    \includegraphics[width=0.82\textwidth]{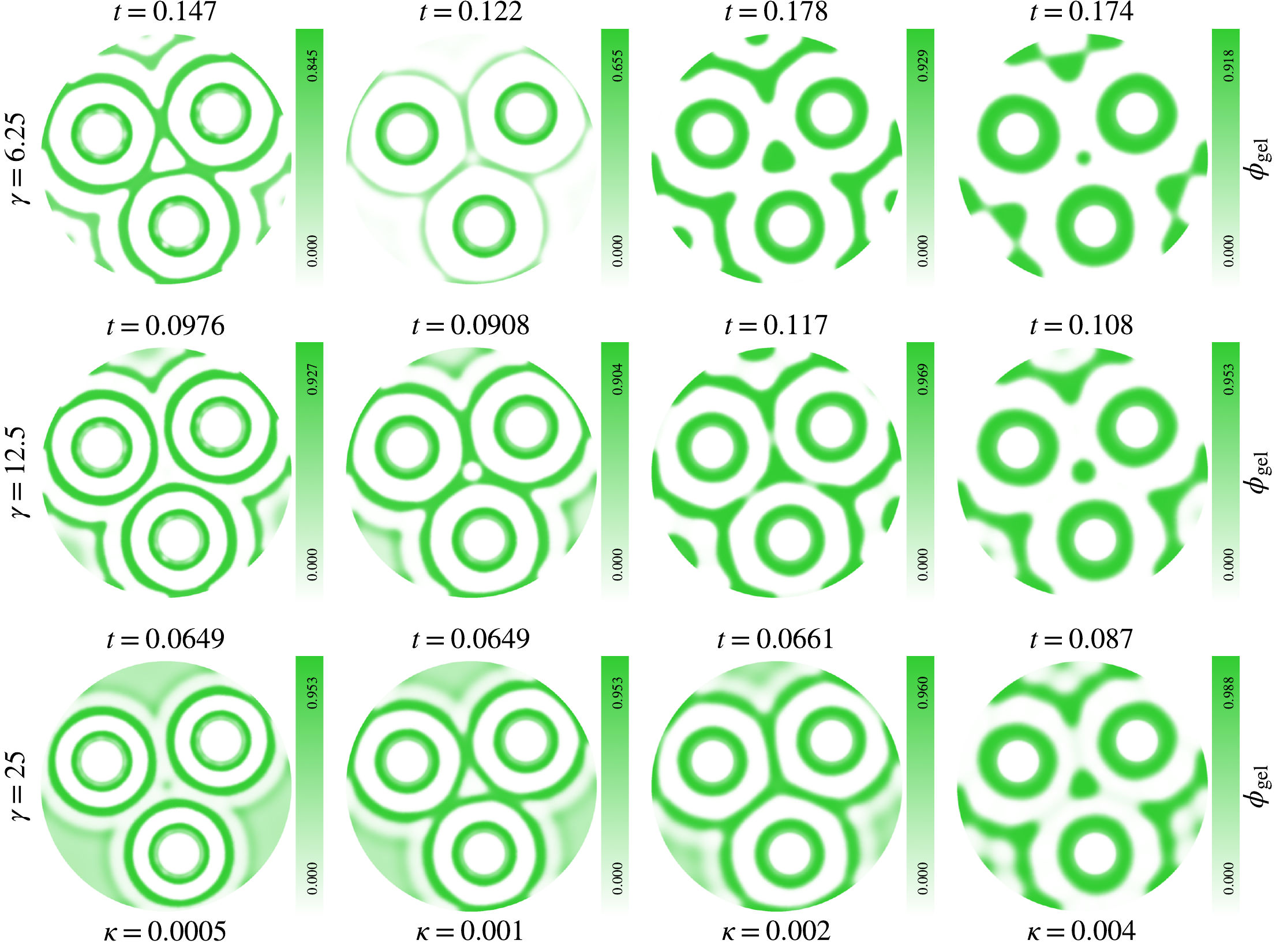}
    \caption{
        Parameter sweep of interfacial penalty $\kappa$ (increasing, x-axis) versus crosslinking rate $\gamma$ (decreasing, y-axis) shows a strong dependence of the compartmental morphologies on $\kappa$, with complete walls forming robustly whenever $\kappa$ is sufficiently low.
        Gel phase shown in each panel, at respective final simulation times determined by invariant violations as discussed in the main text (gelled structures already seen here are permanent, however, as Polymerizing-Model B does not have reverse gel$\to$sol transitions).
        The surface affinities are scaled to each $\kappa$ to maintain the same contact angle \eqref{eq:diffuse_wet_bc}.
    }
    \label{fig:pips_sweep} 
\end{figure*}

Next, we perform a numerical study of the same cell-triplet configuration in Polymerizing-Model B (Table~\ref{tab:moving_polyb_eps}).
We take the same wetting contact-angle conditions as in LLPS, with slightly more equal volume fractions of solvent (``water,'' volume fraction $\approx 0.6$) and initially neutrally miscible monomer (``protein,'' volume fraction $\approx 0.4$) as seen in Fig.~\ref{fig:pips}.
The initial conditions of the latter are those of fully unreacted trifunctional $(f_{\rm protein}=3)$ monomers, as taken throughout.
The miscibility of unreacted monomer is unfavorable but below the critical value of $\chi=2$ (Appendix~\eqref{eq:bulk_spinodal}), given by the coefficient $c_{\rm wp}^{00} = 1.5$ (``water-protein''), recalling the general reaction-dependent form of the effective Flory-Huggins interaction we take in \eqref{eq:chi_alpha}.
We set a stronger degree of immiscibility at full reaction extent, given by $c_{\rm wp}^{01} = 4.0$, leading to $\chi_{\rm eff} = 5.5$ at exhaustion, similar to the time-independent value of $\chi=5$ used in LLPS.
The rate of the crosslinking reaction $\gamma_{\rm protein} = O(10)$ ($\approx 7$, to be precise), leading to an expected gel time (recalling \eqref{eq:tau_gel}, an estimate in the case of zero spatial fluxes) of $\tau_{\rm gel} = \nu/(\gamma f(f-2)\phi_0) \approx 0.12$.
As seen in Fig.~\ref{fig:pips}, Row 4, the onset of gelation is somewhat earlier, particularly around the cells where the protein-sol phase is wetted and therefore more strongly concentrated than the bulk $\phi_{\rm protein}(0, x) = 0.4$ initial volume fraction.
However, it is indeed right around this homogeneously estimated gel time which is when the structure formation suddenly takes place in the bulk, farther afield from cells: unlike LLPS (Fig.~\ref{fig:llps}), a strong feedback effect between demixing, reaction, and gelation is observed in which cured patterns appear within a matter of $\Delta t=0.01$.

\begin{figure*}[t]
    \centering
    \includegraphics[width=\textwidth]{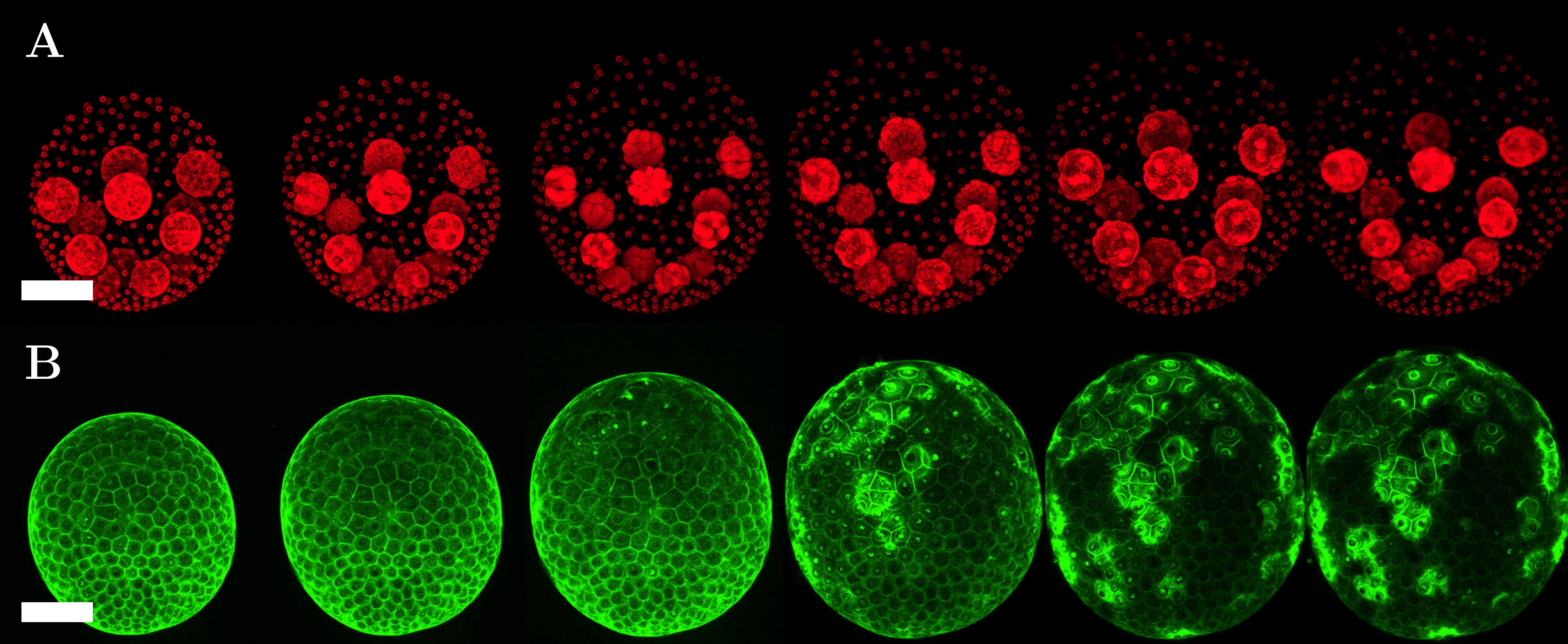}
    \caption{
        Time-resolved fluorescence of expansion dynamics over $\sim 12$ h of a \textit{Volvox} spheroid (transformant with \textit{yfp}-tagged Pherophorin II extracellular matrix protein, strain developed in \cite{von_der_heyde_spatiotemporal_2025}). 
        A: Autofluorescence of chlorophyll-containing cells, excited at 639 nm.
        B: Emission of \textit{yfp}, excited at 514 nm.
        Both acquired simultaneously on Zeiss LSM 980, Plan Neofluar 20/0.5, Airyscan SR-4Y, with spheroid immobilized by hydrostatic micropipette aspiration from the bottom of the image.
        Scale bars are $100\,\mu$m.
        Daughter colonies (visible in A) undergo successive cell divisions (columns 1-3), differentiation (columns 4-5), and inversion (columns 5-6) as part of the normal developmental cycle \cite{kirk_volvox_1998}.
        The extracellular CZ3 meshwork (visible in B) expands significantly along with the spheroid, developing as-yet unexplained bright patches in late stages which nevertheless highlight inner ring-like structures around cells within compartments not typically visible in brightfield (Fig.~\ref{fig:volvox_intro}B).
        Importantly, the extracellular structures dilate (B) while the cells themselves remain relatively fixed in size (A), as originally quantified by developmental cohorts in \cite{von_der_heyde_spatiotemporal_2025}.
        }
    \label{fig:volvox_outro}
\end{figure*}

In particular, as the reaction proceeds in the bulk (reaction extent $\alpha$ \eqref{eq:alpha_i} shown in Row 5), miscibility decreases further as $\chi(\alpha)\to\chi_{\rm eff}$, leading to strong demixing forces which further concentrate reactants (Columns 3-4), leading to crosslinking sites reacting faster, increasing $\chi(\alpha)$ further, and so forth.
This leads to the rapid formation of thin gel boundaries precisely at the inter-cell midpoints (Columns 5-6, Row 4, gel phase).
The structures appear suddenly (we estimate, as a consequence of the feedback) out of a seemingly flat background (first column, Row 4); however, a rapid demixing underlies their formation, as seen in the protein's sol phase (Row 3).
We note that within our model, this gel phase will no longer coarsen further, as there is no damage mechanics; it can only deform as it has zero Onsager mobility.
As a consequence, the newly formed hydrophobic gel cannot diffusively demix with already-present solvent; rather, solvent is expelled from the gel, accompanied by the latter thinning into walls (Fig.~\ref{fig:pips}, final column, Row 4) which appear to be of a smaller lengthscale than the depletion fronts observed in LLPS (Fig.~\ref{fig:llps}), suggesting elastic deformation. 
We have used $\kappa = 10^{-3}$; compare with the leftmost column of LLPS, Fig.~\ref{fig:llps_sweep}.
We note that at the thinnest regions, the formed gel phase is much sharper than any depletion fronts observed in LLPS. 
The striking sharpness of these walls, which appear to be thinning further at the midpoints with time (Fig.~\ref{fig:pips}, Row 4), was one of the characteristic features of the CZ3 meshwork which we had hoped to observe (see introduction, Fig.~\ref{fig:volvox_intro} and the time-resolved fluorescence image below, Fig.~\ref{fig:volvox_outro}).
 
To visualize the mechanical state of the gel phase, we have plotted both the gel's deviatoric stress modulus (Fig.~\ref{fig:pips} Row 6) and hydrostatic stress (Row 7).
The former is defined as 
\begin{align} 
    {\rm dev}({\sf T}_{\rm gel}) &= ||{\sf T}_{\rm gel} - \frac12\tr({\sf T}_{\rm gel})I||,\ \norm{A} = \sqrt{\tr(A^\intercal A)}.
\end{align}
As seen, the deviatoric stress is initially concentrated in concentric rings emanating from cells (Column 1, Row 6 Fig.~\ref{fig:pips}), presumably as solvent-depletion zones emanate and meet, while finally (Columns 6-7) concentrating precisely at the midpoint-junctions between cells forming the gelled structure (Row 4).
The hydrostatic stress (final row) increasingly (but weakly) concentrates at the vertices of this ``graph''; the mildly negative values (bottom-right corner, Fig.~\ref{fig:pips}) indicate that the gel phase is in fact under compression precisely at the triple-point junction.
We observe from the water phase-field (Row 2) that in fact it is being progressively expelled from the gelled walls as the latter thins.
At this point, the primary gelled structures have formed, proceeding further to reaction exhaustion while continuing to thin at the inter-cell midpoints.
Shortly beyond this timepoint, the simulation cannot be continued due to broken algebraic invariants of the gelation reaction \eqref{eq:m_i_0}, \eqref{eq:phi_xs_m0_rel}, likely due to vanishing gel in sufficiently demixed, solvent-rich regions, which is to be remedied in future updates to the solver via separate CFL conditions on sol and gel phases comprising the phase-field transport \eqref{eq:mech_phi_i_discrete}.

Lastly, we perform a parameter sweep to understand the stability of these compartmentalizations (Fig. \ref{fig:pips_sweep}), in the interfacial penalty $\kappa \in [0.001, 0.004]$ (which is the primary morphological parameter in thermally induced phase separation, as it sets the pattern characteristic lengthscale, \eqref{eq:tau_sp_intro} and Fig. \ref{fig:llps_sweep}) and the crosslinking rate $\gamma \in [6.25, 50]$.
Similarly, the times noted are the final simulation cutoffs before gelation invariants are violated, while displayed gel structures are permanent within this model. 
Both set the Damk\"ohler number \eqref{eq:damkohler} as ${\rm Da} \propto \kappa\gamma$.
Above a critical value of $\kappa \sim 0.002$, surface tension is sufficiently strong that walls do not form, with globular cell-bound gel phases stabilized instead. 
Below this value, however, walls robustly form, particularly at high crosslinking rates. 
In particular, the second column ($\kappa = 10^{-3}$) shows how crosslinking rate alone tunes not only the gel point (as noted by the decreasing simulation lengths at which gelled compartments have formed) but also the morphology of the patterns: from thin, sharp, and polyhedral ($\gamma \sim 6$) to thicker, more diffuse walls with a gap at the triple-point junction. 
Both morphologies were observed, with the former at earlier stages and the latter at later stages of the lifecycle, in fluorescence microscopy in \cite{von_der_heyde_spatiotemporal_2025}.
Notably, all polymerizing studies (Figs. \ref{fig:pips} and \ref{fig:pips_sweep}) display, beyond the far-field compartmentalization, a near-cell gelled annulus arising from polymerization of the wetting layer; this is suggestive of the ``Cellular Zone 1'' (CZ1) structure \cite{kirk_extracellular_1986} identified in electron microscopy, which is thought to be the same dense fibrous phase as the CZ3 compartmentalization.

\section{Discussion}

In this study, we introduced Polymerizing-Model B (``PolyB'') and variants, which augment the multi-component Cahn-Hilliard system with internal chemical state variables arising from an underlying crosslinking kinetics.
These state variables both drive the onset of spinodal decomposition and arrest the patterns at finite lengthscales, by, respectively, introducing a time-dependence of the parameters in the free energy of mixing and a sol$\to$gel reaction whose gel product has zero Onsager mobility.
This system was originally motivated by studies of the model multicellular alga \textit{Volvox} (Figs.~\ref{fig:volvox_intro}, \ref{fig:volvox_outro}): how do the simplest organisms produce highly patterned structures in the extracellular space (Fig.~\ref{fig:volvox_intro})?

We discussed in the introduction the numerous observations of liquid-liquid phase separation (LLPS, see e.g. \cite{brangwynne_polymer_2015} and other references there) in the intracellular space, and postulated that a similar mechanism could underlie extracellular self-assembly of such a structure (Fig.~\ref{fig:volvox_intro}) through polymerization-induced phase separation (PIPS).
Phase separation of elastomeric proteins during ECM self-assembly is well studied in particular cases, such as elastin \cite{muiznieks_role_2018,reichheld_direct_2017}.
However, to our knowledge, no comprehensive quantitative treatment of the dynamics of coarsening up to and beyond the gel point exists, with early \cite{chan_polymerization-induced_1996} and subsequent \cite{higuchi_phase-field_2013} studies primarily treating the effects of polymerization in the free energy density of mixing.
This characterizes well the onset of spinodal decomposition (Appendix, Fig.~\ref{fig:spinodal_intro}) and the early times of coarsening, but does not resolve the formation of an explicit gel phase which sets the late-stage pattern lengthscales of interest during ECM development.
Furthermore, the incorporation of cell-surface thermodynamics strongly alters the early-time dynamics (Fig.~\ref{fig:llps}), which falls under the well-studied class of surface-directed phase separation phenomena \cite{jones_surface-directed_1991,puri_surface-directed_1992} yet has not been studied as a mechanism of extracellular self-assembly.
Surface-directed pattern formation is an attractive explanation for such one-to-one patterns around cells as seen in Fig.~\ref{fig:volvox_intro}, as it does not require the typical top-down mechanisms of regular  macroscale pattern formation in phase-separating systems such as scheduled \cite{tanaka_periodic_1995} and directional \cite{krekhov_formation_2009,kurita_control_2017} quenches.

\subsection{Biological comparisons with numerical studies}

In short, we find that thermally induced phase separation (TIPS) templated by cell-surface wetting (Fig.~\ref{fig:llps}) indeed initiates at early times the concentric-ring target patterns often observed in surface-directed spinodal decomposition \cite{puri_surface-directed_1992}.
This corresponds to a temperature quench (with Flory-Huggins parameter $\chi$ constant throughout the dynamics) and the transient patterns coarsen into droplet-like configurations expected in two dimensions.
With the same templating effect now acting upon PIPS (Fig.~\ref{fig:pips}), thin-walled gel structures emerge rapidly as a consequence of the strong drop in miscibility as the polymerization reaction proceeds.
These structures form precisely at the midpoints between cells, forming a meshwork strongly evocative of the CZ3 (``Cellular Zone 3'') ECM tessellation-like structure long observed in \textit{Volvox} (Fig.~\ref{fig:volvox_intro}).
Moreover, we have also included some experimental time-resolved fluorescence of a single growing \textit{Volvox carteri} spheroid, with \textit{yfp}-tagged Pherophorin II protein as originally developed in \cite{von_der_heyde_spatiotemporal_2025}, immobilized gently by hydrostatic pressure on a micropipette (Fig.~\ref{fig:volvox_outro}).
Its developmental dynamics are visible both at the cellular (Panel A, autofluorescence) and extracellular (Panel B, \textit{yfp}) levels.
This initial developmental data precedes a more detailed experimental study of the \textit{Volvox} extracellular matrix, to be made available in a separate manuscript.

As mentioned in the introduction, the extracellular structure swells dramatically (by a radial factor of $\sim 4$ in healthy spheroids, a sub-window of which we have captured here), and notably is present in all developmental stages of the adult (mother spheroid).
Moreover, as is visible already by inspection of Panel B, column 1, Fig.~\ref{fig:volvox_outro}, the protein localizes not only at the tessellation-like meshwork but also at inner rings around cells (whose dark regions indicate autofluorescence eliminated by filter in B, which can be correlated with cell positions in Panel A).
As-yet unexplained ``bright patches'' appear in the meshwork, perhaps corresponding to enhanced expression brought on by environmental stress or wounding, which coincidentally highlight these ``inner rings'' far more clearly.
We hypothesize that these rings form precisely by a phenomenon of cell-surface wetting during ECM self-assembly, which characteristically induces concentric rings around cells in numerical simulations of PolyB (Fig.~\ref{fig:pips}), with double rings in the protein gel phase and even triple rings in the sol phase (Row 3, last column of the same figure). 
As cell-surface wetting is a cornerstone hypothesis underlying the pattern formation we observe, this in particular deserves to be tested experimentally in future studies, perhaps through purification (e.g. through crosslinking inhibition as in \cite{sumper2000self}) of fluorescently tagged extracellular proteins.

\subsection{Limitations and extensions}

\paragraph{Thermodynamic and chemical aspects.}
One of the key physical limitations of the present approach is the lack of surface thermodynamics at the gel front itself. 
We explicitly account for wetting at cell surfaces via the surface free energy both in the sharp-interface \eqref{eq:E_surf} and diffuse-domain \eqref{eq:diffuse_E_mixing} treatment of cells, while energetic contributions at gel interfaces are implicit only through the surface tension $\kappa|\nabla \phi|^2$ between phases.
The formation of a gel phase can therefore further alter the course of spinodal decomposition. 
Along these lines, genuine separate surface thermodynamics \cite{zhao_theory_2024} at cells involving also transfer of materials between bulk and surface \cite{knopf_phase-field_2021} is also possible; here we have considered the simplest possible scenario underpinning surface-directed spinodal decomposition, which is a surface-equilibrium, contact-angle condition.
Lastly, we have assumed neutral contact-angle conditions with the outer boundary $\Sigma$ \eqref{eq:eggshell_contact_angles}, which is reasonable within our two-dimensional surface schematic studies (Fig.~\ref{fig:llps}) but in general requires reconsideration in a genuine, predictive three-dimensional theory (say, in which the spherical shell $\Sigma$ is the \textit{embryonic vesicle} containing daughter colonies in early stages of development, Fig.~\ref{fig:volvox_intro}A).
In fact, it has been shown that the very same protein localizing at the surface tessellation structure (Fig.~\ref{fig:volvox_outro}B) also clearly localizes at the embryonic vesicle (Fig. 4C, \cite{von_der_heyde_spatiotemporal_2025}) suggesting possible wetting effects.
Thus, in the general case $\Sigma$ should be endowed with a surface free energy analogous to those we incorporate at cell surfaces, \eqref{eq:E_surf}. 

Another primary limitation arises from the underlying kinetic gelation model we use, which arises from Smoluchowski coagulation kinetics \cite{ziff_kinetics_1980}.
In this model, crosslinking is microscopically irreversible and reverse gel$\to$sol transitions are not possible.
While prior kinetic models of polymer degradation \cite{ziff_kinetics_1986} have been posed, it is not yet clear whether the same generating-function approach to resolving the sol-gel split is possible. 
An approach analogous to ``Flory's model'' \cite{ziff_kinetics_1980} which continues an underlying reversible crosslinking kinetics (i.e. one with nonzero rates of transition $(p+q)\mapsto (p,q)$-mers) smoothly through the gel point may be possible.
Lastly, another simplification we make at the level of kinetics as in prior studies \cite{ziff_kinetics_1980} is the assumption of step-wise polymerization of a single monomer type (corresponding to chemically distinct species $\phi_i$).
Step-wise copolymerizations would be a natural extension, for which equilibrium properties including the average molecular weights and respective gel points are known \cite{miller_new_1976}.

\paragraph{Biological aspects.}
An underexplored aspect of our model from the developmental perspective is scheduled or triggered synthesis.
The fluxes imposed at cell surfaces (recalling e.g. \eqref{eq:diffuse_sol_noncrossing}) are in general allowed to vary in time.
Multi-step polymerization procedures are standard in the synthesis of multiple-network hydrogels \cite{zhang_hydrogels_2023} and are plausibly leveraged by even the simplest organisms such as \textit{Volvox}, whose control of ECM protein transcription can be extremely tight: one (inversion-specific glycoprotein, ISG) is synthesized solely for a brief period of minutes during inversion, yet remains stable in the ECM for over 24 h \cite{ertl_novel_1992}.

Next, let us make a specific note on the biochemistry of secreted ECM proteins in \textit{Volvox}: these are predominantly hydroxyproline-rich glycoproteins (HRGPs), many of which are known to be highly sulfated \cite{sumper_biochemistry_1998}.
Therefore, if the monomers comprising extracellular species carry fixed charges, the dominant contribution to osmotic pressure across surfaces (e.g. gel surfaces formed between cells, Figs.~\ref{fig:volvox_intro} and \ref{fig:pips}) may not be the mixing entropy of sol protein itself, but rather that of smaller counterions keeping the system charge neutral. This is known as the Gibbs-Donnan effect.
The resulting chemical potential is known as the Donnan osmotic pressure, driving swelling of ionic gels \cite{ricka_swelling_1984}, and hydrated charged ECMs such as cartilage \cite{lai_triphasic_1991}.
This enters in the free energy of mixing \eqref{eq:fe_g_mix} as an additional entropic contribution from the counterions, which are assumed to colocalize with the respective extracellular species.
In particular, if the mixing entropy of counterions $f\phi \log (f\phi)$ (where $f$ is the number of fixed charges on a monomer) dominates that of secreted species itself \eqref{eq:g_bulk}, the spinodal region (Appendix~\eqref{eq:bulk_spinodal}) is dependent upon $1/N + f$ rather than only $1/N$, and hence the increase in polymerization degree as a reaction proceeds may no longer be a primary driver of spinodal decomposition (Appendix, Fig.~\ref{fig:spinodal_intro}).
Moreover, if the number of fixed charges $f$ is time-independent, the reaction-dependence of the spinodal region therefore enters solely through the Flory-Huggins coefficients $\chi_{ij}$ \eqref{eq:chi_alpha}.
Thus, in the case of charged gels, the second ($\chi_{ij}$) time-dependence of the free energy of mixing is likely to be the dominant effect.

As discussed earlier in the introduction and numerical analysis, here we formulate perhaps the simplest case of rigid cell motions.
This captures accurately the case in which cell stiffness dominates that of newly gelled ECM material, which is the early developmental timescale forming the region of interest in this study.
However, in general it would be more physically realistic to treat cells as a genuine separate phase with bulk (cortical) viscoelasticity and membrane elasticity \cite{zhong-can_instability_1987}.
This general treatment of cell motions may in fact simplify the numerical implementation, as we discuss below.

\paragraph{Theoretical aspects.}
With the extension to microscopically reversible crosslinking kinetics, the reaction can be accounted for at the level of free energy descent in the following sense.
The Markov chain on the $k$-mer distribution \eqref{eq:c_ik_dynamics}, which now satisfies detailed balance, can be endowed with a \textit{generalized gradient structure} \cite{mielke_gradient_2011} whose natural dissipation potential may be of non-quadratic, hyperbolic-cosine type \cite{peletier_cosh_2023}.
The resulting system is then a genuine autonomous gradient flow \eqref{eq:ovp_intro}, as opposed to the current construction which is a gradient flow of a time-dependent free energy with parameters dependent upon internal chemical state variables.

\paragraph{Numerical aspects.}
Incorporation of the reaction kinetics into the energetic gradient structure enables the currently Lie-split system \eqref{eq:abs_chem_timestep}-\eqref{eq:abs_mech_timestep} to be solved within a single step, as the kinetics is induced by stationarity of the Rayleighian \eqref{eq:fe_rayleighian}.
As a consequence, this upgrades the individual rate-step energy descent \eqref{eq:fe_unconditional_descent} into a global-in-time unconditional energy descent.

Second, an overwhelmingly simplifying assumption we have made in the numerical implementation is to assume that cell positions are fixed across the energy increment \eqref{eq:fe_delta_E_mix}.
This was to retain convexity in rates \eqref{eq:fe_rayleighian}; with cell motions, the increment is merely biconvex.
Perspective transforms of \eqref{eq:fe_delta_E_mix} by the extracellular measure $\chi_\varepsilon$ in principle resolve this issue for the pointwise free energy density $g^{\rm mix}$, but numerically introduce a division by vanishing values and moreover do not resolve the issue for the gradient penalty $\kappa|\nabla \phi|^2$, since we carry only the product $\chi_\varepsilon \phi$ in dynamics \eqref{eq:mech_phi_i_discrete}.
A simpler solution, alluded to earlier in the physical treatments of cell motion, may be to discard the diffuse-domain approximation entirely and treat cells as separate genuine bulk phases.
The primary motivations for DDM include rigorous analyses establishing convergence to sharp-interface limits, particularly with regard to the treatment of boundary conditions \cite{li_solving_2009,lervag_analysis_2015}.
This establishes the $\varepsilon$-regularization as indeed an approximation of the underlying boundary-value problem.
However, a different model entirely would be to consider each cell phase $\phi_a^{\rm c}$ with motion governed by viscous and elastic contributions, analogously to the way in which we treat the gel phase.
This removes the multiplicative structure of DDM \eqref{eq:diffuse_measures}, which originally led to the final loss of joint convexity in cell motions and other rates in the discretization \eqref{eq:fe_delta_E_mix}, and replaces it with an additive one which is already governed by the bulk incompressibility \eqref{eq:incompressibility_sg}.
Moreover, floor regularizations of the form \eqref{eq:fe_chi_floor} become unnecessary.
Cell motions are then governed as usual by the Onsager variational principle \eqref{eq:ovp_intro}, with bulk elastic modulus set arbitrarily high to enforce rigid motions.
However, we note the loss of interpretation of this model as a regularization of a genuine boundary value problem.

\paragraph{Experimental aspects, predictivity, and calibration.}

For the sake of simplicity in comparisons against the observed morphology (Fig.~\ref{fig:volvox_intro}) and computational time, we have limited our numerical studies to a few cells in the unit disk (Fig.~\ref{fig:llps}), which already demonstrates the striking similarities and features as discussed in the last section.
However, genuine three-dimensional studies within a spherical domain are best used as a comparative model against \textit{Volvox} development.
In addition to the outer boundary now having a true physical interpretation as the embryonic vesicle as discussed previously, the transition from two to three dimensions is well known to change the morphology following coarsening, from breakup into droplets under pinching instabilities (as observed in Fig.~\ref{fig:llps}) to labyrinthine ``bicontinuous'' phases even in minority volume fractions.
A recent study \cite{kumar_effect_2025} showed these morphological changes also in the presence of wetted surfaces.
(We note, however, that this is not a genuine hydrodynamic dimension-dependence; unlike the Stokes equations, the viscous dissipation \eqref{eq:fe_psi_visc} in our implementation is purely a regularization term screening mesh-scale velocity gradients which is by construction dominated by the Darcy drag \eqref{eq:Psi_intro}.)
Interestingly, this dimension-dependent morphology exists despite the dimension-independence of coarsening rates \cite{kohn_upper_2002}.
The persistence of bicontinuous surface-directed morphologies in $d=3$ \cite{kumar_effect_2025} can certainly alter the dynamics of sol species over the $d=2$ case.
In our case, polymerization both initiates spinodal decomposition and arrests the patterns shortly thereafter in the gel phase; thus dimension dependence is expected to apply in the long-time dynamics of ambient sol phases (including water/solvent), while in gel, it manifests as distinct stress distributions.
The two-dimensional studies we present here are perhaps a more challenging or unstable case than three dimensions from the morphological perspective, in which surface-directed patterns rapidly break up into droplets in $d=2$ while forming persistent concentric-shell structures in $d=3$ \cite{kumar_effect_2025}.
Thus, we expect the effects observed in Figs.~\ref{fig:llps} and \ref{fig:pips} to in fact hold more robustly, over a wider range of parameter settings, in $d=3$, which is to be confirmed by future studies.

Relatedly, as noted earlier, we provide a numerical software implementation of the topological locking effect (CIPS III) while leaving detailed studies of the genuine ternary system consisting of water and separate hydrophilic and hydrophobic polymerizing species to later studies.
These studies are also perhaps done best in $d=3$ for the reasons above.

Lastly, as mentioned in the introduction, inhibition of crosslinking \cite{sumper2000self} results in complete loss of the cellular organization (Fig.~\ref{fig:volvox_intro}).
It may be possible therefore to calibrate the Flory-Huggins parameters (Table~\ref{tab:ecm_parameters}) by studies of the purified ECM components in monomeric form.
As noted in \cite{sumper2000self}, uncrosslinked ECM components typically remain miscible, without any known reports of spontaneous coacervation.
Therefore, it is likely the polymerization itself which alters the energetic interactions with the bulk solvent and other extracellular species, which may be investigated by selectively reversing the crosslinking inhibition.

\subsection{Conclusions}

In this study, we proposed a mechanism of extracellular self-assembly in which an underlying crosslinking kinetics drives both phase separation and subsequent gelation, producing structures which can exhibit a remarkable degree of regularity reflective of an underlying cellular organization.
We were inspired to examine this problem by the developmental cycle of perhaps one of the simplest multicellular organisms, \textit{Volvox} (Fig.~\ref{fig:volvox_intro}).
Among the many hallmarks of multicellular life exhibited by \textit{Volvox}, including differentiation into reproductive and locomotive cells \cite{kirk_volvox_1998} and a gastrulation-like event \cite{hohn2015dynamics}, is the development of a strikingly organized, multifunctional extracellular matrix \cite{kirk_extracellular_1986}.
In \textit{Volvox}, in fact, the ECM holds the organism together and comprises more than 90\% by volume.
This enables a dramatic expansion event (Fig.~\ref{fig:volvox_outro}) during which, without further cell divisions, the radius can nearly quadruple, likely playing a role in enabling the $O(10)$ daughter colonies to fully develop and expand within the mother prior to release.
As noted by Kirk \cite{kirk_volvox_1998}, the final volume ($\sim 10^9\mu$m$^3$) is already several orders of magnitude more than the predation threshold of filter-feeders such as rotifers, raising questions about the function of expansion, which could trace back to nutrient accumulation (\S 3.3, \cite{kirk_volvox_1998}).
Mechanisms underlying self-assembly of this structure, which is massive in volume relative to that of the total cell monolayer, are therefore extremely interesting yet generally remain open questions from a physical perspective.
Here we have posited one possible mechanism by which a cell monolayer exporting biopolymers into an extracellular bulk can spontaneously assemble a macroscale meshwork resembling that of \textit{Volvox} (Figs.~\ref{fig:volvox_intro} and \ref{fig:pips}).

We augment the standard multi-component Cahn-Hilliard system \cite{e_phase_1997,otto_thermodynamically_1997} with an underlying polymerization kinetics leading to an explicit split of phases into sol and gel.
By treating the ensuing finite-strain kinematics of gel against continued thermodynamic forces, we are able to provide a dynamic description of gelled structures up to final cure (complete reaction extent).
This intrinsically assumes ``Flory's model'' \cite{ziff_kinetics_1980}: polymers oligomerize acyclically up to the gel point, at which point intra-gel bonds form cycles, stiffening the material as the reaction further proceeds.
This affords one possible dynamic view, which is of interest from the developmental perspective, into a process which prior theories typically treat as already having occurred before the time horizon of interest (e.g., of spinodal decomposition within an already-prepared gel). 
The resulting rate-form description of this dynamically gelling and phase-separating mixture, which we term ``crosslinking-induced phase separation'' or simply ``Polymerizing-Model B,'' was made significantly easier to obtain by application of the Onsager variational principle \cite{doi_onsagers_2011} (also called the energetic variational principle \cite{liu_energetic_2019}).
At a theoretical level, such variational principles very often endow the rate-form description with a certain gradient-flow structure \cite{mielke_relation_2014,liero_microscopic_2017} of the free energy.
Thus, the most promising theoretical extension may involve incorporating the polymer chemistry into this structure.

\begin{acknowledgments}

We are grateful to Sumit Birwa, Steph H{\"o}hn, Benjamin von der Heyde, Eva von der Heyde, and
Armin Hallmann for discussions. This work was supported in part by the Cambridge Trust (AS),
the Complex Systems Fund (AS) and Wellcome Trust Discovery Award 307079/Z/23/Z (JW, REG).

\end{acknowledgments} 

\appendix

\section{Ginzburg-Landau energy}

The Dirichlet energy contribution in \eqref{eq:E_bulk} is a phenomenological local contribution which can be motivated on the basis of the following long-wavelength expansion of a nonlocal interaction.
We treat the diagonal (self-interaction) case as is standard and as assumed throughout the main text \eqref{eq:E_bulk}, noting in general that cross-interactions analogous to the pointwise $\chi_{ij}$ terms of the Flory-Huggins potential \eqref{eq:g_bulk} are possible.
Let $\phi = \phi_0 + u$ with $u$ in the domain of the Fourier transform (e.g. $u \in \mathcal S$ the Schwartz space).
For a single species with volume fraction $\phi$, define the free energy relative to the uniform value as 
\begin{align}
    \label{eq:E_nonlocal_appendix}
    E^{\rm nl} &= \int_{\R^d}\int_{\R^d}(\phi(x)\phi(y) - \phi_0^2)k(x-y)\,dx\,dy,
\end{align}
where $k(r)$ is an interaction kernel, which is assumed to be radially symmetric as $k(r) = k(|r|)$.
Taking the Fourier transform
\begin{align}
    \hat k(\xi) &= \int_{\R^d} k(r') e^{-2\pi i\xi \cdot r'}dr',
\end{align}
the nonlocal energy \eqref{eq:E_nonlocal_appendix} is expressible by Plancherel's theorem as
\begin{align}
    \label{eq:E_nl_four}
    E^{\rm nl} &=2\hat k(0)\phi_0\int_{\R^d}u(x)dx + \int_{\R^d}\overline{\hat k(\xi)} |\hat u(\xi)|^2\, d\xi,
\end{align}
where we take $k \in L^1$ so the first term is finite.
The expansion of the coefficient of the quadratic contribution about $\xi = 0$ is
\begin{align}
    \label{eq:hat_k_exp_appendix}
    \overline{\hat k(\xi)} = \hat k(\xi) &= \hat k(0) - \frac{2\pi^2}{d}m_2|\xi|^2 + O(|\xi|^4),
\end{align}
where $m_2$ is the second moment of $k$,
\begin{align}
    m_2 &= \int_{\R^d}|r|^2k(r)\,dr,
\end{align}
and we assume integrability of the integrand as $|r|^2k(r) \in L^1$, which is the finite-second-moment assumption.
We may therefore redefine the nonlocal free energy \eqref{eq:E_nonlocal_appendix} by retaining contributions in \eqref{eq:E_nl_four} to $O(|\xi|^2)$, so that again by Plancherel's theorem,
\begin{align}
    \begin{split}
        E^{\rm nl} &:\approx \hat k(0)\int_{\R^d}(2\phi_0u(x) + u(x)^2)dx \\
        &\qquad - \int_{\R^d}\frac{2\pi^2}{d}m_2|\xi|^2|\hat u(\xi)|^2d\xi\\
        &= \int_{\R^d}\Big[\hat k(0)(\phi(x)^2 - \phi_0^2) + \frac{\kappa}{2} |\nabla \phi|^2\Big]\,dx\\
        \kappa &= -\frac{m_2}{d},
    \end{split}
\end{align}
with the $\hat k(0)$ contribution now absorbed into the pointwise Flory-Huggins interactions \eqref{eq:g_bulk}, and the condition on the interaction kernel $k$ that it has negative second moment $m_2 < 0$ to result in a physically meaningful surface tension \eqref{eq:surf_tension_intro}.

\section{Review of spinodal decomposition in binary mixtures}
\label{sec:spinodal_appendix}

\begin{figure*}[t]
    \centering
    \includegraphics[width=\textwidth]{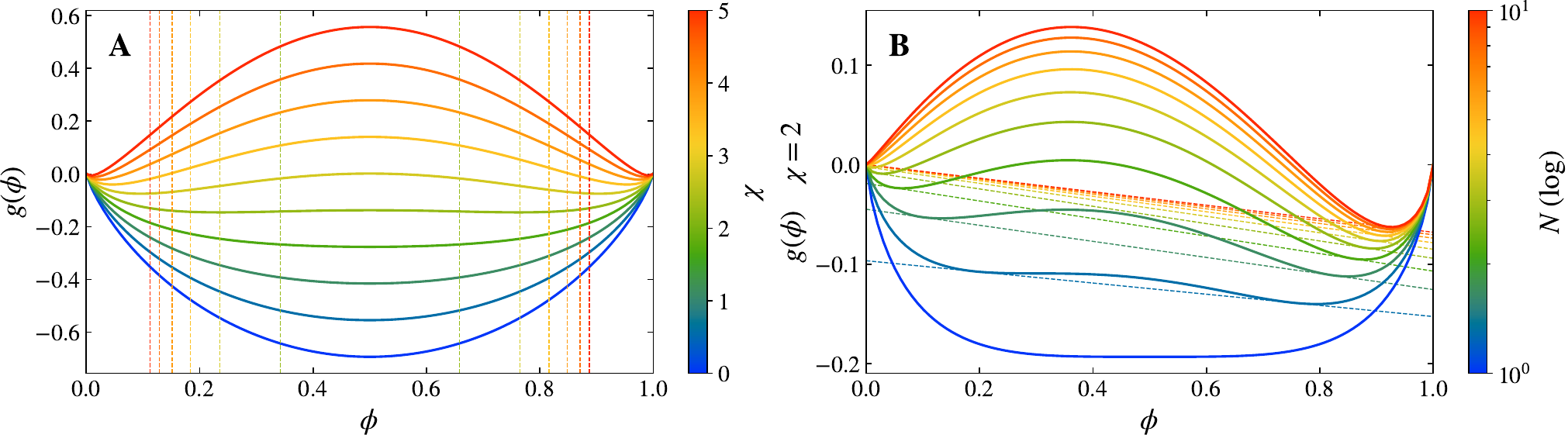}
    \caption{
        A. Free energy density $g(\phi)$ \eqref{eq:fe_intro} over the interval $\chi \in [0, 5]$ with $k_BT=N=1$, with respective spinodal boundaries $g'' = 0$ marked by dotted lines.
        B. Same with fixed $\chi=2$ and varying polymerization degrees $N \in [1, 10]$ logarithmically spaced, showing the negative slope of the common tangent $\ell(\phi)$ \eqref{eq:ode_phi_intro} with increasing $N$.
    }
    \label{fig:spinodal_intro}
\end{figure*}

Let us now review the fundamental feature of the Cahn-Hilliard system \eqref{eq:E_bulk}, \eqref{eq:ovp_intro} \cite{cahn_free_1958} which produces instability, the nonconvex contribution of the Flory-Huggins potential to the free energy of mixing \eqref{eq:fe_intro}.
For the purposes of this review, we shall limit ourselves to the binary mixture with a single Flory-Huggins interaction parameter $\chi$ in \eqref{eq:fe_intro}, introducing the multi-component interactions as necessary later.
In other words, let $\phi_1=\phi$ denote the volume fraction of polymer phase with polymerization degree $N$ as in \eqref{eq:fe_intro}, and $\phi_2=1-\phi$ the volume fraction of solvent (with polymerization degree $1$).
Let us abbreviate the linear mobilities \eqref{eq:mobility_intro} as
\begin{align}
    M_1 &= D_1\phi,\ M_2 = D_2(1-\phi),\ M_{\rm tot} = M_1 + M_2
\end{align}
and denote the respective chemical potentials from \eqref{eq:mu_bulk} by
\begin{align}
    \mu_1 &= \frac{1}{N}\log\phi+\chi(1-\phi) - \kappa_1\Delta \phi + \frac1N,\\
    \mu_2 &= \log(1-\phi) + \chi\phi + \kappa_2\Delta\phi + 1,
\end{align}
which can be expressed in terms of the original single-variable form \eqref{eq:fe_intro} as 
\begin{align}
    \label{eq:diff_mus_intro}
    g'(\phi) = \mu_1 - \mu_2 + \kappa\Delta \phi,\quad \kappa := \kappa_1 + \kappa_2.
\end{align} 
Using this and the force-balance \eqref{eq:ovp_flux_intro}, we can eliminate pressure as
\begin{align}
    \label{eq:mu_eff_intro}
    \frac{J_1}{M_1} - \frac{J_2}{M_2} &= -\nabla(g'(\phi) - \kappa\Delta \phi) =: -\nabla \mu,
\end{align}
where $\mu$ denotes the chemical potential of the variable $\phi$ in \eqref{eq:E_intro}, now the standard form of the usual (pressure-free) binary C-H equation.
To collapse the system \eqref{eq:ovp_intro} onto the single variable $\phi = \phi_1$, let us rewrite \eqref{eq:mu_eff_intro} as 
\begin{align}
    J_1M_{\rm tot} - M_1J_{\rm tot} &= -M_1M_2\nabla \mu,
\end{align}
yielding
\begin{align}
    \label{eq:two_phase_reduction_intro}
    \frac{\partial \phi}{\partial t} + \nabla \cdot \bigg[\frac{M_1}{M_{\rm tot}}J_{\rm tot} - \frac{M_1M_2}{M_{\rm tot}}\nabla \mu\bigg] &= 0,
\end{align}
which is of the form previously derived for the two-flux incompressible model (eq. 24, \cite{cances_two-phase_2019}).
Let us note that the effective mobility of $\phi$ in \eqref{eq:two_phase_reduction_intro} in the special case of equal diffusion constants $D_1 = D_2 = D$ reproduces the classical degenerate mobility 
\begin{align}
    \label{eq:M_eff_intro}
    \eta &:= \frac{M_1M_2}{M_{\rm tot}} = D\phi(1-\phi).
\end{align}
Now, consider the plane wave ansatz about a uniform state $\phi_0 \in (0, 1)$
\begin{align}
    \label{eq:ls_intro}
    \phi(t, x) &= \phi_0 + \phi_k(t, x),\ \phi_k(t, x) = \epsilon e^{\lambda t}e^{ik\cdot x},
\end{align}
with $k$ the wavevector.
Then 
\begin{align}
    \mu &= g'(\phi_0) + (g''(\phi_0) + \kappa|k|^2)\phi_k + O(\epsilon^2).
\end{align}
Noting that along solutions, by incompressibility 
\begin{align}
    \nabla \cdot \rho(\phi)J_{\rm tot} = \rho'(\phi) J_{\rm tot} \cdot \nabla \phi = O(\epsilon^2),\ \rho = \frac{M_1}{M_{\rm tot}},
\end{align}
and similarly,
\begin{align}
    \nabla \cdot \eta(\phi)\nabla \mu &= \eta(\phi_0)\Delta \mu + O(\epsilon^2),
\end{align}
with the effective mobility $\eta$ as defined in \eqref{eq:M_eff_intro}.
Then retaining terms in \eqref{eq:two_phase_reduction_intro} to $O(\epsilon)$,
\begin{align}
    \frac{\partial \phi_k}{\partial t} - \lambda(k)\phi_k &= 0,
\end{align}
where the dispersion relation for the two-flux system \eqref{eq:ovp_intro} is now seen to be the same as that for the standard C-H equation,
\begin{align}
    \label{eq:dispersion_intro}
    \lambda(|k|) &= -\eta(\phi_0)|k|^2(g''(\phi_0) + \kappa|k|^2).
\end{align}
The fastest growing mode is as usual 
\begin{align}
    |k_{\max}|^2 &= -\frac{g''(\phi_0)}{2\kappa},
\end{align}
with the region of negative curvature 
\begin{align}
    \label{eq:bulk_spinodal}
    \frac{g''(\phi)}{k_BT} &= \frac{1}{N\phi} + \frac{1}{1-\phi} -2\chi,\quad \phi \in (0,1),
\end{align}
minimized at $\phi = (1+\sqrt{N})^{-1}$, and hence $g'' < 0$ holds on a nonempty region when $\chi > (1+\sqrt{N})^2/2N$. 
The region of concavity at increasing $N$ for fixed $\chi=2$ is seen in Fig.~\ref{fig:spinodal_intro}. 
The timescale of growth (\textit{spinodal decomposition}) is
\begin{align}
    \label{eq:tau_sp_intro}
    \tau_{\rm sp} &= \frac{1}{\lambda(|k_{\max}|)} = \frac{4\kappa}{\eta(\phi_0)|g''(\phi_0)|^2}
\end{align}
with the mobility $\eta$ as defined in \eqref{eq:M_eff_intro}.

To estimate the gradient (hence interface width), let us consider the one-dimensional case at equilibrium (see e.g. \S b, \cite{cahn_free_1958}), 
\begin{align}
    \label{eq:1d_eq_intro}
    g'(\phi) - \kappa \phi'' &= \mu_{\rm eq}\ \text{ on } \R,
\end{align}
with $\mu$ the effective chemical potential in \eqref{eq:mu_eff_intro} and $\mu_{\rm eq}$ its constant value at equilibrium.
Let $\phi(-\infty) =: \phi_-$ and $\phi(+\infty) =: \phi_+$ denote the boundary values; as these are constant, we have the consistent far-field conditions $\phi_-' = \phi_+' = 0$ and similarly for $\phi''_\pm$.
This yields the common slope
\begin{align}
    \label{eq:common_tangent}
    g'(\phi_-) &= g'(\phi_+) = \mu_{\rm eq}.
\end{align}
Integrating \eqref{eq:1d_eq_intro} against $\phi'$ we have 
\begin{align}
    \label{eq:1d_misc_intro}
    \mu_{\rm eq}(\phi_+ - \phi_-) &= \int_\R \mu_{\rm eq}\phi'(x)\,dx = g(\phi_+) - g(\phi_-),
\end{align}
applying the boundary conditions.
The difference $(\phi_+ - \phi_-)$ is known as the \textit{miscibility gap}, and together \eqref{eq:common_tangent}, \eqref{eq:1d_misc_intro} define the \textit{common tangent} as below.
Noting that 
\begin{align}
    \label{eq:diff_ode_intro}
    \frac{d}{dx}\big[g(\phi) - \frac{\kappa}{2}(\phi')^2 - \mu_{\rm eq}\phi\big] &= 0,
\end{align}
and letting $\Pi_{\rm eq}$ be the constant value of the argument, 
\begin{align}
    \label{eq:ode_phi_intro}
    \begin{split}
        \frac{\kappa}{2}(\phi')^2 &= g(\phi) - \ell(\phi) =: \Delta g(\phi)\\
        \ell(\phi) &= \mu_{\rm eq}\phi + \Pi_{\rm eq},
    \end{split}
\end{align}
where we have defined the excess free energy density of mixing $\Delta g(\phi)$ above the tangent $\ell(\phi)$ with slope precisely the common value \eqref{eq:common_tangent}.
The free energy density $g(\phi)$ \eqref{eq:fe_intro} is plotted at $\chi=2$ and several values of $N$ along with their tangents $\ell(\phi)$ in Fig.~\ref{fig:spinodal_intro}. 

This \eqref{eq:ode_phi_intro} is precisely the balance of interfacial and mixing free energies at equilibrium, yielding the total gradient energy in terms of the energy barrier height by the change of variables
\begin{align}
    \label{eq:grad_energy_intro}
    \int_\R (\phi')^2\,dx &= \int_{\phi_-}^{\phi_+}\phi'd\phi =  \int_{\phi_-}^{\phi_+}\sqrt{\frac{2\Delta g(\phi)}{\kappa}}d\phi,
\end{align}
using from \eqref{eq:ode_phi_intro} that $\Delta g(\phi) \ge 0$.
Conventionally, the surface tension $\gamma$ is then the integrated energy barrier height at equilibrium plus the interfacial penalty (\S2, \cite{cahn_free_1958}), yielding from \eqref{eq:ode_phi_intro} and \eqref{eq:grad_energy_intro}
\begin{align}
    \label{eq:surf_tension_intro}
    \gamma &=  \int_\R(\Delta g(\phi) + \frac{\kappa}{2}(\phi')^2)\,dx = \int_{\phi_-}^{\phi_+}\sqrt{2\kappa\Delta g(\phi)}d\phi.
\end{align}
Lastly, the interface width across a jump $[\phi_1, \phi_2]$ over a monotone interface $\phi$ is, inverting the change of variables \eqref{eq:grad_energy_intro},
\begin{align}
    \label{eq:int_width_intro}
    x(\phi_2) - x(\phi_1) &= \int_{\phi_1}^{\phi_2}(dx/d\phi)d\phi = \int_{\phi_1}^{\phi_2}\sqrt{\frac{\kappa}{2\Delta g(\phi)}}d\phi,
\end{align}
consistent with the well-known estimate from \eqref{eq:ode_phi_intro}
\begin{align}
    \label{eq:eps_int_width_intro}
    \varepsilon &:= \frac{(\phi_+ - \phi_-)}{|\phi'|_{\max}}=(\phi_+ - \phi_-)\sqrt{\frac{\kappa}{2\Delta g_{\rm max}}}
\end{align}
where $\Delta g_{\max}$ is the energy barrier height above the tangent (we suppose that $|\phi'|_{\rm max}$ is the level-set between phases).

Finally, the surface tension \eqref{eq:surf_tension_intro} indicates the natural rescaling of the energy as $\kappa^{-\frac12}E$, in which $\gamma$ is independent of $\kappa$ and facilitates taking a sharp-interface limit $\kappa\downarrow 0$ \cite{alberti_variational_2000,modica_gradient_1987}.
Beyond the timescale of spinodal decomposition $\tau_{\rm sp}$ \eqref{eq:tau_sp_intro}, phases \textit{coarsen} to decrease the surface energy $\gamma A$ of droplets at various rates (e.g. $\ell \sim t^{1/3}$ for constant mobility and $\ell\sim t^{1/4}$ for degenerate mobility \eqref{eq:M_eff_intro} \cite{kohn_upper_2002}) which have been deduced from scale-invariances of these sharp-interface limits \cite{kohn_upper_2002}.
Moreover, as the sharp-interface limits are essentially isoperimetric problems \cite{alberti_variational_2000}, the curvature of the underlying domain \cite{osserman_isoperimetric_1978} is expected to affect the coarsening dynamics (which we do not explore here, always taking the domain $\Omega$ to be a subset of $\R^d$, but which is relevant to e.g. surface phase-separation at lipid membranes \cite{garcke_coupled_2016}).
In any case, as a consequence of surface tension between phases, patterns are transient with some mechanism of arrest \cite{chan_polymerization-induced_1996} required to stabilize them.

\section{Auxiliary calculations for CIPS I}

\paragraph{Polymerization kinetics.}

Let us drop the subscripts $i$ in this section, as the arguments apply identically to each species $i$.
Let $R_k := R_{i,k}$ be defined as in \eqref{eq:R_ik} and $f_k := f_{i,k}$ as in \eqref{eq:f_k}. 
(Note that, as in the main text \eqref{eq:c_ik}, $k$ here denotes an index variable rather than the interaction kernel in the first section.)
Then using the acyclic construction 
\begin{align}
    \label{eq:f_i_recurrence}
    f_{p+q} &= f_{p} + f_{q} - 2,
\end{align}
we have 
\begin{align}
    \label{eq:sum_f_r_ik_appendix}
    \begin{split}
        &\frac{1}{\gamma }\sum_{k=1}^\infty f_{k}R_{k} \\
        &= c^{\rm x}\sum_{k=1}^\infty f_{k}^2c_{k} - \frac{1}{2}\sum_{p,q=1}^\infty(f_{p}+f_{q}-2)f_{p}c_{p}f_{q}c_{q}\\
        &= \bigg(\sum_{p=1}^\infty f_pc_p\sum_{q=1}^\infty f_qc_q\bigg)=(c^{\rm x})^2
\end{split}
\end{align}
using \eqref{eq:c_ix_sum}.
We note that rearrangements of $f_k^2$ summands demand second-moment finiteness, i.e. the pre-gel regime as stated in the main text \eqref{eq:y_var}.
Next, the partial sums of the source terms in the coagulation kinetics \eqref{eq:c_ik_dynamics}, \eqref{eq:R_ik} are
\begin{align}
    \label{eq:sum_k_r_ik_appendix}
    \frac{1}{\gamma }\sum_{k= 1}^KkR_{k} &= c^{\rm x}\sum_{k=1}^Kkf_{k}c_{k} - \frac12\sum_{p+q\le K}(p+q)f_{p}c_{p}f_qc_q\\
    &= \sum_{k=1}^Kkf_{k}c_{k}\bigg(c^{\rm x} - \sum_{p=1}^{K-k}f_pc_p\bigg),
\end{align}
yielding the identity in the main text, \eqref{eq:sum_rik}.

\paragraph{Determination of chemical potentials.}

Next, let us recall from \eqref{eq:g_bulk_s}, \eqref{eq:k_avg} that, on the state space of pre-gel PolyB (Table~\ref{tab:polyb_pregel}), using the relation \eqref{eq:c_ix_moments},
\begin{align}
    \label{eq:pregel_ns_appendix}
    \frac{\partial}{\partial \phi} \bigg[\frac{\phi}{N^{\rm s}}\log \phi\bigg] &= \frac{\partial}{\partial \phi} \bigg[\frac{\nu m_{0}}{N}\log \phi\bigg] \\
    \label{eq:ent_phi_sol_appendix}
    &= \frac{1}{N^{\rm s}} - \frac{f-2}{2N}\log\phi =: \mu_\phi^{\rm ent},
\end{align}
leading to \eqref{eq:g_deriv_bulk_s}.
Similarly, 
\begin{align}
    \label{eq:ent_cx_sol_appendix}
    \frac{\partial}{\partial c^{\rm x}} \bigg[\frac{\phi}{N^{\rm s}}\log \phi\bigg] &= \frac{\nu}{2N}\log\phi =: \mu_{c^{\rm x}}^{\rm ent}
\end{align}
using \eqref{eq:c_ix_moments}.
Then, using the relations \eqref{eq:k_avg_derived}, \eqref{eq:g_bulk_s},
\begin{align}
    \nabla \frac{1}{N^{\rm s}} &= - \frac{f}{2N}\nabla \alpha 
\end{align}
where from \eqref{eq:alpha_i}
\begin{align}
    \nabla \alpha &= \frac{\nu}{f}\bigg[\frac{c^{\rm x}}{\phi^2}\nabla \phi - \frac{1}{\phi}\nabla c^{\rm x}\bigg].
\end{align}
Therefore, the total entropic contribution to the force is, from \eqref{eq:ent_phi_sol_appendix} and \eqref{eq:ent_cx_sol_appendix},
\begin{align}
    \phi s^{\rm ent} &= \phi\nabla \mu_\phi^{\rm ent} + c^{\rm x} \nabla \mu_{c^{\rm x}}^{\rm ent}\\
    &= \frac{\nu}{2N}\nabla c^{\rm x} - \frac{f-2}{2N}\nabla \phi\\
    \label{eq:ent_s_i_appendix}
    &= \nabla \frac{\nu m_0}{N} = \nabla \frac{\phi}{N^{\rm s}},
\end{align}
using again the relation \eqref{eq:c_ix_moments}.

\paragraph{Force-balance at the surface.}

We note now the presence of second-order boundary conditions from varying the dissipation rate \eqref{eq:E_tot_s_dot} in velocity.
We have from the transport law \eqref{eq:c_ix}
\begin{align}
    \label{eq:E_tot_s_surf_var_appendix}
    &\delta_{v}\int_\Gamma \frac{\partial \hat g}{\partial c^{\rm x}}\frac{\partial c^{\rm x}}{\partial t}d\Gamma = C\int_\Gamma\nabla \cdot (c^{\rm x}\delta v)\, d\Gamma\\
    \label{eq:E_tot_s_surf_var_appendix_2}
    &= C\int_\Gamma ((2Hc^{\rm x} + \partial_nc^{\rm x})\delta v + c^{\rm x}(\nabla \delta v) n)\cdot n\, d\Gamma,
\end{align}
using some standard identities (see the following section~\eqref{eq:div_decomp_1_appendix}-\eqref{eq:surf_div_const_appendix}), where $H$ is the mean curvature of the surface $\Gamma$, $\partial_n = (n \cdot \nabla)$ and $C$ is a constant arising from the surface free energy \eqref{eq:E_surf}.

\section{Surface gradients}

For a surface $\Gamma$ with unit normal vector $n$, define the tangential projection operator 
\begin{align}
    \label{eq:tan_P_appendix}
    P &= I - n \otimes n
\end{align}
and the surface gradient of any $C^1$ field $\psi$ defined on an open neighborhood of $\Gamma$ as 
\begin{align}
    \nabla_\Gamma \psi = P\nabla\psi.
\end{align}
Then, for a velocity field $v$ satisfying such criteria,
\begin{align}
    \label{eq:tan_div_appendix}
    \nabla_\Gamma \cdot v &= \tr(P\nabla v) = \nabla \cdot v - n \cdot (\nabla v)n.
\end{align}
Now, let us make two decompositions using \eqref{eq:tan_div_appendix}:
\begin{align}
    \label{eq:div_decomp_1_appendix}
    \nabla \cdot \psi v &= \nabla_\Gamma \cdot \psi v + \psi n\cdot (\nabla v) n + v_n \nabla \psi \cdot n,\\
    \nabla\cdot \psi v &= v \cdot \nabla \psi + \psi \nabla_\Gamma \cdot v + \psi n \cdot (\nabla v)n.
\end{align}
Subtracting them gives
\begin{align}
    \label{eq:surf_grad_id_1_appendix}
    v \cdot \nabla \psi + \psi \nabla_\Gamma \cdot v &= \nabla_\Gamma \cdot \psi v + v_n \nabla \psi \cdot n.
\end{align}
Let us decompose $v = v_\parallel + v_nn$, with $v_\parallel = P v$ and $v_n = v \cdot n$.
Then, 
\begin{align}
    \nabla_\Gamma \cdot \psi v &= \nabla_\Gamma \cdot \psi v_\parallel + n \cdot \nabla_\Gamma (\psi v_n) + \psi v_n \nabla_\Gamma \cdot n.
\end{align}
The middle term vanishes since $Pn = 0$. 
Then, denoting by $H$ the mean curvature of $\Gamma$,
\begin{align}
    \label{eq:mean_curvature_app}
    \nabla_\Gamma \cdot \psi v &= \nabla_\Gamma \cdot \psi v_\parallel + 2H \psi v_n.
\end{align}
Combining with \eqref{eq:surf_grad_id_1_appendix}, and using the fact that integrating $\nabla_\Gamma \cdot \psi v_\parallel$ over a closed surface $\Gamma$ vanishes, we have using \eqref{eq:div_decomp_1_appendix} and \eqref{eq:mean_curvature_app} that, defining $\partial_n = (n \cdot \nabla)$,
\begin{align}
    \label{eq:surf_div_const_appendix}
    \int_\Gamma (\nabla \cdot \psi v) d\Gamma &= \int_\Gamma((2H\psi + \partial_n\psi) v + \psi(\nabla v)n)\cdot n\,d\Gamma,
\end{align}
over the closed cell surface $\Gamma$, yielding \eqref{eq:E_tot_s_surf_var_appendix_2}.

Let us now use the above in integrals on moving surfaces (sometimes called the surface transport theorem \cite{gurtin_transport_1989} or the Leibniz rule for moving surfaces).
Let $\Gamma_0$ be an initial closed surface, with an explicit flow-map parameterization $\Gamma(t) = X_t(\Gamma_0)$ (preserving topology and smoothness) given by 
\begin{align}
    \label{eq:surf_flow_map_appendix}
    \frac{\partial}{\partial t}X_t(y) &= v(t, X_t(y))
\end{align}
which is nearly identical to the earlier gel kinematics \eqref{eq:gel_flow_map}, just restricted to the $(d-1)$-dimensional surface $\Gamma(t)$.
The change of surface measure is given by 
\begin{align}
    \frac{\partial}{\partial t} J_\Gamma(t,y) &= J_\Gamma(t, y)(\nabla_\Gamma \cdot v(t, X_t(y))),\ J_\Gamma(0, y) = 1
\end{align}
for $y \in \Gamma_0$.
Then, for a quantity $\hat g$ which is $C^1$ in a neighborhood of $\Gamma(t)$ (or merely $C^1$ limiting from one side),
\begin{align}
    \frac{d}{dt}\int_{\Gamma(t)} \hat gd\Gamma &= \frac{d}{dt}\int_{\Gamma_0}\hat g(t, X_t(y))J_\Gamma(t, y) d\Gamma_0\\
    &= \int_{\Gamma_0} \bigg(\frac{\partial \hat g}{\partial t} + \nabla \hat g\cdot v + \hat g(\nabla_\Gamma\cdot v)\bigg)J_\Gamma d\Gamma_0.
\end{align}
Pushing forward by $X_t$ and using \eqref{eq:surf_grad_id_1_appendix} and \eqref{eq:mean_curvature_app} on the closed surface $\Gamma(t)$, this becomes
\begin{align}
    \label{eq:surf_transport_appendix}
    \frac{d}{dt}\int_{\Gamma(t)} \hat gd\Gamma &= \int_{\Gamma(t)} \bigg(\frac{\partial \hat g}{\partial t} + (2H\hat g + \nabla \hat g \cdot n)v_n\bigg)d\Gamma(t),
\end{align}
yielding the identity stated in the main text \eqref{eq:E_dot_surf_transport}.

\section{Auxiliary calculations for CIPS II: Kinetics}

From \eqref{eq:eta_i} and \eqref{eq:R_ik}, and again using the recurrence \eqref{eq:f_i_recurrence}, we have 
\begin{align}
    \label{eq:eta_expansion}
    \begin{split}
        &\sum_{k=1}^\infty R_{k}z^{f_{k}} \\
        &\quad = \gamma \bigg(c^{\rm x}z\frac{\partial \eta}{\partial z} - \frac12\sum_{p,q=1}^\infty f_{p}c_{p}z^{f_{p}-1}f_{q}c_{q}z^{f_{q}-1}\bigg)    
    \end{split}\\
    &\quad = \gamma \bigg(c^{\rm x}z\frac{\partial \eta}{\partial z} - \frac12\bigg(\frac{\partial \eta}{\partial z}\bigg)^2\bigg),
\end{align}
yielding the source term of \eqref{eq:eta_i_dynamics}.
By definition of the moments  \eqref{eq:m_l},
\begin{align}
    \label{eq:eta_2}
    &\frac{\partial^2 \eta}{\partial z^2}(t, x, 1) = \sum_{k=1}^\infty f_{k}(f_{k}-1)c_{k}(t, x) \\
    &= (f-2)^2m_{2}(t, x) + 3(f-2)m_{1}(t, x) + 2m_0(t,x).
\end{align}
Next, let us derive the Burgers-type equation for the variable $u$ stated in the main text, \eqref{eq:u_i_dynamics}.
Using momentarily the subscripts $t, z$ as shorthand for differentiation,
\begin{align}
    \label{eq:u_i_dynamics_1_appendix}
    \begin{split}
        u_t &= zc_t^{\rm x} - (\eta_t)_z\\ 
        &= -z(\nabla \cdot (v^{\rm s}c^{\rm xs} + v^{\rm g}c^{\rm xg}) + \gamma (c^{\rm x})^2) \\
        &\qquad + (\nabla \cdot v^{\rm s}\eta - \gamma H)_z,
    \end{split}
\end{align}
which becomes, using $\eta_z = zc^{\rm x} - u$ by definition~\eqref{eq:u_i},
\begin{align}
    \begin{split}
        u_t &+ \nabla \cdot [v^{\rm s}(u - zc^{\rm xg}) + v^{\rm g}zc^{\rm xg}] \\
            &+ \gamma [z(c^{\rm x})^2 + H_z]=0.
    \end{split}
\end{align}
The final derivative expands as, using again definition~\eqref{eq:u_i},
\begin{align}
    \label{eq:H_z_appendix}
    \begin{split}
        (H(z, \eta_z))_z &= -c^{\rm x}\eta_z -u\eta_{zz} \\
        &= -c^{\rm x}(zc^{\rm x} - u) - u(c^{\rm x} - u_z)\\
        &= -z(c^{\rm x})^2 + uu_z,
    \end{split}
\end{align}
giving the Burgers equation in the main text \eqref{eq:u_i_dynamics}.

\section{Auxiliary calculations for CIPS II: Kinematics}

Let the gel material derivative $\frac{D_i}{Dt} := \frac{D_i^{\rm g}}{Dt}$ (dropping superscript ${\rm g}$ for clarity as everything below refers to the gel) be defined as in \eqref{eq:gel_mat}.
Unlike other sections here, we shall retain the indices $i$ to avoid ambiguity of the material derivative $D/Dt$.
Differentiating the identity map in time, we obtain
\begin{align}
    0 &= \frac{\partial}{\partial t}x = \frac{\partial}{\partial t}X_{i,t,s}(X_{i,s,t}(x)) \\
    \label{eq:gel_kinematics_1_appendix}
    &= {\sf F}_{i,t,s}(X_{i,s,t}(x))\frac{\partial}{\partial t} X_{i,s,t} + v_i^{\rm g}(t, x).
\end{align}
Similarly, differentiating the identity in space yields
\begin{align}
    \label{eq:gel_kinematics_2_appendix}
    \begin{split}
        I &= \nabla x = \nabla (X_{i,t,s} \circ X_{i,s,t}) \\
        &\qquad = {\sf F}_{i,t,s}(X_{i,s,t}(x))\nabla X_{i,s,t}(x),
    \end{split}
\end{align}
from which it follows that
\begin{align}
    \nabla X_{i,s,t}(x) &= {\sf F}_{i,t,s}^{-1}(X_{i,s,t}(x)).
\end{align}
Thus, combining with \eqref{eq:gel_kinematics_1_appendix} we have
\begin{align}
    \label{eq:mat_deriv_pullback_appendix}
    \frac{\partial}{\partial t}X_{i,s,t} &= -\nabla X_{i,s,t}\,v_i^{\rm g},
\end{align}
or equivalently, 
\begin{align}
    \frac{D_i}{Dt} X_{i,s,t}&=0,
\end{align}
with the vector gradient convention \eqref{eq:vector_grad_convention} as used throughout; this is in some sense just a restatement of the definition of the flow map \eqref{eq:cocycle}.
Similarly, note that 
\begin{align}
    \label{eq:mat_deriv_pullback_grad_appendix}
    \frac{\partial}{\partial t}{\sf F}_{i,t,s}^{-1}(y) &= -{\sf F}_{i,t,s}^{-1}(y)\nabla v_i^{\rm g}(X_{i,t,s}(y))
\end{align} 
using the basic identity \eqref{eq:strain_rate} in the main text.

Now, let $\phi(s, t, y)$ be any function of times $s, t$ and $y \in \Omega$. 
It follows that $\phi$ evaluated by the pullback $X_{i,s,t}$, i.e. the composition $\phi(s, t, X_{i,s,t}(x)) =: (\phi_{s, t} \circ X_{i,s,t})(x)$, satisfies
\begin{align}
    \label{eq:mat_deriv_func_appendix}
    \begin{split}
        &\frac{D_i}{Dt} (\phi_{s,t} \circ X_{i,s,t}) = \frac{\partial \phi}{\partial t}(s, t, y) \\
        & + \nabla \phi_{s,t}(y) \cdot \evalbelow{\frac{\partial X_{i,s,t}}{\partial t}(x) + \nabla X_{i,s,t}(x)v_i^{\rm g}(x)}{y = X_{i,s,t}(x)}
    \end{split}\\
    & = \frac{\partial \phi}{\partial t}(s, t, y)\Big\lvert_{y = X_{i,s,t}(x)}
\end{align}
using \eqref{eq:mat_deriv_pullback_appendix}, yielding the identity in the main text \eqref{eq:f_pullback_deriv}.
(In fact, it is more commonly the case that such physical quantities are only evaluated at time $s$, i.e. $\phi(s, y) = \phi(s, X_{i,s,t}(x))$, in which case $\frac{D_i}{Dt} (\phi_s \circ X_{i,s,t}) = 0$. 
In general, however, we may have $\phi = \phi(s, t, y)$.)

Then, following the main text (see e.g. \eqref{eq:f_pullback_deriv} and onwards), all of the following functions are evaluated in composition with the pullback $X_{i,s,t}$. 
For example, below, ${\sf F}_{i,t,s}(y) = {\sf F}_{i,t,s}(X_{i,s,t}(x))$.
Thus, given the material derivative identity \eqref{eq:mat_deriv_func_appendix}, we simultaneously drop the space argument $X_{i,s,t}$ in these quantities and simply consider the partial derivative $\frac{\partial}{\partial t}$ in the following identities.
We shall make use of the following Jacobi identities throughout, using the rate \eqref{eq:strain_rate}
\begin{align}
    \label{eq:jacobi_appendix}
    \begin{split}
        \frac{\partial}{\partial t}|{\sf F}_{i,t,s}| &= |{\sf F}_{i,t,s}|\tr({\sf F}_{i,t,s}^{-1}\frac{\partial {\sf F}_{i,t,s}}{\partial t}) \\
        &=  (\nabla \cdot v_i^{\rm g}) |{\sf F}_{i,t,s}|
    \end{split}\\
    \label{eq:jacobi_inv_appendix}
    \frac{\partial}{\partial t}|{\sf F}_{i,t,s}|^{-1} &= -(\nabla \cdot v_i^{\rm g})|{\sf F}_{i,t,s}|^{-1}\\
    \label{eq:log_jacobi_appendix}
    \frac{\partial}{\partial t}\log|{\sf F}_{i,t,s}| &= \nabla \cdot v_i^{\rm g},
\end{align}
with the first by cyclicity of trace.
Thus, by definition of the stress-like tensor ${\sf A}$ \eqref{eq:stress_like_A},
\begin{align}
    \label{eq:Adot_appendix}
    \begin{split}
        \frac{\partial}{\partial t}{\sf A}_{i,t,s} &= |{\sf F}_{i,t,s}|^{-1}(\nabla v_i^{\rm g}{\sf B}_{i,t,s} + {\sf B}_{i,t,s}(\nabla v_i^{\rm g})^\intercal \\
        &\qquad - (\nabla \cdot v_i^{\rm g})({\sf B}_{i,t,s} - I))
    \end{split}\\
    \begin{split}
        &= (\nabla v_i^{\rm g}){\sf A}_{i,t,s} + {\sf A}_{i,t,s}(\nabla v_i^{\rm g})^{\intercal} - (\nabla \cdot v_i^{\rm g}){\sf A}_{i,t,s} \\
        &\qquad + |{\sf F}_{i,t,s}|^{-1}(\nabla v_i^{\rm g} + (\nabla v_i^{\rm g})^{\intercal}).
    \end{split}
\end{align}
Note finally from \eqref{eq:jacobi_inv_appendix} that the quantity \eqref{eq:gel_shear_modulus} evolves as
\begin{align}
    \label{eq:shear_rate_appendix}
    \frac{D_i^{\rm g}}{Dt}\vartheta_i &= -(\nabla \cdot v_i^{\rm g})\vartheta_i + b_i^\vartheta,
\end{align}
which becomes the transport law in the main text \eqref{eq:gel_shear_transport}.
Similarly to \eqref{eq:Adot_appendix}, we have 
\begin{align}
    \label{eq:B_lie_appendix}
    \begin{split}
        &\frac{\partial}{\partial t} {\sf B}_{i,t,s}|{\sf F}_{i,t,s}|^{-1} = \\
        &|{\sf F}_{i,t,s}|^{-1}\Big[\nabla v_i^{\rm g}{\sf B}_{i,t,s} + {\sf B}_{i,t,s}(\nabla v_i^{\rm g})^\intercal - (\nabla \cdot v_i^{\rm g}){\sf B}_{i,t,s}\Big].
    \end{split}
\end{align}

\section{Stress rate for other strain energy densities}

\paragraph{Neo-Hookean without volumetric contribution.}
Suppose instead of \eqref{eq:Psi_nh} we take the strain energy density, 
\begin{align}
    \label{eq:Psi_nh_incompressible}
    W^{\rm in}({\sf F}) &= \frac12(\tr({\sf F}^\intercal {\sf F}) - d).
\end{align}
In this case the stress-like tensor \eqref{eq:stress_like_A} defining the Cauchy stress \eqref{eq:cauchy_stress} becomes 
\begin{align}
    {\sf A}_{i,t,s}^{\rm in} &= |{\sf F}_{i,t,s}|^{-1}{\sf B}_{i,t,s},
\end{align}
dropping the argument $y$ due to the property \eqref{eq:mat_deriv_func_appendix}.
Then the calculation analogous to \eqref{eq:Adot_appendix} becomes 
\begin{align}
    \label{eq:Adot_appendix_incompressible}
    \frac{\partial}{\partial t} {\sf A}_{i,t,s}^{\rm in} &= \nabla v_i^{\rm g}{\sf A}_{i,t,s}^{\rm in} + {\sf A}_{i,t,s}^{\rm in}(\nabla v_i^{\rm g})^{\intercal} - (\nabla \cdot v_i^{\rm g}){\sf A}_{i,t,s}^{\rm in}.
\end{align}
Then the stress rate law analogous to \eqref{eq:cauchy_stress_rate} is, using the definition of the compressible upper-convected time derivative in \eqref{eq:upper_convected_lie},
\begin{align}
    \label{eq:cauchy_stress_rate_incompressible}
    \mathcal{L}_i{{\sf T}_i^{\rm in}} &= b_i^\vartheta I,
\end{align}
where the right-hand side is the now-nonvanishing Leibniz $t$-boundary contribution 
\begin{align}
    b_i^\vartheta(t, X_{i,t,t}(x)){\sf A}_{i,t,t}^{\rm in}(X_{i,t,t}(x)) &= b_i^\vartheta I,
\end{align}
which normally vanishes in the compressible case \eqref{eq:stress_like_A} (corresponding to the natural requirement that the birth frame is stress-free; in incompressible elasticity this extraneous stress is resolved by the pressure).
The upper-convected time derivative $\bigtriangledown_i$ is as defined in \eqref{eq:upper_convected_lie}.

\paragraph{A general class of compressible strain energies.}
Suppose now that we have the general strain energy 
\begin{align}
    \label{eq:Psi_nh_compressible_generalized}
    W^{U}({\sf F}) &= W({\sf F}) + U(|{\sf F}|),
\end{align}
where $W$ is the compressible neo-Hookean strain energy defined in the main text, \eqref{eq:Psi_nh}.
We assume that 
\begin{align}
    U(1) &= U'(1) = 0,
\end{align}
so that the identity deformation is always stress-free.
In this part only, let us drop all obvious subscripts and superscripts, as well as the argument $y$, and use $J=|{\sf F}_{i,t,s}|$ and let ${\sf L} = \nabla v$ for brevity.
Then, the stress-like tensor \eqref{eq:stress_like_A} becomes for \eqref{eq:Psi_nh_compressible_generalized},
\begin{align}
    \begin{split}
        {\sf A}^U &= {\sf A} + J^{-1}\frac{\partial}{\partial {\sf F}}U(J){\sf F}^{\intercal}\\
        &= {\sf A} + U'(J)I.
    \end{split}
\end{align}
Then, using the operator $\mathcal L$ from \eqref{eq:upper_convected_lie},
\begin{align}
    \mathcal L (U'(J)I) &= \bigg(\frac{\partial}{\partial t} U'(J) + (\nabla \cdot v)U'(J)\bigg)I -2U'(J){\sf D}\\
    &= (\nabla \cdot v)(JU''(J) + U'(J))I - 2U'(J)D.
\end{align}
It follows that the rate is, re-using the calculation from \eqref{eq:Adot_appendix}, 
\begin{align}
    \label{eq:generalized_stress_rate_appendix}
    \mathcal{L}{{\sf A}^U} &= 2{\sf D}(J^{-1} - U'(J))+ (\nabla \cdot v)(JU''(J) + U'(J))I.
\end{align}

\section{Auxiliary calculations for CIPS II: Force-balances}

\paragraph{Determination of chemical potentials.}
As before, we shall drop subscripts $i$.
Let us now determine the contributions to the chemical potential arising from the entropy of sol \eqref{eq:ent_i_s_gel}, as analogously done before for CIPS I \eqref{eq:pregel_ns_appendix}.
Note that by definition of $N^{\rm s}$ \eqref{eq:N_i_s} and \eqref{eq:ent_i_s_gel}, we have 
\begin{align}
    {\rm Ent}_i^{\rm s} = \frac{\phi^{\rm s}}{N^{\rm s}}\log\phi^{\rm s} &= \frac{\nu m_0}{N}\log \phi^{\rm s},
\end{align}
hence from the generating-function derived closure for $m_0$ \eqref{eq:m_i_0}, we have
\begin{align}
    \label{eq:c_x_deriv_ent_gel_appendix}
    \frac{\partial}{\partial c^{\rm x}}{\rm Ent}_i^{\rm s} &= \frac{\nu}{2N}\log \phi^{\rm s}.
\end{align}
Similarly, the variation of entropy with respect to the auxiliary variable $u$ \eqref{eq:u_s} is
\begin{align}
    \label{eq:u_phi_s_variation_appendix}
    \begin{split}
        &\delta_u{\rm Ent}_i^{\rm s} = \\
        &\bigg(\frac{2\nu}{N^{\rm s}(f-2)}-\frac{\nu}{N}\log\phi^{\rm s}\bigg)\int_0^1\delta u(z)dz - \frac{\delta u(1)\nu}{N^{\rm s}(f-2)}.
    \end{split}
\end{align} 

\paragraph{Sol force-balance.}
Let us first define for convenience 
\begin{align}
    \mu^{\rm c} &:= k_BT\frac{\partial w}{\partial c^{\rm x}}.
\end{align}
Recalling the chemical potentials defined in \eqref{eq:E_dot_mix}-\eqref{eq:E_dot_surf}, we have the following cancellation in the thermodynamic contribution to the sol variations in the bulk,
\begin{align}
    \label{eq:sol_var_R_appendix}
    &\frac{\delta \mathcal R_{\rm PB}}{\delta v^{\rm s}}\bigg\lvert_\Omega = \ldots + c^{\rm xs} \nabla \mu^{\rm x} + (\overline u - \frac{c^{\rm xg}}{2})\nabla \mu^{\rm a}.
\end{align}
Recalling from \eqref{eq:m_i_0} that $m_0 = \frac{c^{\rm x}}{2} - \overline u$, the remainder becomes 
\begin{align}
    &c^{\rm xs}\nabla \mu^{\rm x} + \bigg(\frac{c^{\rm xs}}{2} - m_0\bigg)\nabla \mu^{\rm a}\\
    \label{eq:r_sol_simp_1_appendix}
    &=c^{\rm xs} \nabla (\mu^{\rm c} + \mu^{\rm b}) - m_0\nabla \mu^{\rm a}.
\end{align}
Recalling that 
\begin{align}
    \label{eq:mu_a_b_appendix}
    \mu^{\rm a} &= 2\mu^{\rm b} - k_BT\frac{1}{m_0}{\rm Ent}^{\rm s},
\end{align}
we have 
\begin{align}
    &c^{\rm xs}\nabla \mu^{\rm b} - m_0\nabla \mu^{\rm a}\\
    &= (c^{\rm xs} - 2m_0)\nabla \mu^{\rm b} +  k_BT m_0\nabla \frac{1}{m_0}{\rm Ent}^{\rm s}\\
    &= \frac{\phi^{\rm s}(f-2)}{\nu}\nabla \mu^{\rm b} + k_BT \frac{\nabla \phi^{\rm s}}{N^{\rm s}}
\end{align}
recalling the relationship in the main text \eqref{eq:phi_xs_m0_rel} and definition~\eqref{eq:N_i_s_gel}.
This further becomes 
\begin{align}
    \label{eq:r_sol_simp_1a_appendix}
    &= k_BT\bigg(\phi^{\rm s} \nabla \frac{1}{N^{\rm s}}  + \frac{\nabla \phi^{\rm s}}{N^{\rm s}}\bigg) = k_BT\nabla \bigg(\frac{\phi^{\rm s}}{N^{\rm s}}\bigg)
\end{align}
yielding finally that the remainder \eqref{eq:r_sol_simp_1_appendix} becomes 
\begin{align}
    \label{eq:r_sol_simp_2_appendix}
    c^{\rm xs}\nabla \mu^{\rm c} +k_BT\nabla \bigg(\frac{\phi^{\rm s}}{N^{\rm s}}\bigg),
\end{align}
yielding the identity in the main text \eqref{eq:R_var_sol_v}.
Let us similarly note that the sol force-balance at the surface \eqref{eq:lambda_i_sol_surf} acquires terms 
\begin{align}
    \label{eq:r_sol_surf_simp_1_appendix}
    -\frac{\delta \mathcal R_{\rm PB}}{\delta v^{\rm s}}\bigg\lvert_\Gamma &= \ldots + c^{\rm xs}\mu^{\rm x} + (\overline u - \frac{c^{\rm xg}}{2})\mu^{\rm a},
\end{align}
which by identical logic to \eqref{eq:sol_var_R_appendix}-\eqref{eq:r_sol_simp_1a_appendix} becomes 
\begin{align}
    \label{eq:r_sol_surf_simp_2_appendix}
    &= \ldots + c^{\rm xs}\mu^{\rm c} + k_BT\bigg(\frac{\phi^{\rm s}}{N^{\rm s}} + {\rm Ent}^{\rm s}\bigg),
\end{align}
yielding the identity in the main text \eqref{eq:lambda_i_sol_surf}.

\paragraph{Gel force-balance.}
Next, the gel force-balance in the bulk \eqref{eq:R_var_gel_v} acquires terms 
\begin{align}
    \label{eq:gel_var_R_appendix}
    &\frac{\delta \mathcal R_{\rm PB}}{\delta v^{\rm g}}\bigg\lvert_\Omega = \ldots +  c^{\rm xg}\nabla \mu^{\rm x} + \frac{c^{\rm xg}}{2}\nabla \mu^{\rm a} - c^{\rm xg}\nabla \mu^{\rm b},
\end{align}
where the remainder term is, using once again \eqref{eq:mu_a_b_appendix}, 
\begin{align}
    \label{eq:gel_var_R_appendix_2}
    &c^{\rm xg}\nabla \bigg(\mu^{\rm x} - k_BT\frac{\nu\log\phi^{\rm s}}{2N}\bigg)= c^{\rm xg}\nabla \mu^{\rm c},
\end{align}
yielding \eqref{eq:R_var_gel_v}.
Similarly, we have the surface cancellation 
\begin{align}
    \label{eq:gel_var_R_surf_appendix}
    -\frac{\delta \mathcal R_{\rm PB}}{\delta v^{\rm g}}\bigg\lvert_\Gamma &= \ldots + c^{\rm xg}\mu^{\rm x} + \frac{c^{\rm xg}}{2}\mu^{\rm a} - c^{\rm xg}\frac{k_BT\nu}{N^{\rm s}(f - 2)}\\
    &= \ldots + c^{\rm xg}\mu^{\rm c}
\end{align}
yielding \eqref{eq:lambda_i_gel_surf}.

\section{Auxiliary calculations for CIPS III}

\paragraph{Kinematics.}

Recalling the pair-frame $(x_i, x_j)$ defined in the main text \eqref{eq:pair_frame}, such that $X_{i,s,t}(x_i) = y = X_{j,s,t}(x_j)$, define the map 
\begin{align}
    X_{ij,s,t}(x_i, x_j) &= X_{i,s,t}(x_i) = X_{j,s,t}(x_j) = y.
\end{align}
Then, with the mixed material derivative as defined in the main text \eqref{eq:ij_gel_mat}, we have of course
\begin{align}
    \frac{D_{ij}}{Dt} X_{ij,s,t} 
    &=\frac{\partial X_{i,s,t}}{\partial t}(x_i) + \nabla X_{i,s,t}(x_i)v_i^{\rm g}(x_i)\\
    &= \frac{\partial X_{j,s,t}}{\partial t}(x_j) + \nabla X_{j,s,t}(x_j)v_j^{\rm g}(x_j)  = 0
\end{align}
symmetrically. 
Hence for a function $\phi(s, t, y)$, we have 
\begin{align}
    \label{eq:mat_deriv_func_ij_appendix}
    \begin{split}
        &\frac{D_{ij}}{Dt} (\phi_{s,t} \circ X_{ij,s,t})(x_j, x_i) = \\
    & \frac{\partial \phi}{\partial t}(s, t, y) + \nabla \phi_{s, t}(y) \cdot \frac{D_{ij}}{Dt}X_{ij,s,t} = \frac{\partial \phi}{\partial t}(s, t, y).
    \end{split}
\end{align}
Next, dropping all subscripts for the moment, letting $\varphi \in C_c^1((0, T)\times\Omega\times\Omega)$ be a compactly supported test function, we have, integrating by parts 
\begin{align}
    \label{eq:lambda_transport_appendix}
    \begin{split}
        &\int_0^T\!\!\int_{\Omega\times\Omega} \varphi(t, x, x')\frac{D_{ij}}{Dt}\Lambda(x, x')\,dx\,dx'\,dt \\
        &\ = -\int_0^T\!\!\int_{\Omega\times\Omega}\Lambda(x, x')\bigg(\frac{\partial \varphi}{\partial t} + \nabla_x \cdot (v_i(x)\varphi(t, x, x'))\\
        &\  + \nabla_{x'} \cdot (v_j(x')\varphi(t, x, x'))\bigg)\,dx\,dx'\,dt
    \end{split}\\
    &= -\int_0^T\!\!\int_{\Omega\times\Omega}\Lambda(x, x')\bigg(\frac{D_{ij}}{Dt}\varphi + (\nabla \cdot v_{ij})\varphi\bigg)\,dx\,dx'\,dt
\end{align}
yielding the measure-transport identity stated in the main text, \eqref{eq:lambda_ij_rate}.

\paragraph{Rate of the mixed stress.}

We refer to the development of the cross-strain energy, \eqref{eq:E_ij} onwards in the main text.
The following explicit derivation of rates for the mixed-stress ${\sf T}_{ij}$ (\eqref{eq:T_ij} in the main text) primarily serves to make clear the motivation for defining the second-moment of strain tensor \eqref{eq:M_tensor}.
Let us define the strain-rate tensors 
\begin{align}
    \label{eq:D_ij_appendix}
    {\sf D}_i &= \frac12({\sf L}_i + {\sf L}_i^\intercal),\quad {\sf D}_j = \frac12({\sf L}_j + {\sf L}_j^\intercal),    
\end{align}
with ${\sf L}_i, {\sf L}_j$ the velocity gradients as defined in \eqref{eq:ij_strain_rate_tensors}.
We have from the mixed strain rate \eqref{eq:ij_strain_rate} that 
\begin{align}
    &\frac{\partial \sigma_{ij,t,s}}{\partial t} = b_{ij}^\vartheta\,
    \begin{psmallmatrix}
        {\sf L}_i{\sf B}_{ij} + {\sf B}_{ij}{\sf L}_i^\intercal - 2{\sf F}_{ij}{\sf D}_j{\sf F}_{ij}^\intercal \\
        {\sf L}_j^\intercal {\sf C}_{ij} + {\sf C}_{ij}{\sf L}_j - 2{\sf F}_{ij}^\intercal {\sf D}_i{\sf F}_{ij}
    \end{psmallmatrix}\\
    \label{eq:sigma_ij_rate}
    &= 
    \begin{psmallmatrix}
        {\sf L}_i \sigma_{ij}^{\rm fst} + \sigma_{ij}^{\rm fst} {\sf L}_i^\intercal \\ 
        -{\sf L}_j^\intercal \sigma_{ij}^{\rm snd} - \sigma_{ij}^{\rm snd} {\sf L}_j
    \end{psmallmatrix}
    + 2b_{ij}^\vartheta\, 
    \begin{psmallmatrix}
        {\sf D}_i - {\sf F}_{ij}{\sf D}_j{\sf F}_{ij}^\intercal\\
        {\sf D}_j - {\sf F}_{ij}^\intercal {\sf D}_i{\sf F}_{ij}
    \end{psmallmatrix}.
\end{align} 
Note that $\sigma_{ij}^{\rm fst}$ is upper-convected, while $\sigma_{ij}^{\rm snd}$ is lower-convected. 
We shall make this clear in a moment.
With the two-gel material derivative as defined in \eqref{eq:ij_gel_mat}, the Cauchy stress rate is (again dropping subscripts from $\Lambda$), using the transport of measure \eqref{eq:lambda_ij_rate}
\begin{align}
    \label{eq:T_ij_rate_pre}
    \begin{split}
        &\bigg(\frac{D_{ij}}{Dt} + (\nabla \cdot v_{ij})\bigg){\sf T}_{ij}^{\{{\rm fst, snd}\}} = \\
        &\qquad \int_0^t\!\int_\Omega \frac{\partial\sigma_{ij}}{\partial t}^{\{{\rm fst, snd}\}}\!\!\!\!\!\!\!\!\!\!\!\!\!\!\!\!\!\!\Lambda(x, x')\,dy\,ds
    \end{split} 
\end{align}
with no $t$-boundary contribution since $\sigma_{ij,t,t}^{\{{\rm fst, snd}\}} = 0$ by \eqref{eq:sigma_ij}.
Let us now define the upper- and lower-convected derivatives \cite{hinch_oldroyd_2021}, now acting upon two-point functions ${\sf A} = {\sf A}(x, x')$ via the pair-material derivative \eqref{eq:ij_gel_mat},
\begin{align}
    \overset{\,\, \bigtriangledown_i}{\sf A} &= \frac{D_{ij}}{Dt}{\sf A} - {\sf L}_i(x){\sf A} - {\sf A}{\sf L}_i^\intercal(x)\\
    \overset{\,\, \bigtriangleup_j}{\sf A} &= \frac{D_{ij}}{Dt}{\sf A} + {\sf L}_j^\intercal(x'){\sf A} + {\sf A}{\sf L}_j(x').
\end{align}
It follows from \eqref{eq:sigma_ij_rate} that the rate \eqref{eq:T_ij_rate_pre} is expressible as 
\begin{align}
    \label{eq:mixed_stress_rate_appendix_1}
    \begin{split}
        &\big[\overset{\bigtriangledown_i}{{\sf T}_{ij}^{\rm fst}} + (\nabla \cdot v_{ij}){\sf T}_{ij}^{\rm fst}\big]^{ab}(x, x') = \\
        &\qquad 2(\vartheta_{ij}{\sf D}_i^{ab}(x) - {\sf M}_{ij}^{abcd}{\sf D}_j^{cd}(x'))  
    \end{split}\\
    \label{eq:mixed_stress_rate_appendix_2}
    \begin{split}
        &\big[\overset{\bigtriangleup_j}{{\sf T}_{ij}^{\rm snd}} + (\nabla \cdot v_{ij}){\sf T}_{ij}^{\rm snd}\big]^{cd}(x, x') = \\
        &\qquad 2(\vartheta_{ij}{\sf D}_j^{cd}(x') - {\sf M}_{ij}^{abcd}{\sf D}_i^{ab}(x))
    \end{split}
\end{align}
in terms of the moment \eqref{eq:M_tensor} defined in the main text, noting the identities
\begin{align}
    \label{eq:indices_transpose}
    ({\sf A}{\sf B}{\sf A}^\intercal)^{ab} &= {\sf A}^{ac}{\sf A}^{bd}{\sf B}^{cd},\ ({\sf A}^\intercal {\sf B}{\sf A})^{cd} = {\sf A}^{ac}{\sf A}^{bd}{\sf B}^{ab}.
\end{align}
This motivates its definition, and since it closes in terms of itself, we evolve it rather than the Cauchy stresses \eqref{eq:mixed_stress_rate_appendix_1}, \eqref{eq:mixed_stress_rate_appendix_2}.
The operators on the left-hand sides of \eqref{eq:mixed_stress_rate_appendix_1}, \eqref{eq:mixed_stress_rate_appendix_2} may be viewed as Lie derivatives along the pair of velocities $v_i, v_j$, although we do not discuss this formulation further here.

\section{Distributional solutions to Moving-PolyB}

We say that the cell transport equation~\eqref{eq:cell_adv_dist} admits a solution $\mathds{1}^{\rm c}(t, x)$ in the distributional sense over $t \in [0, T]$ if 
\begin{align}
    \label{eq:cell_adv_dist_appendix}
    \int_0^T\int_{\Tilde \Omega} \big(\partial_t \varphi + \nabla \varphi \cdot v^{\rm c}\big)d\mathds{1}^{\rm c}(t, x) &= 0
\end{align}
for all compactly supported, once continuously differentiable test functions $\varphi \in C_c^{1}((0, T) \times \Tilde \Omega)$.

\section{Diffuse-domain method}

Let us abbreviate the cell phase-fields as defined in the main text \eqref{eq:single_cell_phase} by $\phi_\varepsilon^{\rm c} =: \phi_\varepsilon$, $\phi_{\varepsilon,a}^{\rm c} =: \phi_a$, and $v_a := v_a^{\rm c}$ for brevity. 
We shall also abbreviate summations over cell indices as $\sum_a = \sum_{a=1}^M$.
First,
\begin{align}
    \label{eq:analytical_surface_diffuse_measure}
    \nabla \phi_a &= -\frac{3}{2\varepsilon} \operatorname{sech}^2\bigg(\frac{3r_a}{\varepsilon}\bigg)\hat r_a,\\
    \label{eq:spherical_df_appendix}
    r_a(x) &= |x - c_a| - R_a,\quad \hat r_a = \frac{x-c_a}{|x-c_a|},
\end{align}
making the assumption as we have throughout the main text that the cellular domains $\Omega_a$ are spheres of radii $R_a$ with centers 
\begin{align}
    c_a(t) &= c_a(0) + x_a^{\rm c}(t)
\end{align}
with the latter given by \eqref{eq:rigid_cell_ode}.
Next, using the eikonal property $|\nabla r_a| = 1$ of the signed distance (which holds in general, not just for the spherical case \eqref{eq:spherical_df_appendix}), and recalling $0 \le \phi_a \le 1$ by construction,
\begin{align}
    \label{eq:cell_phase_double_well}
    |\nabla \phi_a| &= \bigg|\frac{3}{2\varepsilon}\bigg(\tanh\frac{3r_a}{\varepsilon} + 1\bigg)\bigg(\tanh\frac{3r_a}{\varepsilon} - 1\bigg)\nabla r_a\bigg|\\
    \label{eq:cell_phase_double_well_2}
    &= \frac{6}{\varepsilon}\phi_a(1-\phi_a) = \frac{1}{\varepsilon}\sqrt{B(\phi_a)},
\end{align}
as claimed in the main text \eqref{eq:diffuse_width}.
Then, from \eqref{eq:cell_phase_double_well} as well as \eqref{eq:single_cell_phase}, we have the estimate for $r_a > 0$
\begin{align}
    \label{eq:cell_phase_grad_est_appendix}
    |\nabla \phi_a| &\le \frac{6}{\varepsilon}\phi_a \le \frac{6}{\varepsilon}e^{-6r_a/\varepsilon}. 
\end{align}
Lastly, the diffuse surface measure $d\Gamma_\varepsilon = |\nabla \phi_\varepsilon|dx$ \eqref{eq:diffuse_measures} is simply given by \eqref{eq:analytical_surface_diffuse_measure} and 
\begin{align}
    |\nabla \phi_\varepsilon| &= \bigg|\sum_a \nabla \phi_a\bigg|.
\end{align}
Next, let us define per-cell complement and surface measures, analogously to \eqref{eq:diffuse_measures}, \eqref{eq:diffuse_normal} as
\begin{align}
    dx_a &:= \chi_a d\Tilde x,\ \chi_a = (1-\phi_a),\ n_a,\ d\Gamma_a
\end{align}
and note that 
\begin{align}
    \frac{\partial \chi_a}{\partial t} &= v_a \cdot \nabla \phi_a
\end{align}
from \eqref{eq:diffuse_cell_transport}.
This lets us establish a diffuse equivalent of the Reynolds transport theorem for a function $f$ as
\begin{align}
    \label{eq:diffuse_reynolds_appendix}
    \frac{d}{dt}\int_{\Tilde \Omega} f\,dx_a &= \int_{\Tilde \Omega}\frac{\partial f}{\partial t}dx_a + \int_{\Tilde \Omega}f(v_a \cdot n_a)d\Gamma_a.
\end{align}
Similarly, for the total cell phase-field  $\phi_\varepsilon$ \eqref{eq:total_cell_phase},
\begin{align}
    \label{eq:diffuse_reynolds_total_appendix}
    \frac{d}{dt}\int_{\Tilde \Omega} fdx_\varepsilon &= \int_{\Tilde \Omega}\frac{\partial f}{\partial t}dx_\varepsilon + \int_{\Tilde \Omega}f\sum_a v_a\cdot n_a d\Gamma_a.
\end{align}
Next, we have
\begin{align}
    \label{eq:grad_norm_rate}
    \frac{\partial}{\partial t} |\nabla \phi_a| &= \nabla \frac{\partial \phi_a}{\partial t} \cdot n_a,\quad \frac{\partial}{\partial t}|\nabla \phi_\varepsilon|= \nabla \frac{\partial \phi_\varepsilon}{\partial t} \cdot n_\varepsilon.
\end{align} 
Using \eqref{eq:grad_norm_rate}, integrating by parts on $\Tilde \Omega$, and substituting the transport law for $\phi_a$ from the main text \eqref{eq:diffuse_cell_transport}, we have for a function $f$
\begin{align}
    \label{eq:diffuse_surface_transport_appendix}
    \begin{split}
        &\frac{d}{dt} \int_{\Tilde \Omega} f d\Gamma_a = \int_{\Tilde \Omega}\frac{\partial f}{\partial t}d\Gamma_a + \int_\Sigma \bigg(f\frac{\partial \phi_a}{\partial t}n_a \cdot n_\Sigma\bigg) d\Sigma \\
        &+ \int_{\Tilde \Omega}(\nabla \cdot f n_a)(v_a \cdot \nabla \phi_a)d\Tilde x
    \end{split}
\end{align}
with the surface integral on $\Sigma$ vanishing by the zero contact angle condition \eqref{eq:eggshell_contact_angles} for the domain phase-field $\phi_a$ in the main text.
Then, \eqref{eq:diffuse_surface_transport_appendix} becomes the level-set transport identity
\begin{align}
    \label{eq:diffuse_surface_transport_appendix_2}
    \frac{d}{dt} \int_{\Tilde \Omega} f d\Gamma_a&= \int_{\Tilde \Omega}\bigg(\frac{\partial f}{\partial t} + (2H_a f + \nabla f \cdot n_a)(v_a \cdot n_a)\bigg)d\Gamma_a,
\end{align}
using the definition of diffuse mean curvature \eqref{eq:diffuse_mean_curvature}.
This is the diffuse form of the sharp-interface surface transport theorem as derived earlier, \eqref{eq:surf_transport_appendix}.
Similarly, using \eqref{eq:grad_norm_rate} again for the total cell phase-field $\phi_\varepsilon$, 
\begin{align}
    \begin{split}
        &\frac{d}{dt}\int_{\Tilde \Omega}fd\Gamma_\varepsilon = \int_{\Tilde\Omega}\frac{\partial f}{\partial t}d\Gamma_\varepsilon + \int_\Sigma \bigg(f\frac{\partial \phi_\varepsilon}{\partial t}n_\varepsilon \cdot n_\Sigma\bigg)d\Sigma\\
        &+ \int_{\Tilde \Omega}(\nabla \cdot fn_\varepsilon)\sum_a(v_a\cdot \nabla \phi_a)d\Tilde x,
    \end{split}
\end{align}
which again using zero contact angles \eqref{eq:eggshell_contact_angles} and mean curvature of total cell phase \eqref{eq:diffuse_mean_curvature}, becomes 
\begin{align}
    \label{eq:diffuse_surface_transport_appendix_total_2}
    \begin{split}
        \frac{d}{dt}\int_{\Tilde \Omega}fd\Gamma_\varepsilon &= \int_{\Tilde \Omega}\frac{\partial f}{\partial t}d\Gamma_\varepsilon \\
        &+ \int_{\Tilde \Omega}(2H_\varepsilon f + \nabla f \cdot n_\varepsilon)\sum_a (v_a\cdot n_a)d\Gamma_a,    
    \end{split}
\end{align} 
yielding the result in the main text \eqref{eq:diffuse_E_dot_bulk_surf_transport}.

Next, note that the diffuse $u$-flux condition \eqref{eq:diffuse_u_flux} contains the term
\begin{align}
    \label{eq:diffuse_u_flux_appendix}
    &\sum_a (J_i^{\rm u} - v_au_i)\cdot \nabla \phi_a \\
    &=\sum_a \bigg[v_i^{\rm s}(u_i - zc_i^{\rm xg}) + v_i^{\rm g}zc_i^{\rm xg} - v_au_i\bigg]\cdot \nabla \phi_a\\
    &=zc_i^{\rm xg}\frac{D_i^{\rm g}}{Dt}\phi_\varepsilon + \sum_a \bigg[v_i^{\rm s}(u_i - zc_i^{\rm xg}) + v_azc_i^{\rm xg} - u_iv_a\bigg]\cdot \nabla \phi_a\\
    &= \sum_a (v_i^{\rm s} - v_a)(u_i - zc_i^{\rm xg})\cdot \nabla \phi_a
\end{align} 
where we used the diffuse gel non-crossing condition \eqref{eq:diffuse_gel_noncrossing}.

\section{Finite volume scheme for gelation kinetics}

\begin{figure*}[t]
    \includegraphics[width=0.95\textwidth]{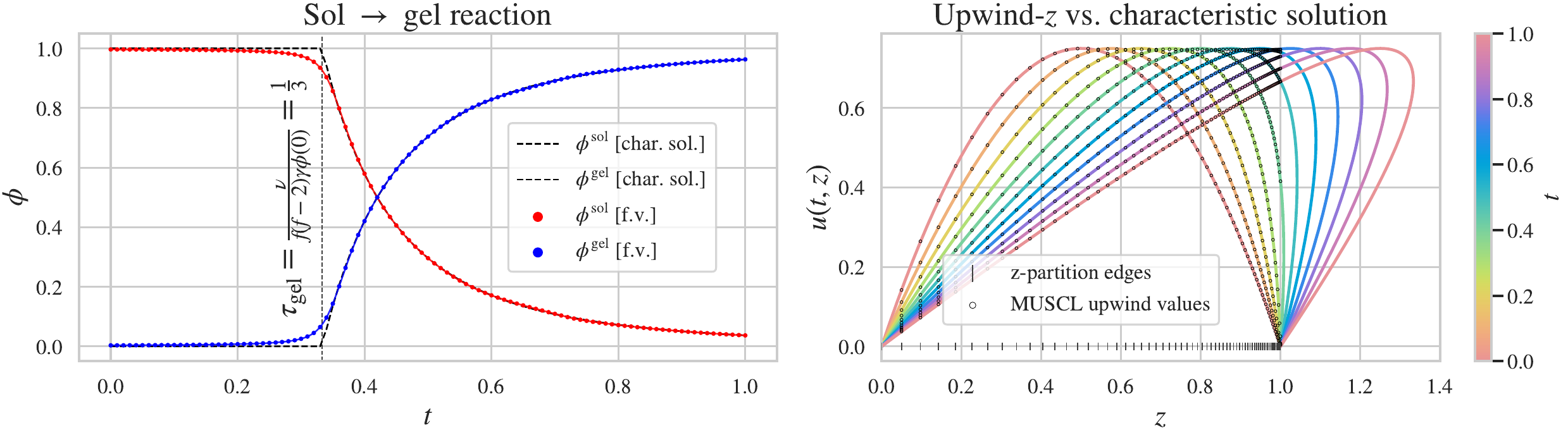} 
    \caption{Comparison of the characteristic solution to the gelation kinetics \eqref{eq:u_i_dynamics} versus the finite-volume solution with zero spatial fluxes. Exact values (black) are plotted against the upwind values of the MUSCL scheme \eqref{eq:u_fv_dt} up to and through the gel point at $t = 1/3$.
    Right-biased grid in $z$ used \eqref{eq:u_node_bias} with geometric ratio $r=1.05$. 
    Solution shown at a randomly chosen mesh node.
    Kinetic parameters are functionality $f=3$, crosslinking rate $\gamma=1$, molecular volume $\nu=1$ and initial homogeneous sol volume fraction $\phi_0 = 1$.
    Good agreement is established with the characteristic solution up to and through the gel point, shown in the second panel at $z=1$.
    As with the Beam-Warming scheme used in \cite{fogelson_framework_2015}, some diffusion is observed around the gel point (left panel), with otherwise good agreement for early and late times.}
    \label{fig:gelation}
\end{figure*}

Let us recall from \eqref{eq:hat_u_i} (main text) that we are interested in solving the inviscid Burgers equation 
\begin{align}
    \label{eq:u_burgers_appendix}
    \frac{\partial u}{\partial t} + \frac{\partial}{\partial z}\bigg(\gamma \frac{u^2}{2}\bigg) &= 0\ \text{ on } z \in [0, 1]
\end{align}
with the Dirichlet boundary condition at $z=0$ and outflow boundary condition at $z=1$.
We shall drop the subscript $i$ of $u_i$ from the main text, \eqref{eq:hat_u_i}, as they are understood to apply throughout.
Here we use a finite-volume discretization in $z$ following the \textit{monotone upstream-centered scheme for conservation laws} (MUSCL), a total-variation diminishing (TVD) scheme for which we use the van Leer slope limiter \cite{van_leer_towards_1979}.
Let 
\begin{align}
    \label{eq:u_z_nodes}
    \{I_b &:= [z_{b-\frac12}, z_{b+\frac12}]\}_{b=1}^B,\ z_{\frac12}=0,\ z_{B+\frac12}=1
\end{align}
be a partition of $[0, 1]$ into $B$ finite-volume partitions with partition centers 
\begin{align}
    \label{eq:z_b_midpoints}
    z_b &:= \frac12\Big(z_{b-\frac12} + z_{b+\frac12}\Big).
\end{align}
The unknowns of the scheme are the approximate partition averages, which are simply the scalars
\begin{align}
    \label{eq:u_z_averages} 
    u_{b}(t) &\approx \frac{1}{\Delta z_b}\int_{I_b} u(t, z)\,dz,\ \Delta z_b = |I_b|.
\end{align}
As noted in the main text \eqref{eq:mech_utrace_discrete}, the position of the
final node $z_B$ introduces an $O(\Delta z_B)$ error which we shall diminish by
using the geometrically right-biased partitioning scheme for the nodes \eqref{eq:u_z_nodes},
\begin{align}
    \label{eq:u_node_bias}
    z_{b+\frac12} = \frac{1-r^{-b}}{1-r^{-B}},\quad \Delta z_b &= \frac{(r-1)r^{B-b}}{r^B-1},\ r\ge 1
\end{align}
for factor $r$, i.e. the partition lengths satisfy $\Delta z_b / \Delta z_{b+1} = r$.
This refines the partition \eqref{eq:u_z_nodes} towards $z=1$, with the uniform partition recovered as $r \downarrow 1$.
The final partition width is therefore
\begin{align}
    \label{eq:u_node_bias_last}
    \Delta z_B &= \frac{r-1}{r^B-1},
\end{align}
decreasing the $O(\Delta z_B)$ left-trace error \eqref{eq:mech_utrace_discrete} with increasing $r$ and $B$ (while trading off against a more restrictive CFL condition \eqref{eq:u_fv_cfl}). 

From these, \cite{van_leer_towards_1979} uses the piecewise-linear reconstructions from the unknowns \eqref{eq:u_z_averages}, the functions
\begin{align}
    u_{b}(t, z) &:= u_{b}(t) + \sigma_b(z-z_b),
\end{align} 
where $\sigma_b$ is a slope, imposed shortly.
This defines the left- and right-reconstructions of the values at the partition endpoints $z_{b+\frac12}$ as 
\begin{align}
    \label{eq:u_b_left_trace}
    u_{b+\frac12}^-(t) &:= u_{b}(t) + \sigma_b(t)\frac{\Delta z_b}{2},\\
    u_{b+\frac12}^+(t) &:= u_{b+1}(t) - \sigma_{b+1}(t)\frac{\Delta z_{b+1}}{2},
\end{align}
with the Dirichlet condition at $z=0$, consistently with the continuum equation~\eqref{eq:dirichlet_z_u_i},
\begin{align}
    \label{eq:u_fv_dirichlet}
    u_{\frac12}^-(t) &= 0.
\end{align}
We then take the upwind flux as in the original Beam-Warming scheme \cite{fogelson_framework_2015}, since $u \ge 0$ and the direction of advection is to the right,
\begin{align}
    \label{eq:u_upwind_flux}
    h_{b+\frac12}(t) &:= \frac{\gamma}{2}\Big(u_{b+\frac12}^-(t)\Big)^2,
\end{align}
and the finite-volume scheme for the unknowns \eqref{eq:u_z_averages} finally reads 
\begin{align}
    \label{eq:u_fv_dt}
    \frac{du_b}{dt}  &= - \frac{1}{\Delta z_b}\Big(h_{b+\frac12}-h_{b-\frac12}\Big).
\end{align}
Finally, the total-variation diminishing (TVD) property of the scheme \cite{van_leer_towards_1979} is given by the limited slope 
\begin{align}
    \sigma_b &:= \begin{cases}  
        \frac{2m_b^-m_b^+}{m_b^- + m_b^+} & m_b^-m_b^+ > 0\\
        0 & \text{otherwise},
    \end{cases}
\end{align}
where the left- and right-slopes are 
\begin{align}
    m_b^- &= \frac{u_b - u_{b-1}}{z_b-z_{b-1}},\quad m_b^+ = \frac{u_{b+1}-u_b}{z_{b+1}-z_b},
\end{align}
with the left-boundary value consistent with \eqref{eq:u_fv_dirichlet}
\begin{align}
    m_1^- &=\frac{u_1 - u(0)}{z_1 - z_{\frac12}} = \frac{u_1}{z_1}
\end{align}
and right boundary value simply the zero-slope (Neumann) value
\begin{align}
    \label{eq:muscl_boundary_slope}
    m_B^+(t) &= 0.
\end{align}
Then, the left trace is given approximately by the reconstruction, using the boundary slope \eqref{eq:muscl_boundary_slope}
\begin{align} 
    \label{eq:u_muscl_left_trace}
    u(t, 1)^{-} &\approx u_{B+\frac12}^- = u_B
\end{align}
and the integral $\overline u$ (recall \eqref{eq:bar_u_i}) is approximated by the finite-volume quadrature  
\begin{align}
    \label{eq:fv_quadrature}
    \overline u_i(t) &\approx \sum_{b=1}^B \Delta z_b u_{b}(t).
\end{align}
Note that under this definition, due to the conservative form \eqref{eq:u_fv_dt} and the Dirichlet condition \eqref{eq:u_fv_dirichlet},
\begin{align}
    \frac{d}{dt} \overline u_i &= h_{\frac12} - h_{B+\frac12} = -\frac{\gamma}{2}\Big(u_{B+\frac12}^-\Big)^2 \\
    &= -\frac{\gamma }{2}(\hat u_i(t, 1)^{-})^2,
\end{align}
which is the exact continuum flux \eqref{eq:bar_u_i_dot} as required.
Lastly, since the characteristics travel with speed $\gamma u$ as we state below, the CFL condition for the scheme \eqref{eq:u_fv_dt} is 
\begin{align}
    \label{eq:u_fv_cfl}  
    \Delta t < {\rm CFL}_u\cdot \min_b\bigg[\frac{\Delta z_b}{\gamma \max\Big(u_{b-\frac12}^-,u_{b+\frac12}^-\Big)}\bigg],
\end{align}
and we shall choose $\Delta t, \Delta z_b$ accordingly.
Finally, we shall benchmark this scheme against the characteristics 
\begin{align}
    \label{eq:u_characteristics}
    \frac{d}{dt}u(t, z(t)) &= \frac{\partial u}{\partial z}\frac{dz}{dt} + \frac{\partial u}{\partial t} = 0,\quad \frac{dz}{dt} = \gamma u.
\end{align}
Consistently with \eqref{eq:u_i_ic}, we shall set as initial condition the unreacted monomer concentration $c_0$, which yields
\begin{align}
    u(0, \xi) &= u_0(\xi) = fc_0(\xi - \xi^{f-1}),
\end{align}
where $\xi \in [0, 1]$ are now fixed nodes upon the domain, while the characteristic curve is 
\begin{align}
    z(t, \xi) &= \xi + \gamma u_0(\xi)t.
\end{align}
As we are using the upwind flux in the scheme \eqref{eq:u_upwind_flux}, we shall compare the characteristics against the left-trace values $u_{b+\frac12}^-$ \eqref{eq:u_b_left_trace} located at nodes $z_{b+\frac12}$ \eqref{eq:u_z_nodes}, which are determined at time $t$ by solving for 
\begin{align}
    \label{eq:u_z_char_roots}
    z(t, \xi_*) &= z_{b+\frac12},\quad u_0(\xi_*),
\end{align}
which in general has multiple real roots, resulting in the multivaluedness at $z=1$ as shown in Fig.~\ref{fig:gelation}.

\bibliography{arxiv_references}

\end{document}